\documentclass[longauth]{aa}
\usepackage{natbib}
\usepackage{float}
\usepackage{amsmath,amssymb}
\usepackage{xcolor}
\definecolor{darkblue}{rgb}{0.00,0.00,0.55}
\usepackage{txfonts}
\usepackage{url}
\usepackage{hyperref}
\usepackage{graphicx}
\usepackage{subcaption}
\usepackage{placeins}
\usepackage{booktabs}

\hypersetup{colorlinks=true, citecolor=blue, linkcolor=blue, urlcolor=blue, breaklinks=true}
\newcommand{\orcit}[1]{\protect\href{https://orcid.org/#1}{\protect\includegraphics[width=8pt]{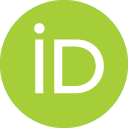}}}

\newcommand{\Msun}{\ensuremath{M_\odot}}
\newcommand{\MJup}{\ensuremath{M_{\rm Jup}}}
\newcommand{\gaia}{\textit{Gaia}}
\newcommand{\dr}[1]{\textit{Gaia} DR{#1}}

\newcommand{\Mtwo}{\ensuremath{M_2}}
\newcommand{\Mtwodark}{\ensuremath{M_{2,\rm dark}}}

\newcommand{\pvptableI}{\texttt{nss\_orbital\_alternative\_validation\_criteria\_k1\_a0}\xspace}

\newcommand{\pvptableIII}{\texttt{nss\_orbital\_alternative\_validation\_criteria\_k2\_a0}\xspace}
\newcommand{\nssTwoBodyOrbit}{\texttt{nss\_two\_body\_orbit}\xspace}
\newcommand{\nssMultipleOrbits}{\texttt{nss\_multiple\_orbits}\xspace}
\newcommand{\nssTwoBodyOrbitSupp}{\texttt{nss\_two\_body\_orbit\_supp}\xspace}
\newcommand{\nssMultipleOrbitsSupp}{\texttt{nss\_multiple\_orbits\_supp}\xspace}
\newcommand{\epochastro}{\texttt{EPOCH\_ASTROMETRY}\xspace}
\newcommand{\epochRVS}{\texttt{EPOCH\_PARAMETERS\_RVS\_SINGLE}\xspace}
\newcommand{\typeOrbAlt}{\texttt{OrbitalAlternative}\xspace}
\newcommand{\typeOrbAltMult}{\texttt{OrbitalAlternativeMultiple}\xspace}
\newcommand{\nssMasses}{\texttt{nss\_masses}\xspace}
\newcommand{\nssMassesSupp}{\texttt{nss\_masses\_supp}\xspace}
\newcommand{\circumpla}{Gaia-14}
\newcommand{\circumplaHD}{HD~224810}
\newcommand{\circumplaid}{Gaia DR4 2421123474787861120}
\newcommand{\invalidbd}{Gaia DR4 5067447679929532032}

\newlength{\panw}
\newcommand{\panelheads}[2][0.1955]{
  \setlength{\panw}{#2}
  \noindent\makebox[\panw][l]{
    \hspace*{#1\panw}\makebox[0pt][c]{\bfseries LOOSE}
    \hspace*{0.3315\panw}\makebox[0pt][c]{\bfseries STRICT}
    \hspace*{0.3315\panw}\makebox[0pt][c]{\bfseries DISCARDED}
  }\par\vspace{0.6mm}}

\begin{document}

\title{\textit{Gaia} Data Release 4}
\subtitle{Exploring the brown-dwarf desert and the architectures of multiple systems
          from stellar companions down to giant planets\thanks{Example notebooks are available at \url{https://www.cosmos.esa.int/web/gaia/dr4-papers-notebooks}}}
\author{
{\it Gaia} Collaboration
\and D.~S\'{e}gransan\orcit{0000-0003-2355-8034}\inst{\ref{inst:0001}}
\and J.-B.~Delisle\orcit{0000-0001-5844-9888}\inst{\ref{inst:0001}}
\and J.~Sahlmann\orcit{0000-0001-9525-3673}\inst{\ref{inst:0003}}
\and T.~Mazeh\orcit{0000-0002-3569-3391}\inst{\ref{inst:0004}}
\and B.~Holl\orcit{0000-0001-6220-3266}\inst{\ref{inst:0001},\ref{inst:0006}}
\and C.~Cantero Mitjans\orcit{0000-0003-2073-782X}\inst{\ref{inst:0001}}
\and F.~Arenou\orcit{0000-0003-2837-3899}\inst{\ref{inst:0008},\ref{inst:0009}}
\and C.~Babusiaux\orcit{0000-0002-7631-348X}\inst{\ref{inst:0010}}
\and A.~Barbieri\orcit{0009-0004-8303-0076}\inst{\ref{inst:0011},\ref{inst:0012},\ref{inst:0001}}
\and M.~Pinamonti\orcit{0000-0002-4445-1845}\inst{\ref{inst:0014}}
\and A.~Sozzetti\orcit{0000-0002-7504-365X}\inst{\ref{inst:0014}}
\and A.G.A.~Brown\orcit{0000-0002-7419-9679}\inst{\ref{inst:0016}}
\and A.~Vallenari\orcit{0000-0003-0014-519X}\inst{\ref{inst:0012}}
\and J.H.J.~de Bruijne\orcit{0000-0001-6459-8599}\inst{\ref{inst:0018}}
\and T.~Prusti\orcit{0000-0003-3120-7867}\inst{\ref{inst:0019},\ref{inst:0018}}
\and J.~Bakker\inst{\ref{inst:0003}}
\and A.~Barbier\orcit{0009-0004-0983-931X}\inst{\ref{inst:0022}}
\and M.~Biermann\orcit{0000-0002-5791-9056}\inst{\ref{inst:0023}}
\and O.L.~Creevey\orcit{0000-0003-1853-6631}\inst{\ref{inst:0024}}
\and C.~Ducourant\orcit{0000-0003-4843-8979}\inst{\ref{inst:0025}}
\and D.W.~Evans\orcit{0000-0002-6685-5998}\inst{\ref{inst:0026}}
\and L.~Eyer\orcit{0000-0002-0182-8040}\inst{\ref{inst:0001}}
\and C.~Jordi\orcit{0000-0001-5495-9602}\inst{\ref{inst:0028},\ref{inst:0029},\ref{inst:0030}}
\and S.A.~Klioner\orcit{0000-0003-4682-7831}\inst{\ref{inst:0031}}
\and U.~Lammers\orcit{0000-0001-8309-3801}\inst{\ref{inst:0003}}
\and L.~Lindegren\orcit{0000-0002-5443-3026}\inst{\ref{inst:0033}}
\and X.~Luri\orcit{0000-0001-5428-9397}\inst{\ref{inst:0028},\ref{inst:0035},\ref{inst:0029}}
\and F.~Mignard\orcit{0000-0002-9525-6505}\inst{\ref{inst:0024}}
\and S.~Randich\orcit{0000-0003-2438-0899}\inst{\ref{inst:0038}}
\and P.~Sartoretti\orcit{0000-0002-6574-7565}\inst{\ref{inst:0008},\ref{inst:0009}}
\and R.~Smiljanic\orcit{0000-0003-0942-7855}\inst{\ref{inst:0041}}
\and P.~Tanga\orcit{0000-0002-2718-997X}\inst{\ref{inst:0024},\ref{inst:0038}}
\and D.~Teyssier\orcit{0000-0002-6261-5292}\inst{\ref{inst:0003},\ref{inst:0045}}
\and N.A.~Walton\orcit{0000-0003-3983-8778}\inst{\ref{inst:0026}}
\and C.~Aerts\orcit{0000-0003-1822-7126}\inst{\ref{inst:0047},\ref{inst:0048},\ref{inst:0049}}
\and C.A.L.~Bailer-Jones\inst{\ref{inst:0049}}
\and U.~Bastian\orcit{0000-0002-8667-1715}\inst{\ref{inst:0023}}
\and M.~Cropper\orcit{0000-0003-4571-9468}\inst{\ref{inst:0052}}
\and R.~Drimmel\orcit{0000-0002-1777-5502}\inst{\ref{inst:0014}}
\and A.~Hutton\inst{\ref{inst:0003}}
\and F.~Jansen\inst{\ref{inst:0055}}
\and D.~Katz\orcit{0000-0001-7986-3164}\inst{\ref{inst:0009}}
\and M.G.~Lattanzi\orcit{0000-0003-0429-7748}\inst{\ref{inst:0014},\ref{inst:0058}}
\and C.~Nicolas\inst{\ref{inst:0022}}
\and C.~Soubiran\orcit{0000-0003-3304-8134}\inst{\ref{inst:0025}}
\and F.~Th\'{e}venin\orcit{0000-0002-5032-2476}\inst{\ref{inst:0024}}
\and F.~van Leeuwen\orcit{0000-0003-1781-4441}\inst{\ref{inst:0026}}
\and R.~Andrae\orcit{0000-0001-8006-6365}\inst{\ref{inst:0049},\ref{inst:0064}}
\and M.~Audard\orcit{0000-0003-4721-034X}\inst{\ref{inst:0001}}
\and R.~Blomme\orcit{0000-0002-2526-346X}\inst{\ref{inst:0066}}
\and J.~Casta\~{n}eda\orcit{0000-0001-7820-946X}\inst{\ref{inst:0067},\ref{inst:0028},\ref{inst:0029}}
\and F.~De Angeli\orcit{0000-0003-1879-0488}\inst{\ref{inst:0026}}
\and C.~Fabricius\orcit{0000-0003-2639-1372}\inst{\ref{inst:0029},\ref{inst:0028},\ref{inst:0035}}
\and M.~Fouesneau\orcit{0000-0001-9256-5516}\inst{\ref{inst:0049}}
\and Y.~Fr\'{e}mat\orcit{0000-0002-4645-6017}\inst{\ref{inst:0066}}
\and L.~Galluccio\orcit{0000-0002-8541-0476}\inst{\ref{inst:0024},\ref{inst:0077}}
\and A.~Guerrier\orcit{0009-0009-8218-5670}\inst{\ref{inst:0022}}
\and U.~Heiter\orcit{0000-0001-6825-1066}\inst{\ref{inst:0079}}
\and E.~Masana\orcit{0000-0002-4819-329X}\inst{\ref{inst:0029},\ref{inst:0028},\ref{inst:0035}}
\and R.~Messineo\inst{\ref{inst:0083}}
\and K.~Nienartowicz\orcit{0000-0001-5415-0547}\inst{\ref{inst:0084},\ref{inst:0006}}
\and F.~Pailler\orcit{0000-0002-4834-481X}\inst{\ref{inst:0022}}
\and P.~Panuzzo\orcit{0000-0002-0016-8271}\inst{\ref{inst:0008},\ref{inst:0009}}
\and W.~Roux\orcit{0000-0002-7816-1950}\inst{\ref{inst:0022}}
\and G.M.~Seabroke\orcit{0000-0003-4072-9536}\inst{\ref{inst:0052}}
\and R.~Sordo\orcit{0000-0003-4979-0659}\inst{\ref{inst:0012}}
\and G.~Gracia-Abril\orcit{0009-0002-3537-2982}\inst{\ref{inst:0092},\ref{inst:0023}}
\and A.~Mora\inst{\ref{inst:0045}}
\and J.~Portell\orcit{0000-0002-8886-8925}\inst{\ref{inst:0067},\ref{inst:0028},\ref{inst:0029}}
\and M.~Altmann\orcit{0000-0002-0530-0913}\inst{\ref{inst:0023},\ref{inst:0099}}
\and K.~Benson\inst{\ref{inst:0052}}
\and J.~Berthier\orcit{0000-0003-1846-6485}\inst{\ref{inst:0099}}
\and P.W.~Burgess\orcit{0009-0002-6668-4559}\inst{\ref{inst:0026}}
\and D.~Busonero\orcit{0000-0002-3903-7076}\inst{\ref{inst:0014}}
\and G.~Busso\orcit{0000-0003-0937-9849}\inst{\ref{inst:0026}}
\and H.~C\'{a}novas\orcit{0000-0001-7668-8022}\inst{\ref{inst:0045}}
\and J.M.~Carrasco\orcit{0000-0002-3029-5853}\inst{\ref{inst:0035},\ref{inst:0028},\ref{inst:0029}}
\and B.~Carry\orcit{0000-0001-5242-3089}\inst{\ref{inst:0024}}
\and A.~Cellino\orcit{0000-0002-6645-334X}\inst{\ref{inst:0014}}
\and N.~Cheek\inst{\ref{inst:0111}}
\and G.~Clementini\orcit{0000-0001-9206-9723}\inst{\ref{inst:0112}}
\and Y.~Damerdji\orcit{0000-0002-3107-4024}\inst{\ref{inst:0113},\ref{inst:0114},\ref{inst:0115}}
\and M.~Davidson\orcit{0000-0001-9271-4411}\inst{\ref{inst:0116}}
\and P.~de Teodoro\inst{\ref{inst:0003}}
\and L.~Delchambre\orcit{0000-0003-2559-408X}\inst{\ref{inst:0114}}
\and A.~Dell'Oro\orcit{0000-0003-1561-9685}\inst{\ref{inst:0038}}
\and E.~Fraile Garcia\orcit{0000-0001-7742-9663}\inst{\ref{inst:0120}}
\and D.~Garabato\orcit{0000-0002-7133-6623}\inst{\ref{inst:0121},\ref{inst:0122}}
\and P.~Garc\'{i}a-Lario\orcit{0000-0003-4039-8212}\inst{\ref{inst:0003}}
\and N.~Garralda Torres\inst{\ref{inst:0124}}
\and P.~Gavras\orcit{0000-0002-4383-4836}\inst{\ref{inst:0120}}
\and R.~Haigron\inst{\ref{inst:0008},\ref{inst:0009}}
\and N.C.~Hambly\orcit{0000-0002-9901-9064}\inst{\ref{inst:0116}}
\and D.L.~Harrison\orcit{0000-0001-8687-6588}\inst{\ref{inst:0026}}
\and D.~Hatzidimitriou\orcit{0000-0002-5415-0464}\inst{\ref{inst:0130}}
\and J.~Hern\'{a}ndez\orcit{0000-0002-0361-4994}\inst{\ref{inst:0003}}
\and S.T.~Hodgkin\orcit{0000-0002-5470-3962}\inst{\ref{inst:0026}}
\and S.~Jamal\orcit{0000-0002-3929-6668}\inst{\ref{inst:0049}}
\and G.~Jevardat de Fombelle\orcit{0000-0001-6166-8221}\inst{\ref{inst:0001}}
\and S.~Jordan\orcit{0000-0001-6316-6831}\inst{\ref{inst:0023}}
\and A.~Krone-Martins\orcit{0000-0002-2308-6623}\inst{\ref{inst:0136},\ref{inst:0137}}
\and A.C.~Lanzafame\orcit{0000-0002-2697-3607}\inst{\ref{inst:0138},\ref{inst:0139}}
\and A.~Lobel\orcit{0000-0001-5030-019X}\inst{\ref{inst:0066}}
\and W.~L\"{o}ffler\orcit{0009-0003-1319-5601}\inst{\ref{inst:0023}}
\and A.~Lorca\orcit{0000-0002-7985-250X}\inst{\ref{inst:0142}}
\and O.~Marchal\orcit{0000-0001-7461-8928}\inst{\ref{inst:0143}}
\and P.M.~Marrese\orcit{0000-0002-8162-3810}\inst{\ref{inst:0077},\ref{inst:0145}}
\and A.~Moitinho\orcit{0000-0003-0822-5995}\inst{\ref{inst:0146},\ref{inst:0147}}
\and P.~Montegriffo\orcit{0000-0001-5013-5948}\inst{\ref{inst:0112}}
\and K.~Muinonen\orcit{0000-0001-8058-2642}\inst{\ref{inst:0149},\ref{inst:0150}}
\and M.~Nu\~{n}ez Campos\inst{\ref{inst:0142}}
\and I.~Oreshina-Slezak\inst{\ref{inst:0024}}
\and P.~Osborne\orcit{0000-0003-4482-3538}\inst{\ref{inst:0026}}
\and E.~Pancino\orcit{0000-0003-0788-5879}\inst{\ref{inst:0038}}
\and T.~Pauwels\inst{\ref{inst:0066}}
\and A.~Recio-Blanco\orcit{0000-0002-6550-7377}\inst{\ref{inst:0024}}
\and M.~Riello\orcit{0000-0002-3134-0935}\inst{\ref{inst:0026}}
\and A.C.~Robin\orcit{0000-0001-8654-9499}\inst{\ref{inst:0158}}
\and T.~Roegiers\orcit{0000-0002-1231-4440}\inst{\ref{inst:0159}}
\and L.M.~Sarro\orcit{0000-0002-5622-5191}\inst{\ref{inst:0160}}
\and C.~Siopis\orcit{0000-0002-6267-2924}\inst{\ref{inst:0161},\ref{inst:0162}}
\and M.~Smith\inst{\ref{inst:0052}}
\and E.~Utrilla\inst{\ref{inst:0164}}
\and K.~Weingrill\orcit{0000-0002-8163-2493}\inst{\ref{inst:0165}}
\and H.~Zhao\orcit{0000-0003-2645-6869}\inst{\ref{inst:0166}}
\and U.~Abbas\orcit{0000-0002-5076-766X}\inst{\ref{inst:0014}}
\and P.~\'{A}brah\'{a}m\orcit{0000-0001-6015-646X}\inst{\ref{inst:0168},\ref{inst:0169}}
\and A.~Abreu Aramburu\orcit{0000-0003-3959-0856}\inst{\ref{inst:0170}}
\and S.~Ahmed\orcit{0000-0001-8304-5586}\inst{\ref{inst:0026}}
\and V.S.~Akhmetov\orcit{0000-0001-8824-9385}\inst{\ref{inst:0014},\ref{inst:0173},\ref{inst:0174}}
\and B.~Alessi\orcit{0000-0003-3900-0254}\inst{\ref{inst:0146}}
\and D.~Almeida\orcit{0009-0007-7230-1434}\inst{\ref{inst:0146},\ref{inst:0147},\ref{inst:0178}}
\and G.~Altavilla\orcit{0000-0002-9934-1352}\inst{\ref{inst:0077},\ref{inst:0145}}
\and M.A.~\'{A}lvarez\orcit{0000-0002-6786-2620}\inst{\ref{inst:0121},\ref{inst:0122}}
\and F.~Anders\orcit{0000-0003-4524-9363}\inst{\ref{inst:0028},\ref{inst:0035},\ref{inst:0029}}
\and R.I.~Anderson\orcit{0000-0001-8089-4419}\inst{\ref{inst:0186}}
\and E.~Anglada Varela\orcit{0000-0001-7563-0689}\inst{\ref{inst:0142}}
\and T.~Antoja\orcit{0000-0003-2595-5148}\inst{\ref{inst:0028},\ref{inst:0035},\ref{inst:0029}}
\and S.~Baig\orcit{0009-0004-8992-680X}\inst{\ref{inst:0191}}
\and D.~Baines\orcit{0000-0002-6923-3756}\inst{\ref{inst:0003}}
\and S.G.~Baker\orcit{0000-0002-6436-1257}\inst{\ref{inst:0052}}
\and L.~Balaguer-N\'{u}\~{n}ez\orcit{0000-0001-9789-7069}\inst{\ref{inst:0029},\ref{inst:0028},\ref{inst:0035}}
\and Z.~Balog\orcit{0000-0003-1748-2926}\inst{\ref{inst:0023}}
\and C.~Barache\inst{\ref{inst:0099}}
\and M.A.~Barstow\orcit{0000-0002-7116-3259}\inst{\ref{inst:0199}}
\and S.~Bartolom\'{e}\orcit{0000-0002-6290-6030}\inst{\ref{inst:0067},\ref{inst:0028},\ref{inst:0029}}
\and D.~Bashi\orcit{0000-0002-9035-2645}\inst{\ref{inst:0203},\ref{inst:0204},\ref{inst:0026}}
\and J.-L.~Bassilana\inst{\ref{inst:0206}}
\and N.~Baudeau\orcit{0009-0002-9116-3296}\inst{\ref{inst:0207}}
\and U.~Becciani\orcit{0000-0002-4389-8688}\inst{\ref{inst:0138}}
\and M.~Bellazzini\orcit{0000-0001-8200-810X}\inst{\ref{inst:0112}}
\and W.~Beordo\orcit{0000-0002-5094-1306}\inst{\ref{inst:0014},\ref{inst:0211}}
\and M.~Bernet\orcit{0000-0001-7503-1010}\inst{\ref{inst:0028},\ref{inst:0035},\ref{inst:0029}}
\and C.~Bertolotto\inst{\ref{inst:0083}}
\and S.~Bertone\orcit{0000-0001-9885-8440}\inst{\ref{inst:0014},\ref{inst:0217}}
\and L.~Bianchi\orcit{0000-0002-7999-4372}\inst{\ref{inst:0218}}
\and A.~Binnenfeld\orcit{0000-0002-9319-3838}\inst{\ref{inst:0219}}
\and J.~Bland-Hawthorn\orcit{0000-0001-7516-4016}\inst{\ref{inst:0220}}
\and T.~Boch\orcit{0000-0001-5818-2781}\inst{\ref{inst:0143}}
\and C.~Boeche\inst{\ref{inst:0012}}
\and F.~Boix Duran\orcit{0009-0000-6092-1256}\inst{\ref{inst:0029},\ref{inst:0028},\ref{inst:0035}}
\and A.~Bombrun\inst{\ref{inst:0226}}
\and D.~Bossini\orcit{0000-0002-9480-8400}\inst{\ref{inst:0011},\ref{inst:0012}}
\and S.~Bouquillon\inst{\ref{inst:0099}}
\and J.~Braine\orcit{0000-0003-1740-1284}\inst{\ref{inst:0025}}
\and L.~Bramante\inst{\ref{inst:0083}}
\and E.~Breedt\orcit{0000-0001-6180-3438}\inst{\ref{inst:0026}}
\and N.~Brouillet\orcit{0000-0002-3274-7024}\inst{\ref{inst:0025}}
\and B.~Bucciarelli\orcit{0000-0002-5303-0268}\inst{\ref{inst:0014},\ref{inst:0211}}
\and A.G.~Butkevich\orcit{0000-0002-4098-3588}\inst{\ref{inst:0014}}
\and R.~Buzzi\orcit{0000-0001-9389-5701}\inst{\ref{inst:0014}}
\and I.~Caballero\orcit{0000-0001-7675-7956}\inst{\ref{inst:0238}}
\and D.~Cabezas\inst{\ref{inst:0111}}
\and E.~Caffau\orcit{0000-0001-6011-6134}\inst{\ref{inst:0009}}
\and R.~Cancelliere\orcit{0000-0002-9120-3799}\inst{\ref{inst:0241}}
\and T.~Cantat-Gaudin\orcit{0000-0001-8726-2588}\inst{\ref{inst:0049}}
\and D.~Capilla Guilarte\inst{\ref{inst:0026}}
\and R.~Carballo\orcit{0000-0001-7412-2498}\inst{\ref{inst:0244}}
\and M.I.~Carnerero\orcit{0000-0001-5843-5515}\inst{\ref{inst:0014}}
\and L.~Casamiquela\orcit{0000-0001-5238-8674}\inst{\ref{inst:0009}}
\and A.R.~Casey\orcit{0000-0003-0174-0564}\inst{\ref{inst:0247},\ref{inst:0248}}
\and M.~Castellani\orcit{0000-0002-7650-7428}\inst{\ref{inst:0077}}
\and A.~Castro-Ginard\orcit{0000-0002-9419-3725}\inst{\ref{inst:0035},\ref{inst:0028},\ref{inst:0029}}
\and V.~Cesare\orcit{0000-0003-1119-4237}\inst{\ref{inst:0253}}
\and S.~Chamarthi\inst{\ref{inst:0026}}
\and P.~Charlot\orcit{0000-0002-9142-716X}\inst{\ref{inst:0025}}
\and C.~Chaudet\orcit{0000-0003-2535-0202}\inst{\ref{inst:0006}}
\and L.~Chemin\orcit{0000-0002-3834-7937}\inst{\ref{inst:0257},\ref{inst:0143}}
\and A.~Chiavassa\orcit{0000-0003-3891-7554}\inst{\ref{inst:0024}}
\and N.~Chornay\orcit{0000-0002-8767-3907}\inst{\ref{inst:0006}}
\and D.~Chosson\orcit{0009-0009-2092-5514}\inst{\ref{inst:0008},\ref{inst:0009}}
\and M.~Chritin\inst{\ref{inst:0001}}
\and W.J.~Cooper\orcit{0000-0003-3501-8967}\inst{\ref{inst:0191},\ref{inst:0014}}
\and T.~Cornez\inst{\ref{inst:0206}}
\and A.~Couanon\inst{\ref{inst:0206}}
\and S.~Cowell\inst{\ref{inst:0026}}
\and N.~Cristi-Cambiaso\orcit{0009-0005-2053-1671}\inst{\ref{inst:0024},\ref{inst:0270}}
\and M.~Crosta\orcit{0000-0003-4369-3786}\inst{\ref{inst:0014},\ref{inst:0272}}
\and C.~Crowley\orcit{0000-0002-9391-9360}\inst{\ref{inst:0273}}
\and M.~Cruz Reyes\orcit{0000-0003-2443-173X}\inst{\ref{inst:0274}}
\and C.~Dafonte\orcit{0000-0003-4693-7555}\inst{\ref{inst:0121},\ref{inst:0122}}
\and M.~Dal Ponte\orcit{0000-0003-1056-2747}\inst{\ref{inst:0012}}
\and M.~David\orcit{0000-0002-4172-3112}\inst{\ref{inst:0278}}
\and P.~de Laverny\orcit{0000-0002-2817-4104}\inst{\ref{inst:0024}}
\and R.~De March\orcit{0000-0003-0567-842X}\inst{\ref{inst:0083}}
\and G.~De Somma\orcit{0000-0002-5819-3461}\inst{\ref{inst:0281},\ref{inst:0282}}
\and R.~de Souza\orcit{0009-0007-7669-0254}\inst{\ref{inst:0283}}
\and A.~de Torres\inst{\ref{inst:0273}}
\and E.F.~del Peloso\inst{\ref{inst:0023}}
\and M.~Delbo\orcit{0000-0002-8963-2404}\inst{\ref{inst:0024}}
\and A.~Delgado\inst{\ref{inst:0120}}
\and L.~Denglos\inst{\ref{inst:0022}}
\and T.E.~Dharmawardena\orcit{0000-0002-9583-5216}\inst{\ref{inst:0049},\ref{inst:0248},\ref{inst:0247}}
\and F.~Di Giacomo\orcit{0000-0002-9180-1019}\inst{\ref{inst:0012}}
\and C.~Diener\inst{\ref{inst:0026},\ref{inst:0294}}
\and E.~Distefano\orcit{0000-0002-2448-2513}\inst{\ref{inst:0138}}
\and C.~Dolding\orcit{0009-0003-7199-6108}\inst{\ref{inst:0052}}
\and I.~Dolgakov\orcit{0009-0009-8144-3789}\inst{\ref{inst:0031}}
\and K.~Dsilva\orcit{0000-0002-1476-9772}\inst{\ref{inst:0161},\ref{inst:0162}}
\and K.~El-Badry\orcit{0000-0002-6871-1752}\inst{\ref{inst:0300},\ref{inst:0049}}
\and H.~Enke\orcit{0000-0002-2366-8316}\inst{\ref{inst:0165}}
\and J.J.~Escribano\inst{\ref{inst:0045}}
\and P.~Esquej\inst{\ref{inst:0120}}
\and M.~Fabrizio\orcit{0000-0001-5829-111X}\inst{\ref{inst:0077},\ref{inst:0145}}
\and S.~Faes\orcit{0009-0005-3013-7774}\inst{\ref{inst:0008}}
\and S.~Faigler\orcit{0000-0002-8368-5724}\inst{\ref{inst:0004}}
\and M.~Fatovi\'{c}\orcit{0000-0003-1911-4326}\inst{\ref{inst:0309},\ref{inst:0310},\ref{inst:0281}}
\and G.~Fedorets\orcit{0000-0002-8418-4809}\inst{\ref{inst:0312}}
\and A.~Fernandez Centeno\inst{\ref{inst:0111}}
\and J.~Fern\'{a}ndez-Hern\'{a}ndez\inst{\ref{inst:0120}}
\and P.~Fernique\orcit{0000-0002-3304-2923}\inst{\ref{inst:0143}}
\and A.~Fienga\orcit{0000-0002-4755-7637}\inst{\ref{inst:0316},\ref{inst:0317}}
\and F.~Figueras\orcit{0000-0002-3393-0007}\inst{\ref{inst:0028},\ref{inst:0035},\ref{inst:0029}}
\and L.~Filipello\orcit{0009-0004-1059-5316}\inst{\ref{inst:0014},\ref{inst:0211}}
\and C.~Fouron\inst{\ref{inst:0207}}
\and M.~Gai\orcit{0000-0001-9008-134X}\inst{\ref{inst:0014}}
\and N.~Gaillard\orcit{0009-0007-9914-4109}\inst{\ref{inst:0003},\ref{inst:0326}}
\and M.~Galinier\orcit{0000-0001-7920-0133}\inst{\ref{inst:0327}}
\and A.~Garcia-Serrano\orcit{0009-0001-7124-2766}\inst{\ref{inst:0029},\ref{inst:0028},\ref{inst:0035}}
\and A.~Garofalo\orcit{0000-0002-5907-0375}\inst{\ref{inst:0112}}
\and E.~Gerlach\orcit{0000-0002-9533-2168}\inst{\ref{inst:0031}}
\and R.~Geyer\orcit{0000-0001-6967-8707}\inst{\ref{inst:0031}}
\and P.~Giacobbe\orcit{0000-0001-7034-7024}\inst{\ref{inst:0014}}
\and G.~Gilmore\orcit{0000-0003-4632-0213}\inst{\ref{inst:0026},\ref{inst:0336}}
\and S.~Girona\orcit{0000-0002-1975-1918}\inst{\ref{inst:0337}}
\and G.~Giuffrida\orcit{0000-0002-8979-4614}\inst{\ref{inst:0077}}
\and A.~Gomboc\orcit{0000-0002-0908-914X}\inst{\ref{inst:0339}}
\and A.~Gomez\orcit{0000-0002-3796-3690}\inst{\ref{inst:0121}}
\and J.~Gonz\'{a}lez-N\'{u}\~{n}ez\orcit{0000-0001-5311-5555}\inst{\ref{inst:0111},\ref{inst:0342}}
\and E.~Gosset\inst{\ref{inst:0114}}
\and M.~Granvik\orcit{0000-0002-5624-1888}\inst{\ref{inst:0149},\ref{inst:0345}}
\and V.~Gregori Barrera\inst{\ref{inst:0029},\ref{inst:0028},\ref{inst:0035}}
\and B.~Grieger\orcit{0000-0002-9420-4295}\inst{\ref{inst:0142}}
\and R.~Guerra\orcit{0000-0002-9850-8982}\inst{\ref{inst:0003}}
\and R.~Guti\'{e}rrez-S\'{a}nchez\orcit{0009-0003-1500-4733}\inst{\ref{inst:0351}}
\and J.-L.~Halbwachs\orcit{0000-0003-2968-6395}\inst{\ref{inst:0143}}
\and S.~Harnqvist\orcit{0000-0002-6315-5531}\inst{\ref{inst:0116}}
\and M.~Haywood\orcit{0000-0003-0434-0400}\inst{\ref{inst:0009}}
\and A.~Helmi\orcit{0000-0003-3937-7641}\inst{\ref{inst:0355}}
\and S.L.~Hidalgo\orcit{0000-0002-0002-9298}\inst{\ref{inst:0356},\ref{inst:0357}}
\and T.~Hilger\orcit{0000-0003-1646-0063}\inst{\ref{inst:0031}}
\and D.~Hobbs\orcit{0000-0002-2696-1366}\inst{\ref{inst:0033}}
\and C.~Hottier\orcit{0000-0002-3498-3944}\inst{\ref{inst:0008}}
\and H.E.~Huckle\inst{\ref{inst:0052}}
\and P.~Huijse\orcit{0000-0003-3541-1697}\inst{\ref{inst:0047},\ref{inst:0363}}
\and J.~Hurtado Moreno\inst{\ref{inst:0067},\ref{inst:0028},\ref{inst:0029}}
\and M.~Illingworth\inst{\ref{inst:0116}}
\and \'{O}.~Jim\'{e}nez-Arranz\orcit{0000-0001-7434-5165}\inst{\ref{inst:0033}}
\and A.~Jorissen\orcit{0000-0002-1883-4578}\inst{\ref{inst:0161},\ref{inst:0162}}
\and J.~Juaristi Campillo\inst{\ref{inst:0023}}
\and T.~Juhasz\inst{\ref{inst:0168}}
\and Z.~Kaczmarek\orcit{0009-0007-4089-5012}\inst{\ref{inst:0023}}
\and I.N.~Kallimanis\orcit{0009-0003-9842-7087}\inst{\ref{inst:0012},\ref{inst:0011}}
\and P.~Kervella\orcit{0000-0003-0626-1749}\inst{\ref{inst:0009},\ref{inst:0377}}
\and S.~Khanna\orcit{0000-0002-2604-4277}\inst{\ref{inst:0014}}
\and G.~Kordopatis\orcit{0000-0002-9035-3920}\inst{\ref{inst:0024}}
\and A.J.~Korn\orcit{0000-0002-3881-6756}\inst{\ref{inst:0079}}
\and \'{A}.~K\'{o}sp\'{a}l\orcit{0000-0001-7157-6275}\inst{\ref{inst:0168}}
\and Z.~Kostrzewa-Rutkowska\inst{\ref{inst:0016},\ref{inst:0124}}
\and K.~Kruszy\'{n}ska\orcit{0000-0002-2729-5369}\inst{\ref{inst:0384},\ref{inst:0385}}
\and V.~Lainey\orcit{0000-0003-1618-4281}\inst{\ref{inst:0099}}
\and S.~Lambert\orcit{0000-0001-6759-5502}\inst{\ref{inst:0387}}
\and A.F.~Lanza\orcit{0000-0001-5928-7251}\inst{\ref{inst:0138}}
\and C. F. P.~Laporte\inst{\ref{inst:0009},\ref{inst:0390}}
\and A.~Latorre\inst{\ref{inst:0028}}
\and J.-F.~Le Campion\inst{\ref{inst:0025}}
\and Y.~Lebreton\orcit{0000-0002-4834-2144}\inst{\ref{inst:0009},\ref{inst:0394}}
\and T.~Lebzelter\orcit{0000-0002-0702-7551}\inst{\ref{inst:0169}}
\and S.~Leccia\orcit{0000-0001-5685-6930}\inst{\ref{inst:0281}}
\and N.~Leclerc\orcit{0009-0001-5569-6098}\inst{\ref{inst:0008},\ref{inst:0009}}
\and I.~Lecoeur-Taibi\orcit{0000-0003-0029-8575}\inst{\ref{inst:0006}}
\and G.~Lecoutre\inst{\ref{inst:0158}}
\and S.~Liao\orcit{0000-0002-9346-0211}\inst{\ref{inst:0058},\ref{inst:0014},\ref{inst:0403}}
\and L.~Liberato\orcit{0000-0003-3433-6269}\inst{\ref{inst:0024}}
\and E.~Licata\orcit{0000-0002-5203-0135}\inst{\ref{inst:0014}}
\and T.A.~Lister\orcit{0000-0002-3818-7769}\inst{\ref{inst:0384}}
\and Z.~Liu\orcit{0009-0004-6815-5794}\inst{\ref{inst:0099}}
\and J.~L\'{o}pez-Miralles\orcit{0000-0002-6187-2713}\inst{\ref{inst:0238}}
\and C.~Loup\inst{\ref{inst:0143}}
\and M.~Madar\'{a}sz\orcit{0009-0005-4037-5506}\inst{\ref{inst:0168},\ref{inst:0411}}
\and L.~Mahy\orcit{0000-0003-0688-7987}\inst{\ref{inst:0066}}
\and K.~Makan\orcit{0000-0003-3157-1191}\inst{\ref{inst:0165}}
\and H.~Manche\inst{\ref{inst:0099}}
\and R.~Manick\orcit{0000-0001-7633-7038}\inst{\ref{inst:0008}}
\and R.G.~Mann\orcit{0000-0002-0194-325X}\inst{\ref{inst:0116}}
\and M.~Manteiga\orcit{0000-0002-7711-5581}\inst{\ref{inst:0121},\ref{inst:0122}}
\and C.P.~Marcellino\orcit{0009-0004-1508-1218}\inst{\ref{inst:0138}}
\and J.M.~Marchant\orcit{0000-0002-3678-3145}\inst{\ref{inst:0420}}
\and M.~Marconi\orcit{0000-0002-1330-2927}\inst{\ref{inst:0281}}
\and D.~Mar\'{i}n Pina\orcit{0000-0001-6482-1842}\inst{\ref{inst:0028},\ref{inst:0029},\ref{inst:0424}}
\and S.~Marinoni\orcit{0000-0001-7990-6849}\inst{\ref{inst:0077},\ref{inst:0145}}
\and D.J.~Marshall\orcit{0000-0003-3956-3524}\inst{\ref{inst:0427}}
\and J.~Mart\'{i}n Lozano\orcit{0009-0001-2435-6680}\inst{\ref{inst:0111}}
\and L.~Martin Polo\inst{\ref{inst:0111}}
\and J.M.~Mart\'{i}n-Fleitas\orcit{0000-0002-8594-569X}\inst{\ref{inst:0142}}
\and G.~Marton\orcit{0000-0002-1326-1686}\inst{\ref{inst:0168}}
\and C.~Mas\inst{\ref{inst:0001}}
\and D.~Mascarenhas\orcit{0000-0003-1574-4304}\inst{\ref{inst:0206}}
\and A.~Masip\orcit{0000-0003-1419-0020}\inst{\ref{inst:0067},\ref{inst:0028},\ref{inst:0029}}
\and S.~Massalkhi\orcit{0000-0002-7387-9787}\inst{\ref{inst:0437}}
\and P.J.~McMillan\orcit{0000-0002-8861-2620}\inst{\ref{inst:0199}}
\and J.~Meichsner\orcit{0000-0002-9900-7864}\inst{\ref{inst:0031}}
\and J.~Merc\orcit{0000-0001-6355-2468}\inst{\ref{inst:0440},\ref{inst:0356}}
\and S.~Messina\orcit{0000-0002-2851-2468}\inst{\ref{inst:0138}}
\and Sz.~M\'{e}sz\'{a}ros\orcit{0000-0001-8237-5209}\inst{\ref{inst:0168},\ref{inst:0444}}
\and N.R.~Millar\inst{\ref{inst:0026}}
\and A.~Mints\orcit{0000-0002-8440-1455}\inst{\ref{inst:0165}}
\and D.~Mohamed\inst{\ref{inst:0447}}
\and A.~Mohandasan\orcit{0000-0001-5182-0330}\inst{\ref{inst:0158}}
\and D.~Molina\orcit{0000-0003-4814-0275}\inst{\ref{inst:0035},\ref{inst:0028},\ref{inst:0029}}
\and R.~Molinaro\orcit{0000-0003-3055-6002}\inst{\ref{inst:0281}}
\and L.~Moln\'{a}r\orcit{0000-0002-8159-1599}\inst{\ref{inst:0168},\ref{inst:0454}}
\and G.~Monari\orcit{0000-0002-6863-0661}\inst{\ref{inst:0143}}
\and M.~Mongui\'{o}\orcit{0000-0002-4519-6700}\inst{\ref{inst:0028},\ref{inst:0457}}
\and A.~Montero\inst{\ref{inst:0111}}
\and L.~Monti\orcit{0000-0002-2087-0535}\inst{\ref{inst:0112}}
\and S.~Moreira\orcit{0009-0008-5421-9979}\inst{\ref{inst:0146},\ref{inst:0147}}
\and D.~Morris\orcit{0000-0002-1952-6251}\inst{\ref{inst:0116}}
\and N.~Mowlavi\orcit{0000-0003-1578-6993}\inst{\ref{inst:0001}}
\and R.~Mudimadugula\inst{\ref{inst:0165}}
\and T.~Muraveva\orcit{0000-0002-0969-1915}\inst{\ref{inst:0112}}
\and C.~Murphy\inst{\ref{inst:0003}}
\and I.~Musella\orcit{0000-0001-5909-6615}\inst{\ref{inst:0281}}
\and Z.~Nagy\orcit{0000-0002-3632-1194}\inst{\ref{inst:0168}}
\and N.~Nardetto\orcit{0000-0002-7399-0231}\inst{\ref{inst:0024}}
\and C.~Navarrete\orcit{0000-0002-4777-9934}\inst{\ref{inst:0024},\ref{inst:0471}}
\and B.~O'Brien\orcit{0009-0004-2026-9952}\inst{\ref{inst:0116}}
\and A.~Ogden\inst{\ref{inst:0026}}
\and J.~Oliveira\inst{\ref{inst:0238}}
\and C.~Ordenovic\inst{\ref{inst:0024}}
\and O.~Orenstein\orcit{0009-0008-5052-6226}\inst{\ref{inst:0004},\ref{inst:0477}}
\and I.~Ortiz de Landaluce\orcit{0000-0003-4899-1184}\inst{\ref{inst:0045}}
\and C.~Pagani\orcit{0000-0001-5477-4720}\inst{\ref{inst:0199}}
\and I.~Pagano\orcit{0000-0001-9573-4928}\inst{\ref{inst:0138}}
\and J.~Palacios Calatayud\inst{\ref{inst:0111}}
\and L.~Palaversa\orcit{0000-0003-3710-0331}\inst{\ref{inst:0310}}
\and P.A.~Palicio\orcit{0000-0002-7432-8709}\inst{\ref{inst:0024},\ref{inst:0356},\ref{inst:0357}}
\and L.~Pallas-Quintela\orcit{0000-0001-9296-3100}\inst{\ref{inst:0121},\ref{inst:0122}}
\and M.~Pawlak\orcit{0000-0002-5632-9433}\inst{\ref{inst:0033}}
\and S.~Payne-Wardenaar\inst{\ref{inst:0023}}
\and S.~Pearson\inst{\ref{inst:0016}}
\and A.~Penttil\"{a}\orcit{0000-0001-7403-1721}\inst{\ref{inst:0149}}
\and X.~P\'{e}rez-Couto\orcit{0000-0001-5797-252X}\inst{\ref{inst:0121},\ref{inst:0122}}
\and S.~Perina\orcit{0000-0001-6189-3883}\inst{\ref{inst:0014}}
\and J.~Phillips\inst{\ref{inst:0026}}
\and F.-X.~Pineau\orcit{0000-0002-2335-4499}\inst{\ref{inst:0143}}
\and E.~Plachy\orcit{0000-0002-5481-3352}\inst{\ref{inst:0168}}
\and G.~Plum\inst{\ref{inst:0498}}
\and E.~Poggio\orcit{0000-0003-3793-8505}\inst{\ref{inst:0014}}
\and A.~Polidoro\inst{\ref{inst:0206}}
\and D.~Pourbaix$^\dagger$\orcit{0000-0002-3020-1837}\inst{\ref{inst:0161},\ref{inst:0502}}
\and A.~Pr\v{s}a\orcit{0000-0002-1913-0281}\inst{\ref{inst:0503}}
\and L.~Pulone\orcit{0000-0002-5285-998X}\inst{\ref{inst:0077}}
\and M.~Rainer\orcit{0000-0002-8786-2572}\inst{\ref{inst:0505}}
\and C.M.~Raiteri\orcit{0000-0003-1784-2784}\inst{\ref{inst:0014}}
\and P.~Ramos\orcit{0000-0002-5080-7027}\inst{\ref{inst:0507},\ref{inst:0028},\ref{inst:0029}}
\and M.~Ramos-Lerate\orcit{0009-0005-4677-8031}\inst{\ref{inst:0045}}
\and M.~Ratajczak\orcit{0000-0002-3218-2684}\inst{\ref{inst:0385}}
\and P.~Re Fiorentin\orcit{0000-0002-4995-0475}\inst{\ref{inst:0014}}
\and C.~Reyl\'{e}\orcit{0000-0003-2258-2403}\inst{\ref{inst:0158}}
\and L.~Rimoldini\orcit{0000-0002-0306-585X}\inst{\ref{inst:0006}}
\and C.~Rios Diaz\inst{\ref{inst:0120}}
\and V.~Ripepi\orcit{0000-0003-1801-426X}\inst{\ref{inst:0281}}
\and A.~Riva\orcit{0000-0002-6928-8589}\inst{\ref{inst:0014}}
\and H.-W.~Rix\orcit{0000-0003-4996-9069}\inst{\ref{inst:0049}}
\and G.~Rixon\orcit{0000-0003-4399-6568}\inst{\ref{inst:0026}}
\and N.~Robichon\orcit{0000-0003-4545-7517}\inst{\ref{inst:0009}}
\and C.~Robin\inst{\ref{inst:0206}}
\and M.~Romero-G\'{o}mez\orcit{0000-0003-3936-1025}\inst{\ref{inst:0028},\ref{inst:0035},\ref{inst:0029}}
\and N.~Rowell\orcit{0000-0003-3809-1895}\inst{\ref{inst:0116}}
\and D.~Ruz Mieres\orcit{0000-0002-9455-157X}\inst{\ref{inst:0026}}
\and K.A.~Rybicki\orcit{0000-0002-9326-9329}\inst{\ref{inst:0385}}
\and G.~Sadowski\orcit{0000-0002-3411-1003}\inst{\ref{inst:0161},\ref{inst:0162}}
\and A.~S\'{a}ez N\'{u}\~{n}ez\orcit{0009-0001-6078-0868}\inst{\ref{inst:0029},\ref{inst:0028},\ref{inst:0035}}
\and A.~Sagrist\`{a} Sell\'{e}s\orcit{0000-0001-6191-2028}\inst{\ref{inst:0023}}
\and L.~Sairam\orcit{0000-0001-8102-3033}\inst{\ref{inst:0026}}
\and J.~Saiz Santos\inst{\ref{inst:0120}}
\and V.~Sanchez Gimenez\orcit{0000-0003-1797-3557}\inst{\ref{inst:0029},\ref{inst:0028},\ref{inst:0035}}
\and N.~Sanna\orcit{0000-0001-9275-9492}\inst{\ref{inst:0038}}
\and T.~Santana-Ros\orcit{0000-0002-0143-9440}\inst{\ref{inst:0540},\ref{inst:0028}}
\and M.~Sarasso\orcit{0000-0001-5121-0727}\inst{\ref{inst:0014}}
\and M.~Sch\"{o}lch\orcit{0009-0001-3227-2145}\inst{\ref{inst:0028},\ref{inst:0035},\ref{inst:0029}}
\and M.~Schultheis\orcit{0000-0002-6590-1657}\inst{\ref{inst:0024}}
\and E.~Sciacca\orcit{0000-0002-5574-2787}\inst{\ref{inst:0138}}
\and M.~Semczuk\orcit{0000-0002-8191-8918}\inst{\ref{inst:0028},\ref{inst:0035},\ref{inst:0029}}
\and E.~Serpell\orcit{0009-0005-2537-1793}\inst{\ref{inst:0551}}
\and S.~Shahaf\orcit{0000-0001-9298-8068}\inst{\ref{inst:0552}}
\and A.~Siebert\orcit{0000-0001-8059-2840}\inst{\ref{inst:0143},\ref{inst:0554}}
\and L.~Siltala\orcit{0000-0002-6938-794X}\inst{\ref{inst:0149},\ref{inst:0556}}
\and E.~Slezak\inst{\ref{inst:0024}}
\and R.L.~Smart\orcit{0000-0002-4424-4766}\inst{\ref{inst:0014},\ref{inst:0191}}
\and O.N.~Snaith\orcit{0000-0003-1414-1296}\inst{\ref{inst:0498},\ref{inst:0561},\ref{inst:0562}}
\and E.~Solano\orcit{0000-0003-1885-5130}\inst{\ref{inst:0351}}
\and T.~Soler-Terricabras\orcit{0009-0004-1989-9754}\inst{\ref{inst:0028},\ref{inst:0035},\ref{inst:0029}}
\and F.~Solitro\inst{\ref{inst:0083}}
\and D.~Souami\orcit{0000-0003-4058-0815}\inst{\ref{inst:0009},\ref{inst:0569}}
\and F.~Spoto\orcit{0000-0001-7319-5847}\inst{\ref{inst:0570}}
\and L.A.~Squillante\orcit{0009-0007-6460-9279}\inst{\ref{inst:0083}}
\and I.A.~Steele\orcit{0000-0001-8397-5759}\inst{\ref{inst:0420}}
\and H.~Steidelm\"{u}ller\inst{\ref{inst:0031}}
\and M.~Stuhlinger\inst{\ref{inst:0111}}
\and L.~Szabados\orcit{0000-0002-2046-4131}\inst{\ref{inst:0168}}
\and M.~Szil\'{a}gyi\orcit{0000-0002-3648-433X}\inst{\ref{inst:0168}}
\and F.~Taris\inst{\ref{inst:0099}}
\and M.B.~Taylor\orcit{0000-0002-4209-1479}\inst{\ref{inst:0578}}
\and R.~Teixeira\orcit{0000-0002-6806-6626}\inst{\ref{inst:0283}}
\and T.~Tepper-Garcia\orcit{0000-0002-1081-883X}\inst{\ref{inst:0220}}
\and W.~Thuillot\orcit{0000-0002-5203-6932}\inst{\ref{inst:0099}}
\and L.~Tolomei\orcit{0000-0002-3541-3230}\inst{\ref{inst:0083}}
\and N.~Tonello\orcit{0000-0003-0550-1667}\inst{\ref{inst:0337}}
\and F.~Torra\orcit{0000-0002-8429-299X}\inst{\ref{inst:0120},\ref{inst:0028},\ref{inst:0029}}
\and G.~Torralba Elipe\orcit{0000-0001-8738-194X}\inst{\ref{inst:0121},\ref{inst:0588},\ref{inst:0122}}
\and M.~Trabucchi\orcit{0000-0002-1429-2388}\inst{\ref{inst:0011},\ref{inst:0012},\ref{inst:0001}}
\and E.~Trentin\orcit{0000-0002-3899-566X}\inst{\ref{inst:0281}}
\and M.~Tsantaki\orcit{0000-0002-0552-2313}\inst{\ref{inst:0038}}
\and C.~Turon\orcit{0000-0003-1236-5157}\inst{\ref{inst:0009}}
\and A.~Ulla\orcit{0000-0001-6424-5005}\inst{\ref{inst:0596},\ref{inst:0597}}
\and N.~Unger\orcit{0000-0003-3993-7127}\inst{\ref{inst:0001}}
\and M.~van Leeuwen\orcit{0000-0001-9698-2392}\inst{\ref{inst:0026}}
\and O.~Vanel\orcit{0000-0002-7898-0454}\inst{\ref{inst:0008},\ref{inst:0009}}
\and A.~Vecchiato\orcit{0000-0003-1399-5556}\inst{\ref{inst:0014}}
\and M.~Dirk\orcit{0009-0000-5181-7924}\inst{\ref{inst:0603},\ref{inst:0014}}
\and D.~Vicente\orcit{0000-0002-1584-1182}\inst{\ref{inst:0337}}
\and E.~Villar\orcit{0009-0004-9526-4224}\inst{\ref{inst:0124},\ref{inst:0028},\ref{inst:0029}}
\and S.~Voutsinas\inst{\ref{inst:0116}}
\and M.~Weiler\inst{\ref{inst:0029},\ref{inst:0028},\ref{inst:0035}}
\and M.~Wicker\orcit{0009-0006-7642-0943}\inst{\ref{inst:0385}}
\and \L{}.~Wyrzykowski\orcit{0000-0002-9658-6151}\inst{\ref{inst:0385},\ref{inst:0615}}
\and A.~Yoldas\inst{\ref{inst:0026}}
\and J.~Zorec\orcit{0000-0003-1257-6915}\inst{\ref{inst:0617}}
\and S.~Zucker\orcit{0000-0003-3173-3138}\inst{\ref{inst:0618},\ref{inst:0004}}
\and A.~\v{Z}upi\'{c}\orcit{0009-0002-0811-2931}\inst{\ref{inst:0121},\ref{inst:0122}}
}
\institute{
\and Department of Astronomy, University of Geneva, Chemin Pegasi 51, 1290 Versoix, Switzerland\label{inst:0001}
\and European Space Agency (ESA), European Space Astronomy Centre (ESAC), Camino bajo del Castillo, s/n, 28692 Villanueva de la Ca\~{n}ada, 28692 Madrid, Spain\label{inst:0003}
\and School of Physics and Astronomy, Tel Aviv University, Tel Aviv 6997801, Israel\label{inst:0004}
\and Department of Astronomy, University of Geneva, Chemin d'Ecogia 16, 1290 Versoix, Switzerland\label{inst:0006}
\and UNIDIA, Observatoire de Paris, Universit\'{e} PSL, CNRS, 5 Place Jules Janssen, 92190 Meudon, France\label{inst:0008}
\and LIRA, Observatoire de Paris, Universit\'{e} PSL, Sorbonne Universit\'{e}, Universit\'{e} Paris Cit\'{e}, CY Cergy Paris Universit\'{e}, CNRS, 5 Place Jules Janssen, 92190 Meudon, France\label{inst:0009}
\and Univ. Grenoble Alpes, CNRS, IPAG, 38000 Grenoble, France\label{inst:0010}
\and Department of Physics and Astronomy G. Galilei, University of Padova, Vicolo dell'Osservatorio 3, 35122, Padova, Italy\label{inst:0011}
\and INAF - Osservatorio astronomico di Padova, Vicolo Osservatorio 5, 35122 Padova, Italy\label{inst:0012}
\and INAF - Osservatorio Astrofisico di Torino, via Osservatorio 20, 10025 Pino Torinese (TO), Italy\label{inst:0014}
\and Leiden Observatory, Leiden University, Einsteinweg 55, 2333 CC Leiden, The Netherlands\label{inst:0016}
\and European Space Agency (ESA), European Space Research and Technology Centre (ESTEC), Keplerlaan 1, 2201AZ Noordwijk, The Netherlands\label{inst:0018}
\and Department of Theoretical Physics and Astrophysics, Faculty of Science, Masaryk University, Kotl\'{a}\v{r}sk\'{a} 2, 611 37 Brno, Czechia\label{inst:0019}
\and CNES Centre Spatial de Toulouse, 18 avenue Edouard Belin, 31401 Toulouse Cedex 9, France\label{inst:0022}
\and Astronomisches Rechen-Institut, Zentrum f\"{u}r Astronomie der Universit\"{a}t Heidelberg, M\"{o}nchhofstr. 12-14, 69120 Heidelberg, Germany\label{inst:0023}
\and Universit\'{e} C\^{o}te d'Azur, Observatoire de la C\^{o}te d'Azur, CNRS, Laboratoire Lagrange, Bd de l'Observatoire, CS 34229, 06304 Nice Cedex 4, France\label{inst:0024}
\and Laboratoire d'astrophysique de Bordeaux, Univ. Bordeaux, CNRS, B18N, all{\'e}e Geoffroy Saint-Hilaire, 33615 Pessac, France\label{inst:0025}
\and Institute of Astronomy, University of Cambridge, Madingley Road, Cambridge CB3 0HA, United Kingdom\label{inst:0026}
\and Institut de Ci\`{e}ncies del Cosmos (ICCUB), Universitat  de  Barcelona  (UB), Mart\'{i} i  Franqu\`{e}s  1, 08028 Barcelona, Spain\label{inst:0028}
\and Institut d'Estudis Espacials de Catalunya (IEEC), c. Esteve Terradas 1, 08860 Castelldefels (Barcelona), Spain\label{inst:0029}
\and Institut d'Estudis Catalans (IEC), c. del Carme 47, 08001 Barcelona, Spain\label{inst:0030}
\and Lohrmann Observatory, Technische Universit\"{a}t Dresden, Mommsenstra{\ss}e 13, 01062 Dresden, Germany\label{inst:0031}
\and Lund Observatory, Division of Astrophysics, Department of Physics, Lund University, Box 118, 22100 Lund, Sweden\label{inst:0033}
\and Departament de F\'{i}sica Qu\`{a}ntica i Astrof\'{i}sica (FQA), Universitat de Barcelona (UB), c. Mart\'{i} i Franqu\`{e}s 1, 08028 Barcelona, Spain\label{inst:0035}
\and INAF - Osservatorio Astrofisico di Arcetri, Largo Enrico Fermi 5, 50125 Firenze, Italy\label{inst:0038}
\and Nicolaus Copernicus Astronomical Center, Polish Academy of Sciences, ul. Bartycka 18, 00-716 Warsaw, Poland\label{inst:0041}
\and Telespazio UK S.L. for European Space Agency (ESA), European Space Astronomy Centre (ESAC), Camino bajo del Castillo, s/n, 28692 Villanueva de la Ca\~{n}ada, 28692 Madrid, Spain\label{inst:0045}
\and Institute of Astronomy, KU Leuven, Celestijnenlaan 200D, 3001 Leuven, Belgium\label{inst:0047}
\and Department of Astrophysics/IMAPP, Radboud University, P.O.Box 9010, 6500 GL Nijmegen, The Netherlands\label{inst:0048}
\and Max Planck Institute for Astronomy, K\"{o}nigstuhl 17, 69117 Heidelberg, Germany\label{inst:0049}
\and Mullard Space Science Laboratory, University College London, Holmbury St Mary, Dorking, Surrey RH5 6NT, United Kingdom\label{inst:0052}
\and European Space Agency (ESA, retired), European Space Research and Technology Centre (ESTEC), Keplerlaan 1, 2201AZ Noordwijk, The Netherlands\label{inst:0055}
\and Shanghai Astronomical Observatory, Chinese Academy of Sciences, 80 Nandan Road, Shanghai 200030, People's Republic of China\label{inst:0058}
\and Deutsches Zentrum f\"{u}r Astrophysik, Postplatz 1, 02826 G\"{o}rlitz, Germany\label{inst:0064}
\and Royal Observatory of Belgium, Ringlaan 3, 1180 Brussels, Belgium\label{inst:0066}
\and DAPCOM Data Services, Vilabella, 5-7, 08500 Vic, Barcelona, Spain\label{inst:0067}
\and INAF - Osservatorio Astronomico di Roma, Via Frascati 33, 00078 Monte Porzio Catone (Roma), Italy\label{inst:0077}
\and Observational Astrophysics, Division of Astronomy and Space Physics, Department of Physics and Astronomy, Uppsala University, Box 524, 751 20 Uppsala, Sweden\label{inst:0079}
\and ALTEC S.p.a, Corso Marche, 79,10146 Torino, Italy\label{inst:0083}
\and Sednai S\`{a}rl, Geneva, Switzerland\label{inst:0084}
\and Gaia DPAC Project Office, ESAC, Camino bajo del Castillo, s/n, Urbanizaci\'{o}n Villafranca del Castillo, Villanueva de la Ca\~{n}ada, 28692 Madrid, Spain\label{inst:0092}
\and LTE, Observatoire de Paris, Universit\'{e} PSL, Sorbonne Universit\'{e}, Universit\'{e} de Lille, LNE, CNRS, 61 avenue de l'Observatoire, Paris, 75014, France\label{inst:0099}
\and Serco Gesti\'{o}n de Negocios for European Space Agency (ESA), European Space Astronomy Centre (ESAC), Camino bajo del Castillo, s/n, 28692 Villanueva de la Ca\~{n}ada, 28692 Madrid, Spain\label{inst:0111}
\and INAF - Osservatorio di Astrofisica e Scienza dello Spazio di Bologna, via Piero Gobetti 93/3, 40129 Bologna, Italy\label{inst:0112}
\and CRAAG - Centre de Recherche en Astronomie, Astrophysique et G\'{e}ophysique, Route de l'Observatoire Bp 63 Bouzareah 16340 Algiers, Algeria\label{inst:0113}
\and Institut d'Astrophysique et de G\'{e}ophysique, Universit\'{e} de Li\`{e}ge, 19c, All\'{e}e du 6 Ao\^{u}t, B-4000 Li\`{e}ge, Belgium\label{inst:0114}
\and Research Center in Applied Mathematics, CRMA. Sidi Abdellah Scientific and Technological Hub, Algeria\label{inst:0115}
\and Institute for Astronomy, University of Edinburgh, Royal Observatory, Blackford Hill, Edinburgh EH9 3HJ, United Kingdom\label{inst:0116}
\and Starion for European Space Agency (ESA), European Space Astronomy Centre (ESAC), Camino bajo del Castillo, s/n, 28692 Villanueva de la Ca\~{n}ada, 28692 Madrid, Spain\label{inst:0120}
\and Universidade da Coru\~{n}a (UDC), Department of Computer Science and Information Technologies, Campus de Elvi\~{n}a s/n, 15071, A Coru\~{n}a, Galicia, Spain\label{inst:0121}
\and CIGUS CITIC, Centre for Information and Communications Technologies Research, Universidade da Coru\~{n}a, Campus de Elvi\~{n}a s/n, 15071 A Coru\~{n}a, Galicia, Spain\label{inst:0122}
\and ATG Europe for European Space Agency (ESA), European Space Astronomy Centre (ESAC), Camino bajo del Castillo, s/n, 28692 Villanueva de la Ca\~{n}ada, 28692 Madrid, Spain\label{inst:0124}
\and Department of Physics, Section of Astrophysics, Astronomy and Mechanics, National and Kapodistrian University of Athens, University Campus Zografos, GR 15784, Athens, Greece\label{inst:0130}
\and Donald Bren School of Information and Computer Sciences, University of California, Irvine, CA 92697, USA\label{inst:0136}
\and Instituto de Astrof\'{i}sica e Ci\^{e}ncias do Espa\c{c}o, Faculdade de Ci\^{e}ncias, Universidade de Lisboa, Campo Grande, 1749-016 Lisboa, Portugal\label{inst:0137}
\and INAF - Osservatorio Astrofisico di Catania, via S. Sofia 78, 95123 Catania, Italy\label{inst:0138}
\and Dipartimento di Fisica e Astronomia "Ettore Majorana", Universit\`{a} di Catania, Via S. Sofia 64, 95123 Catania, Italy\label{inst:0139}
\and Aurora Technology for European Space Agency (ESA), European Space Astronomy Centre (ESAC), Camino bajo del Castillo, s/n, 28692 Villanueva de la Ca\~{n}ada, 28692 Madrid, Spain\label{inst:0142}
\and Universit\'{e} de Strasbourg, CNRS, Observatoire astronomique de Strasbourg, UMR 7550,  11 rue de l'Universit\'{e}, 67000 Strasbourg, France\label{inst:0143}
\and Space Science Data Center - ASI, Via del Politecnico SNC, 00133 Roma, Italy\label{inst:0145}
\and Universidade de Lisboa - Faculdade de Ci\^{e}ncias, Campo Grande, 1749-016 Lisboa, Portugal\label{inst:0146}
\and LIP, Laboratory for Instrumentation and Experimental Particle Physics, Av. Prof. Gama Pinto 2, Lisbon 1649-003, Portugal\label{inst:0147}
\and Department of Physics, University of Helsinki, P.O. Box 64, 00014 Helsinki, Finland\label{inst:0149}
\and Finnish Geospatial Research Institute FGI, Vuorimiehentie 5, 02150 Espoo, Finland\label{inst:0150}
\and Universit\'{e} Marie et Louis Pasteur, CNRS, Observatoire des Sciences de l’Univers THETA Franche-Comt\'{e} Bourgogne, Institut UTINAM, Observatoire de Besan\c{c}on, BP~1615, 25010 Besan\c{c}on Cedex, France\label{inst:0158}
\and HE Space Operations BV for European Space Agency (ESA), European Space Research and Technology Centre (ESTEC), Keplerlaan 1, 2201AZ Noordwijk, The Netherlands\label{inst:0159}
\and Dpto. de Inteligencia Artificial, UNED, c/ Juan del Rosal 16, 28040 Madrid, Spain\label{inst:0160}
\and Institut d'Astronomie et d'Astrophysique, Universit\'{e} Libre de Bruxelles CP 226, Avenue Franklin Roosevelt 50, 1050 Brussels, Belgium\label{inst:0161}
\and Brussels Laboratory of the Universe (BLU-ULB), Universit\'{e} libre de Bruxelles, Brussels, Belgium\label{inst:0162}
\and Aurora Technology for European Space Agency (ESA), European Space Astronomy Centre (ESAC), Camino bajo del Castillo, s/n, 28692 Villanueva de la Ca\~{n}ada, 28692 Madrid, Spain\label{inst:0164}
\and Leibniz Institute for Astrophysics Potsdam (AIP), An der Sternwarte 16, 14482 Potsdam, Germany\label{inst:0165}
\and Institute of Astronomy and Physics, Inner Mongolia University, Hohhot 010021, People's Republic of China\label{inst:0166}
\and Konkoly Observatory, HUN-REN Research Centre for Astronomy and Earth Sciences, MTA Centre of Excellence, H-1121, Konkoly Thege Mikl\'os \'ut 15-17, Budapest, Hungary\label{inst:0168}
\and University of Vienna, Department of Astrophysics, T\"{u}rkenschanzstra{\ss}e 17, A1180 Vienna, Austria\label{inst:0169}
\and Universidad Complutense de Madrid, Av. Complutense, s/n, Moncloa - Aravaca, 28040 Madrid, Spain\label{inst:0170}
\and Main Astronomical Observatory, National  Academy of Sciences of Ukraine, 27 Akademika Zabolotnoho St, 03143 Kyiv, Ukraine\label{inst:0173}
\and Institute of Astronomy, V.N.Karazin Kharkiv National University, Svobody sq. 4, 61022, Kharkiv, Ukraine\label{inst:0174}
\and CENTRA - Centro de Astrof\'{i}sica e Gravita\c{c}\~{a}o, IST, Universidade de Lisboa, 1049-001 Lisboa, Portugal\label{inst:0178}
\and Institut f\"ur Astrophysik und Geophysik, Georg-August-Universit\"at G\"ottingen, Friedrich-Hund-Platz 1, 37077 G\"ottingen, Germany\label{inst:0186}
\and Centre for Astrophysics Research, University of Hertfordshire, College Lane, AL10 9AB, Hatfield, United Kingdom\label{inst:0191}
\and School of Physics and Astronomy, University of Leicester, University Road, Leicester LE1 7RH, United Kingdom\label{inst:0199}
\and Astrophysics Group, Cavendish Laboratory, University of Cambridge, JJ Thomson Avenue, Cambridge CB3 0HE, United Kingdom\label{inst:0203}
\and Department of Physics, Bar-Ilan University, Ramat Gan 5290002, Israel\label{inst:0204}
\and Thales Services for CNES Centre Spatial de Toulouse, 18 avenue Edouard Belin, 31401 Toulouse Cedex 9, France\label{inst:0206}
\and Telespazio for CNES Centre Spatial de Toulouse, 18 avenue Edouard Belin, 31401 Toulouse Cedex 9, France\label{inst:0207}
\and University of Turin, Department of Physics, Via Pietro Giuria 1, 10125 Torino, Italy\label{inst:0211}
\and University of Maryland, College Park, MD, USA\label{inst:0217}
\and EURIX S.r.l., Corso Vittorio Emanuele II 61, 10128, Torino, Italy\label{inst:0218}
\and Institute of Physics, Ecole Polytechnique F\'ed\'erale de Lausanne (EPFL), Observatoire de Sauverny, 1290 Versoix, Switzerland\label{inst:0219}
\and Sydney Institute for Astronomy, School of Physics, University of Sydney, NSW 2006, Australia\label{inst:0220}
\and bombrunbecker GmbH, Bergstr. 6, 69120 Heidelberg, Germany\label{inst:0226}
\and SSC Space for European Space Agency (ESA), European Space Astronomy Centre (ESAC), Camino bajo del Castillo, s/n, 28692 Villanueva de la Ca\~{n}ada, 28692 Madrid, Spain\label{inst:0238}
\and University of Turin, Department of Computer Sciences, Corso Svizzera 185, 10149 Torino, Italy\label{inst:0241}
\and Dpto. de Matem\'{a}tica Aplicada y Ciencias de la Computaci\'{o}n, Univ. de Cantabria, ETS Ingenieros de Caminos, Canales y Puertos, Avda. de los Castros s/n, 39005 Santander, Spain\label{inst:0244}
\and Monash University, 10 College Walk, Monash University, Clayton, VIC 3800, Australia\label{inst:0247}
\and Center for Computational Astrophysics, Flatiron Institute, 162 Fifth Ave, New York, NY 10010, USA\label{inst:0248}
\and IRA, Medicina Radio Astronomical Station, INAF, Via Fiorentina 3513, 40059, Medicina (BO), Italy\label{inst:0253}
\and Universidad Andres Bello, Facultad de Ciencias Exactas, Departamento de Ciencias F\'{\i}sicas - Instituto de Astrof\'{\i}sica, Fernandez Concha 700, Las Condes, Santiago, Chile\label{inst:0257}
\and Centre d’Etudes et de Recherche de Grasse (CERGA), ACRI-ST, Avenue Nicolas Copernic, Grasse, 06130, Provence-Alpes-C\^{o}te-d’Azur, France\label{inst:0270}
\and University of Turin, Mathematical Department "G.Peano", Via Carlo Alberto 10, 10123 Torino, Italy\label{inst:0272}
\and HE Space Operations BV for European Space Agency (ESA), European Space Astronomy Centre (ESAC), Camino bajo del Castillo, s/n, 28692 Villanueva de la Ca\~{n}ada, 28692 Madrid, Spain\label{inst:0273}
\and Department of Physics and Astronomy, Johns Hopkins University, Baltimore, MD 21218, USA\label{inst:0274}
\and University of Antwerp, Onderzoeksgroep Toegepaste Wiskunde, Middelheimlaan 1, 2020 Antwerp, Belgium\label{inst:0278}
\and INAF - Osservatorio Astronomico di Capodimonte, Via Moiariello 16, 80131, Napoli, Italy\label{inst:0281}
\and Istituto Nazionale di Fisica Nucleare (INFN) -- Sezione di Napoli, Complesso Universitario di Monte Sant'Angelo, Edificio G, Via Cinthia, 80126 Napoli, Italy\label{inst:0282}
\and Instituto de Astronomia, Geof\`{i}sica e Ci\^{e}ncias Atmosf\'{e}ricas, Universidade de S\~{a}o Paulo, Rua do Mat\~{a}o, 1226, Cidade Universitaria, 05508-900 S\~{a}o Paulo, SP, Brazil\label{inst:0283}
\and State Secretariat for Education, Research and Innovation (SERI), Switzerland\label{inst:0294}
\and Department of Astronomy, California Institute of Technology, 1200 E. California Blvd., Pasadena, CA 91125, USA\label{inst:0300}
\and Dipartimento di Fisica "Ettore Pancini'', Universit\`{a} di Napoli Federico II, Via Cintia 80126, Naples, Italy\label{inst:0309}
\and Ru{\dj}er Bo\v{s}kovi\'{c} Institute, Bijeni\v{c}ka cesta 54, 10000 Zagreb, Croatia\label{inst:0310}
\and Finnish Centre for Astronomy with ESO, University of Turku, FI-20014 Turku, Finland\label{inst:0312}
\and Universit\'{e} C\^{o}te d'Azur, Observatoire de la C\^{o}te d'Azur, CNRS, Laboratoire G\'{e}oazur, Bd de l'Observatoire, CS 34229, 06304 Nice Cedex 4, France\label{inst:0316}
\and IMCCE, Observatoire de Paris, Universit\'{e} PSL, CNRS, Sorbonne Universit{\'e}, Univ. Lille, 77 av. Denfert-Rochereau, 75014 Paris, France\label{inst:0317}
\and Forest, Nature and Landscape Unit, KU Leuven, Celestijnenlaan 200E, 3001 Leuven-Heverlee, Belgium\label{inst:0326}
\and Istituto di Astrofisica e Planetologia Spaziali, Istituto Nazionale di Astrofisica, via del Fosso del Cavaliere, 100, Rome, Italy\label{inst:0327}
\and Institute of Astrophysics, FORTH, Crete, Greece\label{inst:0336}
\and Barcelona Supercomputing Center (BSC), Pla\c{c}a Eusebi G\"{u}ell 1-3, 08034-Barcelona, Spain\label{inst:0337}
\and Center for Astrophysics and Cosmology, University of Nova Gorica, Vipavska 13, 5000 Nova Gorica, Slovenia\label{inst:0339}
\and Escola de Enxe\~{n}ar\'{i}a de Telecomunicaci\'{o}n, Universidade de Vigo, Campus Lagoas-Marcosende, 36310 Vigo, Galicia, Spain\label{inst:0342}
\and Asteroid Engineering Laboratory, Lule\aa{} University of Technology, Box 848, 981 28 Kiruna, Sweden\label{inst:0345}
\and Departamento de Astrof\'{i}sica, Centro de Astrobiolog\'{i}a (CSIC-INTA), ESA-ESAC. Camino Bajo del Castillo s/n. 28692 Villanueva de la Ca\~{n}ada, Madrid, Spain\label{inst:0351}
\and Kapteyn Astronomical Institute, University of Groningen, Landleven 12, 9747 AD Groningen, The Netherlands\label{inst:0355}
\and IAC - Instituto de Astrofisica de Canarias, Via L\'{a}ctea s/n, 38200 La Laguna S.C., Tenerife, Spain\label{inst:0356}
\and Department of Astrophysics, University of La Laguna, Via L\'{a}ctea s/n, 38200 La Laguna S.C., Tenerife, Spain\label{inst:0357}
\and Millennium Institute of Astrophysics, Nuncio Monse\~{n}or Sotero Sanz 100, Of. 104, Providencia, Santiago, Chile\label{inst:0363}
\and French-Chilean Laboratory for Astronomy, IRL 3386, CNRS and U. de Chile, Casilla 36-D, Santiago, Chile\label{inst:0377}
\and Las Cumbres Observatory, 6740 Cortona Drive Suite 102, Goleta, CA 93117, USA\label{inst:0384}
\and Astronomical Observatory, University of Warsaw, Al. Ujazdowskie 4, 00-478 Warszawa, Poland\label{inst:0385}
\and SYRTE, Observatoire de Paris, Universit\'{e} PSL, CNRS, Sorbonne Universit\'{e}, LNE, 61 avenue de l'Observatoire 75014 Paris, France\label{inst:0387}
\and Kavli IPMU (WPI), UTIAS, The University of Tokyo, Kashiwa, Chiba 277-8583, Japan\label{inst:0390}
\and Universit\'{e} Rennes, CNRS, IPR (Institut de Physique de Rennes) - UMR 6251, 35000 Rennes, France\label{inst:0394}
\and University of Chinese Academy of Sciences, No.19(A) Yuquan Road, Shijingshan District, Beijing 100049, People's Republic of China\label{inst:0403}
\and Department of Experimental Physics, Institute of Physics, University of Szeged, D\'{o}m t\'{e}r 9, 6720 Szeged, Hungary\label{inst:0411}
\and Astrophysics Research Institute, Liverpool John Moores University, 146 Brownlow Hill, Liverpool L3 5RF, United Kingdom\label{inst:0420}
\and Institut f\"{u}r Theoretische Astrophysik, Zentrum f\"{u}r Astronomie der Universit\"{a}t Heidelberg, M\"{o}nchhofstr. 12-14, 69120 Heidelberg, Germany\label{inst:0424}
\and Institut de Recherche en Astrophysique et Plan\'{e}tologie (IRAP), CNRS, CNES, Universit\'{e} de Toulouse, France\label{inst:0427}
\and Quasar Science Resources, S.L. for European Space Agency (ESA), European Space Astronomy Centre (ESAC), Camino bajo del Castillo, s/n, 28692 Villanueva de la Ca\~{n}ada, 28692 Madrid, Spain\label{inst:0437}
\and Astronomical Institute, Faculty of Mathematics and Physics, Charles University, V Hole\v{s}ovi\v{c}k{\'a}ch 2, 180 00 Prague, Czech Republic\label{inst:0440}
\and ELTE E\"{o}tv\"{o}s Lor\'and University, Gothard Astrophysical Observatory, 9700, Szombathely, Szent Imre H. st. 112, Hungary\label{inst:0444}
\and SII for CNES Centre Spatial de Toulouse, 18 avenue Edouard Belin, 31401 Toulouse Cedex 9, France\label{inst:0447}
\and Institute of Physics and Astronomy, ELTE E\"{o}tv\"{o}s Lor\'and University, H-1117, P\'azm\'any P\'eter s\'et\'any 1A, Budapest, Hungary\label{inst:0454}
\and Dribia Data Research S.L., Pg. de Gr\`acia, 55, 3r 4a, 08007 Barcelona\label{inst:0457}
\and Departamento de F\'{i}sica, Universidad T\'{e}cnica Federico Santa Mar\'{i}a, Vicu\~{n}a Mackenna 3939, San Joaqu\'{i}n, Santiago de Chile, Chile\label{inst:0471}
\and Department of Computer Science and Applied Mathematics, Weizmann Institute of Science, Rehovot 7610001, Israel\label{inst:0477}
\and GEPI, Observatoire de Paris, Universit\'{e} PSL, CNRS, 5 Place Jules Janssen, 92190 Meudon, France\label{inst:0498}
\and F.R.S.-FNRS, Rue d'Egmont 5, 1000 Brussels, Belgium\label{inst:0502}
\and Villanova University, Department of Astrophysics and Planetary Science, 800 E Lancaster Avenue, Villanova PA 19085, USA\label{inst:0503}
\and INAF - Osservatorio Astronomico di Brera, via E. Bianchi, 46, 23807 Merate (LC), Italy\label{inst:0505}
\and National Astronomical Observatory of Japan, 2-21-1 Osawa, Mitaka, Tokyo 181-8588, Japan\label{inst:0507}
\and Departamento de F\'{\i}sica, Ingenier\'{\i}a de Sistemas y Teor\'{\i}a de la Se\~{n}al, Universidad de Alicante, Carr. San Vicente del Raspeig, s/n, 03690 San Vicente del Raspeig, Alicante, Spain\label{inst:0540}
\and Telespazio Germany for European Space Agency (ESA), European Space Operations Centre (ESOC), Robert-Bosch Strasse 5, 64293 Darmstadt, Germany\label{inst:0551}
\and Department of Particle Physics and Astrophysics, Weizmann Institute of Science, Rehovot 7610001, Israel\label{inst:0552}
\and Centre de Donn\'{e}es Astronomique de Strasbourg, Strasbourg, France\label{inst:0554}
\and Department of Systems Innovation, University of Tokyo, Tokyo, 113-8656, Japan\label{inst:0556}
\and Research Software Engineering, Newcastle University, Newcastle upon Tyne,  NE4 5TG, England, United Kingdom\label{inst:0561}
\and Astrophysics Group, Department of Physics and Astronomy, University of Exeter, Exeter EX4 4QL, United Kingdom\label{inst:0562}
\and naXys, Department of Mathematics, University of Namur, Rue de Bruxelles 61, 5000 Namur, Belgium\label{inst:0569}
\and Harvard-Smithsonian Center for Astrophysics, 60 Garden St., MS 15, Cambridge, MA 02138, USA\label{inst:0570}
\and H H Wills Physics Laboratory, University of Bristol, Tyndall Avenue, Bristol BS8 1TL, United Kingdom\label{inst:0578}
\and Escuela Superior de Ingenier\'{i}a y Tecnolog\'{i}a - Universidad Internacional de la Rioja, Spain\label{inst:0588}
\and Applied Physics Department, Universidade de Vigo, 36310 Vigo, Spain\label{inst:0596}
\and Centro de Investigaci\~{o}n Mari\~{n}a, Universidade de Vigo, CIM/GEOMA, 36310 Vigo, Galicia, Spain\label{inst:0597}
\and University of Hertfordshire, Hertfordshire, United Kingdom\label{inst:0603}
\and Astrophysics Division, National Centre for Nuclear Research, Pasteura 7, 02-093, Warsaw, Poland\label{inst:0615}
\and Sorbonne Universit\'{e}, CNRS, UMR7095, Institut d'Astrophysique de Paris, 98bis bd. Arago, 75014 Paris, France\label{inst:0617}
\and Department of Earth and Planetary Sciences, Tel Aviv University, Tel Aviv 6997801, Israel\label{inst:0618}
}
\vfill

\date{Received 5 October 2026 / Accepted 27 November 2026}

\abstract{\gaia\ DR4 provides an extensive catalog of non-single-star solutions.
Its astrometric exoplanet pipeline, applied for
the first time on a large scale and mainly to sources within
200~pc, delivers orbital solutions for $150\,059$ distinct
sources with photocentric mass functions below $0.5\,M_\odot$,
including $1088$ solutions with two distinct Keplerian signals.
While statistical filtering criteria have been applied to produce this catalog,
there remain a significant fraction of spurious solutions, precluding reliable population studies.
For low-mass companions such as planets and brown dwarfs,
a major source of false positives are "twin binaries," i.e., close-to-equal-flux unresolved binaries.
In such a case, the astrometry tracks the orbit of the photocenter of the two stars
and thus mimics the reflex motion of a low-mass companion.

We designed a set of orbit-quality statistics that
allow robust orbital solutions to be selected.
For single-Keplerian systems with hosts close to the main sequence,
we propose probabilistic criteria for distinguishing dark from bright companions and classifying candidates for further studies.
We used these criteria to identify $1016$ \gaia\ astrometric
objects of interest ($<30\,\MJup$) and $2092$
\gaia\ brown dwarf astrometric objects of interest ($30$--$100\,\MJup$).

From the G9-M1.5 dwarfs with spectroscopic metallicities,
we selected a \textsc{gold} sample of $1800$ companions below
$120\,\MJup$ within 200~pc and with $300\leq P<3000$~d,
including 566 (553 new + 13 known) giant planets with $M_2<13\,\MJup$,
considered as good as confirmed
because the twin-binary scenario can essentially be ruled out.

The companion-mass distribution in the \textsc{gold} sample
shows a broad brown-dwarf desert floor at approximately
$15$--$35\,\MJup$, separating the overdensity at planetary
masses from the rise toward more massive brown dwarfs
and stellar companions. Within this floor, a transition
in host metallicity at $23.1\pm1.2\,\MJup$  provides an empirical division
between the two populations, with lower-mass companions
orbiting significantly more metal-rich hosts.

For three-body systems (two-Keplerian solutions), we studied the distribution
of mutual inclinations between the two orbits in the population.
Among the 730 robust two-Keplerian solutions,
orbital alignment is strongly favored, and most systems have mutual inclinations lower than 60\degr.
The most compact systems, with period ratios lower than 30,
are more closely aligned, while at higher period ratios,
we find a clear secondary peak in the mutual inclination distribution close to 45\degr\
and a tentative one close to 135\degr.
These peaks could be related to the von Zeipel-Lidov-Kozai effect.

Joint fits of \gaia{} epoch astrometry and RVS velocities allowed us to constrain
companion masses and flux ratios in multiple systems.
We identify a likely, nearly coplanar $\sim20\,\MJup$ circumbinary planet in
\circumpla{} and spot a stellar triple whose luminous outer
companion mimics the astrometric signature of a circumbinary brown dwarf.
For Kepler-1541,
\textit{Gaia} astrometry favors a white-dwarf interpretation for the
companion previously validated as an Earth-sized planet.
In the young PDS~70 system, we identify a third planet to which our main-sequence-based
classification does not apply,
PDS~70~e, with a mass of $9.2^{+1.4}_{-1.1}\,\MJup$ and an
orbital period of $865\pm26$~d. Archival HARPS spectra reject
the near-equal-brightness stellar-binary interpretation,
supporting the planetary nature of this inner companion.

We provide in the \gaia{} archive tables the various samples defined in this study
as well as statistical criteria for all solutions
that can be used by the community to design
adapted filters for various science cases.
}

\maketitle
\nolinenumbers

\section{Introduction}
\label{sec:introduction}
The Non-Single-Star (NSS) catalog of \textit{Gaia} Data Release 4 (DR4) delivers orbital
solutions on an unprecedented scale for binary and multiple
systems with companions ranging from giant planets to dormant
stellar-mass black holes \citep{DR4-DPACP-223,DR4-DPACP-225}.
The first NSS catalogs in \textit{Gaia} Data Release 3 (DR3) established the methods and
demonstrated their scientific potential
\citep{holl_2023_gaia,arenou2023}, paving the way for this
much larger release.

The strength of \gaia\ astrometry is fully revealed in combination
with radial velocities (RVs): together they remove the $\sin i$
ambiguity of RV companion masses, resolve the $\pi$ ambiguity
in the longitude of the ascending node ($\Omega$), and precisely
constrain eccentricity, establishing the full three-dimensional
orbit. The discovery of Gaia~BH3 using preliminary \dr4 astrometry
and \gaia\ RVs illustrates this complementarity
\citep{Panuzzo2024}. At lower masses, ground-based RV observations
confirmed the planetary companion Gaia-4b and the brown-dwarf
companion Gaia-5b identified in \dr3 astrometry
\citep{Stefansson2025}.

Targeted ground-based studies with the GRAVITY instrument at the Very Large
Telescope Interferometer (VLTI/GRAVITY; \citealt{GRAVITY2017}) pursue similar
measurements by combining interferometric astrometry, with
relative precisions of tens of microarcseconds, and near-infrared
spectroscopy. Combined with long-term monitoring, GRAVITY
astrometry revealed the Schwarzschild precession of the star S2
orbiting the supermassive black hole at the Galactic center
\citep{GRAVITY2020S2}. For the directly imaged giant planet
$\beta$~Pictoris~b, GRAVITY measurements, combined with
\textsc{Hipparcos} and \gaia\ astrometry, constrain its orbit and
dynamical mass, while its near-infrared spectrum provides
constraints on atmospheric composition
\citep{GRAVITY2020BetaPicb}.

At the population level, the distribution of companion masses
provides observational constraints on the formation of planets
and stellar companions. Precise RV surveys revealed early on
that close brown-dwarf companions are rare around solar-type
and low-mass stars \citep{Campbell1988,MarcyBenitz1989}.
As planetary discoveries accumulated, this scarcity became
apparent as a minimum between the giant-planet and
stellar-companion populations: the brown-dwarf desert.
\citet{MayorQuelozUdry1998} interpreted the observed
companion-mass distribution as the sum of two distinct functions,
while \citet{MazehGoldbergLatham1998} identified a sparsely
populated transition at $10$-$30\,\MJup$ between their
contrasting slopes in logarithmic mass.

Combining RV orbits with \textsc{Hipparcos} astrometry, \citet{Halbwachs2000}
and \citet{ZuckerMazeh2001} identified stellar companions among
brown-dwarf candidates and showed that the deficit persists in
true masses. Statistical de-convolutions of the $M_2\sin i$
distribution independently found a sharp decline above
$\sim10\,\MJup$ \citep{ZuckerMazeh2001maxlima,Jorissen2001}.
\citet{Udry2002} illustrated the two-population picture, with
the minimum-mass distribution rising toward planets on one
side and stellar companions on the other. For nearby Sun-like
stars with periods shorter than five years,
\citet{GretherLineweaver2006} subsequently placed the minimum
per logarithmic mass interval at $31^{+25}_{-18}\,\MJup$.
The analysis of \citet{Sahlmann2011}, combining CORALIE \citep{Udry2000} and HARPS \citep{Pepe2000}
RVs with \textsc{Hipparcos} astrometry, further established the importance of
orbital inclinations in removing stellar interlopers from
RV-selected brown-dwarf samples.

Long-baseline RV programs extended these investigations
to wider orbits. The California Legacy Survey (CLS) monitored
719 FGKM stars \citep{Rosenthal2021,Fulton2021}, with recent
analyses examining the transition through companion masses,
host metallicities, and orbital eccentricities
\citep{Giacalone2025,Gilbert2025,VanZandt2025}.
Studies based on 25 years of CORALIE monitoring combined
the RV time series with \textsc{Hipparcos}-\gaia\
proper-motion anomalies \citep{Barbato2023} or used
\dr3 orbital solutions as priors in the RV analysis
\citep{Unger2023}.
Using archival RV data, \citet{An2025} likewise combined
RVs with astrometric accelerations and, where available,
relative astrometry, finding a deficit of brown-dwarf
companions out to separations of about 10~au.
Using combined RVs and \textsc{Hipparcos}-\textit{Gaia}
astrometry, \citet{Cui2026} inferred a brown-dwarf desert extending
to at least 20~au after accounting for detection efficiency
and sample selection.

In multiple systems, companion masses and host properties can be
complemented by measurements of the relative orbital orientations.
The angle between the orbital planes, or mutual
inclination, can give insights into the formation and dynamical evolution
of these systems.
Studies of visual triples indicate a
preference for orbital alignment that is stronger in more
compact systems
\citep{sterzik_2002_relative,tokovinin_2017_orbit}.
Eclipse-timing analyses \citep{borkovits_2016_comprehensive}
have also constrained mutual inclinations
in a few dozen triples that contain an eclipsing binary,
revealing mostly nearly coplanar configurations,
but with a tentative excess of inclinations close to 40\degr{} that might be linked with the von Zeipel-Lidov-Kozai (ZLK) effect \citep[see][]{vonzeipel_1910_lapplication,lidov_1962_evolution,kozai_1962_secular,fabrycky_2007_shrinking}.
The two-Keplerian solutions delivered by \dr4 can extend these
investigations to a large sample of unresolved multiple systems.
The statistical approach developed by
\citet{delisle_2026_uncovering} allows one to account for the ambiguity in
the individual orbital orientations in astrometry when inferring the
distribution of mutual inclinations in the population.

In this performance and verification paper, we use the
orbital solutions delivered by the \gaia\ DR4 exoplanet
pipeline, primarily for sources within 200~pc
\citep{DR4-DPACP-223}, to investigate the transition from
stellar companions through brown dwarfs to giant planets
and the architectures of multiple systems.
These investigations require reliable orbital solutions
and an assessment of the companions' contribution to the
observed flux.
We therefore provide complementary archive tables containing
additional orbit-quality statistics and, for single-Keplerian
systems with main-sequence hosts, a probabilistic classification
of dark and bright companions.
These tables facilitate the analyses presented here and allow
the community to select samples suited to their scientific
objectives.

We define two lists for further investigation: the \textit{Gaia}
astrometric objects of interest (\textit{Gaia}-ASOI;
$M_{2,\rm dark}<30\,\MJup$) and the \textit{Gaia} brown dwarf astrometric
objects of interest (\textit{Gaia}-BDASOI;
$30\leq M_{2,\rm dark}<100\,\MJup$).
These are operational mass intervals, not physical classifications:
\textit{Gaia}-ASOI includes candidates above the conventional deuterium-burning
threshold, and \textit{Gaia}-BDASOI extends above the hydrogen-burning limit.
The broad limits accommodate uncertainties in inferred companion masses
and avoid imposing a unique planet--brown-dwarf boundary across host types.

Section~\ref{sec:provenance} presents the orbital samples
and additional quality statistics.
Section~\ref{sec:sample} describes the companion
characterization and candidate catalogs.
Section~\ref{sec:bddesert} examines the brown-dwarf desert
and its dependence on host properties.
Section~\ref{sec:architectures} investigates the architectures
of multiple systems.
Section~\ref{sec:showcases} presents a few illustrative systems.
We discuss our results in Sect.~\ref{sec:conclusions}.

\providecommand{\seltBIC}[1]{\Delta\mathrm{BIC}_{\mathrm{#1}}}

\section{\textit{Gaia} DR4 orbital solutions and sample selection}
\label{sec:provenance}
\subsection{Catalog provenance and model families }
\label{sec:dr4pipeline}

We used the results of the exoplanet pipeline described in \citet{DR4-DPACP-223}.
The exoplanet pipeline complements the processing of astrometric
binaries in the NSS pipeline \citep{DR4-DPACP-216}, which uses the same
epoch astrometry but a much larger input list, built from
distance and magnitude limited samples (median distance of the
resulting binaries ${\approx}1.3$~kpc).
The exoplanet pipeline instead
processed a sample that is mostly complete within 200~pc, with a
different period search, lower significance and parallax
signal-to-noise thresholds to reach planetary signals, and a wider set
of models. Within 200~pc, 62\% of the sources
with an orbital solution from either pipeline have one from both, with
consistent orbital parameters \citep{DR4-DPACP-216}.

The exoplanet pipeline processed the 66-month-long epoch astrometry time series for
$5\,798\,902$ sources, drawn primarily from a sample within
approximately 200~pc, complemented with a sample of young stars and known exoplanets \citep{DR4-DPACP-223}.
The pipeline, based on the algorithm of \citet{delisle_2022_analytical},
compared up to 21 models: zero or one Keplerian orbit, each with no
additional term, an acceleration, or a jerk term, and two Keplerian
orbits without additional terms, each fitted without and with
scan-angle harmonics. The harmonic models were
used only to identify spurious periodic signals that arise when the
along-scan centroid of a partially resolved, blended, or asymmetric
source shifts according to the \textit{Gaia} scanning law \citep{holl_2023_gaia_b}.
During processing, the periodogram false-alarm probability (FAP) was used as
a stopping condition (non-significant period detection in the astrometric time series),
and differences in the Bayesian information
criterion ($\Delta\mathrm{BIC}$) were used for model selection.

The orbital solutions presented and analyzed here were produced
exclusively by the \dr4 astrometric exoplanet pipeline
\citep{DR4-DPACP-223} and are available in the archive as four orbital
model families, all without scan-angle terms. For convenience, we
refer to these as K1A0, K1A2, K1A3, and K2A0; Table~\ref{tab:modelmap}
gives the corresponding archive identifiers.
In this notation, K$n$ gives the number of Keplerian orbits; A0, A2,
and A3 denote no additional term, an acceleration term, and a jerk
term; and H$m$ gives the highest scan-angle harmonic included, with H0
for none, H3 for the third harmonic, and H5 for the third and fifth
harmonics.

Very bright sources ($G\lesssim5.7$) missing from the original
processing were recovered in a supplementary run after correction
of the relevant observation filters \citep{DR4-DPACP-223}.
The two runs are published
as separate sets of tables in the \dr4 archive, which we merged
into a single sample for this study.
Together, the Original and Supplementary archive tables contain
$150\,830$ solutions for $150\,059$ distinct
sources. The $771$ sources processed in both runs were
assigned different models; for these, we used the supplementary
solution. The merged sample therefore contains one entry per source.
All counts below refer to this sample, and the same selection
criteria are applied regardless of processing run.

\begin{table}[t]
\caption{Orbital families, archive solution types, and numbers of sources
before and after the statistical selection, following the merging of
the original and supplementary catalogs.}
\label{tab:strictcut}
\label{tab:modelmap}
\centering
\small
\setlength{\tabcolsep}{5pt}
\begin{tabular}{llrr}
\hline\hline
Family & Archive \texttt{solution\_type}
       & \textsc{loose} & \textsc{strict} \\
\hline
K1A0 & \texttt{OrbitalAlternative}
     & $135\,489$ & $117\,583$
    \\
K1A2 & \texttt{OrbitalAlternativeAcceleration}
     & $9\,127$ & -- \\
K1A3 & \texttt{OrbitalAlternativeJerk}
     & $4\,355$ & -- \\
K2A0 & \texttt{OrbitalAlternativeMultiple}
     & $1\,088$ & $730$
     \\
\hline
Total & & $150\,059$ & -- \\
\hline
\end{tabular}
\tablefoot{K1A0 is published in "\texttt{nss\_two\_body\_orbit}";
the other families are in "\texttt{nss\_multiple\_orbits}," with
corresponding "\texttt{\_supp}" extensions for the supplementary run
\citep[see \href{https://gea.esac.esa.int/archive/documentation/GDR4/Gaia_archive/chap_datamodel/sec_dm_non--single_stars/}{\dr4 documentation}, Sect. 25.10,][]{2026gdr4.reptE..25H}.}
\end{table}

\subsection{Orbit-quality extended statistics }
\label{sec:criteria}

The \dr4 processing criteria \citep{DR4-DPACP-223}, hereafter \textsc{loose}, were
deliberately broad and are summarized in
Table~\ref{tab:selection-thresholds}. They were designed to preserve promising candidates
for more detailed orbital modeling or analysis with external data.
In particular, the low threshold on the formal photocenter significance
($a_s/\sigma_{a_s}$) allows partly covered, long-period orbits to remain
in the catalog even when their semimajor axes are poorly determined.

However, the statistics computed for the alternative models tested
by the Exoplanet-pipeline (up to 21 per source) are not directly available in the
\dr4 archive, although they provide valuable diagnostics for
refining the \textsc{loose} selection.
For example, $\Delta\mathrm{BIC}$ between the chosen model for a source and
alternative models including scan-angle harmonics terms
can be used to diagnose spurious signals \citep{holl_2023_gaia_b}.
While not directly available, these statistics could be reproduced by retrieving
from the archive the residuals of the published model,
adding back this model (using the provided fitted parameters),
and fitting in this reconstructed dataset each of the alternative models.

For convenience, we provide a set of complementary
quantities for all \texttt{solution\_type} present in the merged sample,
enabling the community to
apply dedicated filters or construct more advanced merit functions
suited to their scientific objectives.
For example, we provide the quantity $\Delta{\rm BIC}_{K0}$,
which is the BIC of the best
non-Keplerian model among K0A$\{0,2,3\}$H$\{0,3,5\}$ minus that
of the adopted orbital model.
Positive values therefore favor
the orbital solution over all tested models without a Keplerian.
Similarly, $\Delta{\rm BIC}_{K1A0[!H0]}$ is the BIC of the best single-Keplerian model (No acceleration, No Jerk) that includes a scan-angle harmonic, K1A0H$\{3,5\}$, minus that of the adopted model. Since those are precisely the models that reproduce a spurious scan-angle signal, a negative value means the signal is better described as an artifact rather than as an orbit.
The complete list and definitions of these intermediate statistics
are given in Appendix~\ref{app:vetstats} and in the documentation of the
accompanying \gaia\ archive tables.

\subsection{\textsc{strict} selection of the K1A0 and K2A0 samples}
\label{sec:strict}
The analyses in the remainder of this article focus on K1A0 and K2A0 orbital solutions.
We used the K1A0 sample to study the transition from giant planets
through brown dwarfs to very low-mass stellar companions, and
to construct the \textit{Gaia}-ASOI and \textit{Gaia}-BDASOI candidate lists
defined in Sect.~\ref{sec:introduction}.

These analyses require a stricter selection of reliable orbital
solutions. For K2A0 solutions, studying mutual inclinations and
combining astrometry with RVs likewise requires
confidence in both fitted orbits. We therefore applied the additional
criteria listed in Table~\ref{tab:selection-thresholds}, hereafter
\textsc{strict}. This set of  filters require higher astrometric significance and
stronger statistical evidence for the adopted solutions, without
imposing direct cuts on orbital period, eccentricity, inclination or mass function
(see Sect.~\ref{sec:strategy} for a definition of the mass function).

\begin{table}[t]
\caption{Processing \textsc{loose} criteria and the additional
\textsc{strict} criteria adopted in this work.}
\label{tab:selection-thresholds}
\centering
\small
\setlength{\tabcolsep}{3pt}
\begin{tabular}{lcc|cc}
\hline\hline
 & \multicolumn{2}{c}{\textsc{loose}}
 & \multicolumn{2}{|c}{\textsc{strict}}\\
\cline{2-3}\cline{4-5}
Quantity & K1A\{0,\,2,\,3\} & K2A0 & K1A0 & K2A0\\
\hline
$\varpi/\sigma_\varpi$
 &  \multicolumn{2}{c|}{$>2$} & $>5$ & --\\
$a_{s,j}/\sigma_{a_{s,j}}$
 &  \multicolumn{2}{c|}{$>0.5$} &  \multicolumn{2}{c}{$>2$}\\
$\Delta\nu_{\mathrm{H3},j}$ [d$^{-1}$]
 &  \multicolumn{2}{c|}{$< 0.0015$} & \multicolumn{2}{c}{--}\\
$f_{m,j}$ [$M_\odot$]
 &  \multicolumn{2}{c|}{$<0.5$} &$<0.5$&--\\
$\mathrm{FAP}_0$
 &  \multicolumn{2}{c|}{$<0.5$} & $<0.01 $ & -- \\
$\mathrm{FAP}_1$
 & -- &  $<0.01$ & \multicolumn{2}{c}{--}\\
$\seltBIC{K0}$
 &  \multicolumn{2}{c|}{$>0$} & $>5$ & $>20$\\
$\seltBIC{K1}$
 & -- & $>0$ & -- & $>20$\\
Visibility periods
 &  \multicolumn{2}{c|}{ $N_{\rm vis} \ge N_{\rm par} + 2$}& -- & $\geq28$\\
$\left|\frac{1}{P_0} - \frac{1}{P_1}\right|$ [d$^{-1}$]
 & \multicolumn{2}{c|}{--} & -- & $> 0.0015$\\
$\sigma_\varpi$ [mas]
 & \multicolumn{2}{c|}{--} & -- & $<0.04$\\
\hline
\end{tabular}
\tablefoot{The Keplerian index is $j=0$ for K1A0, K1A2, and K1A3,
and $j=0,1$ for K2A0; each indexed criterion must be satisfied by
both Keplerians in K2A0.
$\Delta\nu_{\mathrm{H3},j}$ corresponds to
\texttt{dfreq\_h3}.
The \textsc{strict} criteria apply in addition to the corresponding
\textsc{loose} selection.
$\seltBIC{K1}$ compares the best single-Keplerian model, including
available acceleration and harmonic terms, with the adopted solution.
The K2A0 \textsc{strict} selection also requires a successful covariance
estimate and valid formal uncertainties for all fitted parameters.
A dash denotes no additional criterion.}
\end{table}

\begin{figure*}[tp]
  \centering
  \panelheads{0.95\textwidth}
  \includegraphics[width=0.95\textwidth]{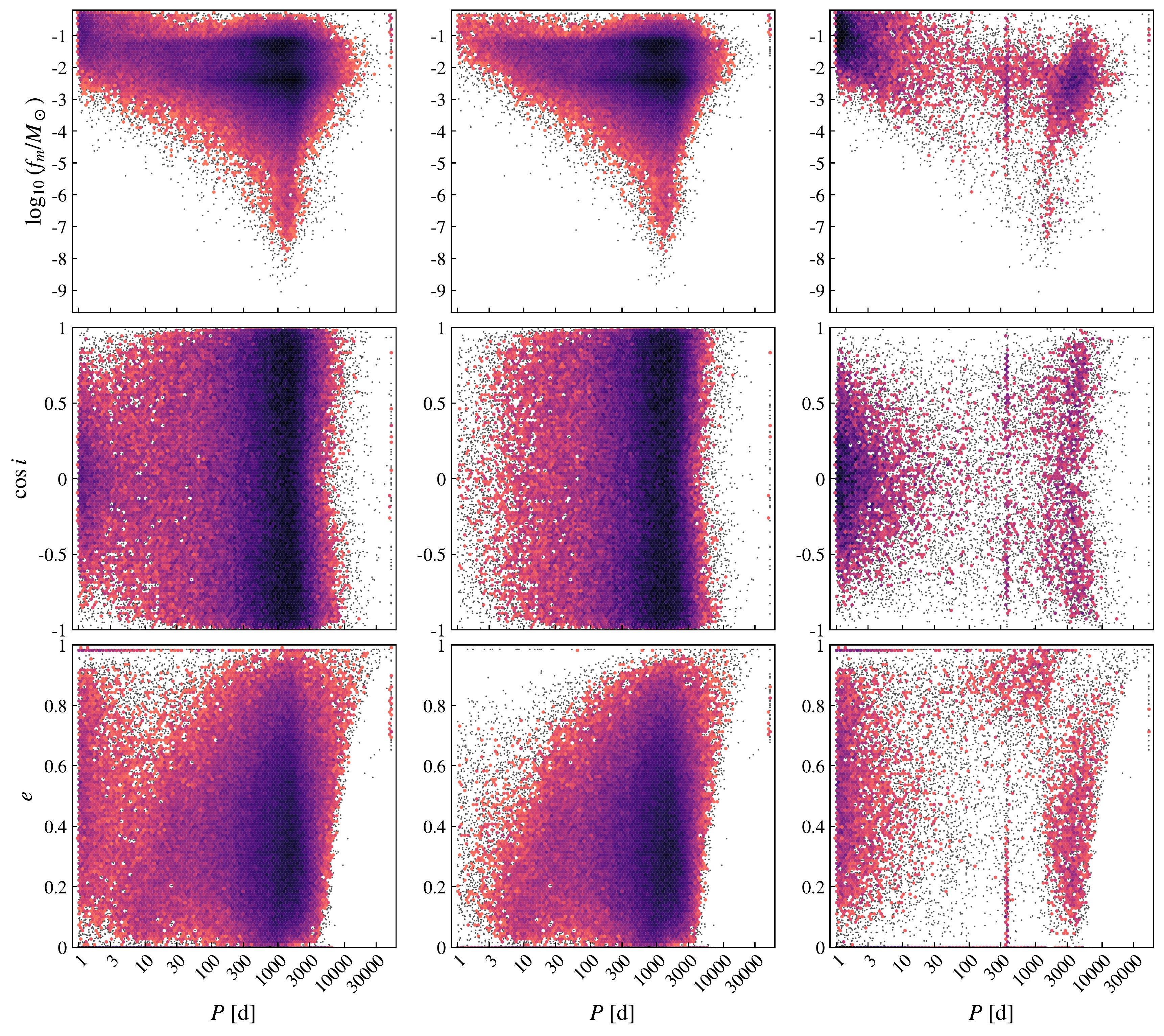}
  \caption{Effect of the statistical selection on K1A0. Columns show
    the published (\textsc{loose}) sample, the \textsc{strict} subset,
    and the excluded solutions. From top to bottom, the panels show
    photocentric mass function, $\cos i$, and eccentricity as a function
    of orbital period. Each panel is normalized independently to highlight the distribution
shapes rather than the relative numbers of sources.}
  \label{fig:strictcut}
\end{figure*}

Despite their simplicity, these criteria substantially reduce
features associated with spurious solutions, as illustrated for
K1A0 in Fig.~\ref{fig:strictcut}. They preferentially remove
short-period solutions with high photocentric mass functions,
reduce the excess of nearly edge-on orbits ($\cos i \simeq 0$; \citealt{arenou2023}), and suppress
concentrations near one year and at eccentricities close to unity.
At the same time, low-mass-function solutions central to the
companion studies presented in the following sections remain in the selected sample.

The concentration of solutions at the upper end of the period range
in Fig.~\ref{fig:strictcut} is an artifact of the period interval explored
by the pipeline ($P\leq50\,000$~d; \citealt{DR4-DPACP-223}).  Of the 81 K1A0 solutions at this boundary, 54 satisfy the  \textsc{strict}  criteria, and 71 have the placeholder period uncertainty of $10^{10}$~d. Despite highly significant astrometric signals, these fits reach the boundary with large eccentricities (0.65–0.98), consistent with degeneracies between period, eccentricity, and semimajor axis when only a limited portion of the orbit is observed. Their orbital parameters and derived masses therefore require caution. These solutions remain in the \textsc{strict} sample because the selection imposes no explicit requirement on period precision or proximity to the boundary. The population analyses of Sects.~\ref{sec:massladder}
and~\ref{sec:bddesert} are restricted to $P<3000$~d, and no boundary
solution belongs to the \textit{Gaia}-ASOI, \textit{Gaia}-BDASOI, or gold samples.

The thresholds were chosen empirically as a simple compromise between suppressing conspicuous concentrations of spurious solutions and retaining potentially genuine companions. They illustrate the use of the additional diagnostics in this performance and verification paper and were not optimized to achieve a prescribed completeness or purity. For K1A0, the \textsc{strict} selection retains 86.8\% of the published solutions, while also excluding potentially genuine but weakly constrained orbits, particularly over periods of $1000<P<2500$~d. The K2A0 sample is more strongly affected by spurious signals, motivating more stringent criteria, particularly for establishing the presence of a second orbit, to obtain a sample suitable for analyzing multiple-system architectures. These criteria retain 67.1\% of the published K2A0 solutions.

These catalog retention fractions do not measure detection completeness, and Fig.~\ref{fig:strictcut} demonstrates the suppression of suspicious concentrations without establishing a calibrated false-positive rate. Our analyses are conditional on the adopted \textsc{strict} selection: they characterize observed companion-mass and eccentricity distributions and infer mutual-inclination distributions for the selected systems, without deriving intrinsic occurrence rates. They nevertheless provide informative constraints on companion populations and multiple-system architectures. The full published catalog and the additional diagnostics (see Sect.~\ref{sec:criteria} and Appendix~\ref{app:vetstats}) remain available for further investigation of excluded sources and for the development of alternative selections suited to other scientific objectives.

\newcommand{\pdark}{P_{\rm dark}}
\newcommand{\cbright}{C_{\rm bright}}
\section{Companion characterization and the \textit{Gaia}-ASOI and \textit{Gaia}-BDASOI catalog}
\label{sec:sample}
The \dr4 \texttt{nss\_masses} and \texttt{nss\_masses\_supp}
tables
\citep[][Sect.~11.9]{2026gdr4.reptE..11A}
provide host-star masses, from which companion-mass estimates,
or intervals, are derived with or without a flux-ratio constraint.
They also give, from the position of the system in the
Hertzsprung-Russell diagram, the probabilities that the companion
is less massive than $20$ and $80\,\MJup$
(\texttt{exoplanet\_candidate\_hrd\_proba} and
\texttt{lowmass\_candidate\_hrd\_proba}). Like the classification
developed here, they are designed to distinguish low-mass companions
from near-equal-flux binaries, but they are computed differently,
from stellar-evolution models in the Hertzsprung-Russell diagram rather than from an
empirical color-magnitude diagram (CMD) reference.
These quantities are estimated for host stars at different stages of their evolution and for companions with a wide range of flux ratios. Stellar
evolution models are used to constrain the component masses
and their contributions to the observed flux.
Where no spectroscopic orbit fixes the flux ratio, it is bracketed between the dark case and the
largest main-sequence-consistent value, so the companion mass is
returned as an interval whose width varies from system to system with
the observations and the solution type \citep{DR4-DPACP-234,2026gdr4.reptE..11A}.

Here, we investigated giant-planet, brown-dwarf,
and very low-mass stellar companions around stars across
the CMD, excluding white-dwarf hosts and strongly
over-luminous systems through the color-magnitude cuts
described in Appendix~\ref{app:ridge:gate}.
When the
companion contributes negligible flux, its mass follows directly
from the photocentric mass function and an estimate of the
host mass. We used an empirical CMD
reference to distinguish these systems probabilistically from
bright binaries producing similarly small photocentric orbits,
building on earlier studies of unresolved binaries
\citep{Shahaf2019,arenou2023,MarcussenAlbrecht2023,BailerJonesKreidberg2026}.

This section addresses K1A0 solutions, with a single Keplerian
orbit and no additional acceleration or jerk terms. In K1A2,
K1A3, and K2A0 systems, additional companions may contribute
to the observed flux, preventing a unique attribution of any
photometric excess.
The K2A0 systems are treated separately in
Sect.~\ref{sec:architectures}.
We do not analyze K1A2 and K1A3 solutions further in this article.
A higher rate of spurious signals seems to affect these class of solutions,
and a dedicated filtering effort would be necessary to obtain a \textsc{strict}
sample of systems.
Nevertheless, some K1A2 and K1A3 systems, for which the acceleration or jerk terms
correspond to a resolved outer stellar companion with a compatible acceleration or
jerk solution, are analyzed in detail in \citet{DR4-DPACP-234}.

\subsection{What a small photocentric orbit measures}
\label{sec:strategy}
Let $M_1$ denote the primary star mass, $M_2$ the companion mass,
$q=M_2/M_1$ the mass ratio, and $\ell=f_{G,2}/f_{G,1}$ the flux ratio in the $G$-band
between the companion and its host star.
The semimajor axis of the photocenter is
\begin{equation}
    a_{\rm phot}=a|B-\beta|,
\end{equation}
where $a$ is the relative semimajor axis,
and
\begin{equation}
 B=\frac{M_2}{M_1+M_2}=\frac{q}{1+q},\qquad \beta=\frac{f_{G,2}}{f_{G,1}+f_{G,2}} = \frac{\ell}{1+\ell}
 \label{eq:massfraction}
\end{equation}
are the mass and flux fractions.
The mass function is defined as (Kepler's law)
\begin{equation}
 f_m \equiv \frac{a_{\rm phot}^{3}}{P^2}
 =(M_1+M_2)|B-\beta|^3,
 \label{eq:photmassfunction}
\end{equation}
assuming $a_{\rm phot}$ is in AU, $P$ in yr, and the masses in solar units
\citep{Shahaf2019,Penoyre2020}.

We defined the dark mass $M_{2,\rm dark}$
by setting $\beta=0$ and solving Eq.~(\ref{eq:photmassfunction})
for the companion mass $M_2$.
This corresponds to the mass needed for a companion with negligible flux contribution to generate the observed astrometric signal ($a_{\rm phot}$).

\begin{figure}[t]
\centering
\includegraphics[width=0.95\hsize]{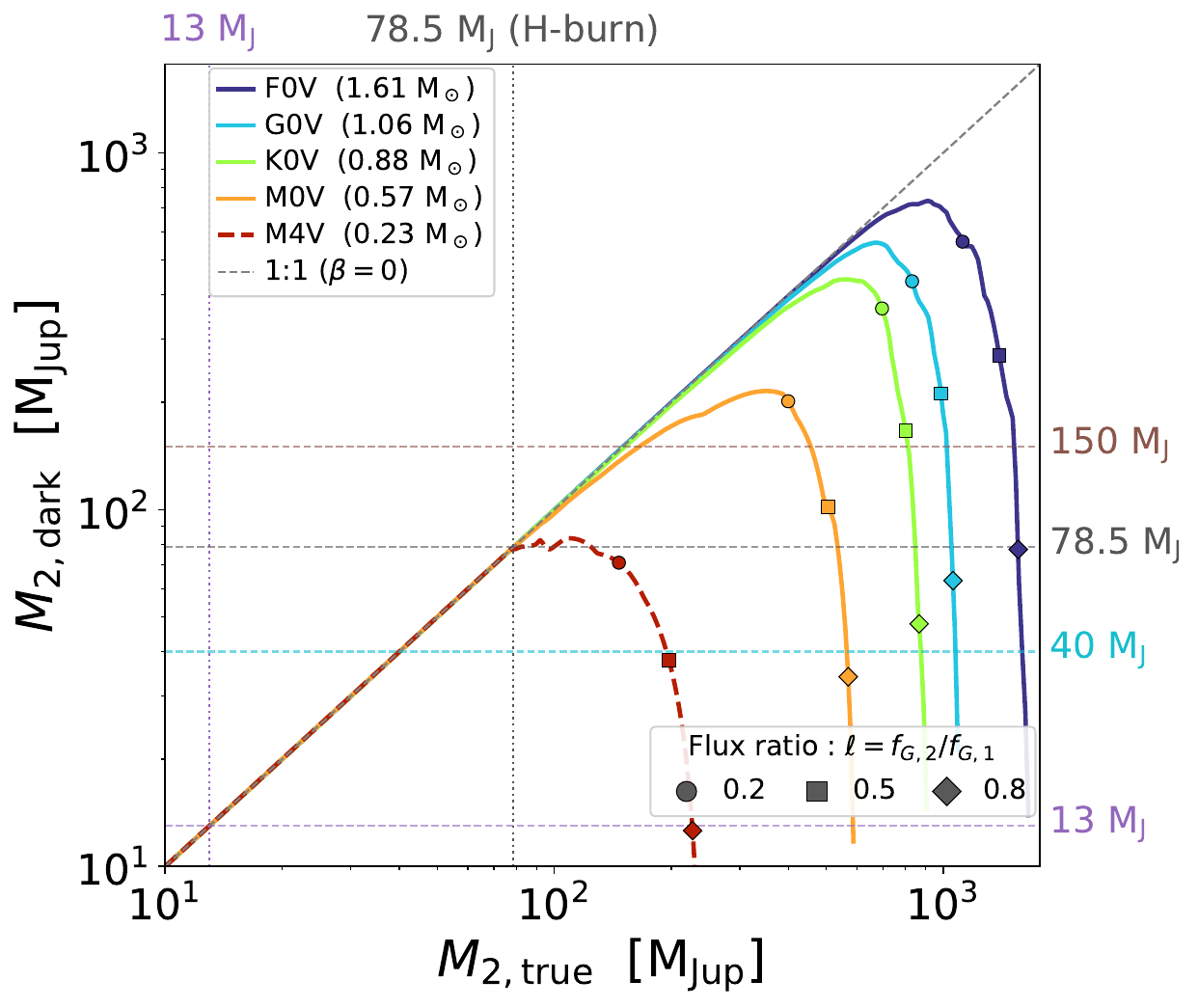}
\caption{Dark mass vs. true companion mass for five main-sequence primary spectral types based on the empirical mass-magnitude relation of \citet{Mamajek2022}. Symbols mark  represent G-band flux ratios at $\ell=f_{G,2}/f_{G,1} = 0.2$, $0.5$, and $0.8$.
}
  \label{fig:m2family}
\end{figure}

The $G$-band main-sequence mass-luminosity relation can be
approximated by piecewise power laws, $L_G\propto M^\alpha$, with $\alpha$ in $3 \to 8$
 across F-M spectral types \citep{Janssens2022} and therefore implies
$\beta<B$: the companion contributes a smaller fraction of the flux than of the mass
\citep{Shahaf2023}.
At fixed $M_1$, neglecting the companion's flux contribution
therefore underestimates the companion mass such that
$\Mtwodark\leq\Mtwo$.
The relation between $\Mtwodark$ and $\Mtwo$ is nevertheless
non-monotonic: as $\Mtwo$ increases, $\Mtwodark$ first rises,
then decreases toward zero as the components approach equal
mass and $B-\beta\to0$ (see Fig.~\ref{fig:m2family}).
A small $M_{2,\rm dark}$ can therefore indicate either
a faint low-mass companion  or  a bright,
near-equal-mass companion.

\subsection{Dark and bright companions in the color–magnitude diagram}
\label{sec:split}

\begin{figure*}[h!]
  \centering
  \raisebox{-2.499pt}{\begin{minipage}[b]{0.5952\textwidth}
    \includegraphics[width=\linewidth]{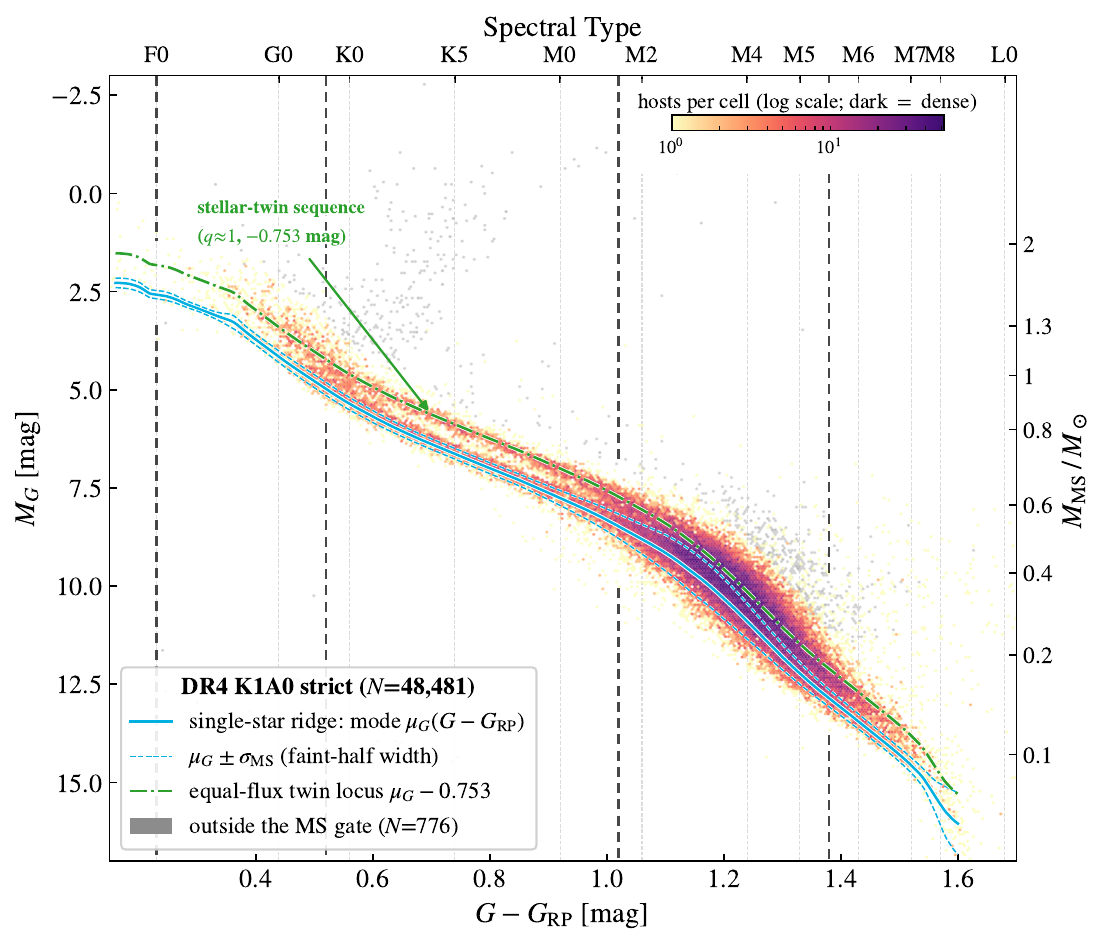}
  \end{minipage}}\hfill
  \begin{minipage}[b]{0.3874\textwidth}
    \includegraphics[width=\linewidth]{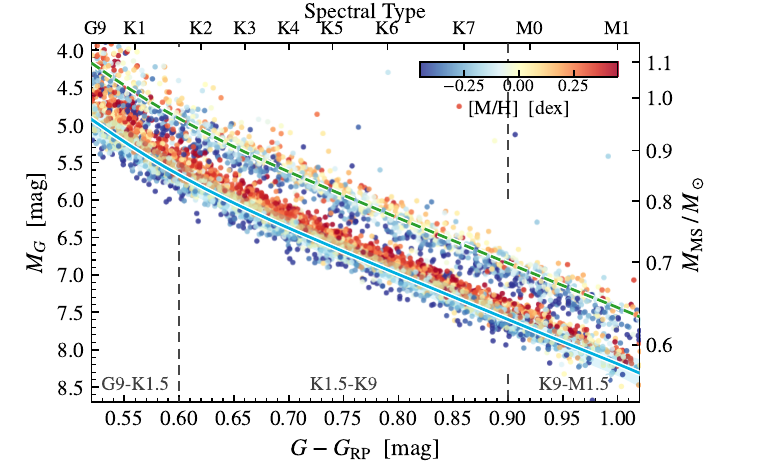}\par
    \vspace{0.6ex}
    \includegraphics[width=\linewidth]{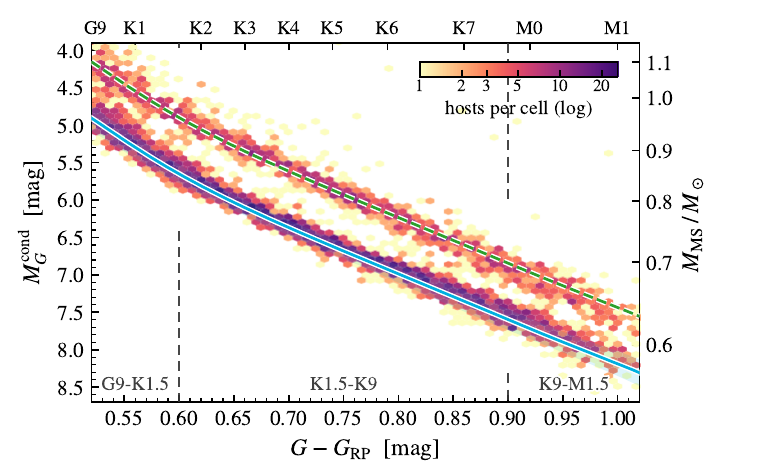}
  \end{minipage}
  \caption{ \textsf{K1A0} \textsc{strict} CMD. The upper and the right-hand axes indicate approximate main-sequence
spectral types and masses, respectively, from the empirical dwarf
sequence \citep{Mamajek2022}. \textit{Left}: 48\,481 hosts selected with a dark mass ceiling of $120\,\MJup$ for spectral type earlier than M5.5 ($G-G_{\rm RP}<1.38$)  and of $80\,\MJup$ redward. Cyan marks the reference ridge and width, together with the stellar twin sequence (green). \textit{Right}: Raw (top) and metallicity-conditioned (bottom) CMDs for the  4\,513 G9-M1.5 hosts. Colors show metallicity in the upper panel and density in the lower.
}
  \label{fig:lowfm_split}
\end{figure*}

We investigated this ambiguity by examining the position of each
system using the three $(M_G,\,G-G_{\rm RP})$ CMDs shown in Fig.~\ref{fig:lowfm_split}.
We adopted $G-G_{\rm RP}$ throughout to use a common
color index across all spectral ranges. Both
$G_{\rm BP}-G_{\rm RP}$ and $G-G_{\rm RP}$ are generally
well measured for nearby FGK hosts, but the weak blue flux
of faint very-low-mass stars limits the precision of
$G_{\rm BP}$ photometry \citep{Riello2021}, whereas
$G$ and $G_{\rm RP}$ are better measured.

The bimodality expected
from Sect.~\ref{sec:strategy} and illustrated in Fig.~\ref{fig:m2family} is enhanced by applying a color-dependent ceiling
on the photocentric mass function,
equivalent to $M_{2,\rm dark}$ limits of $120$ and
$80\,\MJup$ for hosts earlier and later than M5.5,
respectively ($G-G_{\rm RP}\simeq1.38$;
\citealt{Mamajek2022}).
This selection favors both faint low-mass companions
and pairs of near-equal flux or near-equal mass, as already observed in \dr3
\citep[Fig. 47,][]{arenou2023}.
Figure~\ref{fig:lowfm_split} also shows an empirical reference sequence, hereafter the ``ridge'', constructed from \dr4 sources consistent with
single-star astrometry (Appendix~\ref{app:ridge}). It serves as a proxy for the main
sequence over spectral types F0-M9. Parallel to it lies
the sequence of unresolved equal-mass binaries, offset by
$\Delta M_G=-2.5\log_{10}2\simeq-0.753$~mag at unchanged color.

The separation between hosts on the main-sequence and the twin-sequence is clearest among K1.5-K9 hosts. The gap between the two sequences  narrows as
one moves toward earlier spectral types, where stellar evolution  contributes increasingly to the spread above the main sequence
\citep{GaiaBabusiaux2018}. Toward mid-M dwarfs, the broader CMD distribution also masks
the separation between the two sequences, which is consistent with the
strong metallicity dependence of M-dwarf's colors and absolute
magnitudes in the visible \citep{Bonfils2005,Mann2015}.

Even among K dwarfs, whose main sequence is comparatively narrow,
metallicity remains a major source of dispersion in $M_G$: at fixed
optical color, metal-poor dwarfs are fainter than metal-rich dwarfs
\citep{GaiaBabusiaux2018}.
Where \gaia\ DR4 metallicities from the General Stellar Parametriser from
Spectroscopy (GSP-Spec; \citealt{DR4-DPACP-265}) are available, mostly at
$G\lesssim13$, we adopted the
archive-calibrated values $[\mathrm{M/H}]$ directly, applying
no further recalibration to the raw values
\citep[Appendix~\ref{app:ridge:sample};][]{DR4-DPACP-265,GSPSpecCalibDR4}.
We then corrected $M_G$ for the metallicity-dependent
displacement using a linear relation in $[\mathrm{M/H}]$,
fitted to the reference sample separately in each color
interval (Appendix~\ref{app:ridge}).
These spectroscopic metallicities
are independent of the CMD photometry, avoiding confusion
between metallicity effects and binary brightening.

The resulting narrowing of the two sequences is illustrated  in the panels on the right
of Fig.~\ref{fig:lowfm_split}, which compare the same G9-M1.5 host stars
before (top) and after (bottom) metallicity conditioning.
The improvement is strongest among G9-K1.5 stars, where the shallow
minimum between the single-star and equal-flux sequences
deepens after metallicity conditioning. The separation also
becomes clearer at K9-M1.5. Initially distinct only among
K1.5-K9 hosts, the two populations are therefore clearly
separated across the entire G9-M1.5 range after conditioning.

\subsection{Probabilistic identification of dark companions}
\label{sec:mixture}\label{sec:classification}
The CMD morphology in Fig.~\ref{fig:lowfm_split} motivates a separate
analysis of  hosts with spectral types G9-M1.5 and those blueward and redward of this
interval.
We first considered G9-M1.5 hosts with spectroscopic
metallicities, for which conditioning gives the clearest
separation between the main-sequence and twin populations.
The nearly constant widths of both sequences across this
spectral interval allow us to analyze these hosts together.
For each host star with absolute magnitude $M_G$, its metallicity-conditioned
residual is computed as follows:
\begin{equation}
\Delta M_G^{\rm cond} = M_G - \hat{\mu}(G-G_{\rm RP},[\mathrm{M/H}])\,,
\end{equation} where $\hat{\mu}$ is the conditioned ridge estimate at the host star's color and
metallicity (see Appendix~\ref{app:ridge}).

\begin{figure}[h!]
  \centering
  \includegraphics[width=\linewidth]{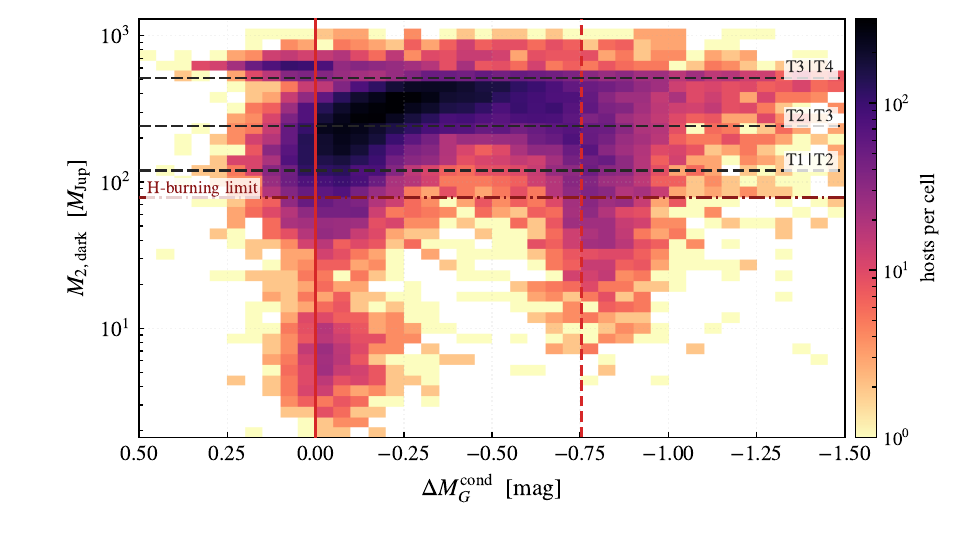}\\[0.4ex]
      \includegraphics[width=\linewidth]{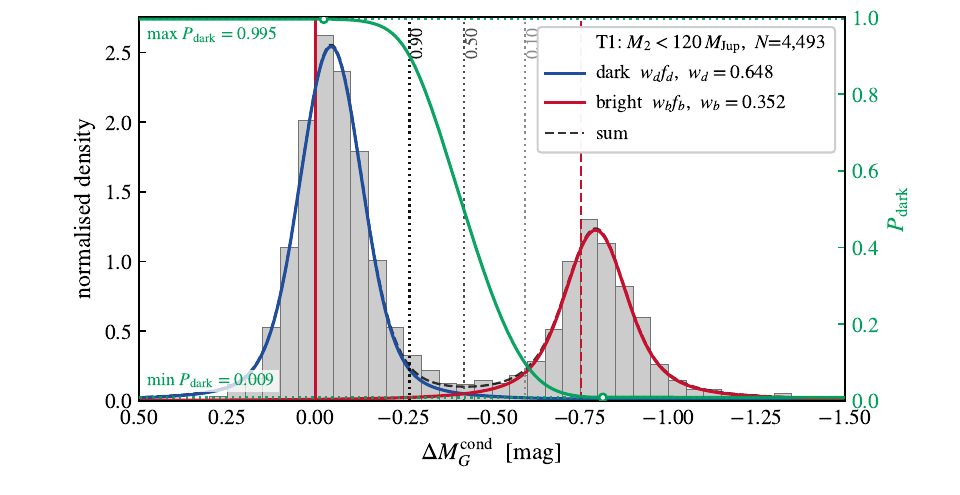}
\caption{Probabilistic classification of G9-M1.5
 K1A0 \textsc{strict} hosts
using metallicity-conditioned CMD residuals.
\emph{Top}: $M_{2,\rm dark}$ vs. $\Delta M_G^{\rm cond}$. Red vertical lines
mark the ridge ($0$~mag, solid) and equal-flux sequence
($-0.753$~mag, dashed); the red horizontal line marks the
adopted hydrogen-burning limit. Dashed black lines delimit
T1-T4 at $120$, $240$, and $516\,\MJup$.
\emph{Bottom}: Normalized residual distribution for T1
($M_{2,\rm dark}<120\,\MJup$; $4\,493$ hosts).
The gray histogram is fitted by weighted dark (blue) and
bright (red) Voigt components; their sum is shown in dashed
black. The green curve gives $\pdark$ on the right-hand
axis. Vertical dotted lines mark its $0.90$, $0.50$, and
$0.10$ crossings , at $\Delta M_G^{\rm cond}=-0.27$, $-0.42$, and $-0.59$~mag.
}
  \label{fig:pdark_tiers}
\end{figure}

We examined the dependence of the metallicity-conditioned
residual $\Delta M_G^{\rm cond}$ on the companion mass
$M_{2,\rm dark}$ (Fig.~\ref{fig:pdark_tiers}, top).
We obtained $M_{2,\rm dark}$ by solving
Eq.~(\ref{eq:photmassfunction}) with $\beta=0$, assuming
negligible companion light.
The primary mass $M_1$ is
interpolated from the empirical dwarf sequence
\citep{Mamajek2022} as a function of the adopted
$G-G_{\rm RP}$ color. Using color rather than $M_G$
avoids attributing the combined luminosity of an unresolved
system to the primary, although companion light can still
bias the color-based estimate. The mass tiers defined below
use these estimates of $M_{2,\rm dark}$.
For a large fraction of the sources, a primary mass  $M_1$ estimate
is also provided in the \texttt{nss\_masses} table,
with a more sophisticated approach using all available information (including luminosity).
We also derived the $M_{2,\rm dark}$ values using this $M_1$ estimate, when available.
In the following, we use the color-based $M_{2,\rm dark}$ values
(with $M_1$ estimates based on the $G-G_{\rm RP}$ color) for all classification purposes,
because it allows for a homogeneous treatment of all sources, and is
more robust against contamination from the companion.
However, once dark companions are clearly identified, we adopted the more precise primary mass estimates
form the \texttt{nss\_masses} table, when available, and fall-back to the color-based ones otherwise
(see Sect.~\ref{sec:catalogues}).

At low $M_{2,\rm dark}$, two vertical branches lie near
$\Delta M_G^{\rm cond}=0$ and $-0.753$~mag, corresponding
respectively to faint low-mass companions and bright
near-equal-mass binaries
(Sect.~\ref{sec:strategy}; Fig.~\ref{fig:m2family}).
The dark branch shows an overdensity at planetary masses,
a relative deficit around $15$--$35\,\MJup$, and an increasing
density toward more massive brown dwarfs and very low-mass
stellar companions.

No comparable variation with
$M_{2,\rm dark}$ is apparent in the bright branch.
This contrast provides a first glimpse of the brown-dwarf
desert and the transition between the planetary and
stellar-companion populations, which we explore across
the main sequence in Sect.~\ref{sec:massladder} and
in greater detail with the \textsc{gold} sample in
Sect.~\ref{sec:bddesert}.

At larger $M_{2,\rm dark}$, the gap between the single-star
and equal-flux sequences fills in, and the two branches
progressively merge. At still higher masses, a separate
concentration appears near the single-star ridge at  $M_{2,\rm dark}\approx 0.58\,\Msun$.\\

The changing structure of the density distribution with
$M_{2,\rm dark}$ motivates a division into four mass intervals,
marked in the upper panel of Fig.~\ref{fig:pdark_tiers}:

\begin{itemize}
\item[-] T1 ($M_{2,\rm dark}<120\,\MJup$).
Two distinct branches follow the ridge and equal-flux sequence.
On the low-mass branch, companion flux produces little
displacement from the ridge: the empirical dwarf sequence
\citep{Mamajek2022} predicts $\ell\lesssim0.013$ for a
companion of true mass $120\,\MJup$ throughout G9-M1.5.
The corresponding brightening of at most $0.014$~mag is
much smaller than the metallicity-conditioned sequence width.

\item[-] T2 ($120\,\MJup\leq M_{2,\rm dark}<240\,\MJup$).
The branches remain distinguishable, but systems extend
from the ridge toward more negative residuals, consistent
with an increasing contribution from companion flux.
For an M1.5 primary, a companion of true mass
$240\,\MJup$ brightens the system by about $0.13$~mag.

\item[-] T3
($240\,\MJup\leq M_{2,\rm dark}<516\,\MJup$).
The branches merge into a broad distribution spanning
the region between the ridge and equal-flux sequence.
Their CMD positions no longer clearly distinguish dark
from bright companions.

\item[-] T4 ($M_{2,\rm dark}\geq516\,\MJup$).
A concentration reappears near the ridge at
$M_{2,\rm dark}\simeq0.58\,M_\odot$.
These large inferred masses combined with little
photometric excess are consistent with white-dwarf
companions. The lower boundary of T4 is determined
separately for each color range
(Table~\ref{tab:t4vis}).
\end{itemize}

We illustrated the probabilistic classification within T1,
where the two sequences are clearly separated.
Combining hosts over this mass interval gives the residual
histogram in the lower panel of Fig.~\ref{fig:pdark_tiers}.
We fitted two normalized Voigt profiles, $\mathcal{V}_d$ and
$\mathcal{V}_b$, for the dark and bright populations, with
free centers, widths, and weights satisfying $w_d+w_b=1$.
For a host with residual $x=\Delta M_G^{\rm cond}$, the
probability of belonging to the dark population is
\begin{equation}
\pdark(x)=
\frac{w_d\,\mathcal{V}_d(x)}
{w_d\,\mathcal{V}_d(x)+w_b\,\mathcal{V}_b(x)}.
\label{eq:pdark}
\end{equation}

However, the tail of the bright component overlaps with the dark population
(see Fig.~\ref{fig:pdark_tiers}, bottom), so even a selection based on a
high $\pdark$ can contain bright systems. To assess this contamination, we
considered the host stars whose residual $x\equiv\Delta M_G^{\rm cond}$ exceeds a
threshold $x_0$, that is, all those at least as dark as the threshold.

For a host star $i$, with $x_i = \Delta M_G^{\rm cond}(i)$, the fraction of systems in the faint tail of the bright distribution is \begin{equation}
C_{\rm bright}(x_i)=
\frac{w_b\displaystyle\int_{x_i}^{x_{\max}}
      \mathcal{V}_b(u)\,\mathrm{d}u}
{\displaystyle\int_{x_i}^{x_{\max}}
 \left[w_d\,\mathcal{V}_d(u)+w_b\,\mathcal{V}_b(u)\right]
 \mathrm{d}u},
\label{eq:cbright}
\end{equation}
where $x_{\rm max}$ is the faint edge of the fitted window.
$\pdark(x_i)$ and $C_{\rm bright}(x_i)$ can be used separately
or together to select samples suited to different scientific
objectives, as illustrated in the following sections.
The calibrations for the different spectral ranges and mass
intervals T1-T4, with or without metallicity conditioning,
are described in Appendix~\ref{app:mixtures}.
Both quantities are provided in the archive table \pvptableI.

\subsection{Classification results by spectral-type range}
\label{sec:results}
\subsubsection{G9-M1.5 hosts}
\paragraph{- Very low-mass star, brown-dwarf, and planetary companions. }
In T1, the metallicity-conditioned residual distribution
shows two peaks separated by a sparsely populated gap
(Fig.~\ref{fig:pdark_tiers}, bottom).
The fitted dark and bright components have weights of
$0.65$ and $0.35$, respectively.
Low-mass dark-companion candidates can therefore be selected with a low expected
contamination: the fitted mixture model predicts  a bright contamination $C_{\rm bright}$ of
$1.3\%$ and $2.1\%$ at $\pdark>0.9$ and
$\pdark>0.5$, respectively, i.e., for
$\Delta M_G^{\rm cond}>-0.27$ and $>-0.42$~mag. This sample forms the basis of the population
analysis in Sect.~\ref{sec:bddesert}.

\paragraph{- White-dwarf candidates.}
In T4 ($M_{2,\rm dark}\geq516\,\MJup$;
the parent sample requires $f_m<0.5\,M_\odot$,
Table~\ref{tab:selection-thresholds}),
systems close to the ridge cluster near $M_{2,\rm dark}\simeq0.58\,M_\odot$.
A main-sequence companion of this mass would brighten
the system and displace it above the single-star ridge.
The observed concentration near $\Delta M_G=0$ therefore
favors white-dwarf companions,  with masses consistent
with the peak near $0.6\,M_\odot$ already seen in
\dr3 astrometric binaries \citep[][Fig.~17]{arenou2023},
with a much narrower peak in \dr4
\citep[][Fig.~11.106]{2026gdr4.reptE..11A}; see also
\citet{Yamaguchi2025}.
Selecting $\pdark>0.5$ and $C_{\rm bright}<0.1$ from
the T4 sample yields $1\,501$
white-dwarf-companion candidates.
The median $C_{\rm bright}$ is close to zero, and
$90\%$ of these candidates have
$C_{\rm bright}<2.5\%$, indicating low
model-predicted contamination from bright companions.
These candidates are flagged in the released catalog
(Sect.~\ref{sec:catalogues}).

\begin{figure}[t]
  \includegraphics[width=0.95\linewidth]{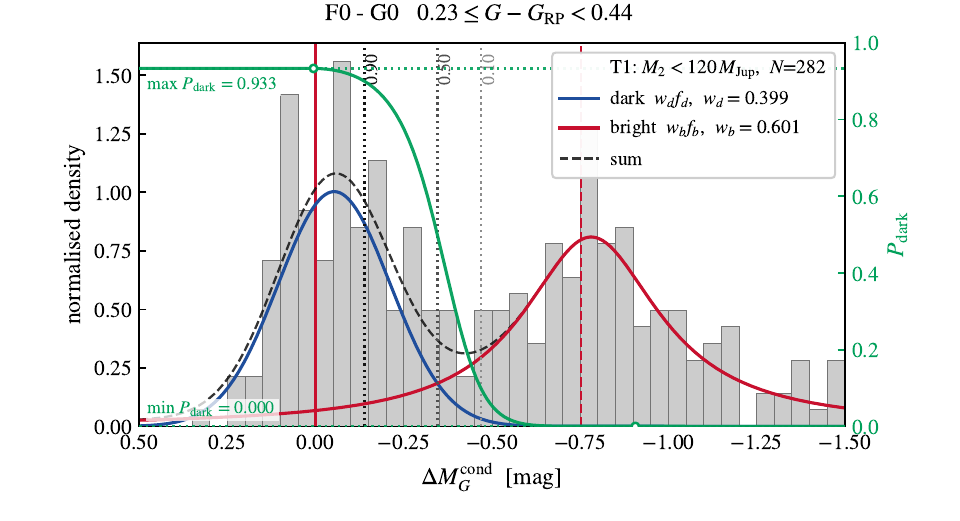}
  \includegraphics[width=0.95\linewidth]{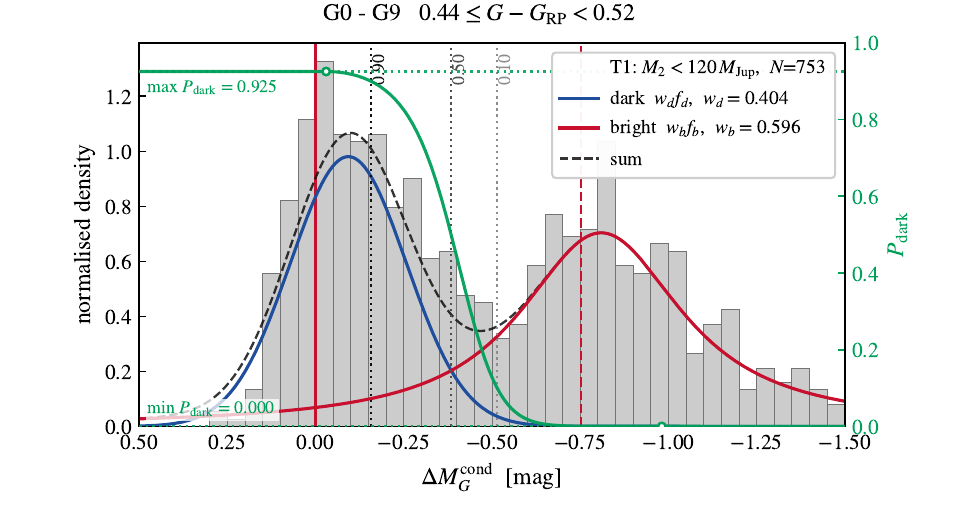}
 \caption{Metallicity-conditioned T1 mixtures for F0-G0 hosts
(\textit{top}) and G0-G9 hosts (\textit{bottom}). Lines and colors are as in
Fig.~\ref{fig:pdark_tiers}. The bright component dominates
both distributions, with fitted weights of
$0.60$ and $0.60$, respectively.}
  \label{fig:T1-mixture_blueward}
\end{figure}

\subsubsection{F0 - G9 hosts}

\paragraph{- F0-G0.}
The bright component dominates the metallicity-conditioned T1 sample
(Fig.~\ref{fig:T1-mixture_blueward}, top), and no clean dark-companion candidate
can be isolated ($\{\,\pdark>0.5 \;\wedge\; C_{\rm bright}<0.1\,\}=\varnothing$).
Near the turn-off, stars evolving toward the subgiant branch
move above the single-star ridge and overlap the near-equal-flux
binary sequence, preventing a clear separation of the two populations.
A white-dwarf population cannot be cleanly identified, the form of the mixture's
bright component being only weakly constrained by the data
(see Appendix~\ref{app:mixtures}).

\paragraph{- G0-G9.}
The bright component still dominates (Fig.~\ref{fig:T1-mixture_blueward},
bottom), and, as at F0-G0, no clean dark-companion candidate can be isolated
($\{\,\pdark>0.5 \;\wedge\; C_{\rm bright}<0.1\,\}=\varnothing$): the clean
separation of the dark sequence sets in only among the G9-M1.5 hosts. The white-dwarf
branch, by contrast, is well recovered, with its luminous edge on the ridge:
selecting $\pdark>0.5$ and $C_{\rm bright}<0.1$ in T4 yields
$577$ white-dwarf-companion candidates with negligible expected
contamination (see Appendix~\ref{app:mixtures}).

\begin{figure}[t]
  \includegraphics[width=0.95\linewidth]{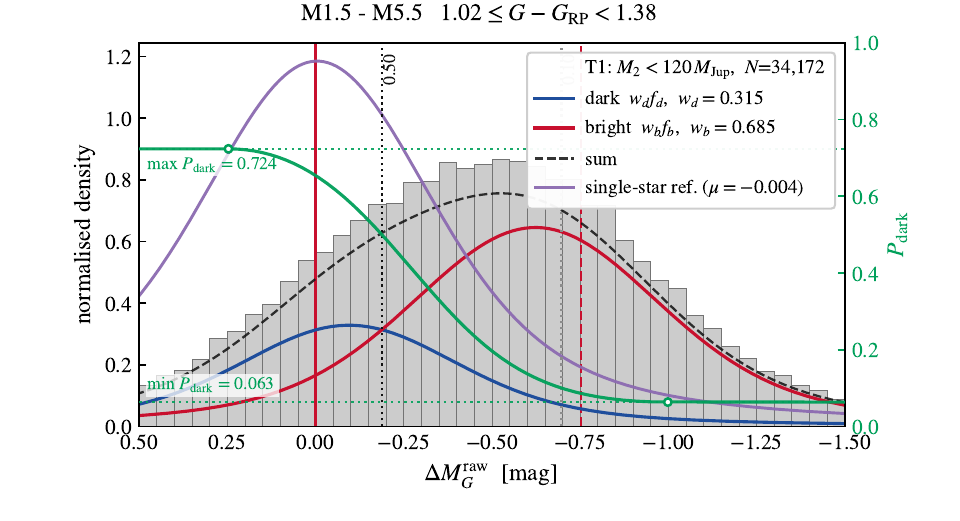}
  \includegraphics[width=0.95\linewidth]{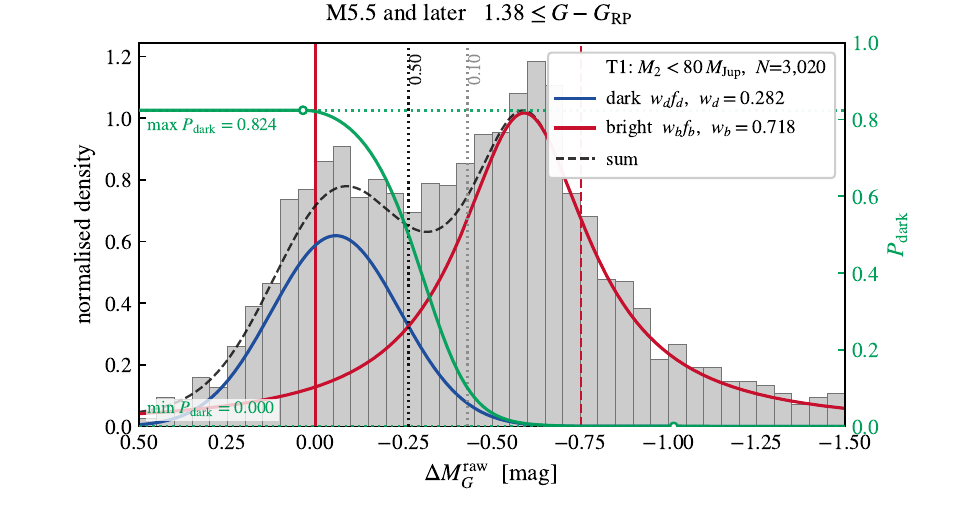}
\caption{Raw-residual T1 mixtures for
$1.02\leq G-G_{\rm RP}<1.38$ (\textit{top}) and
$G-G_{\rm RP}\geq1.38$ (\textit{bottom}).
Dotted horizontal lines mark the clamped score extrema;
maxima are 0.72 and 0.82.
The top panel also shows the single-star reference profile.
The bright component dominates both samples.
For M1.5--M5.5 hosts, the dark component is barely
distinguishable. For M5.5 and later hosts, a clearer
dark peak is visible, but the overlapping bright
distribution still contributes substantial contamination.
In neither range does any host satisfy both $\pdark>0.5$
and $C_{\rm bright}<0.1$, so neither contributes to
the \textit{Gaia}-ASOI or \textit{Gaia}-BDASOI catalogs.}
  \label{fig:T1-mixture_redward}
\end{figure}

\subsubsection{M1.5 - M9 hosts}

\paragraph{- M1.5-M5.5.}
The T1 mixture fitted to the raw CMD residuals is dominated
by the bright component, with weights of
$0.685$ and $0.315$ for the bright
and dark components, respectively
(Fig.~\ref{fig:T1-mixture_redward}, top).
Both components are broad and overlap, partly because of
the uncorrected metallicity spread. Individual classifications
remain uncertain: $\pdark$ never exceeds
$0.72$, and no source satisfies both
$\pdark>0.5$ and $C_{\rm bright}<0.1$.
The host-star distribution is similar in shape to the single-star reference
(purple curve), but shifted toward the twin
sequence. Together with the fitted weights, this supports
the interpretation that the vast majority of these systems
are near-equal-mass, near-equal-flux binaries or contain an
additional bright component not identified in the \gaia\
astrometric solution. Planetary and brown-dwarf companions
would then account for only a small fraction of this
observed sample.

In T4, a concentration near the single-star ridge at
$M_{2,\rm dark}\simeq0.58\,M_\odot$
is consistent with white-dwarf companions.
Selecting $\pdark>0.5$ and $C_{\rm bright}<0.1$
yields $547$ candidates (see Appendix~\ref{app:mixtures}).

\paragraph{- M5.5 and Later}
As in M1.5-M5.5 hosts, the bright component dominates
the T1 sample, with a fitted weight of $0.72$
(Fig.~\ref{fig:T1-mixture_redward}, bottom).
The dark component is narrower, but no source satisfies
both $\pdark>0.5$ and $C_{\rm bright}<0.1$.
This mixture model, again, favor a population dominated by stellar
companions, with a possible substellar contribution that
cannot be isolated reliably. For these low-mass hosts, the $120\,\MJup$ ceiling used
at earlier spectral types can exceed the primary mass.
We therefore restricted T1 to $M_{2,\rm dark}<80\,\MJup$.
Higher-mass solutions are left unclassified, and no
T2-T4 analysis or white-dwarf candidate selection is
performed in this range. No
white-dwarf candidates are selected in this range.

\subsection{A global view of companion masses across the main sequence}
\label{sec:massladder}
\begin{figure*}[t]
  \centering
  \includegraphics[width=0.49\linewidth]{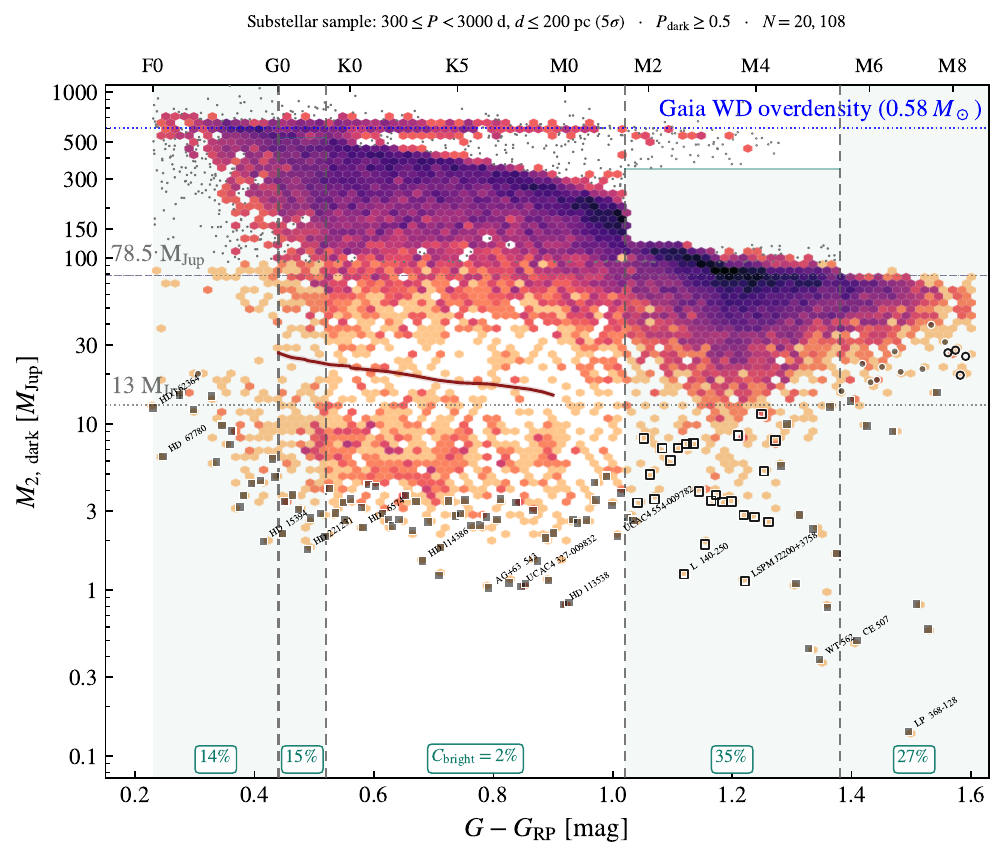}
  \includegraphics[width=0.49\linewidth]{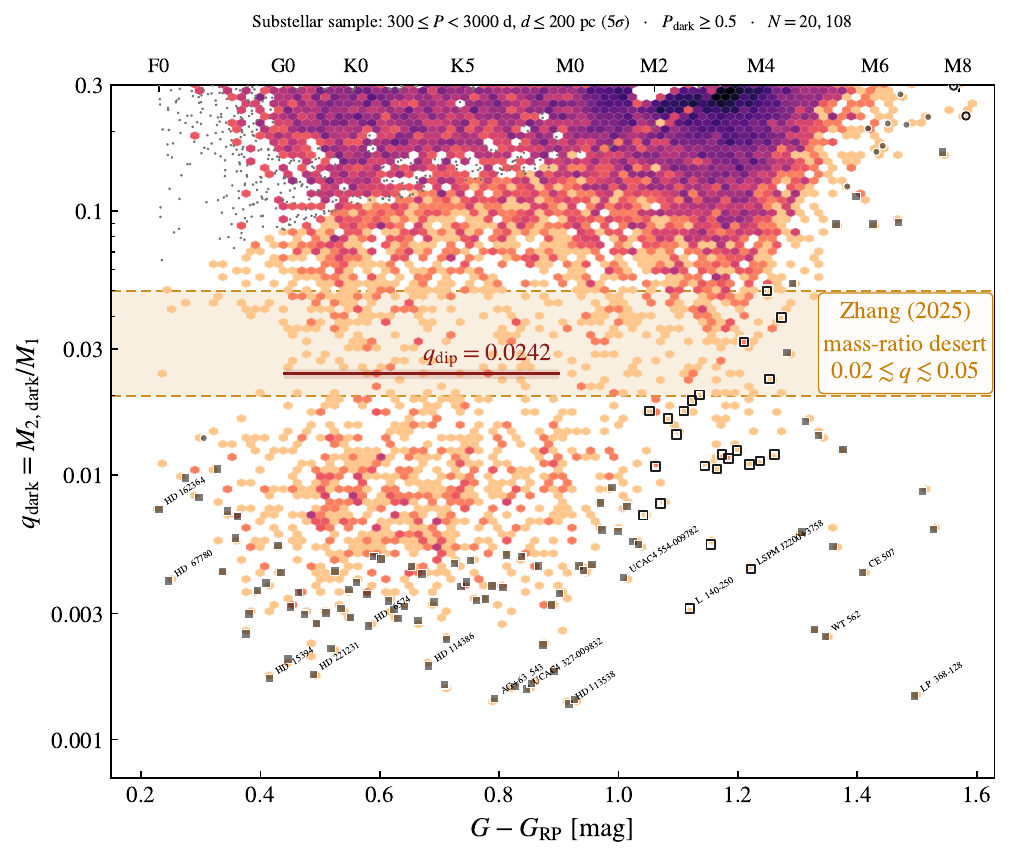}
\caption{Companion masses and mass ratios for
$20\,108$ K1A0 \textsc{strict} systems with
$\pdark\geq0.5$, no $C_{\rm bright}$ cut,
$300\leq P<3000$~d, $d\leq200$~pc, and parallaxes
significant at $5\sigma$. Companion masses are derived with $M_1$ interpolated
from the empirical dwarf sequence in $G-G_{\rm RP}$ \citep{Mamajek2022}.
\emph{Left}: Dark mass $M_{2,\rm dark}$ against
host color. Shading marks the spectral ranges, with
$\cbright$ indicated below.
Horizontal lines mark the adopted mass divisions
($13$ and $78.5\,\MJup$, the latter dashed) and the
white-dwarf concentration ($0.58\,M_\odot$).
\emph{Right}: Corresponding mass ratio
$q_{\rm dark}=M_{2,\rm dark}/M_1$, shown up to $0.3$.
The orange band marks the microlensing mass-ratio desert
of \citet{Zhang2025}, $0.02\lesssim q\lesssim0.05$.
In both panels, the dark-red line represents
$q_{\rm dip}=0.0242$ over G0-K9, where
the split between the two densities is resolved. Its band spans $0.0232-0.0252$, with uncertainties derived from a bootstrap analysis.}

  \label{fig:m2ladder}
\end{figure*}

To compare companion masses across F0-M9 hosts, we selected
K1A0 \textsc{strict} sources with $\pdark\geq0.5$ without
imposing a $\cbright$ cut.
Figure~\ref{fig:m2ladder} (left) shows $M_{2,\rm dark}$
against host color for the resulting
$20\,108$ systems.
The model-predicted bright contamination - $\cbright$ - at $\pdark=0.5$ is indicated for each spectral range: moderate
for F0-G9 hosts ($14\%$), very low for G9-M1.5 hosts
($2\%$), and higher for M dwarfs, consistent with the
classification results in Sect.~\ref{sec:results}.
Despite these levels of contamination by bright companions, the figures nevertheless provides a useful comparison of
the observed mass distributions across the main sequence.

Several features remain apparent in this broader sample.
The white-dwarf candidate population discussed in
Sect.~\ref{sec:results} forms a narrow concentration near
$M_{2,\rm dark}\simeq0.58\,\Msun$, extending from G0 to M5.5.
Below it, the distribution extends through the main-sequence stellar
regime to the adopted hydrogen-burning limit at
$78.5\,\MJup$ \citep{Chabrier2023}, and into the brown-dwarf
domain. A deficit separates the more massive brown dwarfs
and stellar companions from an overdensity at lower
brown-dwarf and giant-planet masses.
The sample includes $940$ hosts with
$M_{2,\rm dark}<13\,\MJup$, and  $1805$ with
$M_{2,\rm dark}<30\,\MJup$.

Across G0-K9, the deficit shifts toward lower companion
masses for later-type hosts
(Fig.~\ref{fig:m2ladder}, left).
Blueward, the F0-G0 sample is too small to locate the minimum reliably. Redward of K9, the deficit becomes shallow and its position can no longer be followed in this selection, in which most M-dwarf hosts lack spectroscopic metallicities and are classified from unconditioned residuals.
For M dwarfs, the interpretation is
additionally limited by contamination from bright companions
(Sect.~\ref{sec:results}) and the metallicity dependence of
color-based primary masses \citep{Bonfils2005,Mann2015}.
We therefore examined the location of the desert over G0-K9,
approximately $0.44\lesssim G-G_{\rm RP}\lesssim0.90$.

This apparent dependence on host color motivates a comparison in
mass ratio. Figure~\ref{fig:m2ladder} (right) shows
$q_{\rm dark}\equiv M_{2,\rm dark}/M_1$, using the empirical
color-based primary masses from Sect.~\ref{sec:strategy}.
For companions with negligible flux, this ratio approximates
the true mass ratio.
To locate the desert in mass ratio, we combined hosts over
G0-K9, where the two populations are resolved and the position
of the deficit in $q_{\rm dark}$ varies little with host color.
We identified the minimum between the two populations using
a Gaussian kernel density estimate of the
$\log_{10}q_{\rm dark}$ distribution, obtaining
$q_{\rm dip}=0.0242$ with a 68\% bootstrap
interval of $0.0232-0.0252$.
In Fig.~\ref{fig:m2ladder} (left),
the relation $M_{2,\rm dark}=q_{\rm dip}M_1$ approximately follows
the observed shift of the minimum toward lower
companion masses for later-type hosts.
Microlensing provides a comparison around lower-mass hosts.
At projected separations of approximately $1$-$5$~au,
\citet{Zhang2025} identifies a mass-ratio desert over
$0.02\lesssim q\lesssim0.05$.
Our estimated minimum lies within the lower part of this
interval, although it locates the minimum of the distribution,
whereas the microlensing result describes the extent of
a depleted interval.
\textit{Gaia} astrometry and microlensing thus reveal a depletion
at similar mass ratios, around G0-K9 hosts in our sample
and lower-mass stars in \citet{Zhang2025}.
This agreement is noteworthy given the different detection
methods and host samples.

A quantitative comparison of the extent of the brown-dwarf
desert in the \gaia\ and microlensing samples would require
a completeness correction for the \gaia\ sample and a
dedicated study of its M-dwarf systems, including
spectroscopic metallicities, reliable primary-mass estimates,
and target-per-target identification of  bright companion contaminant.
Such analyses are beyond the scope of this work.
Section~\ref{sec:bddesert} examines the companion-mass
distribution and host properties using the more restrictive
\textsc{gold} sample of G9-M1.5 hosts.

\subsection{The Gaia-ASOI and Gaia-BDASOI catalogs}
\label{sec:catalogues}

We used the orbital-quality criteria and the probabilistic classification
of companions to define the \textit{Gaia} astrometric objects of interest
(\textit{Gaia}-ASOI)\footnote{\url{https://www.cosmos.esa.int/web/gaia/exoplanets}}
and the \textit{Gaia} brown dwarf astrometric objects of interest (\textit{Gaia}-BDASOI).
\textit{Gaia}-ASOI comprises candidates with
$M_{2,\rm dark}<30\,\MJup$, and \textit{Gaia}-BDASOI those with
$30\leq M_{2,\rm dark}<100\,\MJup$.
These operational mass intervals organize targets for further
investigation and do not imply a definitive physical classification
as planets, brown dwarfs, or stars.
These candidate catalogs are delivered as selected
entries with numbered identifiers in the
\texttt{nss\_orbital\_alternative\_\allowbreak validation\_criteria\_k1\_a0}
table, which also contains the diagnostics for the
broader K1A0 sample.

\paragraph{Delivered parameters.}
The $\pdark$ and $C_{\rm bright}$ diagnostics are derived from mixture models calibrated on the
K1A0 \textsc{strict} sample and applied to the full K1A0 \textsc{loose} catalog within the adopted
main-sequence domain, excluding white-dwarf hosts and the pre-main-sequence and highly evolved
regions of the CMD. Separate calibrations use the residual in absolute $G$-band
magnitude relative to the single-star ridge:
$\Delta M_G^{\rm cond}$, corrected for metallicity when a
spectroscopic measurement is available
(Fig.~\ref{fig:pdark_tiers}), and the unconditioned residual
$\Delta M_G$ otherwise (Appendix~\ref{app:mixtures}).
For each host the catalog records the metallicity treatment, the
membership of the \textsc{strict} or \textsc{loose}-only sample, and the applicable mass interval:
T1, T2, T3, or T4 for the white-dwarf branch. T4 hosts that satisfy the candidate criteria
below additionally carry the white-dwarf-companion-candidate flag. Users can combine these flags
with the extended orbit-quality statistics.
The primary mass $M_1$ is taken from the \dr4 \texttt{nss\_masses} tables when available,
and otherwise interpolated from the empirical dwarf sequence as a function of $G-G_{\rm RP}$
\citep{Mamajek2022}; the dark mass $M_{2,\rm dark}$ is then re-derived
from the photocentric mass function \citep{Shahaf2019,arenou2023} with the adopted $M_1$.

For candidates satisfying these criteria ($\pdark>0.5$, $C_{\rm bright}<0.1$), we estimated
the companion mass under the assumption of negligible
companion flux. The isochrone-based \texttt{nss\_masses}
primary-mass estimate accounts for metallicity and
evolutionary state.

The \texttt{nss\_masses} primary-mass estimates are
systematically higher than those inferred from the empirical
dwarf sequence using $G-G_{\rm RP}$ \citep{Mamajek2022},
with a median ratio of 1.09 for the \textsc{gold}
sample (Sect.~\ref{sec:goldsample}). The isochrone-based
estimates account for differences in metallicity between
hosts, which are not included in the color-only interpolation,
and are scaled to the most recent mass-luminosity relations
\citep{Mann2019,Chevalier2023}, which are confirmed with \dr4 data
by \citet{DR4-DPACP-234}.

\paragraph{Candidate definitions.}
\textit{Gaia}-ASOI candidates have $M_{2,\rm dark}<30\,\MJup$ and \textit{Gaia}-BDASOI candidates
$30\leq M_{2,\rm dark}<100\,\MJup$; both require $\pdark>0.5$ and $C_{\rm bright}<0.1$. They are
drawn from all K1A0 \textsc{strict} solutions and from the \textsc{loose}-only solutions with
$500\leq P<2500$~d; the period restriction removes most of the short-period, high-mass-function
contamination and the one-year pile-up of the \textsc{loose} sample (Fig.~\ref{fig:strictcut},
Sect.~\ref{sec:strict}). \textit{Gaia}-ASOI and \textit{Gaia}-BDASOI are released as numbered identifiers. Table~\ref{tab:ooi_census_cb01} lists their counts by dark mass and metallicity coverage. The
2\,625 T4 white-dwarf-branch hosts (K1A0 \textsc{strict}, $\pdark>0.5$,
$\cbright<0.1$; $M_{2,\rm dark}\simeq0.58\,\Msun$, Sect.~\ref{sec:massladder}) are instead flagged
in the catalog as white-dwarf companion astrometric candidates, without a numbered identifier.
The \textsc{strict}-only white-dwarf candidate selection has no upper-period cut; the
interpretation of the 18 white-dwarf candidates that lie at the 50\,000~d period boundary
(Sect.~\ref{sec:strict}) is therefore uncertain.
The \textit{Gaia}-ASOI candidates feed the companion paper on the \dr4 exoplanet candidate catalog \citep{DR4-DPACP-292}.

\begin{table*}[t]
\centering
\caption{K1A0 source counts by dark mass and metallicity conditioning.}
\label{tab:ooi_census_cb01}
\setlength{\tabcolsep}{5pt}
\footnotesize
\begin{tabular}{lrrrr|r|rr|r}
\hline\hline
 & \multicolumn{2}{c}{Metallicity-conditioned} & \multicolumn{2}{c}{Unconditioned ($G\leq14$)} & & \multicolumn{2}{c}{Unconditioned ($G>14$)} & \\
\cline{2-3}\cline{4-5}\cline{7-8}
$M_{2,\rm dark}$ [$\MJup$] & \textsc{strict} & \textsc{loose} only & \textsc{strict} & \textsc{loose} only & subtotal & \textsc{strict} & \textsc{loose} only & all \\
\hline
\textit{Gaia}-ASOI & 751 & 138 & 83 & 15 & 987 & 24 & 5 & 1\,016\\
\textit{Gaia}-BDASOI & 1\,361 & 17 & 403 & 3 & 1\,784 & 303 & 5 & 2\,092\\
WD Comp. Cand. & -- & -- & 1\,787 & -- & 1\,787 & 838 & -- & 2\,625\\
\hline\hline
$<13$ & 603 & 129 & 40 & 13 & 785 & 1 & 4 & 790\\
$13$--$23$ & 100 & 7 & 23 & 1 & 131 & 12 & 0 & 143\\
$23$--$78.5$ & 861 & 17 & 264 & 3 & 1\,145 & 161 & 5 & 1\,311\\
$78.5$--$100$ & 548 & 2 & 159 & 1 & 710 & 153 & 1 & 864\\
$100$--$120$ & 643 & 1 & 189 & 1 & 834 & 155 & 1 & 990\\
$120$--$150$ & 1\,070 & 3 & 360 & 1 & 1\,434 & 300 & 1 & 1\,735\\
\hline
\end{tabular}
\tablefoot{Hosts with and without a metallicity-conditioned residual are
listed separately, and the unconditioned sample is split at $G=14$. Only
sources with $C_{\rm bright}<0.1$ are counted, an upper bound on the
bright false-positive rate of a dark-side selection at least as dark as
the source. Counts are of sources with $\pdark>0.5$. The \textsc{loose}-only columns hold sources
that fail the \textsc{strict} selection and additionally satisfy $500\leq P<2500$~d, not applied to
the \textsc{strict} columns. The top three rows are the released families: \textit{Gaia}-ASOI
($M_{2,\rm dark}<30\,\MJup$) and \textit{Gaia}-BDASOI ($30$--$100\,\MJup$) regroup the fine-mass rows below
(the $23$--$78.5$ bin straddles the $30\,\MJup$ boundary), while the white-dwarf-companion
candidates (flagged, without a numbered identifier) are the T4
white-dwarf-branch hosts near $0.58\,\Msun$; these are drawn from the \textsc{strict} sample only
and are always scored on the raw residual, hence the dashes in the metallicity-conditioned and
\textsc{loose} columns. Hosts brighter than $G=14$ without a quality GSP-Spec metallicity failed
the spectroscopic quality flags rather than the magnitude limit. The \emph{subtotal} column sums
the metallicity-conditioned and the $G\leq14$ unconditioned counts; the \emph{all} column sums the
six data columns.}
\end{table*}

\section{The brown-dwarf desert and the transition to stellar companions}
\label{sec:bddesert}
\subsection{The \gaia\ \textsc{gold} sample}
\label{sec:goldsample}

The G9-M1.5 population offers the clearest separation between
dark and bright companions in our CMD analysis. We therefore
focused on K1A0 \textsc{strict} hosts with
$0.52\leq G-G_{\rm RP}<1.02$ and quality GSP-Spec metallicities,
using the metallicity-conditioned classifications developed in
Sect.~\ref{sec:classification}. We divided this parent sample
into three mutually exclusive groups: dark companions that satisfy
$P_{\rm dark}\geq0.90$ and $C_{\rm bright}<0.1$ (group A); bright companions
satisfy $P_{\rm dark}\leq0.10$ (group C); and the intermediate group comprises all remaining sources (group B).

\begin{figure*}[t]
  \centering
  \begin{minipage}[b]{0.325\textwidth}\centering
    \includegraphics[width=\linewidth]{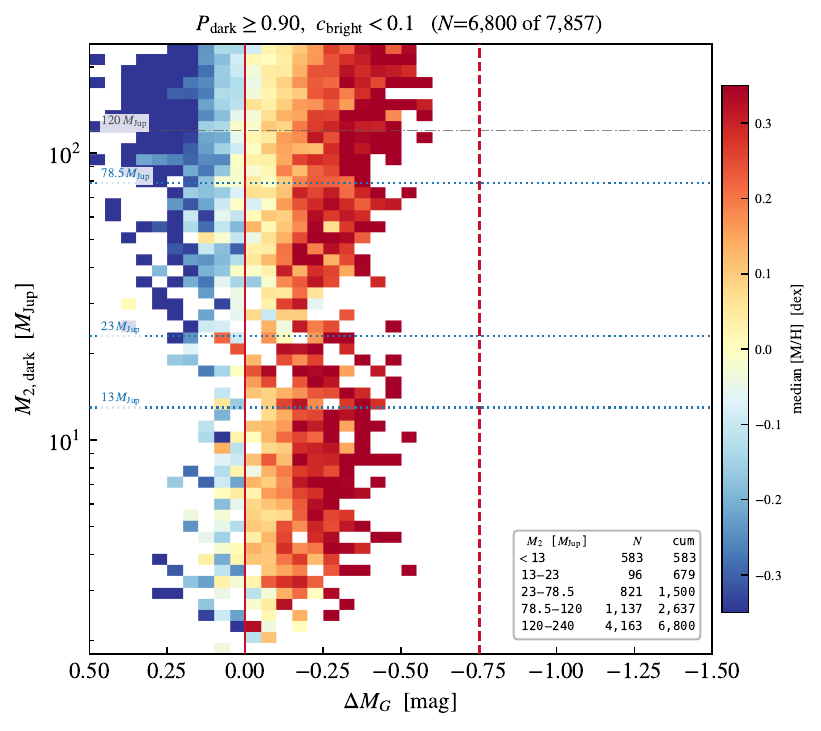}\\[-0.2ex]
    {\footnotesize $A \equiv \, P_{\rm dark}\geq 0.90 \;\wedge\; C_{\rm bright} < 0.1$ }
  \end{minipage}\hfill
  \begin{minipage}[b]{0.325\textwidth}\centering
    \includegraphics[width=\linewidth]{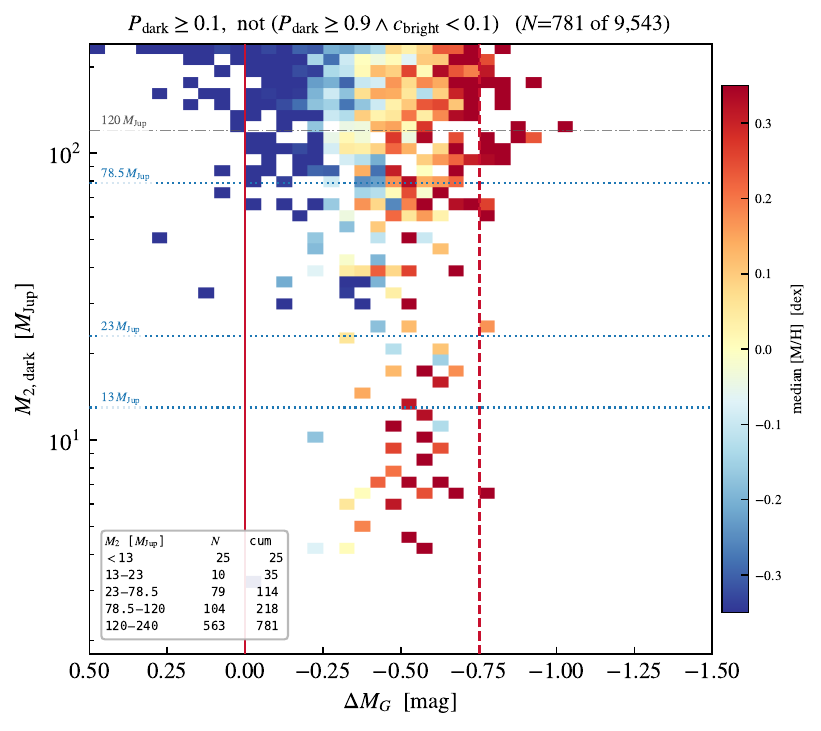}\\[-0.2ex]
    {\footnotesize $B \equiv \overline{A}\cap\overline{C}$}
  \end{minipage}\hfill
  \begin{minipage}[b]{0.325\textwidth}\centering
    \includegraphics[width=\linewidth]{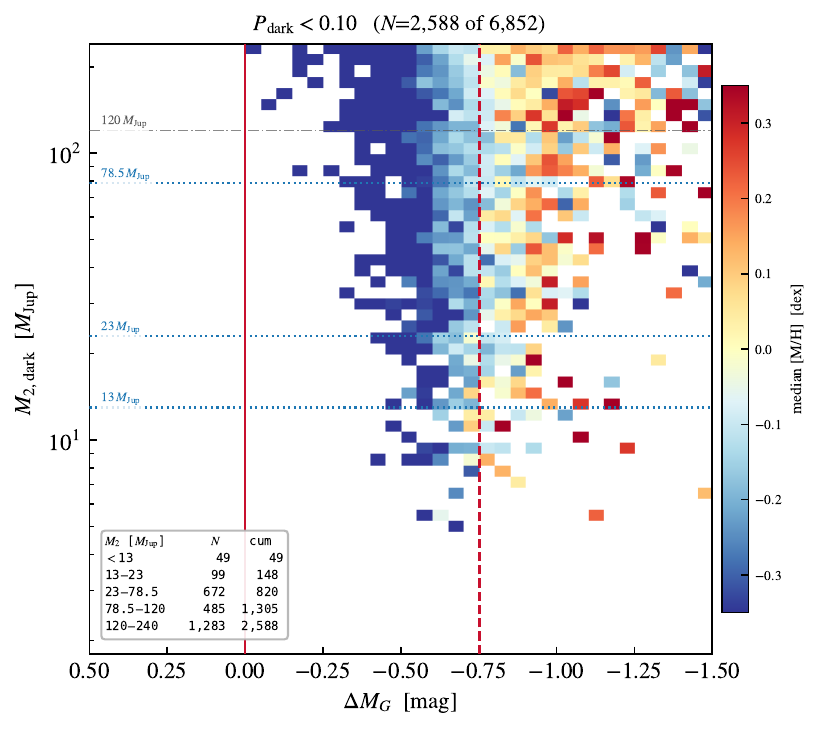}\\[-0.2ex]
    {\footnotesize $C \equiv \, P_{\rm dark}\leq 0.10$ }
  \end{minipage}
  \caption{Metallicity-conditioned G9-M1.5 K1A0 \textsc{strict}
  hosts split into dark ($P_{\rm dark}\geq0.90$ and
  $C_{\rm bright}<0.1$; \textit{left}), intermediate (neither selected
  class; \textit{center}), and bright ($P_{\rm dark}\leq0.10$; \textit{right})
  populations, before the period restriction defining the
  \textsc{gold} sample. Panels show dark mass against
  raw CMD residual. Cells give the median $[\mathrm{M/H}]$, or
  the mean for fewer than five hosts.}
  \label{fig:pdark_classes}
\end{figure*}

Figure~\ref{fig:pdark_classes} illustrates these groups, and
Table~\ref{tab:ooi_census_ABC} gives their source counts.
Although the classification uses metallicity-conditioned
residuals, the three panels show the raw $\Delta M_G$
residuals, making the metallicity-dependent shifts visible.\\
- The dark group (A) extends from giant planets through brown dwarfs
to very low-mass stellar companions. Its mass distribution is
structured, with a relative deficit at a few tens of Jupiter
masses and predominantly metal-rich hosts at lower masses.
These features motivate the population comparison below.\\
-The bright group (C) follows the luminous-companion sequence,
which is consistent with near-equal-mass binaries. Additional unresolved
companions, not identified by the astrometric solution, may also
contribute to the photometric excess. The plotted
$M_{2,\rm dark}$ values in this group do not represent the
physical companion masses. \\
- Sources in the intermediate group (B) have uncertain
classifications or fail the $\cbright$ contamination criterion.
Those with metal-rich hosts and low $M_{2,\rm dark}$ are
particularly promising targets for RV follow-up to establish
the nature of their companions.\\

\begin{table}[t]
\centering
\caption{Metallicity-conditioned G9-M1.5 K1A0 \textsc{strict}
source counts in the dark (A), intermediate (B), and bright (C)
classes, before the period restriction.}
\label{tab:ooi_census_ABC}
\begin{tabular}{lrrr}
\hline\hline
$M_{2,\rm dark}$ [$M_{\rm Jup}$] & A & B & C \\
\hline
$<30$          & 726 & 40 & 235 \\
$30$-$100$    & 1\,301 & 124 & 853 \\
\hline\hline
$<13$          & 583 & 25 & 49 \\
$13$-$23$     & 96 & 10 & 99 \\
$23$-$78.5$   & 821 & 79 & 672 \\
$78.5$-$100$  & 527 & 50 & 268 \\
$100$-$120$   & 610 & 54 & 217 \\
\hline
\end{tabular}
\tablefoot{A: $P_{\rm dark}\geq0.90$ and $C_{\rm bright}<0.1$;
C: $P_{\rm dark}\leq0.10$; B: neither A nor C.}
\end{table}

From the dark group (A), we constructed the \gaia\ \textsc{gold}
sample using the mass, distance, and period limits specified
below. It brings together hundreds of high-confidence
giant-planet and brown-dwarf companion candidates with measured orbital
inclinations, spectroscopic host metallicities, and a common
mass calibration. This combination provides a substantial
advance in the observational basis for studying the
planetary-substellar transition.

\begin{figure}
  \centering
  \includegraphics[width=\columnwidth]{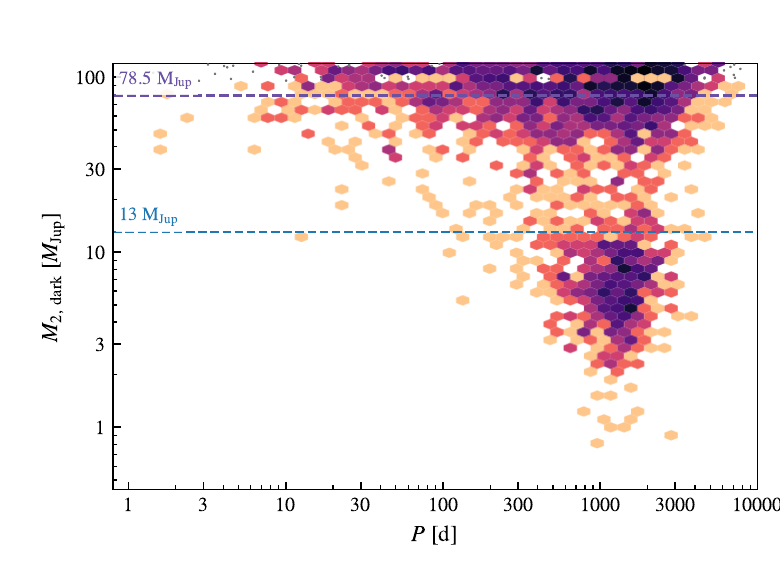}
\caption{Companion mass $M_{2,\rm dark}$ against orbital period for the
2\,553 G9-M1.5 group-A hosts with $d<200$~pc, $\varpi/\sigma_\varpi>10$, and
$M_{2,\rm dark}<120\,\MJup$. The color scale gives the logarithm of the number
of companions per cell; above $94\,\MJup$, hosts in sparsely populated cells
are plotted as individual points.
}
  \label{fig:g9m15-companions}
\end{figure}
\subsection{Companion masses and orbital periods}
\label{sec:massdistribution}

We examined the mass-period distribution of companions
around 2\,553 G9-M1.5 group-A hosts
(Sect.~\ref{sec:goldsample}) satisfying the \textsc{gold}
selection criteria, initially without a period cut.
We required $d<200$~pc, $\varpi/\sigma_\varpi>10$,
and $M_{2,\rm dark}<120\,\MJup$.
The distribution is shown in
Fig.~\ref{fig:g9m15-companions}.
The companion masses are free of the RV $\sin i$
ambiguity, but depend on the adopted primary mass
and the dark-companion interpretation
(Sect.~\ref{sec:strategy}).

The low-mass stellar companion population is visible
across the period range and extends into the massive
brown-dwarf regime, down to about $40\,\MJup$.
Companions become scarce between approximately
$15$ and $35\,\MJup$, before the observed counts rise
sharply toward giant planets, peaking at
$5-10\,\MJup$.
This rise is seen only at periods of $300-3000$~d,
where \gaia\ is most sensitive to planetary companions:
shorter-period orbits produce smaller astrometric
signals, whereas longer-period orbits are incompletely
covered by the 66-month DR4 observing baseline.
This interval contains 97\% of the detected companions
below $13\,\MJup$.
We therefore adopted $300\leq P<3000$~d for the population
analysis, retaining the 1\,800 companions of the
\textsc{gold} sample analyzed in
Sect.~\ref{sec:metallicityeccentricity}.

\subsection{The brown-dwarf desert and host metallicity}
\label{sec:metallicityeccentricity}

Radial-velocity surveys established that giant planets preferentially
orbit metal-rich stars \citep{Santos2004,FischerValenti2005}. This
preference weakens above a few Jupiter masses: hosts of companions more
massive than about $4$-$10\,\MJup$ are on average less metal-rich
\citep{Santos2017,Schlaufman2018}, and hosts of brown dwarfs do not
follow the giant-planet metallicity correlation
\citep{MaldonadoVillaver2017}. Host metallicity therefore provides a diagnostic of
the relative contributions of core accretion and
gravitational fragmentation. Beyond 1~au, \citet{Giacalone2025} locate this transition at
$27^{+12}_{-8}\,\MJup$ in the CLS, whereas
\citet{Gilbert2025} and \citet{VanZandt2025} find that occurrence and
eccentricity change gradually across the same mass range.

These constraints rest on few objects inside the desert. The CLS hosts
are mostly FGK stars \citep[80\% with $5000<T_{\rm eff}<6200$~K;][]{Giacalone2025},
and once the $\sin i$ ambiguity is resolved, only three CLS companions
with true masses of $13$-$80\,\MJup$ orbit at 1-4~au, the separations
probed here \citep{VanZandt2025}.
The \textsc{gold} sample contains
$1\,800$ companions around G9-M1.5 hosts at
$300\leq P<3000$~d ($a\approx0.8-3.7$~au),
including 640 in the same $13-80\,\MJup$ mass interval.
Within the depleted region between $15$ and $35\,\MJup$,
the \textsc{gold} sample contains 115 companions.
We examined the companion-mass distribution and host
metallicity jointly across the desert, using the archive-calibrated DR4
GSP-Spec $[\mathrm{M/H}]$ values described in Sect.~\ref{sec:split}
and Appendix~\ref{app:ridge:sample}.

We present these distributions in companion mass and
mass ratio, $q=M_{2,\rm dark}/M_1$
(Fig.~\ref{fig:g9m15-m2dist}).
Both panels show observed and completeness-corrected
companion counts in logarithmic bins of 0.075~dex,
together with the mean host metallicity.

\subsubsection{First-order completeness correction}
\label{sec:completeness_correction}
While an in-depth study of the completeness of the detections and the intrinsic occurrence rates of companions is beyond the scope of this paper,
we propose a first-order correction of the raw companion mass (and mass-ratio) histogram in the \textsc{gold} sample shown in Fig.~\ref{fig:g9m15-m2dist}.
The details of the correction are provided in Appendix~\ref{app:completeness}.

This is only a first-order approximation and
a more thorough analysis would be necessary to account for all parameters affecting the detection
probability (spurious signals preventing detection, orbital eccentricity, inclination, etc.).
However, our rough completeness correction does account for the fact that
the highest mass companions can be found up to 200~pc
while the lowest-mass companions are only found around close-by stars.
Hence, below $\sim$10~$M_\mathrm{Jup.}$ the raw histogram underestimates the number of companions (see Fig.~\ref{fig:g9m15-m2dist}). While the raw histogram shows a decrease in the number of companions below 6~$M_\mathrm{Jup.}$,the corrected histogram shows a slightly increasing number down to 3~$M_\mathrm{Jup.}$.
Below 3~$M_\mathrm{Jup.}$, the number of raw counts per bin are too low (fewer than 15), and the completeness rapidly decreases (see Fig.~\ref{fig:completeness}),
so the corrected histogram is affected by small number statistics and should be interpreted with care.

\subsubsection{Locating the brown-dwarf desert}
\begin{figure*}[t]
\centering
\includegraphics[width=0.49\textwidth]{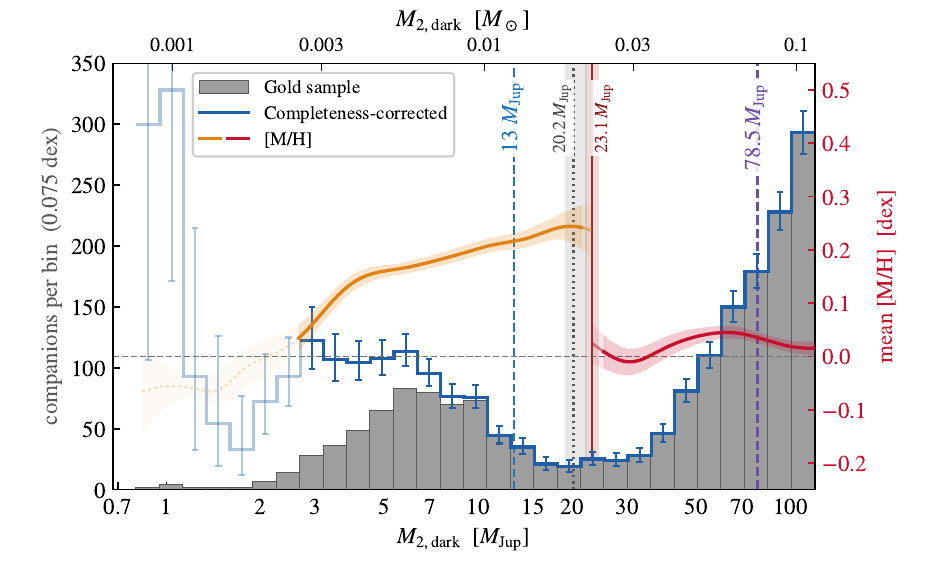}
\includegraphics[width=0.49\textwidth]{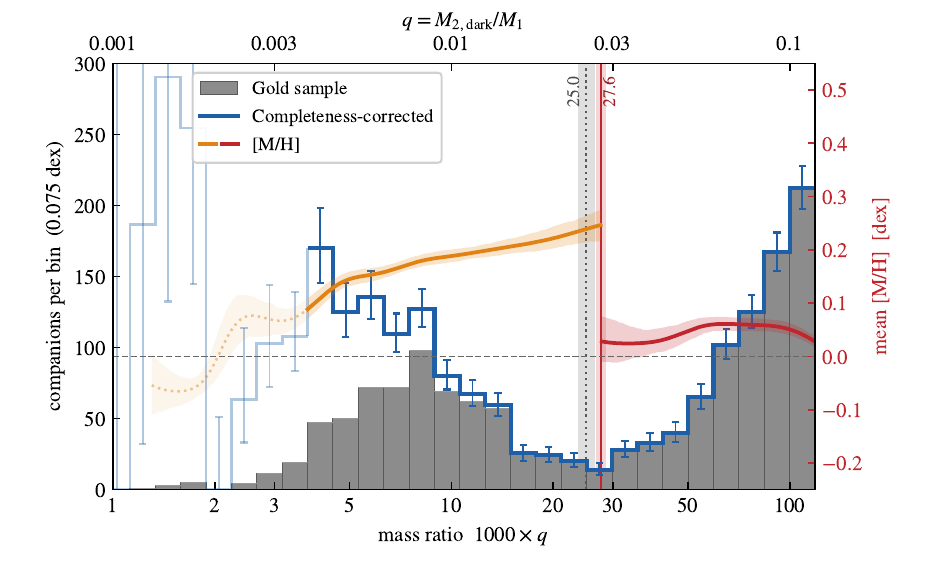}
\caption{Companion distributions and host metallicity for the G9-M1.5
\textsc{gold} sample ($N=1\,800$, $300\leq P<3000$~d), in companion
mass (\textit{left}) and mass ratio (\textit{right}), with logarithmic bins of 0.075~dex.
Gray histograms show observed counts and blue histograms
completeness-corrected counts, with 68\% Poisson confidence intervals
scaled by the same correction. Pale blue marks completeness below 0.2.
Orange and red curves show the smoothed mean host metallicity (right
axes) below and above the metallicity transition, with 68\% uncertainty
bands; dotted segments indicate the low-completeness regime. Vertical
gray and red lines mark the companion-density minimum and the
metallicity transition, with shaded bands showing their 68\% intervals.}
\label{fig:g9m15-m2dist}
\end{figure*}

We sought the companion mass at which the upper tail of the giant-planet
population gives way to the lower tail of the brown-dwarf and
stellar-companion population. Two diagnostics are available in
Fig.~\ref{fig:g9m15-m2dist}: the minimum of the companion density, and
the change in host metallicity.  Both are measured on the uncorrected
\textsc{gold} sample, in $M_{2,\rm dark}$ and in $q$. Above $15\,\MJup$
the completeness is close to unity (Appendix~\ref{app:completeness}),
and weighting each companion by its inverse completeness leaves the
density minimum and the metallicity transition unchanged.  We used a Gaussian
kernel of width $h=0.075$~dex in $\log M_{2,\rm dark}$ and in $\log q$, equal
to the histogram bin width. Uncertainties come from 1\,000 bootstrap
resamples of the hosts, each companion being kept with its host
metallicity; quoted intervals span the 16th-84th percentiles.
Table~\ref{tab:desert_m2_q} lists the results.

\begin{table}
\caption{Density minimum and host-metallicity transition of the
depletion, in companion mass and in mass ratio.}
\label{tab:desert_m2_q}
\centering
\small
\begin{tabular}{lcc}
\hline\hline
Feature & $M_{2,\rm dark}$ [\MJup] & $1000\,q$ \\
\hline
Density minimum             & $20.2\;[18.9,\,22.3]$    & $25.0\;[23.7,\,26.6]$ \\
$[\mathrm{M/H}]$ transition & $23.1\;[21.9,\,24.3]$    & $27.6\;[26.7,\,28.7]$ \\
\hline
\end{tabular}
\tablefoot{Brackets give 68\% bootstrap intervals (16$^{\rm th}$--84$^{\rm th}$
percentiles of 1\,000 host resamples). All quantities are measured with
$h=0.075$~dex on the observed sample, without completeness weighting.}
\end{table}
\vspace{-2mm}
\paragraph{The density minimum.}
The companion density is depleted over a broad floor, at approximately
$15$--$35\,\MJup$, which contains only 115 of the 1\,800 companions.
Its minimum lies at $20.2\,[18.9,\,22.3]\,\MJup$, or
$1000\,q=25.0\,[23.7,\,26.6]$. The broad, nearly flat depletion is more
informative than the precise location of its minimum, which depends on
the smoothing bandwidth ($19.2$--$20.9\,\MJup$ for $h=0.0375$--$0.10$~dex).

\paragraph{The host-metallicity transition.}
Host metallicity gives a better-defined marker. We computed the mean
$[\mathrm{M/H}]$ of the hosts as a function of companion mass with the
same Gaussian weights as the density estimate, and defined the transition
as the steepest decline of this curve, without imposing any mass
division beforehand. It occurs at $23.1\pm 1.2\,\MJup$, or
$1000\,q=27.6^{+1.1}_{-0.9}$, and remains within $23.0$--$23.1\,\MJup$
for $h$ between 0.0375 and 0.10~dex. It lies slightly above the density
minimum, within the depleted interval.
In Fig.~\ref{fig:g9m15-m2dist}, the mean metallicity is smoothed
separately on either side of the transition so that the kernel does not
spread the step across it.
Below about $4\,\MJup$ the smoothed curve steepens, with a slope change
at $3.9\,[3.6,\,4.6]\,\MJup$. We did not interpret this feature: only 101
\textsc{gold} hosts lie below $3.9\,\MJup$, where the completeness is
below 0.5 and falls to about 0.01 at $1\,\MJup$
(Appendix~\ref{app:completeness}). These hosts are excluded from the
comparison that follows.

\begin{figure}[t]
\centering
\includegraphics[width=\columnwidth]{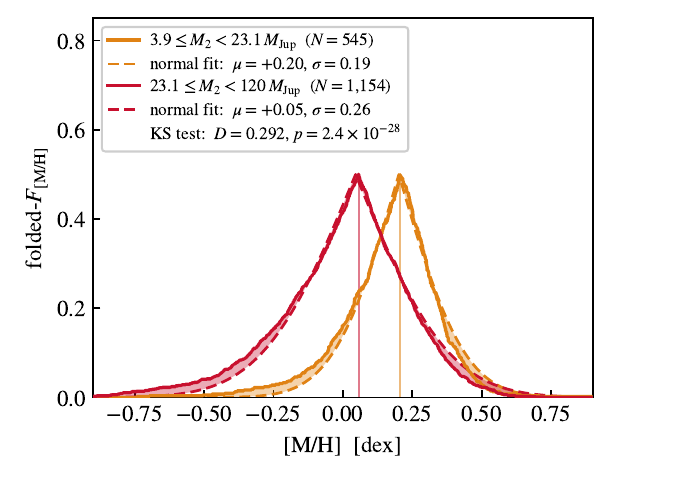}
\caption{Folded cumulative distribution, $F_{\rm fold}=\min(F,1-F)$, of
host metallicity for \textsc{gold} companions with
$3.9\leq M_{2,\rm dark}<23.1\,\MJup$ and
$23.1\leq M_{2,\rm dark}<120\,\MJup$. Vertical lines mark the medians.
Dashed curves are fitted normal distributions folded in the same way;
shading marks the differences between the empirical and fitted curves.}
\label{fig:g9m15-mh-ecc}
\end{figure}

Figure~\ref{fig:g9m15-mh-ecc} compares the unsmoothed metallicity
distributions of the hosts on either side of the transition, for
$3.9\leq M_{2,\rm dark}<23.1\,\MJup$ ($N=545$) and
$23.1\leq M_{2,\rm dark}<120\,\MJup$ ($N=1\,154$). The medians are
$+0.21$ and $+0.06$~dex. Normal fits give means that differ by
$0.156\pm0.012$~dex and widths of 0.19 and 0.26~dex: hosts of the more
massive companions are both more metal-poor and more widely spread in
metallicity. A two-sample Kolmogorov-Smirnov test gives $D=0.29$ and
$p=2\times10^{-28}$, a nominal value since the boundary was measured on
the same data. The step is present in every distance shell and in both
halves of the host-color range, with amplitudes of $+0.10$ to
$+0.25$~dex.

\paragraph{Adopted boundary.}
We adopted the host-metallicity transition at $M_2 = 23.1\pm1.2\,\MJup$ as an empirical boundary between the two companion populations. Unlike the density minimum, it is insensitive to the smoothing and marks a change in host properties rather than in
companion counts.

\paragraph{Caveats on the metallicity scale.}
The location of the transition is robust, but the amplitude of the step
depends on the GSP-Spec calibration. Compared with high-resolution
spectroscopy (Appendix~\ref{app:mh_calib}), the calibrated
$[\mathrm{M/H}]$ has no significant zero-point offset (median difference
$-0.002$~dex, robust dispersion 0.12~dex). The calibrated values also retain a
color-dependent offset, as reported for \dr3 by \citet{YeeWinn2023},
and, for K6-M1.5 dwarfs, a rise with distance that is absent from
high-resolution metallicities of the same stars. The step is
nevertheless present in every distance shell and in both halves of the
color range, and removing these trends leaves the transition at
$23.3\,[22.0,\,24.8]\,\MJup$.

\subsubsection{Companion mass or mass ratio?}
\label{sec:desert_m2_q}
Whether these features are set by $M_{2,\rm dark}$ or by $q$ bears on
their origin, but the \textsc{gold} sample cannot tell. Its hosts are
mainly K dwarfs, with a median $M_1=0.774\,M_\odot$ and a dispersion of
only 0.064~dex in $\log M_1$, smaller than the kernel width, and both
features are located with statistically indistinguishable precision in
the two variables (Table~\ref{tab:desert_m2_q}).  For $q\ll1$,
$M_{2,\rm dark}\propto f_m^{1/3}M_1^{2/3}$ and
$q\propto f_m^{1/3}M_1^{-1/3}$, so $q$ is half as sensitive to
fractional errors in $M_1$; this is a property of the measurement, not
of the population. The steepness of the metallicity step offers no test
either, because the adopted $M_1$ correlates with $[\mathrm{M/H}]$
(correlation coefficient $+0.35$ with $\log M_1$). We therefore kept
$M_{2,\rm dark}$ as the primary variable and quote the equivalent values
in $q$.

A wider range of host masses is needed. As a preliminary test, we
applied the same measurements to F0--G9 hosts with the same astrometric
and distance cuts, but with a relaxed purity criterion
($P_{\rm dark}\geq0.5$, no limit on the bright-companion contamination)
and an earlier metallicity calibration; this sample is not vetted
against near-equal-flux binaries. The metallicity transition is found at
$25.4\,[24.0,\,26.7]\,\MJup$ for G0--G9 hosts ($N=259$, median
$M_1=1.02\,M_\odot$) and at $39.0\,[35.8,\,42.0]\,\MJup$ for F0--G0
hosts ($N=102$, median $M_1=1.22\,M_\odot$), and the density minimum
shifts in the same sense. Combined with the two color halves of the
\textsc{gold} sample, both features scale as $M_1^{\beta}$ with
$\beta\approx0.6$--$0.9$ and a 68\% uncertainty of about 0.2. These
exploratory fits favor a host-mass-dependent transition over a fixed
companion mass, but their significance remains conditional on the
selection and calibration of the F--G samples. They do not distinguish
scaling with mass ratio from scaling with mass function.

\subsubsection{Comparison with previous surveys}

The host-metallicity transition at
$23.1\pm1.2\,\MJup$ agrees with the
$27^{+12}_{-8}\,\MJup$ transition inferred by
\citet{Giacalone2025} from 85 CLS companions at $1$-$50$~au.
\citet{Santos2017} and \citet{Schlaufman2018} place the change at lower
masses, near $4\,\MJup$ and between $4$ and $10\,\MJup$, respectively.
In the \textsc{gold} sample, hosts remain metal-rich up to
$23.1\,\MJup$, with median $[\mathrm{M/H}]=+0.19$ at
$3.9$--$10\,\MJup$ and $+0.26$ at $10$-$23.1\,\MJup$.
The apparent rise within this interval may reflect the GSP-Spec
metallicity calibration (Appendix~\ref{app:mh_calib}), but the
decline reported above $4$--$10\,\MJup$ is not observed.\\
\citet{MaldonadoVillaver2017} report slightly more metal-rich hosts
for companions of $10$--$42.5\,\MJup$ than for those of
$42.5$--$70\,\MJup$. In the \textsc{gold} sample, this contrast
is driven by the metal-rich hosts of companions with masses below $23.1\,\MJup$
(median $[\mathrm{M/H}]=+0.26$); hosts of $23.1$--$42.5\,\MJup$
companions and those above $42.5\,\MJup$ have similar medians
($+0.03$ and $+0.06$). The broad mass intervals of \citet{MaldonadoVillaver2017} could
therefore conceal a transition at a lower companion mass.

The \textsc{gold} hosts are mainly K dwarfs, whereas earlier samples
also include F and G dwarfs. Our preliminary G0--G9 sample (median
$M_1=1.02\,M_\odot$) also shows a metallicity transition, at
$25.4\,[24.0,\,26.7]\,\MJup$ (Sect.~\ref{sec:desert_m2_q}). This
result should be taken with care, as the sample has not been vetted
against near-equal-flux binaries. However, such contaminants would
appear as low-mass companions around hosts of generally lower
metallicity, and would therefore reduce, rather than create, the
metallicity step. A transition near $23$--$25\,\MJup$ is therefore present for both K and
G dwarf hosts.

The location of the density minimum can be compared with
surveys at wider separations. \citet{An2025} identify a deficit of
companions over approximately $25$--$65\,\MJup$, extending to about
10~au, and \citet{Cui2026} infer an occurrence-rate minimum at
$30.9^{+5.5}_{-4.8}\,\MJup$ over $2$--$20$~au after accounting for
selection and detection biases. Their FGK hosts ($0.6$--$1.4\,M_\odot$)
are on average more massive than ours, and their minimum lies between
those of our G0--G9 and F0--G0 samples ($24.6$ and $32.7\,\MJup$), as
expected from the host-mass dependence (Sect.~\ref{sec:desert_m2_q}),
although the orbital ranges also differ.

Orbital eccentricities provide a further diagnostic of these populations
and their dynamical evolution. In the \textsc{gold} sample, the median
formal eccentricity uncertainties are $0.17$ below $23.1\,\MJup$ and
$0.02$ above it. Requiring $\sigma_e<0.05$ leaves only $23$
objects in the lower-mass group, precluding a robust comparison of the
two eccentricity distributions. We therefore cannot test the gradual
eccentricity trend reported in the CLS by \citet{Gilbert2025}, nor the
eccentricity contrast between the two populations reported by
\citet{Cui2026}. This limitation is expected: at comparable
signal-to-noise ratio, RVs constrain eccentricities more precisely than
astrometry \citep{delisle_2022_analytical}.
\subsection{Physical interpretation and limitations}
\label{sec:populationinterpretation}

In the \textsc{gold} sample, the metallicity transition lies within the
depletion of companions, slightly above the density minimum, linking the
relative scarcity of companions to a change in the chemical properties
of their hosts. Together, these diagnostics suggest a change in the
relative contributions of formation pathways between the overdensity at
planetary masses and the rise toward more massive brown dwarfs and
stellar companions.

The predominance of metal-rich hosts below the transition is consistent
with core-accretion models, in which higher solid surface densities
accelerate core growth and favor the onset of runaway gas accretion
before disk dispersal \citep{IdaLin2004,Mordasini2012,Emsenhuber2021b}.
Above the transition, the lower median host metallicity and the
extension toward metal-poor stars agree with the absence of a
metallicity preference among hosts of massive brown dwarfs
\citep{MaldonadoVillaver2017}, and could reflect an increasing
contribution from gravitational fragmentation of molecular clouds or
protostellar disks \citep{Whitworth2018}.

These formation pathways may nevertheless overlap in companion mass.
Core-accretion population syntheses also produce companions in the
brown-dwarf mass range \citep{Emsenhuber2021b}, while subsequent
accretion and dynamical evolution can further modify the mass
distributions.

The step in host metallicity is pronounced and most likely reflects a
change in the dominant formation process across $23.1\,\MJup$. It is,
however, a property of the populations rather than of individual
systems: the metallicity scatter is largest close to the transition,
and 16\% of the hosts between $3.9$ and $23.1,\MJup$ have $[\mathrm{M/H}]<0$,
against 42\% above it. The companion mass alone therefore does not
identify the origin of an individual companion.

The host-mass dependence of the desert location remains tentative
(Sect.~\ref{sec:desert_m2_q}). For populations with scale-free tails, a
shift of the minimum cannot be distinguished from a change in the
planet-to-brown-dwarf ratio at fixed companion mass. The F--G hosts are
also brighter (median $G=9.2$ for F0--G0, against 13.1 for the red half
of the \textsc{gold} sample), so a completeness-driven deficit of
planetary companions would act in the same sense, and a scaling close
to $M_1^{2/3}$ corresponds to a boundary at fixed astrometric mass
function, as expected for a selection effect. We have identified no
such effect but cannot rule one out.

\section{Architectures of multiple systems}
\label{sec:architectures}
In this section we explore the sample of \typeOrbAltMult solutions.
The filtering of \typeOrbAltMult solutions
\citep[see][]{DR4-DPACP-223} performed to generate the archive tables
was intentionally loose to keep low-S/N candidates that could be validated with
additional observational constraints and/or deeper analysis.
Here we work on the \textsc{strict} sample of 730 targets, as defined in Table~\ref{tab:strictcut}.
We discuss some properties of the resulting sample in Sect.~\ref{sec:K2stab}.
We then derive the mutual inclination distribution in the population
(Sect.~\ref{sec:mutualinc}).
We finally illustrate the use of joint modeling of \dr4 astrometry and RV time series
to constrain the flux ratios between the companions and the primary star and disentangle genuine planets and brown dwarfs from close to equal flux binaries generating the same astrometric signature
(Sect.~\ref{sec:jointRVfit}).

\subsection{Properties of the \textsc{strict} multiple solutions}
\label{sec:K2stab}

\begin{figure}
    \centering
    \includegraphics[width=\linewidth]{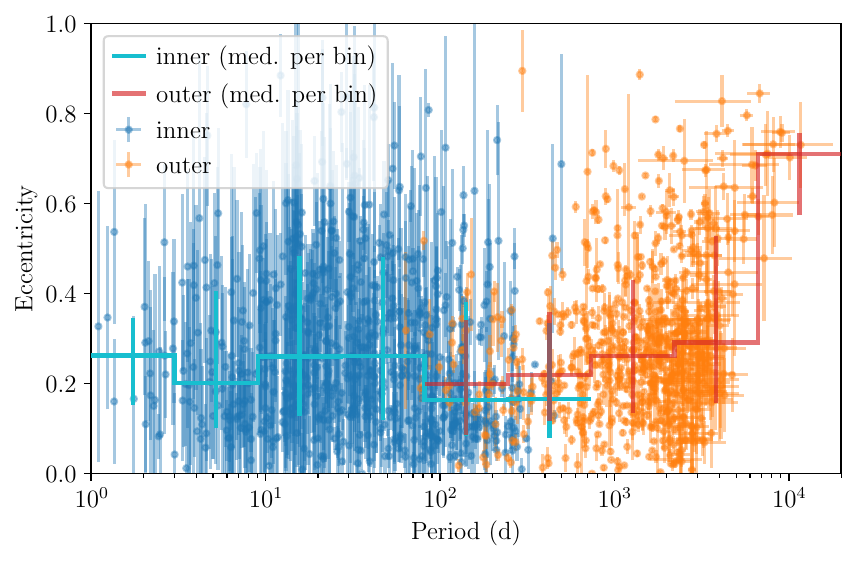}
    \caption{Scatter plots of the eccentricity vs. period for each of the 730 three-body systems that pass our \textsc{strict} filters.
    The cyan and red lines show the median and the error bars the 1$\sigma$ quantiles per period bin, for the inner and outer companions, respectively.}
    \label{fig:P_e}
\end{figure}

\begin{figure}
    \centering
    \includegraphics[width=0.8\linewidth]{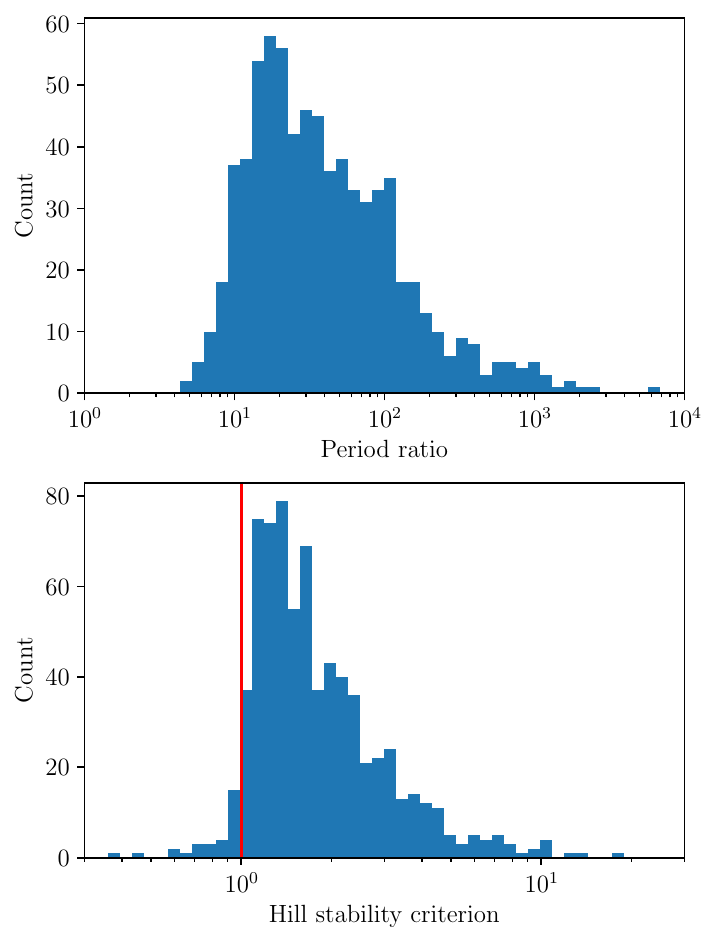}
    \caption{Histograms of period ratios (\textit{top}) and the Hill stability criterion (\textit{bottom}) in three-body systems.}
    \label{fig:hist_Prat_Hill}
\end{figure}

We first studied some basic properties of our sample of three-body solutions. We used the maximum-likelihood orbital parameters
available from the \nssMultipleOrbits and \nssMultipleOrbitsSupp archive tables.
In Fig.~\ref{fig:P_e}, we show the systems passing the \textsc{strict} filters in a period - eccentricity plot.
The inner companions are typically found between 1~d and 1~yr, while the outer companions
are found between about 100~d and $10^4$~d.
The eccentricities of the inner companions have typically much larger uncertainties due
to a typically lower S/N than outer companions.

We plot in Fig.~\ref{fig:hist_Prat_Hill} (top) the period ratio distribution in our cleaned sample.
We observe that the distribution peaks between 10 and 20,
and that only a few systems have period ratios in the range 4--10.
As a first estimate of the stability of these systems,
we plot in Fig.~\ref{fig:hist_Prat_Hill} (bottom) the Hill stability criterion of \citet{marchal_1982_hill}.
Hill stable systems are triple systems that keep their hierarchy at all times: the inner binary cannot be approached or disrupted by the outer body.
We computed the ratio $(p/a)$ over $(p/a)_\mathrm{critical}$ \citep[in the notations of][]{marchal_1982_hill}, using the maximum-likelihood orbital parameters.
We used the nominal masses from the \nssMasses (or \nssMassesSupp) table whenever they were provided and fall-back estimates using the \texttt{fluxratio\_lower} values  from the \nssMasses table otherwise.
In cases where the flux ratio is not constrained, \texttt{fluxratio\_lower} is set to zero and the mass we derived
corresponds to a dark companion mass (i.e., assuming the photocenter of the system is at the primary star center).

According to \citet{marchal_1982_hill}, Hill stability is ensured when $p/a > (p/a)_\mathrm{critical}$, i.e., when the ratio is above one (red line of Fig.~\ref{fig:hist_Prat_Hill}, bottom).
Only a few systems do not pass this criterion, and would thus require further investigation.
It should be noted that the criterion was computed only at the maximum-likelihood estimate of the parameters and with strong assumptions on the companions masses.

\subsection{Uncovering the mutual inclination distribution}
\label{sec:mutualinc}

\begin{figure}
    \centering
    \includegraphics[width=0.85\linewidth]{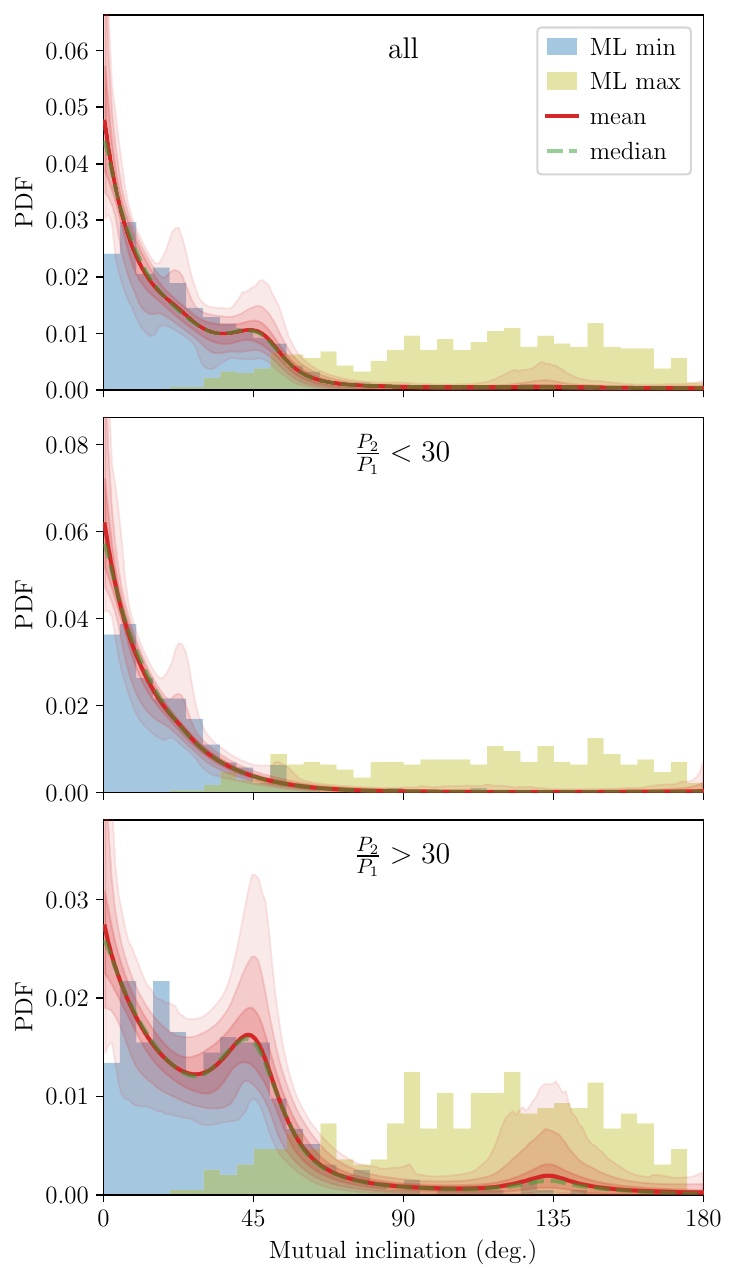}
    \caption{Reconstructed mutual inclination distribution (PDF) based on the hierarchical Bayesian analysis of the 730 three-body systems that pass our strict filters (\textit{top}),
    on the subset of those with a period ratio lower (343 systems; \textit{center}) and higher (387 systems; \textit{bottom}) than 30.
    The posterior mean and 1,2,3~$\sigma$ intervals are shown in red.
    The posterior median is shown in dashed green.
    The two histograms in background show the two possible solutions for $J$ derived from the maximum-likelihood parameters provided in the archive.}
    \label{fig:J_distrib}
\end{figure}

\begin{figure}
    \centering
    \includegraphics[width=0.9\linewidth]{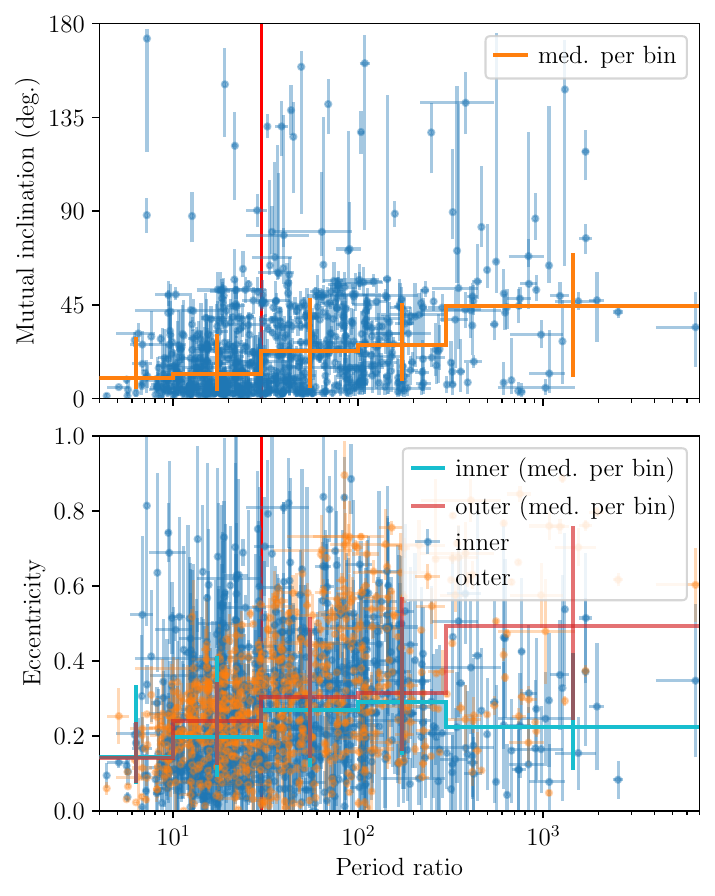}
    \caption{Scatter plots of the posterior median of the mutual inclination (\textit{top}) and eccentricities (\textit{bottom}) vs. period ratio for each of the 730 three-body systems that pass our strict filters. The red line (at a period ratio of 30) highlights the threshold used to separates the two subsets of Fig.~\ref{fig:J_distrib}.
    The orange, cyan and red lines show the median and the error bars the 1$\sigma$ quantiles per period ratio bin, for the mutual inclination, inner, and outer eccentricities, respectively.}
    \label{fig:Prat_J_e}
\end{figure}

The astrometric detection method allows one to measure all orbital parameters, including the inclination and longitude of the node of each companion.
However, there remains a degeneracy between two possible configurations for each companion: one cannot tell which node is the ascending node of the orbit.
In three-body (or more) systems, this degeneracy leads to a degeneracy between two possible solutions for the mutual inclination.
Indeed, the mutual inclination $J$ between both orbits is given by \citep[e.g.,][]{delisle_2026_uncovering}
\begin{equation}
    \cos J = \cos i_1 \cos i_2 + \sin i_1 \sin i_2 \cos \left(\Omega_2 - \Omega_1\right),
\end{equation}
where $\Omega_2 - \Omega_1$ is only known modulo $\pi$, thus yielding two solutions for $J$.
If one of the orbits is close to pole-on (either prograde or retrograde),
the longitude of the node is meaningless,
and both solutions for the mutual inclination will approximately match and will be given by
\begin{equation}
    \cos J \approx \cos i_1 \cos i_2.
\end{equation}
However, pole-on orbits are expected to be rare (for purely geometrical reasons),
and thus for most systems, the two solutions will be significantly different.
While for individual systems, and without any prior knowledge of
the mutual inclination distribution, the astrometric degeneracy can only be solved with complementary observational constraints (e.g.,
RVs),
\citet{delisle_2026_uncovering} proposed a statistical method for analyzing a sample of
systems and recovering the distribution of mutual inclinations in the population.
The method relies on a hierarchical Bayesian framework,
and models the distribution in the population by a Gaussian mixture model.
The caveats of the method are discussed in \citet{delisle_2026_uncovering}.
We discuss here the main caveat, which is is that astrometry is slightly more sensitive to pole-on orbits than edge-on orbits, because for a given semimajor axis,
a pole-on orbit being two-dimensional
will have a factor of $\sqrt{2}$ increase in the S/N compared to an edge-on orbit \citep[see][]{arenou2023}.
For three-body systems, this might favor aligned and anti-aligned orbits with respect to mutual inclinations of 90\degr{}, if both signals have low amplitudes.
However, as long as at least one of the two signals has a large amplitude, it should not have any preferred direction with respect to the observer, and thus should not favor (anti)-aligned
configurations, even if the other (possibly low-amplitude) orbit is preferentially pole-on.

We applied this method to our cleaned sample of 730 three-body solutions.
The results are shown in Fig.~\ref{fig:J_distrib} (top).
We overplot these results with the histograms of the two possible solutions for the mutual inclination $J$ directly derived from the maximum-likelihood parameters provided in the archive.
For each system, we obtain two solutions for $J$ and plot in Fig.~\ref{fig:J_distrib} the histograms of all minimum (maximum) values. These histograms do not take into account the uncertainties on the parameters, but only consider the maximum-likelihood solution.
We note that the histogram of minimum values gives a crude approximation of the probability density function (PDF) we derived with the hierarchical Bayesian framework.

We see in Fig.~\ref{fig:J_distrib} (top) that the three-body systems are preferentially aligned, with a strong peak at 0\degr{} and most systems having a mutual inclination lower than 60\degr.
While the PDF is very low above 60\degr{}, it does not go to 0.
We observe a tentative excess of systems around 45\degr{}.

The hierarchical Bayesian framework proposed in \citet{delisle_2026_uncovering} also allows the posterior distribution to  be
derived for the mutual inclination
in individual systems, informed by the observations of the full population.
Figure~\ref{fig:Prat_J_e} (top) shows a scatter plot of this posterior mutual inclination versus the period ratio between the companion in each system.
We see that compact systems tend to have smaller mutual inclinations.
We also plot the eccentricities of both companions as a function of the period ratio (Fig.~\ref{fig:Prat_J_e}, bottom), and observe a similar trend, especially for the outer companions eccentricities.
The inner companions eccentricities have larger uncertainties,
because of typically smaller semimajor axes (hence lower S/Ns).
Overall, this shows that more compact systems tend to be dynamically cooler.

The correlation of the mutual inclination with the compactness of the systems has already been observed on visual triple-star systems by \citet{sterzik_2002_relative,tokovinin_2017_orbit}.
They used the technique of sign-correlation, first proposed by \citet{worley_1967_multiple}, which consists in comparing the apparent rotation direction of both companions in a visual triple systems.
They found a strong correlation between the apparent rotation directions for compact systems, while the directions are uncorrelated for wide systems \citep[see][Fig.~1]{tokovinin_2017_orbit}.
We note that \citet{sterzik_2002_relative} measured the compactness of the systems with the period ratios between orbits, while \citet{tokovinin_2017_orbit} found an even stronger dependence on the outer companion separation.
We tested both, and found a stronger dependence on the period ratios.

To further study this dependence, we split our sample into two approximately equal-size subsets: a compact subset (period ratio below 30) and a wide subset (period ratio above 30), and
applied again the method of \citet{delisle_2026_uncovering} on each subset.
The mutual inclination distributions obtained for both subsets are shown in Fig.~\ref{fig:J_distrib} (center and bottom).
We see that the mutual inclination distribution of the compact subset is strongly peaked at 0\degr{} while
the wide subset has a clear secondary peak around 45\degr{},
and a tentative one at 135\degr{}.
Interestingly, such peaks around 40\degr{} and 140\degr{}
are expected as an outcome of high-eccentricity migration through the ZLK effect \citep[see][]{vonzeipel_1910_lapplication,lidov_1962_evolution,kozai_1962_secular} cycles and tidal dissipation \citep{fabrycky_2007_shrinking}.
These results are confirming, with a much larger sample,
the results obtained by \citet{borkovits_2016_comprehensive}
on the mutual inclination in triple-star systems detected through eclipse timing variations of the inner binary.
\citet{borkovits_2016_comprehensive} could constrain the mutual inclination in 62 triple-star systems and found
a main peak at 0\degr{} as well as a secondary peak close to 40\degr (see their Fig.~15).
They did not detect any system with a mutual inclination larger than 60\degr{} and thus did not find a peak close to 140\degr{}.
The expected peak close to 140\degr{} is therefore tentatively detected with \textit{Gaia} astrometry for the first time.

\subsection{The three-body orbit catalog}
\label{sec:K2table}

We provide in the \textit{Gaia} archive table
\pvptableIII
our \textsc{strict} flag as well as additional statistics for all three-body solutions from \nssMultipleOrbits and \nssMultipleOrbitsSupp (see Appendix~\ref{app:vetstats}).
We additionally provide the Hill criterion (\texttt{hill\_ratio}) from Sect.~\ref{sec:K2stab}
together with the masses (\texttt{mass\_inner}, \texttt{mass\_outer}) used to compute it.
The method for deriving each of these masses are provided in the \texttt{mass\_inner\_origin} and \texttt{mass\_outer\_origin} fields.
The value \texttt{nss\_masses:m2} (or \texttt{nss\_masses\_supp:m2}) means that the mass was provided in the \texttt{nss\_masses} (or \texttt{nss\_masses\_supp}) table,
while the value \texttt{nss\_masses:fluxratio\_lower} (or \texttt{nss\_masses\_supp:fluxratio\_lower}) means that the mass was computed using the primary mass and \texttt{fluxratio\_lower} value from \texttt{nss\_masses} (or \texttt{nss\_masses\_supp}; see Sect.~\ref{sec:K2stab}).

Finally, we provide, in the field \texttt{mutual\_inclination\_posterior},
the posterior distribution for the mutual inclination
of each system passing the \textsc{strict} filters (see Sect.~\ref{sec:mutualinc}).
The \texttt{mutual\_inclination\_posterior} is an array of 180 values providing
the posterior probability density over 1\degr{} bins in the range $[0\degr, 180\degr]$.

\subsection{Joint fits with Gaia RVS radial velocities}
\label{sec:jointRVfit}

In this section we illustrate how the use of \textit{Gaia} Radial Velocity
Spectrometer (RVS) data together
with \textit{Gaia} astrometry can help constrain the true companion masses and fluxes.
Such a combination has been performed in the \textit{Gaia} pipeline, for two-body systems (single companion)
detected both in astrometry and RVS \citep[see][]{DR4-DPACP-216}.
Here we focus on three-body systems.

In many cases, while the astrometry is sensitive to the photocentric motion,
the RVS remains sensitive to the primary star motion (see Appendix~\ref{app:jointRVfit} for more details).
We performed joint fits of the RVS RVs
together with the astrometry using the \texttt{kepmodel} Python package.\footnote{\url{https://gitlab.unige.ch/delisle/kepmodel}}
We always assumed that the RVS follow the primary star motion.
We included in our fit a scaling factor between the photocenter (astrometric) semimajor axis and the primary (RVS) semimajor axis, for all companions.
In the case of a dark companion, the scaling factor should be found close to one (compatible astrometric and RV orbits),
while it should tend to zero for a close to equal-flux companion (much larger amplitude in RV).

We performed purely Keplerian fits and neglected any dynamical interactions between the two companions.
We thus modeled the motion of the primary (and of the photocenter) as a sum of two
Keplerian orbits, one corresponding to the orbit of the inner binary, and the other corresponding to the orbit of the outer companion around the center of mass of the inner binary (Jacobi coordinates).
For the most compact systems, some dynamical effects might be observed over the time span of
the observations, and N-body fits could be valuable and significantly affect the recovered orbital parameters.
However, this goes beyond the scope of this study.

We retrieved the \epochastro time series, filtered, and binned it by transit using the
\texttt{dr4-nss-tools} python package.\footnote{\url{https://www.cosmos.esa.int/web/gaia/dr4-nss-tools}}
This python package reproduces the filtering and binning recipes used in the NSS pipeline
\citep[see \textit{Gaia}~DR4 documentation,\footnote{\url{https://gea.esac.esa.int/archive/documentation/GDR4/}} Sect. 11.1.3.1 "Filtering and binning";][]{2026gdr4.reptE..11A}.
We retrieved the \epochRVS time series from the archive and filtered it by keeping only transits with \texttt{outlier\_status} set to 0.
We adopted the same conventions as in the NSS pipeline for orbital elements
\citep[e.g.,][Appendix A]{Halbwachs2023}.
In particular, the inclination is in the range $[0,\pi/2]$ when the orbital motion of the photocenter
is in the direct sense in the plane of the sky
and in the range $[\pi/2, \pi]$ for a clockwise orbital motion.

\paragraph{Spectroscopic orbit pipeline \texttt{SB1SB1} cross-match}

\begin{figure}
    \centering
    \includegraphics[width=\linewidth]{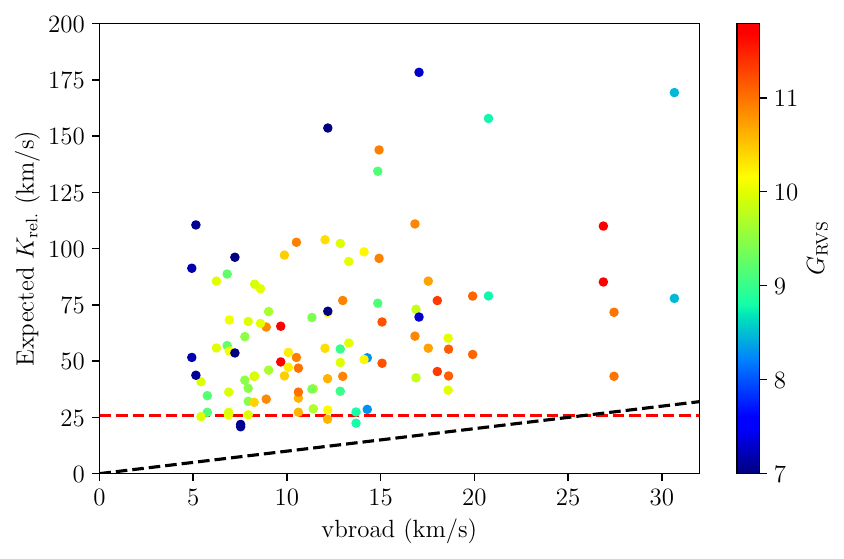}
    \caption{Expected relative RV semi-amplitudes as a function of spectral line broadening for both companions in the 60 three-body systems for which we performed combined astrometry+RVS fits.
    The horizontal dashed red line corresponds to the typical instrumental spectral FWHM (26~km/s). The dashed black line corresponds to the $K_\mathrm{rel.} = \mathrm{vbroad}$ limit.}
    \label{fig:expected_rv_vbroad}
\end{figure}

\begin{table}
  \caption{MCMC priors for joint astrometry-RVS fits.}
  \label{tab:jointfit_priors}
  \centering
  \setlength{\tabcolsep}{1pt}
  \begin{tabular}{llp{4cm}c}
    \hline
    \hline
    par.                    & unit   & description                                      & prior                            \\
    \hline
    $\varpi$                & mas    & parallax                                         & $\mathcal{U}(0, 1000)$           \\
    $\Delta\delta$          & mas    & offset on $\delta$                               & $\mathcal{U}(-100, 100)$         \\
    $\Delta\alpha$          & mas    & offset on $\alpha$                               & $\mathcal{U}(-100, 100)$         \\
    $\mu_\delta$            & mas/yr & proper motion ($\delta$)                         & $\mathcal{U}(-10^5, 10^5)$       \\
    $\mu_\alpha$            & mas/yr & proper motion ($\alpha$)                         & $\mathcal{U}(-10^5, 10^5)$       \\
    $\sigma_\mathrm{astro}$ & mas    & excess noise (astrometry)                        & $\mathcal{TN}(0, 1, [0, 10])$    \\
    $\gamma_\mathrm{RV}$    & km/s   & RV offset                                        & $\mathcal{U}(-10^7, 10^7)$       \\
    $\sigma_\mathrm{RV}$    & km/s   & jitter (RV)                                      & $\mathcal{TN}(0, 10, [0, 100])$  \\
    \hline
    $P$                     & d      & period                                           & $\log\mathcal{U}(1, 10^5)$       \\
    $a_p$                   & AU     & semimajor axis  of the photocenter (astrometry) & $\log\mathcal{U}(10^{-6}, 10^4)$ \\
    $U_0$                   & deg.   & mean argument of latitude at the reference epoch & $\mathcal{U}(0, 360)$            \\
    $e$                     &        & eccentricity                                     & $\mathcal{U}(0, 1)$              \\
    $\omega$                & deg.   & argument of periastron                           & $\mathcal{U}(0, 360)$            \\
    $i$                     & deg.   & inclination                                      & $p(i)\propto\sin(i)$             \\
    $\Omega$                & deg.   & longitude of the node                            & $\mathcal{U}(0, 360)$            \\
    $\alpha_p$              &        & photocenter to primary orbit scale factor        & $\mathcal{U}(10^{-3}, 1)$        \\
    \hline
  \end{tabular}
  \tablefoot{$\mathcal{U}$ stands for uniform, $\log\mathcal{U}$ for log-uniform, and $\mathcal{TN}$ for truncated normal prior.}
\end{table}

\begin{figure}
    \centering
    \includegraphics[width=0.8\linewidth]{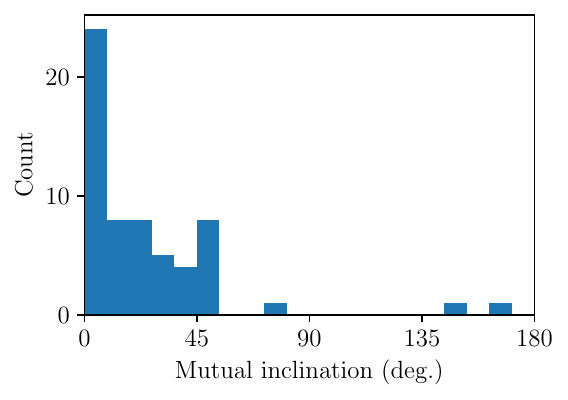}
    \caption{Distribution (histogram) of the mutual inclinations for the 60 three-body systems for which we performed a combined astrometry+RVS fit. The histogram is computed using the median values from the MCMC (the uncertainties are not accounted for).}
    \label{fig:jointfit_hist_J}
\end{figure}

\begin{figure}
    \centering
    \includegraphics[width=\linewidth]{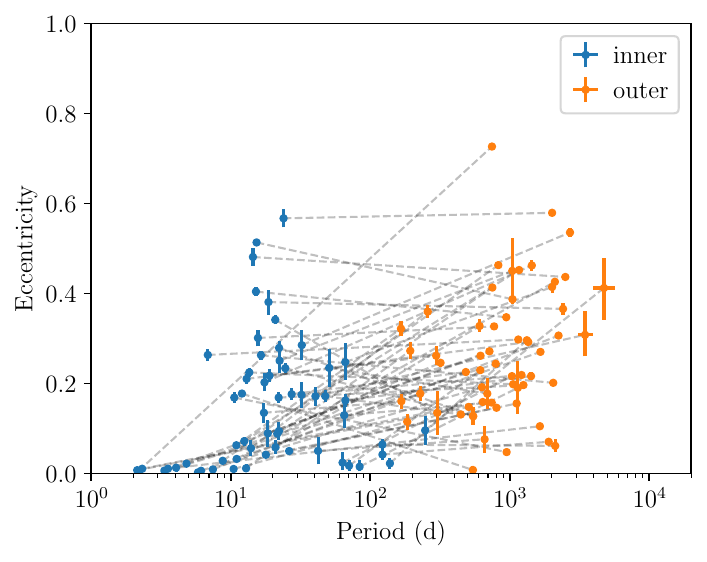}
    \caption{Scatter plots of the period vs. eccentricity for the 60 three-body systems for which we performed a combined astrometry+RVS fit. The median and quantiles at 1$\sigma$ from the MCMC are shown.}
    \label{fig:jointfit_P_e}
\end{figure}

\begin{figure}
    \centering
    \includegraphics[width=\linewidth]{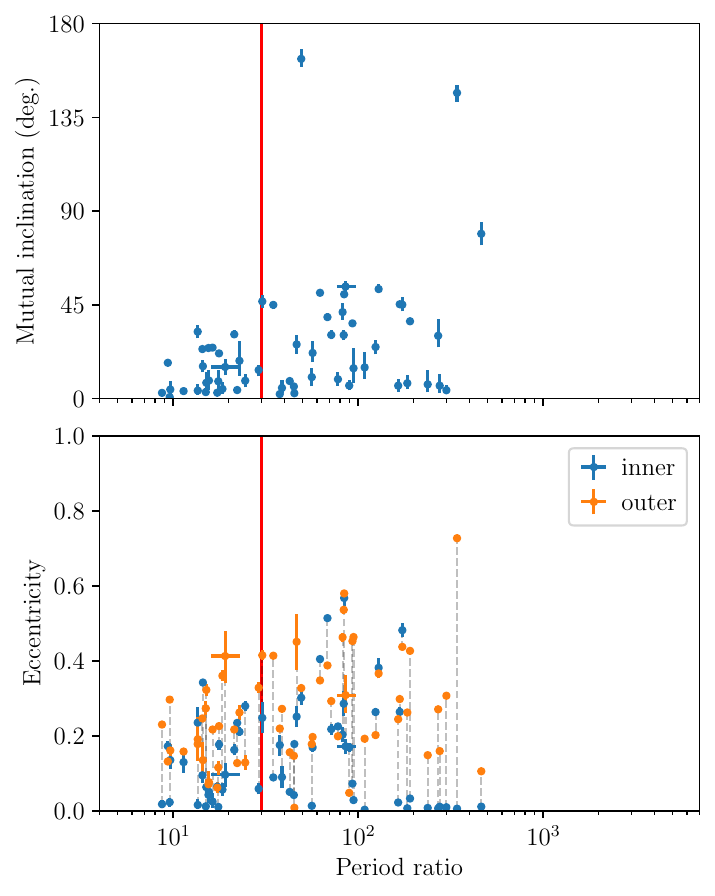}
    \caption{Scatter plots of the period ratio vs. mutual inclination (\textit{top}) and eccentricities (\textit{bottom}) for the 60 three-body systems for which we performed a combined astrometry+RVS fit. The median and quantiles at 1$\sigma$ from the MCMC are shown.}
    \label{fig:jointfit_Prat_J_e}
\end{figure}

\begin{figure}
    \centering
    \includegraphics[width=0.9\linewidth]{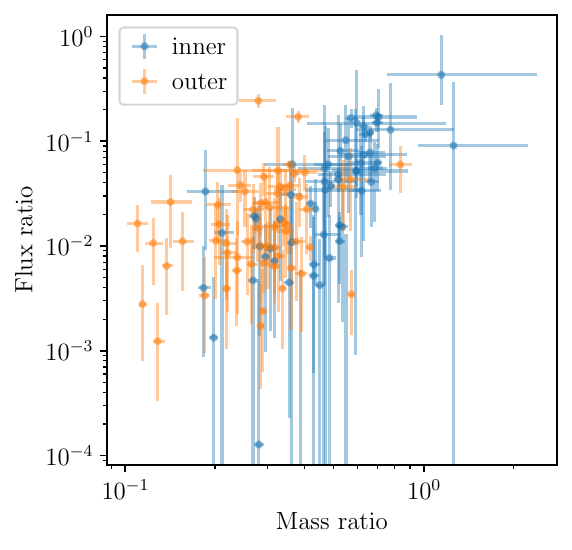}
    \caption{Mass ratio vs. flux ratio estimated for the 60 three-body systems for which we performed a combined astrometry+RVS fit. The median and quantiles at 1$\sigma$ from the MCMC are shown.}
    \label{fig:jointfit_q_fluxratio}
\end{figure}

As mentioned in \citet{DR4-DPACP-223},
60 of the \typeOrbAltMult solutions have also a three-body solution found by the spectroscopic orbit pipeline (solution type \texttt{SB1SB1}).
None of these sources has been detected as an SB2 by the \textit{Gaia} spectroscopic pipeline.
Figure~\ref{fig:expected_rv_vbroad} shows the expected (from the astrometric orbits) relative RV semi-amplitude of both companions with respect to the primary star in each system
as a function of the vbroad and the integrated magnitude over the narrow-band of the \gaia{} RVS instrument ($G_\mathrm{RVS}$) of the stars (see Appendix~\ref{app:jointRVfit} for more details).
For outer companions we accounted for both its motion with respect to the center of mass of the inner binary as well as the motion of the primary star due to the inner companion with respect to the center of mass of the inner binary.
All companions are close to or well above the instrumental spectral full width at half maximum (FWHM) and
we thus assumed that any close to equal-flux companion should have been detected as an SB2. Moreover, given these large relative semi-amplitudes,
the RVS extraction should remain mostly unaffected by a moderately bright companion, and we assumed the RVs follow the primary star motion.
A further vetting of possible SB2 with higher resolution spectrographs would be valuable, notably for the sources whose expected relative RV semi-amplitude is close to the instrumental spectral FWHM.

Following the approach described in \citet{delisle_2022_analytical}, we computed joint periodograms of the astrometry and RV time series together with the associated FAPs and added companions to the model with a period initialized at the highest peak of the periodogram.
We note that the periodogram of \citet{delisle_2022_analytical} implicitly assumes circular orbits, which might lead to a loss of detection power for highly eccentric orbits.
As show in \citet{delisle_2022_analytical}, Fig.~2,
the RVs are much more strongly affected than astrometry by this loss of detection power at high eccentricities.
Indeed, when the eccentricity reaches 1, the fraction of power at the fundamental frequency (orbital period) remains at 80\% for astrometry while it drops to 20\% for RVs.

For all 60 targets both companions were found with a FAP lower than $10^{-8}$ and periods matching the periods found by the astrometric pipeline.
We note that for some systems, the outer period found in RVs alone was underestimated, probably due to a too low S/N.
Only one system (Gaia DR4 4810697730431635072)
showed significant residuals (with a FAP of $3.7\times 10^{-5}$).
However, the additional signal could not be correctly fitted with an additional orbit and seemed to be scan-angle related \citep[see][]{holl_2023_gaia_b}.
We decided not to model this additional signal, and the results for this target should be considered with care.

We then performed a Markov chain Monte Carlo (MCMC) exploration of the parameters
using the \texttt{samsam} Python package\footnote{\url{https://gitlab.unige.ch/delisle/samsam}} in order to better assess the uncertainties and correlations.
The priors are listed in Table~\ref{tab:jointfit_priors}, while posterior samples for all systems are available on the
\texttt{Open Data} module of the \textsc{dace} platform.\footnote{\href{ https://dace.unige.ch/openData/?record=10.82180/dace-2t83mb60}{doi:10.82180/dace-2t83mb60}}

The combination of astrometry with RVs allows one to break the mutual inclination degeneracy,
because the RV evolution is sensitive to the motion orthogonal to the plane of the sky
and thus uniquely determines the absolute orientation of the astrometric orbit.
Figure~\ref{fig:jointfit_hist_J} shows the distribution of mutual inclination we obtain for the 60 targets.
The distribution shows similar features (with less precision given the number of targets) than what we obtained in Fig.~\ref{fig:J_distrib} (top) for the full astrometry-alone sample.

Figure~\ref{fig:jointfit_P_e} shows the results of our fits for the 60 targets in the period - eccentricity plane,
and Fig.~\ref{fig:jointfit_Prat_J_e} shows them in the period ratio - mutual inclination plane as well as the period ratio - eccentricity plane.
We observe the same trends as in Fig.~\ref{fig:Prat_J_e},
more compact systems being dynamically cooler: lower mutual inclinations and lower eccentricities.
In particular, the constraints from RVs allow us to determine the inner companions eccentricities
with much better precision
and to observe the same trend as for outer companions (lower eccentricities for compact systems).

The adjusted scaling factor for the apparent astrometric versus RV orbit size allows the flux ratio of each companion  to
be estimated.
We first generated samples for the primary mass using the estimate and uncertainties from the \nssMasses table.
We then derived from our MCMC samples (plus primary mass samples) the mass of each companion, the mass ratio with respect to the primary, and the flux ratio with respect to the primary.
For outer companions we considered the total inner mass (primary plus inner companion)
and the total inner flux to compute the ratios.
Figure~\ref{fig:jointfit_q_fluxratio} shows the 60 systems in the mass ratio--flux ratio plane.
In Appendix~\ref{app:jointRVfit} we compare the solutions found with our joint fit approach
with the astrometric-only solutions from the \typeOrbAltMult catalog,
and the corresponding companion mass estimates from the \nssMasses{} table,
and find generally a good agreement.

\section{Known systems and showcases}
\label{sec:showcases}

\begin{figure}
    \centering
    \includegraphics[width=\linewidth]{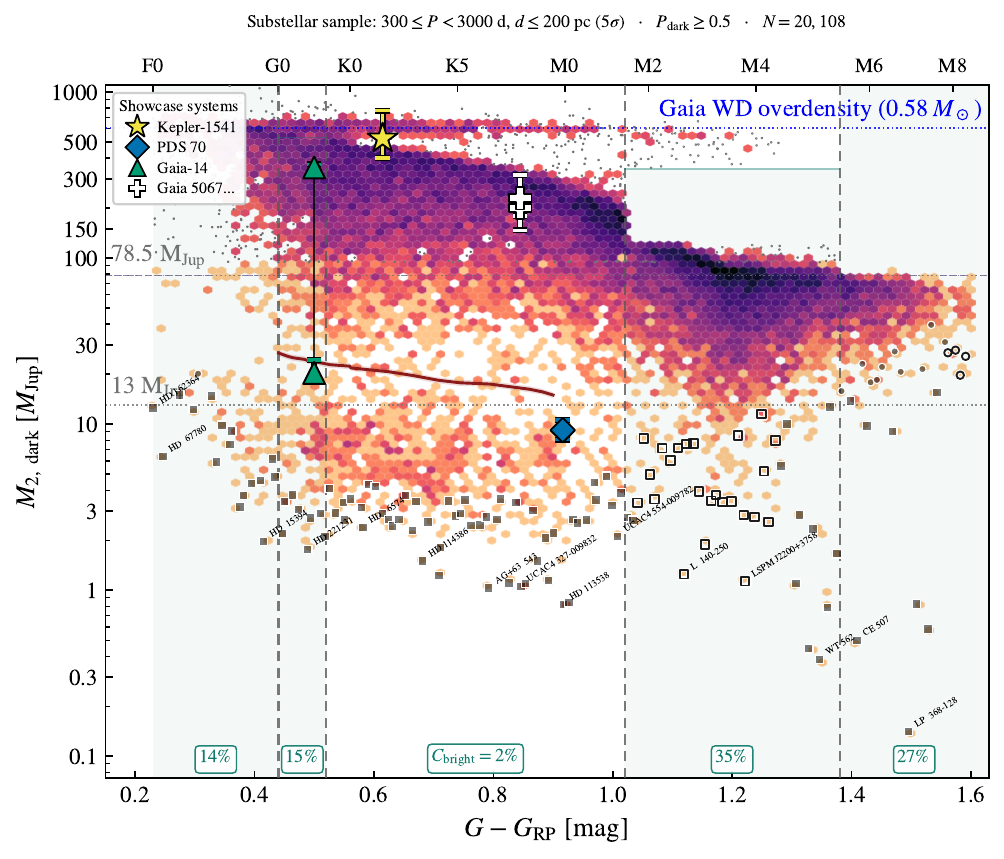}
    \caption{The four showcase systems outside the \textsc{gold}
    sample (colored stars; see the legend) on the dark-companion mass
    ladder of Fig.~\ref{fig:m2ladder}. Error bars show the 16th-84th percentiles of the companion-mass posteriors (Sects.~\ref{sec:kepler1541}--\ref{sec:invalidbd}).
For the two three-body systems
    (\circumpla{} and \invalidbd), both the inner and outer companions
    are shown, joined by a line of the system color.}
    \label{fig:showcase_ladder}
\end{figure}

\begin{figure}
    \centering
    \includegraphics[width=\linewidth]{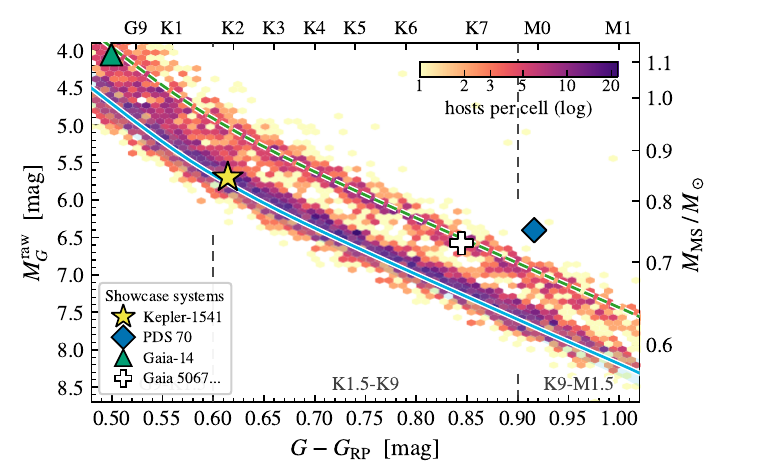}
    \caption{Showcase hosts on the metallicity-conditioned
    CMD described in Sect.~\ref{sec:split}.
    Kepler-1541 lies on the single-star ridge, \invalidbd{} near
    the equal-mass twin sequence, and the young star PDS~70 above it.}
    \label{fig:showcase_cmd}
\end{figure}

We first examine previously known companions and additional companions
to transiting-planet hosts in the \textsc{gold} sample
(Sect.~\ref{sec:known_gold}).
We then present four systems outside
this sample that illustrate the applications and limitations of
our companion characterization: Kepler-1541 (Sect.~\ref{sec:kepler1541}),
PDS~70 (Sect.~\ref{sec:pds70}),
\circumpla{} (Sect.~\ref{sec:circumpla}),
and \invalidbd{} (Sect.~\ref{sec:invalidbd}).
These four systems are shown on the companion-mass diagram and
the metallicity-conditioned CMD in
Figs.~\ref{fig:showcase_ladder} and~\ref{fig:showcase_cmd},
respectively.

We analyzed these four systems with \texttt{kepmodel} \citep{delisle_2022_analytical},
using maximum-likelihood optimization followed by MCMC sampling
with \texttt{samsam}.
For \circumpla{}, and \invalidbd{}, which both are three-body systems,
we analyzed jointly the \dr4 epoch astrometry and \dr4 RVS time series
following the approach described in Sect.~\ref{sec:jointRVfit}.
For Kepler-1541 and PDS~70, we analyzed the \dr4 epoch
astrometry alone, assuming dark companions.
Independent checks are provided by the \textit{Kepler} transit ephemeris for
Kepler-1541 and by HARPS spectra for PDS~70, which exclude a
near-equal-flux stellar companion.
The posterior samples for these four systems are provided on the
\texttt{Open Data} module of the \textsc{dace} platform.\footnote{\href{ https://dace.unige.ch/openData/?record=10.82180/dace-2t83mb60}{doi:10.82180/dace-2t83mb60}}

\subsection{Known planetary systems in the \textsc{gold} sample}
\label{sec:known_gold}

Among the 1\,800 companions of the \textsc{gold} sample
(Sect.~\ref{sec:goldsample}), 646 have a mass below $23.1\,\MJup$
and 566 below $13\,\MJup$.

\paragraph{Previously known companions.}
A cross-match of the \textsc{gold} sources with the
\href{https://exoplanetarchive.ipac.caltech.edu/cgi-bin/TblView/nph-tblView?app=ExoTbls&config=PS}{\textsc{nasa exoplanet archive} \texttt{Planetary Systems} table}
identifies 16 previously known companions
(Table~\ref{tab:known_gold}): 13 below $13\,\MJup$ and three above
$23.1\,\MJup$ (none in between). For these companions, \dr4 astrometry measures
orbital inclinations and resolves the RV mass-$\sin i$ degeneracy.
Two of these systems also host transiting planets, and their \dr4
companions correspond to the outer planets found with RVs:
Kepler-94\,c \citep{Marcy2014}, with $i=112\pm5\degr$, and
TOI-2537\,c \citep{Heidari2025}, with $i=100\pm6\degr$.

\begin{table*}
\caption{Previously known companions and additional astrometric
companions in known planetary systems within the \textsc{gold} sample.}
\label{tab:known_gold}
\centering
\footnotesize
\setlength{\tabcolsep}{3pt}
\begin{tabular}{l c c c c c}
\hline\hline
\noalign{\smallskip}
Name & \gaia\ DR4 \texttt{source\_id} & $P$
     & $M_{2,\mathrm{dark}}$ & $i$ & Status \\
     & & (d) & ($\MJup$) & (\degr) & \\
\noalign{\smallskip}
\hline
\noalign{\smallskip}
HD~113538
 & 6080301367488384896 & $2600\pm1200$ & 0.9
 & $113\pm10$ & Known \\
HD~114386
 & 6166971574132849792 & $977\pm33$ & 1.6
 & $121\pm11$ & Known \\
HD~108341
 & 5842782219960409728 & $1128\pm17$ & 3.0
 & $149\pm14$ & Known \\
BD+63~1405
 & 2160951157908163968 & $1540\pm140$ & 3.1
 & $126\pm14$ & Known \\
HD~73267
 & 5638825939745228544 & $1185\pm44$ & 4.0
 & $94\pm4$ & Known \\
HD~143361
 & 5991331601015519104 & $1076\pm53$ & 4.1
 & $105\pm8$ & Known \\
HD~142022~A
 & 5768159705804908800 & $1810\pm180$ & 5.3
 & $107\pm4$ & Known \\
14~Her
 & 1385293808145621504 & $1731\pm33$ & 7.3
 & $137.7\pm1.7$ & Known \\
HD~147018
 & 5831054382288870912 & $995\pm13$ & 7.4
 & $108.2\pm2.2$ & Known \\
TOI-2537
 & 12320268307415552 & $1416\pm68$ & 7.6
 & $100\pm6$ & Known \\
HD~171238
 & 4048636941542753152 & $1510\pm77$ & 8.3
 & $144\pm6$ & Known \\
Kepler-94
 & 2119602202081351168 & $804\pm14$ & 11.1
 & $112\pm5$ & Known \\
Gaia-4\tablefootmark{a}
 & 1457486023639239296 & $581.3\pm3.5$ & 11.2
 & $121\pm3$ & Known \\
\noalign{\smallskip}
\hline
\noalign{\smallskip}
HIP~105707
 & 1853704144046204032 & $664.5\pm0.7$ & 26.8
 & $130.3\pm1.0$ & Known \\
TYC~4998-437-1
 & 6330529666839726592 & $557.8\pm2.0$ & 37.9
 & $140\pm3$ & Known \\
HD~127506
 & 1480314599451475712 & $2660\pm37$ & 48.1
 & $131.8\pm0.4$ & Known \\
\noalign{\smallskip}
\hline
\noalign{\smallskip}
TOI-1260
 & 1053809778428567680 & $1580\pm160$ & 2.8
 & $88\pm4$ & Additional \\
K2-284
 & 3413793491812093824 & $1680\pm240$ & 6.4
 & $91\pm5$ & Additional \\
TOI-1533
 & 1998672961158273024 & $2290\pm190$ & 9.1
 & $88\pm4$ & Additional \\
TIC~390586021
 & 6181420703109363712 & $827.6\pm9.2$ & 9.9
 & $96\pm3$ & Additional \\
\noalign{\smallskip}
\hline
\end{tabular}
\tablefoot{Known: companions listed in the
\textsc{nasa exoplanet archive} \texttt{ps} table.
Additional: astrometric companions below $13\,\MJup$ around
hosts of known transiting planets, without a counterpart
in this archive cross-match.
\tablefoottext{a}{Gaia-4\,b was identified from a \gaia\ DR3
astrometric orbital solution and confirmed with RVs
\citep{Stefansson2025}; its recovery is therefore not independent
of \gaia.}}
\end{table*}

\paragraph{Additional companions to transiting-planet hosts.}
The remaining 553 companions below $13\,\MJup$ have no counterpart
in this archive cross-match. Four newly discovered planets orbit stars known
to host transiting planets: TOI-1260, K2-284, TOI-1533, and TIC~390586021.
Their astrometric inclinations are all close to $90\degr$
(Table~\ref{tab:known_gold}) and compatible with coplanarity
with the inner planets,  although the unknown difference in the longitudes of the
ascending nodes prevents a determination of their mutual inclinations.

\subsection{Kepler-1541: A white dwarf disguised as a terrestrial planet}
\label{sec:kepler1541}

Kepler-1541 (KOI-4024) illustrates a different configuration,
in which the astrometric companion is identified with the
transiting object itself. The system was reported to host an
Earth-sized planet with an orbital period of
$8.4069\,\mathrm{d}$, based on statistical validation of its
transit signal \citep{Morton2016}.
Its \gaia\ DR4 \texttt{OrbitalAlternative} (K1A0) solution
satisfies our \textsc{strict} selection, with
$P=8.4076\pm0.0019\,\mathrm{d}$ and $i=88.7\pm4.9\degr$,
although the astrometric significance is modest
($a_0/\sigma_{a_0}\simeq2.7$).
The system lies close to the single-star sequence
(Fig.~\ref{fig:showcase_cmd}), with $P_{\rm dark}=0.928$ and
$C_{\rm bright}=0.0044$, favoring a companion that contributes
little to the observed light.
Assuming negligible companion flux and adopting a primary mass
of $M_1=0.813\pm0.025\,M_\odot$ \citep{FultonPetigura2018},
the catalog orbital parameters imply a companion mass
of approximately $0.93\,M_\odot$.
The stellar companion mass and the CMD classification favor
a white dwarf, placing the system among the white-dwarf-mass
companions discussed in Sect.~\ref{sec:massladder} and shown
on the mass ladder (Fig.~\ref{fig:showcase_ladder}).

The astrometry-only maximum-likelihood fit reproduces the catalog
solution, with $e=0.72$, $a_0=124.7\,\mu$as, and
$M_{2,\rm dark}=0.93\,M_\odot$, while the additional noise amplitude
reaches its imposed lower bound. The posterior distributions show
that the eccentricity remains poorly constrained and strongly
correlated with $a_0$, whose distribution has a long tail toward
larger values. The marginal distributions peak near $e=0$ and
$a_0=75.2\,\mu$as, substantially below the maximum-likelihood
estimates. The companion-mass posterior peaks at $0.45\,M_\odot$,
with a median of $M_{2,\rm dark}=0.50^{+0.24}_{-0.12}\,M_\odot$.
The results are summarized in Table~\ref{tab:kepler1541_post};
the orbital and physical parameter distributions are shown in
Fig.~\ref{fig:kepler1541_corner}.

We also computed the predicted transit time near J2017.5 from the \textit{Gaia}-only posterior and compared it with the \textit{Kepler} ephemeris propagated to the same epoch \citep{Gajdos2019}. The mode of the \textit{Gaia} prediction differs from the \textit{Kepler} epoch by only $0.27\,\mathrm{d}$, well within the astrometric uncertainty. The agreement in both period and orbital phase indicates that the \textit{Gaia} astrometric signal and the \textit{Kepler} transits arise from the same companion.

Radial-velocity follow-up observations of \textit{Kepler} targets have also
confirmed white-dwarf companions, notably KOI-74
\citep{Ehrenreich2010} and KOI-256 \citep{Muirhead2013}, the latter
initially reported as a transiting planet candidate. Kepler-1541
illustrates how \textit{Gaia} astrometry can provide an independent mass
constraint and reassess the nature of a statistically validated planet.

\begin{table}
  \caption{Astrometry-only fit of Kepler-1541 (kepmodel maximum-likelihood and MCMC posterior), with the \textit{Kepler} transit light-curve values.}
  \label{tab:kepler1541_post}
  \centering
  \setlength{\tabcolsep}{4pt}
  {\scriptsize
  \begin{tabular}{lcccc}
    \hline
    \hline
     & \multicolumn{3}{c}{\textit{Gaia} DR4 astrometry only} & \textit{Kepler} \\
    Parameter & Max.\ like. & Mode & Median $[16,84]$ & transit LC \\
    \hline
    $\varpi$ (mas) & $2.4001$ & $2.3967$ & $2.3967\,[2.3880,\,2.4053]$ & $\cdots$ \\
    $d$ (pc) & $416.65$ & $417.22$ & $417.24\,[415.74,\,418.76]$ & $\cdots$ \\
    $\Delta\delta$ (mas) & $-0.018$ & $-0.003$ & $-0.007\,[-0.029,\,0.008]$ & $\cdots$ \\
    $\Delta\alpha$ (mas) & $-0.035$ & $-0.010$ & $-0.018\,[-0.046,\,0.001]$ & $\cdots$ \\
    $\mu_\delta$ (mas\,yr$^{-1}$) & $4.064$ & $4.067$ & $4.067\,[4.062,\,4.073]$ & $\cdots$ \\
    $\mu_\alpha$ (mas\,yr$^{-1}$) & $14.390$ & $14.391$ & $14.391\,[14.386,\,14.396]$ & $\cdots$ \\
    $\sigma_\mathrm{astro}$ (mas) & $0.000$ & $0.000$ & $0.006\,[0.002,\,0.013]$ & $\cdots$ \\
    \hline
    \multicolumn{5}{c}{Orbit} \\
    \hline
    $P$ (d) & $8.4076$ & $8.4073$ & $8.4069\,[8.4035,\,8.4097]$ & $8.4069941(22)$ \\
    $a_0$ ($\mu$as) & $124.7$ & $75.2$ & $81.0\,[65.6,\,106.7]$ & $\cdots$ \\
    $U_0$ (deg.) & $198.3$ & $202.0$ & $202.3\,[193.7,\,211.6]$ & $\cdots$ \\
    $T_0^{\ddagger}$ (d) & $7935.32$ & $7934.35$ & $7934.68\,[7934.05,\,7935.70]$ & $7934.0865(78)$ \\
    $e$ & $0.72$ & $0.01$ & $0.40\,[0.13,\,0.70]$ & $\equiv0^{\,\dagger}$ \\
    $\omega$ (deg.) & $256$ & $252$ & $232\,[122,\,268]$ & $\cdots$ \\
    $i$ (deg.) & $88.7$ & $88.5$ & $88.0\,[80.0,\,95.5]$ & $89.97^{\,\dagger}$ \\
    $\Omega$ (deg.) & $51.2$ & $52.6$ & $52.1\,[42.4,\,62.4]$ & $\cdots$ \\
    $f_m$ ($M_\odot$) & $0.265$ & $0.053$ & $0.073\,[0.039,\,0.166]$ & $\cdots$ \\
    $a$ (au) & $0.0974$ & $0.0876$ & $0.0887\,[0.0857,\,0.0937]$ & $\cdots$ \\
    $M_{2,\rm dark}$ ($M_\odot$) & $0.93$ & $0.45$ & $0.50\,[0.38,\,0.74]$ & $\cdots$ \\
    \hline
  \end{tabular}}
\tablefoot{ML fit denotes the maximum-likelihood solution; Mode and
Median refer to the marginal posteriors, with intervals spanning
the 16$^{\rm th}$ to 84$^{\rm th}$ percentiles. The node is folded onto
$\Omega\in[-40\degr,140\degr)$, and $U_0=M_0+\omega$ at J2017.5.
The derived quantities $f_m$, $a$, and $M_{2,\rm dark}$ assume
negligible companion light and $M_1=0.813\pm0.025\,M_\odot$
\citep{FultonPetigura2018}.
The \textit{Kepler} period and ephemeris are from \citet{Gajdos2019};
parentheses indicate $1\sigma$ uncertainties in the last quoted
digits. $^{\ddagger}T_0$ is the companion inferior-conjunction time nearest
J2017.5, expressed in BJD$-2450000$; the \textit{Kepler} ephemeris is propagated over 353 cycles. $^{\dagger}$The DR25 transit fit fixes $e=0$.}
\end{table}

\subsection{An inner planetary companion to PDS 70}
\label{sec:pds70}
PDS~70 is a young K7 weak-line T~Tauri star in the Upper Centaurus-Lupus association, aged
\(5.4\pm1.0\)~Myr \citep{Muller2018}. It hosts a
transition disk whose wide (\(\sim54\)~au) gap separates a compact inner disk from an outer ring, and
two directly imaged, accreting protoplanets --- PDS~70~b \citep{Keppler2018} and PDS~70~c
\citep{Haffert2019} --- orbiting at \(\sim21\) and \(\sim34\)~au.
A third, inner point-like source at \(\sim13\)~au, the candidate
PDS~70~d, remains debated as a protoplanet or a disk feature
\citep{Mesa2019,Christiaens2024,Hammond2025}.
Their orbits and dynamical masses have been refined with VLTI/GRAVITY astrometry
\citep{Wang2021,Trevascus2025}, which also yields a stellar mass
\(M_\star=0.966^{+0.032}_{-0.028}\,M_\odot\) (\citealt{Trevascus2025}, rescaled to the DR4 parallax).

Only the outer-disk geometry is well constrained without orientation priors. The $^{12}$CO velocity field, combined with the identification of the near side in scattered light, establishes clockwise rotation on the sky, with $i=128.3\degr$ ($180\degr-51.7\degr$) and $\Omega=160.4\degr$ \citep{keppler_2019_highly,Hashimoto2012}. The inner disk is only marginally resolved by GRAVITY, leaving its orientation poorly constrained, with $\mathrm{PA}_{\rm in}=166\degr\pm50\degr$, but consistent with alignment with the outer disk \citep{Bohn2022}.

The Gaia DR4 \texttt{OrbitalAlternative} (K1A0) solution for PDS~70
(Gaia DR4 \texttt{6110141563309613056}) places the system at $113.2$~pc and
reveals an inner companion with $P=852\pm24$~d and a photocenter semimajor
axis $a_0=0.129\pm0.019$~mas. The Keplerian model is favored over the
single-star model by $\Delta\mathrm{BIC}=47.8$, and over the best
scan-angle-harmonic alternative by $22.1$. The periodogram FAP is $10^{-9.1}$, and the \texttt{Orbital} solution from the
binary-star pipeline recovers the same orbit. The mass function,
$f_m=5.7\times10^{-7}\,M_\odot$, implies
$M_{2,\rm dark}=8.6\pm1.3\,M_{\rm Jup}$ for the adopted primary mass
$M_1=0.966\pm0.030\,M_\odot$ (symmetrized).
Under the assumption of negligible companion light, this places
the companion in the planetary-mass region of the mass ladder
(Fig.~\ref{fig:showcase_ladder}), at $a=1.76\pm0.04$~au
($15.5$~mas), within the radial extent of the inner disk
\citep{Keppler2018}.

Although its K7 spectral type lies in the range where our CMD classification
is most effective, PDS~70 has not yet reached the main sequence. It lies
above the equal-flux twin sequence (Fig.~\ref{fig:showcase_cmd}), where
the method of Sect.~\ref{sec:split} is not applicable to such a young star.
Its low nominal $P_{\rm dark}=0.04$ therefore cannot be interpreted as
evidence of a luminous companion. The companion's nature must be
established independently of the CMD classification.

The astrometry-only refit yields $P=865\pm26$~d,
$a_0=140^{+20}_{-16}\,\mu$as, and $e=0.39^{+0.22}_{-0.20}$,
with an inclination $i=121.2^{+13.4}_{-10.0}$~deg..
The results are summarized in Table~\ref{tab:PDS70_post};
the orbital and physical parameter distributions are shown in
Fig.~\ref{fig:pds70_corner}.

\begin{figure}
    \centering
    \includegraphics[width=0.8\linewidth]{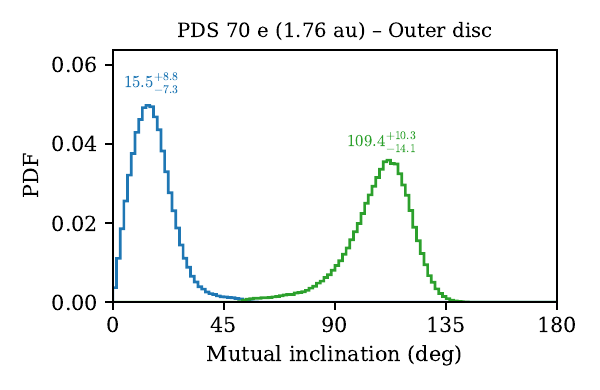}
    \caption{Mutual inclination between the \textit{Gaia} orbit of the inner
    companion and the outer disk of PDS~70 \citep{keppler_2019_highly},
    computed from the astrometric posterior and the uncertainties in the
    disk orientation. The two distributions correspond to the $180\degr$
    ambiguity in the companion's ascending node. Labels give the median
    and the interval between the 16th and 84th percentiles.}
    \label{fig:PDS70_mutual_inc_disk}
\end{figure}

We used the joint posterior samples to compute the mutual inclination
$J$ between the inner orbit and the outer disk, accounting for the
correlations between $i$ and $\Omega$ and sampling the published
uncertainties in the disk orientation \citep{keppler_2019_highly}. Although the outer-disk
orientation is determined, \textit{Gaia} astrometry leaves the ascending node of
the companion ambiguous by $180\degr$. The two possibilities give
$J=15.5^{+8.8}_{-7.3}$ and $109.4^{+10.3}_{-14.1}$~deg.
(Fig.~\ref{fig:PDS70_mutual_inc_disk}). One orientation thus places the
inner orbit at a modest inclination to the outer disk; the alternative
is strongly inclined and remains allowed by the astrometry.

A stellar companion of nearly equal brightness could also produce the observed  small
photocenter orbit. We tested this possibility with
archival HARPS spectra.\footnote{Based on publicly available HARPS data from the ESO archive,
collected under programs 098.C-0739(A), 1101.C-0557(A),
1101.C-0557(D), and 0104.C-0418(C). We gratefully acknowledge
PI~A.-M.~Lagrange and the observing teams for the substantial
effort devoted to preparing and carrying out these observations.}
We recomputed the cross-correlation functions (CCFs) with
\texttt{iCCF},\footnote{\url{https://github.com/j-faria/iCCF}}
using a K6 mask. The \textit{Gaia} posterior predicts the orbital phases at the
HARPS epochs. Under the stellar-binary hypothesis, the 2018 observations
fall near the primary's RV minimum, with a predicted line
separation of about $15$--$20$~km\,s$^{-1}$, whereas the 2020 observations
fall near the line crossing. We therefore compared the median CCF of the
32 spectra obtained in 2018 with that of the 16 spectra obtained in 2020.

\begin{figure*}
    \centering
    \includegraphics[width=0.32\linewidth]{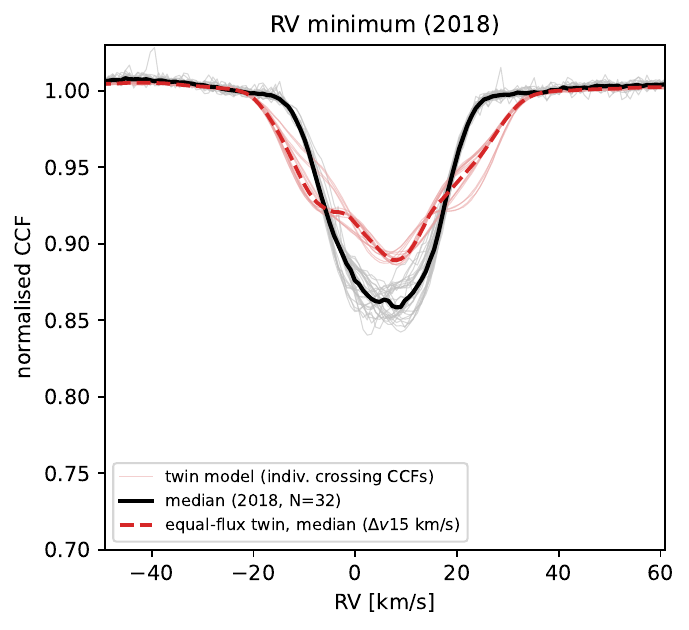}\hfill
    \includegraphics[width=0.32\linewidth]{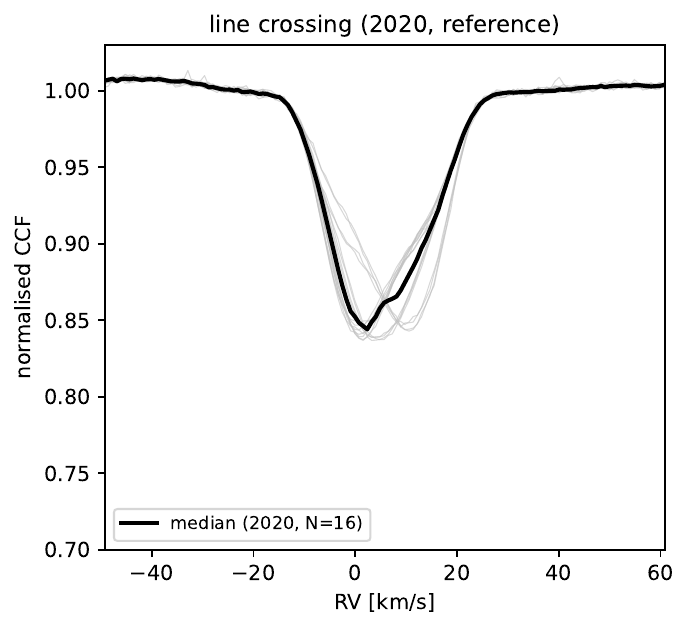}\hfill
    \includegraphics[width=0.32\linewidth]{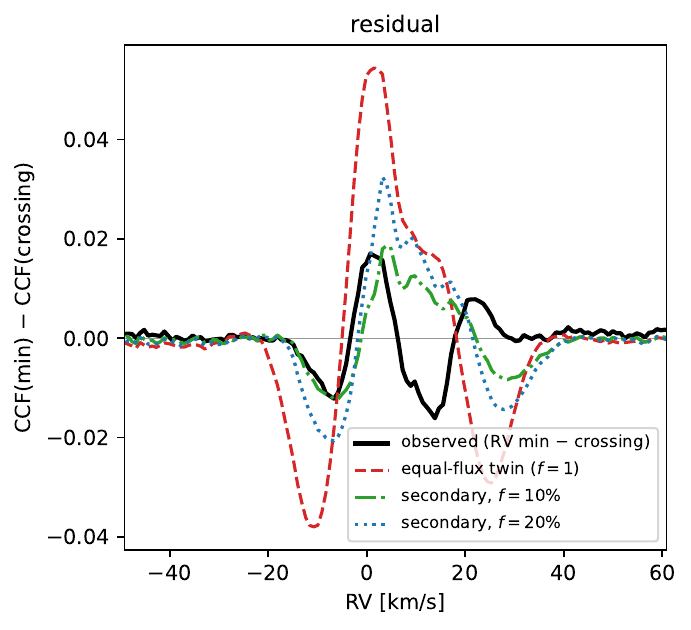}
    \caption{HARPS CCF test of the bright stellar-companion hypothesis for PDS 70.
    \textit{Left:} Median CCF near the predicted RV minimum
    (2018, 32 spectra), compared with the profile expected for an
    equal-flux binary (dashed red). \textit{Center:} Median CCF near the
    predicted line crossing (2020, 16 spectra), used as the reference
    profile. \textit{Right:} Residual after fitting and subtracting the
    reference profile, allowing its velocity, depth, and continuum level
    to vary. The equal-flux model is shown in red; the green dash-dotted
    and blue dotted curves show secondaries with $10\%$ and $20\%$ of the
    primary flux, respectively, with the same spectral type and line
    profile as the primary.}
    \label{fig:pds70_ccf}
\end{figure*}

The median CCF near the crossing provides an empirical reference for the
blended line profile. We fitted the velocity shift, an amplitude (line-depth) scaling, and the continuum level of this fixed-shape template to the median CCF near the velocity minimum before subtracting it.

Apart from a dark companion, only a stellar companion of nearly equal
mass and brightness, whose light largely cancels the photocenter
motion, can reproduce the measured photocenter orbit. The residual
contains structure at the per-cent level, but lacks the secondary
signature expected from such a binary. Assuming the same spectral type
and line profile as the primary, a secondary contributing $20\%$ of the
primary flux would produce a residual approximately twice the observed
amplitude (Fig.~\ref{fig:pds70_ccf}). The HARPS CCF-profiles therefore
exclude this bright stellar-companion interpretation and support the
dark-companion hypothesis.

We therefore identify the inner companion as a planet, PDS~70~e,
with $M_2=9.2^{+1.4}_{-1.1}\,M_{\rm Jup}$. The system thus contains
three confirmed planets, PDS~70~e, b, and c, at semimajor axes of
$1.76\pm0.04$, $20.8$, and $34.1$~au, respectively. Only the inner
planet has a well-determined orbital period, $P=865\pm26$~d;
the estimated periods of b and c are approximately $3.5\times10^4$
and $7.4\times10^4$~d, respectively.

For b and c, we adopted the results of the two-planet fit after the
$N$-body stability selection of \citet{Trevascus2025}, rescaled to
the DR4 distance. This fit does not impose alignment with the disk.
Their dynamical masses are $1.4^{+2.1}_{-1.0}$ and
$6.5^{+4.4}_{-3.8}\,M_{\rm Jup}$, respectively, and the approximate
periods above follow from their semimajor axes and the adopted
masses. These estimates suggest that PDS~70~e is likely the most
massive of the three planets. However, the characterization of
b and c relies on observations covering only a small fraction of
their orbits, and their mass constraints depend strongly on the
stability selection.
The inner planet has a mutual inclination of about $15\degr$
to the outer disk for one of the two allowed node orientations.
PDS~70 illustrates the potential for further discoveries in the
DR4 catalogs and epoch data beyond the main-sequence population
accessible to our CMD classification.

\begin{figure}[h!]
    \centering
    \includegraphics[width=0.95\linewidth]{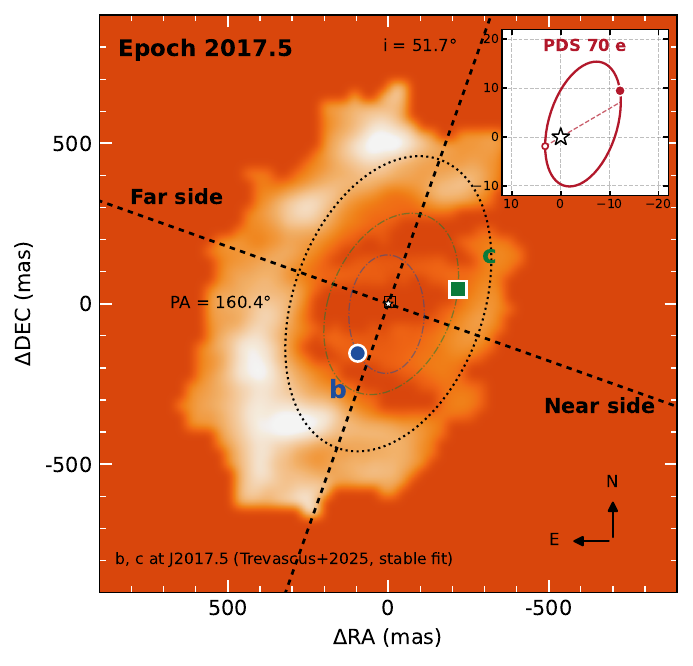}

   \caption{\dr4 \texttt{residual\_image} of PDS~70
\citep{Harrison_inprep}, $r^2$-scaled, S/N$\,\geq15$.
    North is up and east to the left.
For illustration, the dotted ellipse and dashed axes show the
outer-disk geometry adopted from \citet{keppler_2019_highly}:
a ring of radius $\sim54$~au, inclination $i=51.7\degr$,
and major-axis position angle $\mathrm{PA}=160.4\degr$.
The orbit of the \gaia{} detected inner companion PDS~70~e is too small to be represented at scale,
and is shown in the upper right corner.
}
    \label{fig:pds70_diffusepipe}
\end{figure}

The \textit{Gaia} DR4 diffuse-light residual image of PDS~70 \citep[as available in the \dr4 archive table \texttt{residual\_image}; see][]{Harrison_inprep} is shown for illustration in Fig.~\ref{fig:pds70_diffusepipe}. For display, the intensity is multiplied by the squared projected distance from the star to approximately  compensate the $r^{-2}$ stellar-illumination fall-off, an image-enhancement common in scattered-light disk imaging \citep{Avenhaus2018}. The overlaid ellipse and axes adopt the outer-disk geometry measured by \citet{keppler_2019_highly}.

\begin{table}
  \caption{Astrometry-only fit of PDS~70 with \texttt{kepmodel}.}
  \label{tab:PDS70_post}
  \footnotesize
  \centering
  \setlength{\tabcolsep}{4pt}
  \begin{tabular}{lcccc}
    \hline
    \hline
    Parameter & ML fit & Mode & Median & $16$--$84\,\%$ \\
    \hline
    $\varpi$ (mas) & $8.815$ & $8.823$ & $8.823$ & $[8.807,\,8.839]$ \\
    $\Delta\delta$ (mas) & $-0.017$ & $-0.007$ & $-0.006$ & $[-0.041,\,0.032]$ \\
    $\Delta\alpha$ (mas) & $-0.077$ & $-0.023$ & $-0.031$ & $[-0.067,\,-0.005]$ \\
    $\mu_\delta$ (mas/yr) & $-24.112$ & $-24.113$ & $-24.113$ & $[-24.120,\,-24.105]$ \\
    $\mu_\alpha$ (mas/yr) & $-29.581$ & $-29.581$ & $-29.580$ & $[-29.589,\,-29.571]$ \\
    $\sigma_\mathrm{astro}$ ($\mu$as) & $45$ & $51$ & $52$ & $[46,\,58]$ \\
    \hline
    \multicolumn{5}{c}{Orbit}\\
    $P$ (d) & $872$ & $861$ & $865$ & $[839,\,891]$ \\
    $a_0$ ($\mu$as) & $169$ & $136$ & $140$ & $[124,\,160]$ \\
    $U_0$ (deg.) & $49.7$ & $45.7$ & $45.8$ & $[33.4,\,58.3]$ \\
    $e$ & $0.59$ & $0.38$ & $0.39$ & $[0.19,\,0.61]$ \\
    $\omega$ (deg.) & $248$ & $238$ & $211$ & $[157,\,251]$ \\
    $i$ (deg.) & $117.8$ & $118.8$ & $121.2$ & $[111.2,\,134.6]$ \\
    $\Omega$ (deg.) & $169.2$ & $166.8$ & $167.6$ & $[156.3,\,180.4]$ \\
    $f_m$ ($10^{-7}\times M_\odot$) & $12.3$ & $6.2$ & $7.1$ & $[4.9,\,10.8]$ \\
    $a$ (au) & $1.772$ & $1.758$ & $1.761$ & $[1.721,\,1.802]$ \\
    $M_2$ ($M_{\rm Jup}$) & $11.1$ & $9.0$ & $9.2$ & $[8.1,\,10.6]$ \\
    \hline
  \end{tabular}
\tablefoot{ML fit denotes the maximum-likelihood solution; Mode and
Median refer to the marginal posteriors, with intervals spanning
the 16th to 84th percentiles. The node is folded onto
$\Omega\in[75\degr,255\degr)$, and $U_0=M_0+\omega$ at J2017.5.
Here $\omega$ refers to the photocenter orbit; the companion's
argument of periastron differs by $180\degr$.
The derived quantities $f_m$, $a$, and $M_2$ assume negligible
companion light and $M_1=0.966\pm0.030\,M_\odot$
(\citealt{Trevascus2025}, rescaled to the DR4 parallax).}
\end{table}

\subsection{\circumpla{} (\circumplaHD): A $\sim 20 M_J$ circumbinary planet discovery}
\label{sec:circumpla}

\begin{figure}
    \centering
    \includegraphics[height=0.49\linewidth]{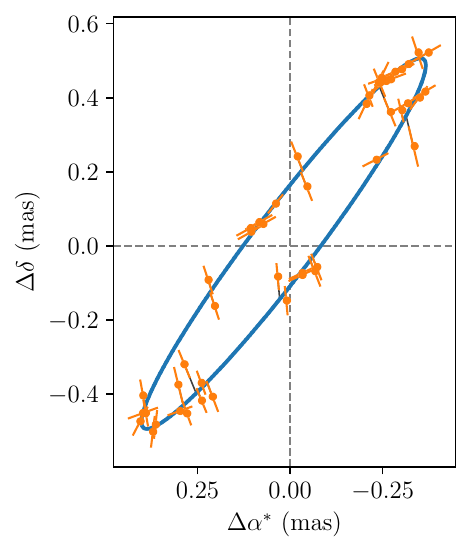}
    \includegraphics[height=0.49\linewidth]{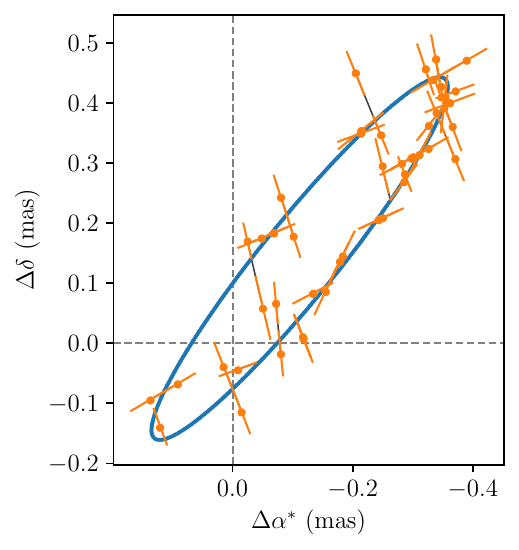}
    \includegraphics[width=0.49\linewidth]{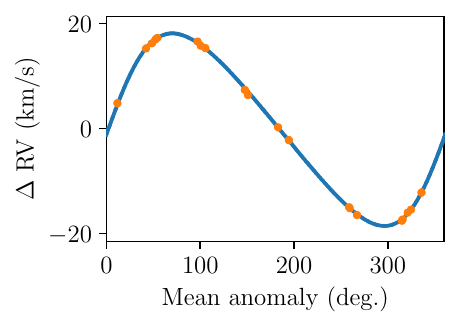}
    \includegraphics[width=0.49\linewidth]{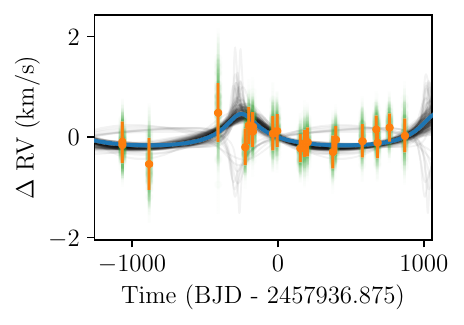}
    \caption{Astrometric (\textit{top}) and RV (\textit{bottom}) orbits of the inner (\textit{left}) and outer (\textit{right}) companions of \circumpla{} (\circumplaid).
    Blue lines correspond to the ML solution of the joint fit, where we only plot the component of the model corresponding to the
    considered companion.
    Orange dots show the residuals from the rest of the model (other companion, etc.), again considering the ML solution.
    The inner companion's RV orbit is phase-folded. We show the full RV time series for the outer companion along with 200 samples from the MCMC, with the model shown as black curves and the residuals as green dots.}
    \label{fig:HD224810_orbits}
\end{figure}

\begin{figure}
    \centering
    \includegraphics[width=0.8\linewidth]{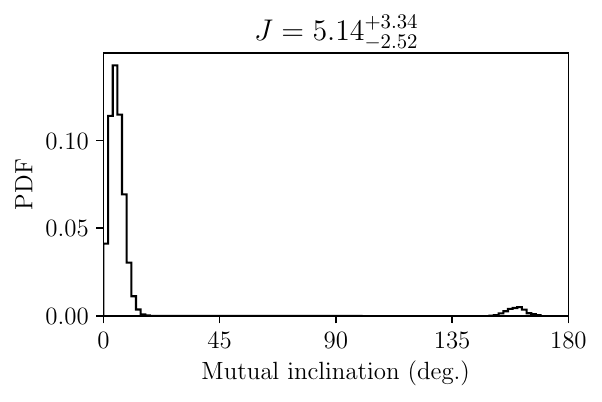}
    \caption{Posterior distribution of the mutual inclination between the two companions of \circumpla{} (\circumplaid).}
    \label{fig:HD224810_mutual_inc}
\end{figure}

\begin{table}
  \caption{MCMC posteriors for \circumpla.{}}
  \label{tab:HD224810_post}
  \centering
  \begin{tabular}{lcl}
    \hline
    \hline
    parameter & median (1$\sigma$ quantiles) & \\
    \hline
    $\varpi$ (mas) & $11.140_{-0.027}^{+0.025}$ & \\
    $\Delta\delta$ (mas) & $-0.264_{-0.106}^{+0.062}$ & \\
    $\Delta\alpha$ (mas) & $0.411_{-0.048}^{+0.085}$ & \\
    $\mu_\delta$ (mas/yr) & $-119.426_{-0.017}^{+0.012}$ & \\
    $\mu_\alpha$ (mas/yr) & $187.968_{-0.012}^{+0.014}$ & \\
    $\sigma_\mathrm{astro}$ (mas) & $0.018_{-0.011}^{+0.012}$ & \\
    $\gamma_\mathrm{RV}$ (km/s) & $-35.668_{-0.089}^{+0.095}$ & \\
    $\sigma_\mathrm{RV}$ (km/s) & $0.091_{-0.064}^{+0.091}$ & \\
    $J$ (deg.) & $5.1_{-2.5}^{+3.3}$ & \tablefootmark{a}\\
    \hline
    \multicolumn{3}{c}{inner orbit}\\
    $P$ (d) & $34.5442_{-0.0030}^{+0.0029}$ & \\
    $a_p$ (AU) & $0.0560_{-0.0013}^{+0.0010}$ & \\
    $U_0$ (deg.) & $254.78_{-0.44}^{+0.47}$ & \\
    $e$ & $0.2000_{-0.0061}^{+0.0059}$ & \\
    $\omega$ (deg.) & $267.3_{-2.4}^{+2.4}$ & \\
    $i$ (deg.) & $98.7_{-1.9}^{+2.1}$ & \\
    $\Omega$ (deg.) & $144.3_{-2.6}^{+2.9}$ & \\
    $\alpha_p$ & $0.970_{-0.026}^{+0.020}$ & \\
    $f_m$ ($M_\odot$) & $0.02149_{-0.00049}^{+0.00057}$ & \tablefootmark{a}\\
    $M$ ($M_\odot$) & $0.335_{-0.014}^{+0.015}$ & \tablefootmark{a}\\
    $f_F$ & $0.0070_{-0.0050}^{+0.0069}$ & \tablefootmark{a}\\
    \hline
    \multicolumn{3}{c}{outer orbit}\\
    $P$ (d) & $1344_{-42}^{+67}$ & \\
    $a_p$ (AU) & $0.0336_{-0.0024}^{+0.0034}$ & \\
    $U_0$ (deg.) & $66.1_{-3.4}^{+3.5}$ & \\
    $e$ & $0.421_{-0.094}^{+0.167}$ & \\
    $\omega$ (deg.) & $5_{-17}^{+25}$ & \\
    $i$ (deg.) & $101.4_{-2.8}^{+2.8}$ & \\
    $\Omega$ (deg.) & $142.3_{-3.5}^{+3.8}$ & \\
    $\alpha_p$ & $0.894_{-0.124}^{+0.077}$ & \\
    $f_m$ ($M_\odot$) & $0.0000041_{-0.0000012}^{+0.0000028}$ & \tablefootmark{a}\\
    $M$ ($M_\odot$) & $0.0194_{-0.0023}^{+0.0038}$ & \tablefootmark{a}\\
    $f_F$ & $0.0015_{-0.0011}^{+0.0023}$ & \tablefootmark{a}\\
    \hline
  \end{tabular}
  \tablefoot{\tablefoottext{a}{Derived quantities.}}
\end{table}

Among the three-body solutions from the \typeOrbAltMult sample, a few have planetary and brown-dwarf companion candidates.
However, disentangling a genuine low-mass dark companion from a close to equal-flux stellar companion is particularly difficult in three-body systems,
where an excess of flux could be attributed to one, the other, or both companions.
We illustrate here how the use of \textit{Gaia} RVS data together with \textit{Gaia} astrometry can help constrain the true companion masses and fluxes.
We used the exact same method as in Sect.~\ref{sec:jointRVfit} to study \circumpla{} (\circumplaHD, \circumplaid).
\circumpla{} is a bright ($\mathrm{Gmag} = 8.83$) solar-type star,
with a mass of $0.987^{+0.071}_{-0.067}$ (according to the \nssMasses table).
The exoplanet pipeline
found a \typeOrbAltMult solution with two companions at 34.5~d and 1353~d.
Assuming both companions to be dark (with respect to the primary star)
they would have masses of about $0.34~M_\odot$ and $0.018~M_\odot$ ($18.7~M_J$).
Both inclinations are close to 90\degr{}, i.e., close to edge-on orbits.

The relative RV semi-amplitude expected between the primary and the inner companion is 73~km/s
(and even more if its mass was underestimated due to a non-negligible brightness),
well above the \textit{Gaia} RVS spectral FWHM of 26~km/s.
The spectral line broadening (vbroad) of the source cannot be determined precisely because it is too small ($<4.5$~km/s).
For the external companion, the relative RV amplitude with respect to the center of mass of the inner binary
is about 23~km/s (or more if it is bright).
The relative RV amplitude of the outer companion with respect to the primary should additionally include the barycentric RV semi-amplitude of the primary
due to the inner companion, which is about 19~km/s.
We thus expect relative RV variation of about 42~km/s for the outer companion (or more if any of the companion is bright).
This is again well above the instrumental spectral FWHM,
which thus justifies our hypothesis that the RVs should follow the primary star motion even in the scenario of bright companions.

The joint astrometry+RVS analysis gives coherent results with the astrometry-only analysis.
We find the same two periods and no additional significant signals.
We explored the parameter space with an MCMC and used the \nssMasses primary star mass estimate and uncertainty (by sampling it),
to derive the two companion masses and flux ratios from our posteriors.
A summary of the posterior samples is given in Table~\ref{tab:HD224810_post}.
We also provide derived parameters: $f_m$ the mass function, $M$ the mass, and $f_F$ the flux ratio,
for each companion, as well as $J$ the mutual inclination between the two orbits.
The astrometric and RV orbits for the two companions are shown in Fig.\ref{fig:HD224810_orbits}.
The posterior for the mutual inclination is shown in Fig.~\ref{fig:HD224810_mutual_inc}.
We find both scaling factors to be preferentially close to one, corresponding to small flux ratios (see Table~\ref{tab:HD224810_post} and Appendix~\ref{app:K2corner}).
The masses we obtain are thus very similar to the estimates assuming dark companions.
The RV orbit is very well constrained for the inner M-dwarf companion (see Fig.~\ref{fig:HD224810_orbits}, bottom left).
The amplitude being compatible with the astrometric orbit, the fitted scaling factor is constrained to be very close to one.
For the outer companion, the RV orbit is poorly constrained (see Fig.~\ref{fig:HD224810_orbits}, bottom right).
However, the RV data allow us to rule out a much larger RV amplitude, which is enough to rule out a bright companion.
We note that a small fractions of the posteriors have the RV orbit flipped vertically,
which corresponds to the degeneracy for the orientation of the orbit in astrometry.
However, we see that one orientation is significantly favored by the RVs.
This reflects in the  mutual inclination posteriors (see Fig.~\ref{fig:HD224810_mutual_inc}),
where we see two modes: a strong mode at zero, and a weak mode around 160\degr.

Interestingly this source is over-luminous compared to the main sequence and lies very close to the twin sequence in the CMD (see Fig.~\ref{fig:showcase_cmd}).
However, the primary star is metal-rich, with a \textit{Gaia} DR4 GSP-Spec metallicity of $0.1470_{-0.0086}^{+0.0131}$.
Moreover, the GSP-Spec $\log g$ of $4.2108_{-0.0040}^{+0.0048}$ puts it in the subgiant regime.
Finally, we note that \citet{jenkins_2011_chromospheric} obtained a FEROS \citep{Kaufer1999} spectrum
of this source, and did not identify it as an SB2, and found a $v\sin i$ of 2.1~km/s.
They also obtained a $\log R'_\mathrm{HK}$ of -5.1 coherently with the subgiant hypothesis.

Overall, these results confirm the scenario of a $\sim 20~M_J$ circumbinary planet around a solar-type star and a M-dwarf binary, and on a coplanar orbit with high probability.
This planet was therefore named \circumpla{}~b and included in the list of confirmed exoplanets from \dr4 \citep{DR4-DPACP-292}.

\subsection{\invalidbd: A triple star system mimicking a circumbinary brown dwarf}
\label{sec:invalidbd}

\begin{figure}
    \centering
    \includegraphics[height=0.4\linewidth]{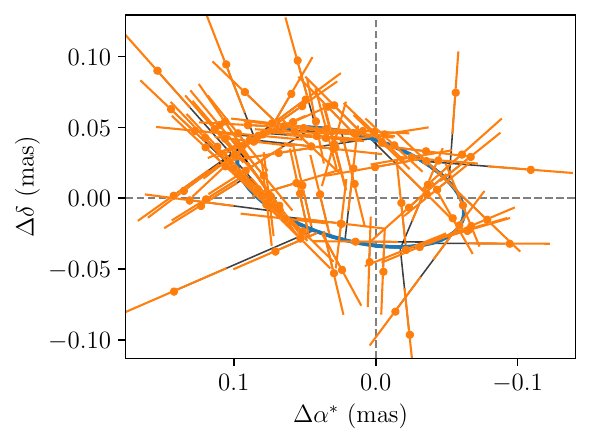}
    \includegraphics[height=0.485\linewidth]{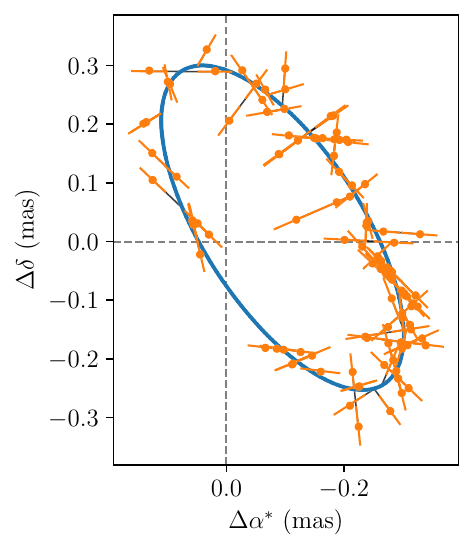}
    \includegraphics[width=0.49\linewidth]{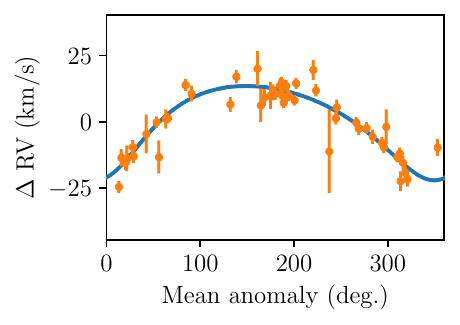}
    \includegraphics[width=0.49\linewidth]{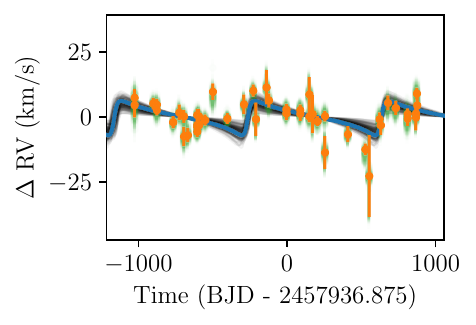}
    \caption{Same as Fig.~\ref{fig:HD224810_orbits} but for \invalidbd.}
    \label{fig:5067447679929532032_orbits}
\end{figure}

\begin{figure}
    \centering
    \includegraphics[width=0.8\linewidth]{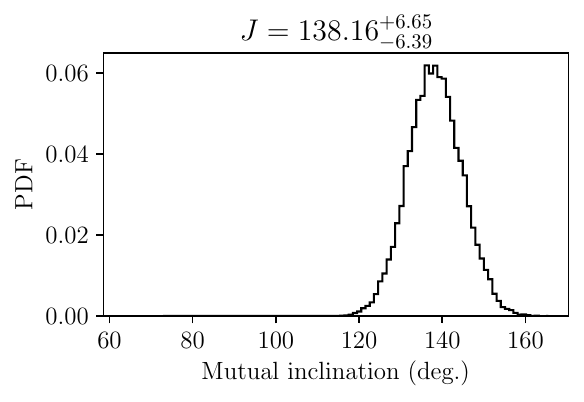}
    \caption{Same as Fig.~\ref{fig:HD224810_mutual_inc} but for \invalidbd.}
    \label{fig:5067447679929532032_mutual_inc}
\end{figure}

\begin{table}
  \caption{MCMC posteriors for 5067447679929532032.}
  \label{tab:5067447679929532032_post}
  \centering
  \begin{tabular}{lcl}
    \hline
    \hline
    parameter & median (1$\sigma$ quantiles) & \\
    \hline
    $\varpi$ (mas) & $6.046_{-0.010}^{+0.010}$ & \\
    $\Delta\delta$ (mas) & $-0.005_{-0.033}^{+0.031}$ & \\
    $\Delta\alpha$ (mas) & $0.144_{-0.025}^{+0.027}$ & \\
    $\mu_\delta$ (mas/yr) & $-26.3094_{-0.0049}^{+0.0049}$ & \\
    $\mu_\alpha$ (mas/yr) & $-14.6061_{-0.0042}^{+0.0041}$ & \\
    $\sigma_\mathrm{astro}$ (mas) & $0.0253_{-0.0044}^{+0.0045}$ & \\
    $\gamma_\mathrm{RV}$ (km/s) & $-9.36_{-0.73}^{+0.77}$ & \\
    $\sigma_\mathrm{RV}$ (km/s) & $3.11_{-0.69}^{+0.75}$ & \\
    $J$ (deg.) & $138.2_{-6.4}^{+6.7}$ & \tablefootmark{a}\\
    \hline
    \multicolumn{3}{c}{inner orbit}\\
    $P$ (d) & $10.1102_{-0.0015}^{+0.0014}$ & \\
    $a_p$ (AU) & $0.0132_{-0.0014}^{+0.0014}$ & \\
    $U_0$ (deg.) & $-1.9_{-3.3}^{+3.4}$ & \\
    $e$ & $0.231_{-0.055}^{+0.055}$ & \\
    $\omega$ (deg.) & $200_{-17}^{+17}$ & \\
    $i$ (deg.) & $117.9_{-7.6}^{+8.5}$ & \\
    $\Omega$ (deg.) & $74.7_{-6.9}^{+6.7}$ & \\
    $\alpha_p$ & $0.76_{-0.12}^{+0.12}$ & \\
    $f_m$ ($M_\odot$) & $0.0070_{-0.0017}^{+0.0026}$ & \tablefootmark{a}\\
    $M$ ($M_\odot$) & $0.191_{-0.020}^{+0.026}$ & \tablefootmark{a}\\
    $f_F$ & $0.023_{-0.028}^{+0.035}$ & \tablefootmark{a}\\
    \hline
    \multicolumn{3}{c}{outer orbit}\\
    $P$ (d) & $894.1_{-5.9}^{+6.0}$ & \\
    $a_p$ (AU) & $0.0722_{-0.0049}^{+0.0056}$ & \\
    $U_0$ (deg.) & $12.1_{-1.9}^{+1.8}$ & \\
    $e$ & $0.695_{-0.048}^{+0.045}$ & \\
    $\omega$ (deg.) & $265.1_{-4.1}^{+3.9}$ & \\
    $i$ (deg.) & $72.4_{-1.9}^{+1.9}$ & \\
    $\Omega$ (deg.) & $211.3_{-2.2}^{+2.1}$ & \\
    $\alpha_p$ & $0.208_{-0.053}^{+0.111}$ & \\
    $f_m$ ($M_\odot$) & $0.0071_{-0.0049}^{+0.0090}$ & \tablefootmark{a}\\
    $M$ ($M_\odot$) & $0.219_{-0.079}^{+0.083}$ & \tablefootmark{a}\\
    $f_F$ & $0.166_{-0.074}^{+0.076}$ & \tablefootmark{a}\\
    \hline
  \end{tabular}
  \tablefoot{\tablefoottext{a}{Derived quantities.}}
\end{table}

We analyzed the \invalidbd{} system using the same technique.
Assuming dark companions, the system would consist in a $0.8~M_\odot$ primary (Gmag 12.67),
orbited by a $0.16~M_\odot$ M-dwarf inner companion at 10.11~d,
and a $44~M_J$ ($0.042~M_\odot$) brown-dwarf companion at 894~d.
The expected relative velocity semi-amplitudes are 96~km/s for the inner companion and 30~km/s (outer vs. center of mass of inner pair) + 16~km/s (primary vs. center of mass of inner pair) for the outer companion.
The vbroad is estimated at 20~km/s but the source is considered too faint for a reliable estimate,
with a $G_\mathrm{RVS}$ of 11.5 (above the 11 threshold).

Table~\ref{tab:5067447679929532032_post} provides a summary of the posterior parameters for this source.
The astrometric and RV orbits for the two companions are shown in Fig.~\ref{fig:5067447679929532032_orbits}.
The posterior for the mutual inclination is shown in Fig.~\ref{fig:5067447679929532032_mutual_inc}.

Contrarily to the previous case, we do observe an apparently larger semimajor axis in RV than in astrometry
for both companions, indicating non-negligible flux ratios (Table~\ref{tab:5067447679929532032_post} and Appendix~\ref{app:K2corner}).
We find a mass of $0.19_{-0.02}^{+0.03}~M_\odot$ for the inner companion, in agreement with the \nssMasses table
(and significantly larger than the dark-companion mass estimate).
The mass increase is more spectacular for the outer companion, for which
our mass estimate is $0.22\pm 0.08~M_\odot$ instead of $0.042~M_\odot$.
Indeed, the RV time series (Fig.~\ref{fig:5067447679929532032_orbits}, bottom right)
does provide a significant constrain on the primary RV semi-amplitude, which is found to be a factor of $\sim 5$
larger than the amplitude expected from astrometry.

The mutual inclination of this very spread system (period ratio of 88) is also well constrained at $138\pm 7\degr$.
This misaligned retrograde configuration is typical of the tentative mode in the mutual inclination distribution of spread systems,
which is also probably related to the ZLK effect (Fig.~\ref{fig:J_distrib}).

Therefore, while the astrometry-only solution for this system was compatible with a circumbinary brown dwarf,
the joint astrometry-RVS analysis shows this system to be a triple star system.
The $0.8~M_\odot$ K-dwarf primary is orbited by two M dwarfs of $0.19~M_\odot$ and $0.22~M_\odot$
at 10~d and 894~d, respectively, and on a misaligned retrograde configuration.

\section{Conclusions}
\label{sec:conclusions}

We have used the \dr4 exoplanet-pipeline solutions
\citep{DR4-DPACP-223} to investigate the transition from giant
planets through brown dwarfs to stellar companions, and the
orbital architectures of unresolved multiple systems.
To facilitate further studies, we provide
statistics and validation criteria
for all $150\,059$ sources in the merged catalog.
These statistics allow orbital solutions to be compared with
alternative models, including those describing accelerations
and scan-angle-dependent signals. Our \textsc{strict} selections
illustrate their use in suppressing concentrations associated
with spurious solutions while leaving the broader catalog
available for other selections and joint analyses.

For single-Keplerian systems with hosts close to the main
sequence, we have developed an empirical CMD classification
that addresses a central ambiguity of astrometric companion
searches: a small photocentric orbit can arise from either
a faint low-mass companion or a bright near-equal-mass binary.
Accounting for spectroscopic metallicity substantially improves
their separation, particularly among G9-M1.5 hosts.
The delivered membership probabilities ($P_{\rm dark}$),
model-predicted contamination estimates ($C_{\rm bright}$),
and host and companion parameters provide the community
with the information needed to select samples for different
scientific objectives. Their applicability is explicitly
limited where stellar evolution or the metallicity spread
precludes a clear separation of the CMD populations.

The \textit{Gaia}-ASOI and \textit{Gaia}-BDASOI catalogs contain
$1\,016$ candidates below $30\,\MJup$ and
$2\,092$ between $30$ and $100\,\MJup$,
respectively, selected using both orbital-quality and
companion-classification criteria. These mass intervals
organize the candidate lists without defining physical
formation boundaries. The \textit{Gaia}-ASOI candidates also
contribute to the \dr4 exoplanet candidate catalog
\citep{DR4-DPACP-292}. The accompanying parameters and
selection flags allow users to revisit these classifications
as additional observations become available.

The more restrictive \textsc{gold} sample contains
$1\,800$ companions with
$M_{2,\rm dark}<120\,\MJup$ around G9-M1.5 hosts within
200~pc, over $300\leq P<3000$~d. It combines
\textsc{strict} orbital selection, spectroscopic metallicities,
and the requirements $P_{\rm dark}\geq0.9$ and
$C_{\rm bright}<0.1$.
With $646$ companions below $23.1\,\MJup$ (566 below $13\,\MJup$),
this sample brings hundreds of planetary-mass companions
into a common astrometric analysis of the brown-dwarf desert.
The companion-mass distribution shows a broad desert floor at
approximately $15$--$35\,\MJup$, with a density minimum near
$20\,\MJup$. Within this floor, host metallicity changes at
$23.1\pm1.2\,\MJup$: hosts of lower-mass companions are
significantly more metal-rich. These hosts remain metal-rich up to
the transition, without the decline above $4$--$10\,\MJup$ reported
from RV surveys. This step most likely reflects a change in the dominant formation
process, although the two populations overlap in companion mass.

Across G0--K9 hosts, the density minimum follows a characteristic mass
ratio $q_{\rm dip}\simeq0.024$, consistent with the broader depleted
interval reported by \citet{Zhang2025} for a microlensing sample
dominated by M dwarfs. Around later M dwarfs, our CMD classification is
not reliable with \dr4 data alone.
At higher masses, a concentration near
$M_{2,\rm dark}\simeq0.58\,\Msun$, with little photometric
excess, identifies $2\,625$ white-dwarf-companion
candidates, which are flagged in the catalog.

For the $730$ \textsc{strict} two-Keplerian
solutions, we inferred the mutual-inclination distribution
using the hierarchical Bayesian approach of
\citet{delisle_2026_uncovering}, accounting for the ambiguity
in astrometric orbital orientations.
The inferred distribution favors alignment, particularly
at low period ratios. Systems with period
ratios below 30 are more closely aligned and
typically have lower eccentricities for both companions.
At higher period ratios, the distribution shows a secondary
peak near $45^\circ$ and a tentative feature near $135^\circ$,
with both peaks possibly related to the ZLK effect.
These results extend the study of orbital alignment to
hundreds of unresolved systems and provide new constraints
on the dynamical evolution of triples.

We performed joint fits of \gaia\ epoch astrometry and RVS velocities
for the $60$ systems with two-Keplerian solutions in both
astrometry and RVs. These fits refine the orbital
parameters and constrain the orbital orientations, companion masses,
and flux ratios. They also resolve the mutual-inclination degeneracy.
The resulting mutual-inclination distribution is consistent with
that inferred for the full two-Keplerian sample through the
hierarchical Bayesian analysis.

Within the \textsc{gold} sample, \dr4 recovers 16 companions listed in
the NASA Exoplanet Archive and measures their orbital inclinations,
resolving the RV $m\sin i$ degeneracy. It also reveals
four new giant planets around stars known to host transiting planets,
TOI-1260, K2-284, TOI-1533, and TIC~390586021, with inclinations close
to $90\degr$, compatible with coplanarity with the inner planets.

The four systems analyzed individually in Sect.~\ref{sec:showcases} illustrate
how detailed analysis of the epoch data can establish the nature
of individual companions and extend the scope of the population
diagnostics. For Kepler-1541, previously reported to host a
statistically validated Earth-sized planet, \textit{Gaia} instead reveals
a companion of stellar mass. The agreement with the \textit{Kepler} signal
in both period and orbital phase associates the astrometric
companion with the transits, while its mass and the CMD
classification favor a white dwarf.

In PDS~70, we identify a new inner planet, PDS~70~e, with a mass
of $9.2^{+1.4}_{-1.1}\,M_{\rm Jup}$, a semimajor axis of
$1.76\pm0.04$~au, and a period of $865\pm26$~d. This young system
lies outside the main-sequence regime in which our CMD
classification applies. Archival HARPS spectra provide the
additional evidence needed to reject the near-equal-brightness
stellar-binary interpretation. PDS~70 thus hosts three confirmed
planets. The inner orbit admits a mutual inclination of about
$15\degr$ to the outer disk, although the alternative node
orientation remains allowed.

The other two showcases demonstrate the value of combining
astrometry and RVs in multiple systems.
For \circumpla{} (\circumplaid) and \invalidbd{},
our joint fits distinguish two
different configurations. The former hosts a likely nearly
coplanar $\sim$20$\,\MJup$ circumbinary planet, whereas the latter
is a mutually inclined triple-star system whose luminous outer
companion mimics the astrometric signal of a circumbinary brown dwarf.
Such combined analyses are particularly valuable when integrated
photometry cannot assign a flux excess uniquely to either
companion.

These population studies and individual discoveries demonstrate
the scientific reach of the \dr4 astrometric solutions, and the
delivered diagnostics, candidate lists, and analysis notebooks
support their further exploitation. Intrinsic occurrence
measurements require completeness analyses that account for
orbital selection, companion classification, and the availability
of spectroscopic metallicities. Additional spectroscopy will be
particularly valuable for M-dwarf hosts and for stars outside
the domain of the CMD classification. Radial-velocity monitoring
can test ambiguous classifications and improve the eccentricities
of the lowest-mass companions in the \textsc{gold} sample.
For accessible companions, imaging and interferometric astrometry
can further constrain their nature and extend the orbital time
baseline. These complementary observations will improve
measurements of companion masses and three-dimensional system
architectures across the diverse systems revealed by \dr4.

\begin{acknowledgements}
This work presents results from the European Space Agency (ESA) space mission {\it Gaia}. {\it Gaia} data are being processed by the {\it Gaia} Data Processing and Analysis Consortium (DPAC). Funding for the DPAC is provided by national institutions, in particular the institutions participating in the {\it Gaia} Multilateral Agreement (MLA). The {\it Gaia} mission website is \url{https://www.cosmos.esa.int/gaia}. The {\it Gaia} archive website is \url{https://archives.esac.esa.int/gaia}. The detailed list of acknowledgements for the {\it Gaia} mission and data processing can be found in \citet{DR4-DPACP-297} and at \url{https://gea.esac.esa.int/archive/documentation/GDR4/Miscellaneous/sec_acknowl}. Instructions for how to acknowledge the use of {\it Gaia} data are given at \url{https://www.cosmos.esa.int/web/gaia-users/credits}.
This work has been carried out within the framework of the National Center of Competence in Research PlanetS supported by the Swiss National Science Foundation under grants $51NF40\_182901$ and $51NF40\_205606$. The authors also acknowledge financial support from the SNSF through the MINT project under grant $200020\_205010$.
\end{acknowledgements}

\appendix
\nolinenumbers

\section{Additional orbit-quality statistics}
\label{app:vetstats}

\subsection{Tables and identification of the orbital solutions}
\label{app:vet-scope}

The additional tables follow the merged Original and
Supplementary sample defined in Sect.~\ref{sec:dr4pipeline},
with one entry per source. They are organized by orbital
model:
\begin{itemize}
\item \texttt{nss\_orbital\_alternative\_\allowbreak validation\_criteria\_k1\_a0}
for single-Keplerian solutions without acceleration;
\item \texttt{nss\_orbital\_alternative\_\allowbreak validation\_criteria\_k1\_a23}
for single-Keplerian solutions with acceleration or jerk;
\item \texttt{nss\_orbital\_alternative\_\allowbreak validation\_criteria\_k2\_a0}
for two-Keplerian solutions.
\end{itemize}

Each entry includes \texttt{source\_id},
\texttt{solution\_type}, \texttt{model\_type} (the fitted model: K1A0, K1A2, K1A3 or K2A0), and \texttt{solution\_origin}.
The last column gives the archive table holding the
solution (\nssTwoBodyOrbit, \nssTwoBodyOrbitSupp, \nssMultipleOrbits or
\nssMultipleOrbitsSupp), and hence the Original or Supplementary
processing run. To retrieve the corresponding orbital
elements, one first selects the archive table associated with
the solution type and processing run
(e.g.,\ \nssTwoBodyOrbit, Table~\ref{tab:modelmap}), and matches it with the additional table (e.g.,\ \pvptableI) on
\texttt{source\_id} and \texttt{solution\_type}.
Using \texttt{source\_id} alone across both runs can return
two solutions for the same source.
The statistics provided here refer to the solution
identified by these three columns.

\subsection{Additional statistical diagnostics}
\label{app:vet-diagnostics}

The tables provide statistics from models that have been evaluated
during processing, allowing users to define
selection criteria beyond those adopted in this paper.
The full list of models evaluated during processing, with their number of parameters
are discussed in \citet{DR4-DPACP-223}.
Table~\ref{tab:diagnostics} summarizes the principal fields.

The BIC differences use the convention
\begin{equation}
\Delta\mathrm{BIC}
=
\mathrm{BIC}_{\rm alternative}
-
\mathrm{BIC}_{\rm adopted}.
\end{equation}
When several alternative models are included in a comparison,
we used the one with the lowest BIC.
Positive $\Delta\mathrm{BIC}$ values favor the adopted solution.
The comparison models are specified in
Table~\ref{tab:diagnostics}: they test the need for Keplerian,
acceleration, or jerk terms, and the effect of including
scan-angle harmonics.

The scan-angle diagnostics also measure changes in the
orbital parameters when a third scan-angle harmonic is
included in the fit. For Keplerian component $j$, the
frequency shift is
\begin{equation}
\Delta\nu_{{\rm H3},j}
=
\left|
\frac{1}{P_j}
-
\frac{1}{P_{{\rm H3},j}}
\right|,
\label{eq:dfreqh3}
\end{equation}
where $P_j$ is the adopted orbital period and
$P_{{\rm H3},j}$ its value in the fit including the harmonic.
The corresponding harmonic amplitude and photocenter
semimajor axis are also supplied, with their formal
uncertainties. Comparing the latter with the published
semimajor axis shows how the inferred orbital amplitude
changes when scan-angle terms are included.
Together with the BIC differences, these quantities help
identify solutions that may be affected by scan-angle
signals. Missing values indicate that this comparison
was unavailable.

The periodogram fields give the period and FAP of the detected peak. However, that period does not necessarily match the final orbital period after model fitting.
FAPs are stored as $\log_{10}\mathrm{FAP}$.
The reduced $\chi^2$ values describe the residual scatter
without and with the fitted jitter term.

\begin{table*}[t]
\caption{Additional orbit-quality statistics.}
\label{tab:diagnostics}
\centering
\small
\setlength{\tabcolsep}{4pt}
\begin{tabular}{
p{0.34\textwidth}
p{0.48\textwidth}
p{0.10\textwidth}}
\hline\hline
Field & Definition & Families \\
\hline
\texttt{dbic\_k0}
& BIC difference relative to the best model without
  a Keplerian, including tested acceleration and
  scan-angle terms.
& All \\

\texttt{dbic\_k1}
& BIC difference relative to the best single-Keplerian
  model, including tested acceleration and scan-angle terms.
& K1A0, K2A0 \\

\texttt{dbic\_k1\_hp}
& BIC difference relative to the best single-Keplerian
  model containing scan-angle harmonics.
& All \\

\texttt{dbic\_k2\_hp}
& BIC difference relative to the best two-Keplerian
  model containing scan-angle harmonics.
& K2A0 \\

\texttt{dbic\_k1\_a0\_h0}
& BIC difference relative to the single-Keplerian model
  without acceleration or scan-angle terms.
& K1A2/K1A3 \\

\texttt{dbic\_k1\_a2\_h0}
& BIC difference relative to the single-Keplerian model
  with acceleration and without scan-angle terms.
& K1A2/K1A3 \\
\hline
\texttt{periodogram\_period}
& Period of the first detected periodogram peak (d).
& All \\

\texttt{periodogram\_log10fap}
& $\log_{10}\mathrm{FAP}_0$ of that peak.
& All \\

\texttt{periodogram2\_period}
& Period of the second detected periodogram peak (d).
& K2A0 \\

\texttt{periodogram2\_log10fap}
& $\log_{10}\mathrm{FAP}_1$ of that peak.
& K2A0 \\
\hline
\texttt{dfreq\_h3}
& Frequency shift $\Delta\nu_{{\rm H3},0}$
  (Eq.~\ref{eq:dfreqh3}; d$^{-1}$).
& All \\

\texttt{dfreq2\_h3}
& Frequency shift $\Delta\nu_{{\rm H3},1}$
  (d$^{-1}$).
& K2A0 \\

\texttt{scanangle\_ampl\_h3}
& Third scan-angle harmonic amplitude (mas).
& All \\

\texttt{semi\_major\_axis\_h3}
& Photocenter semimajor axis of the first Keplerian
  in the fit including the third scan-angle harmonic (mas).
& All \\

\texttt{semi\_major\_axis2\_h3}
& Corresponding semimajor axis of the second Keplerian (mas).
& K2A0 \\
\hline
\texttt{reduced\_chi2\_without\_jitter}
& Reduced $\chi^2$ without the jitter term.
& All \\

\texttt{reduced\_chi2\_with\_jitter}
& Reduced $\chi^2$ with the fitted jitter term.
& All \\
\hline
\end{tabular}
\tablefoot{ BIC differences follow the sign convention given in the text. The harmonic amplitude and semimajor axes have
associated uncertainty columns with the suffix
\texttt{\_error}.
The Keplerian indices are $j=0$ for single-Keplerian
solutions and $j=0,1$ for K2A0.
The full column definitions are provided in the accompanying
table documentation.}
\end{table*}

\subsection{Reproducing the strict selection}

For K1A0 and K2A0, \texttt{strict\_sample}\,=\,true identifies
sources satisfying the additional criteria in
Table~\ref{tab:selection-thresholds};
\texttt{strict\_sample}\,=\,false identifies the remaining
\textsc{loose} sources.
No corresponding \textsc{strict} selection is defined
here for K1A2 or K1A3.

Table~\ref{tab:strict-fields} lists the quantities needed
to reproduce the additional cuts. Orbital parameters
and their uncertainties must be taken from the solution
identified by \texttt{solution\_origin} and
\texttt{solution\_type}.
For K2A0, the semimajor-axis significance criterion
applies to both Keplerians, and the frequency separation
must be calculated from their fitted orbital periods.
The selection also requires a successful covariance
estimate and valid formal uncertainties for all fitted
parameters, as specified in
Table~\ref{tab:selection-thresholds}.
The remaining columns, including derived companion
properties and classification flags, are listed in
Table~\ref{tab:k1a0cols} for K1A0 and in Sect.~\ref{sec:architectures} for K2A0.

\begin{table*}[t]
\caption{Quantities used for the additional
\textsc{strict} selection.}
\label{tab:strict-fields}
\centering
\small
\setlength{\tabcolsep}{4pt}
\begin{tabular}{
p{0.22\textwidth}
p{0.58\textwidth}
p{0.12\textwidth}}
\hline\hline
Quantity & Field or required archive quantity & Families \\
\hline
$\Delta\mathrm{BIC}_{K0}$
& \texttt{dbic\_k0}
& K1A0, K2A0 \\

$\Delta\mathrm{BIC}_{K1}$
& \texttt{dbic\_k1}
& K2A0 \\

$\mathrm{FAP}_0$
& \texttt{periodogram\_log10fap};
  compare with the logarithm of the FAP threshold.
& K1A0 \\

$\varpi/\sigma_\varpi$
& Archive \texttt{parallax} and \texttt{parallax\_error}.
& K1A0 \\

$a_{s,j}/\sigma_{a_{s,j}}$
& Published photocenter semimajor axis and its
  formal uncertainty, for each Keplerian.
& K1A0, K2A0 \\

$\sigma_\varpi$
& Archive \texttt{parallax\_error}.
& K2A0 \\

$N_{\rm vis}$
& Number of visibility periods used in the orbital fit.
& K2A0 \\

$|P_0^{-1}-P_1^{-1}|$
& Published orbital periods of the two Keplerians, in days.
& K2A0 \\
\hline
\end{tabular}
\tablefoot{Thresholds are given in Table~\ref{tab:selection-thresholds}. These cuts apply in addition to the processing
criteria already satisfied by the published
\textsc{loose} sample.}
\end{table*}

\section{The single-star reference sequence}
\label{app:ridge}

\subsection{Reference sample and input quantities}
\label{app:ridge:sample}
\begin{figure*}[h!]
  \centering
  \begin{subfigure}[c]{0.40\textwidth}
    \includegraphics[width=\linewidth]{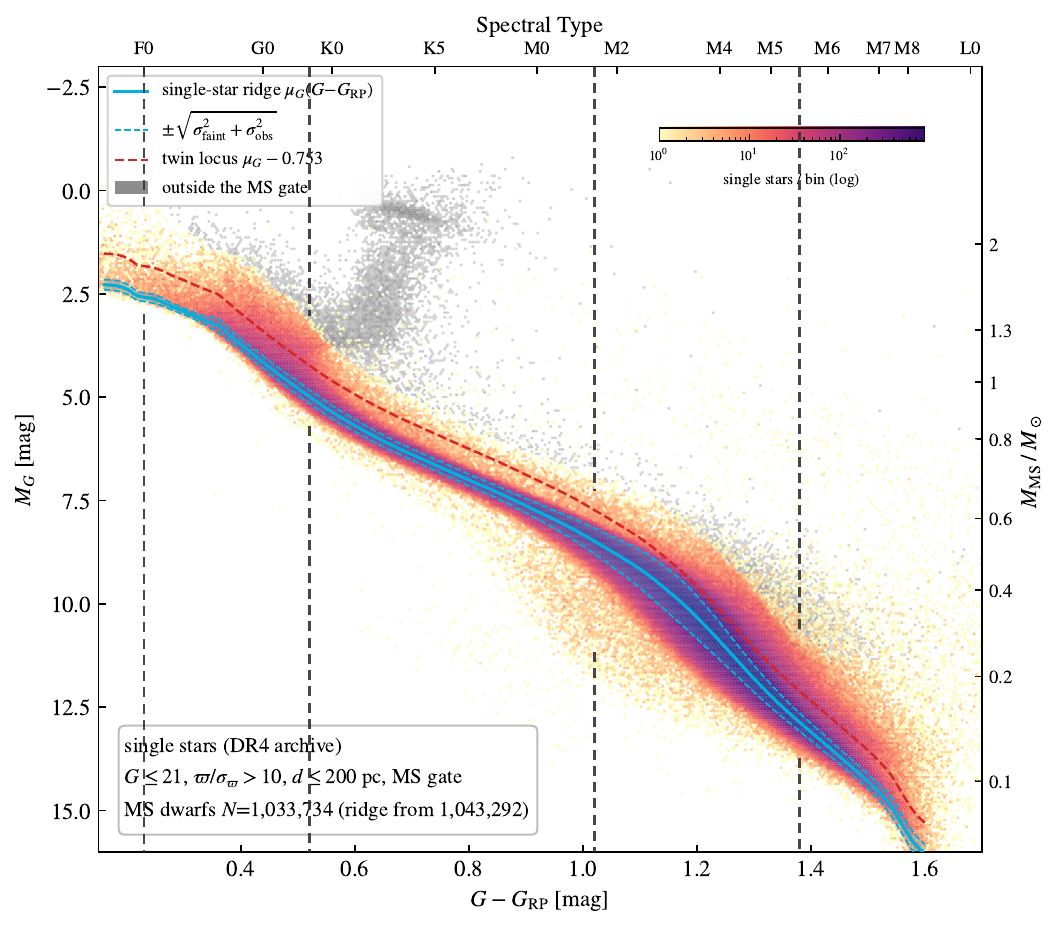}
  \end{subfigure}
  \hfill
  \begin{minipage}[c]{0.58\textwidth}
    \begin{subfigure}{0.49\linewidth}
      \includegraphics[width=\linewidth]{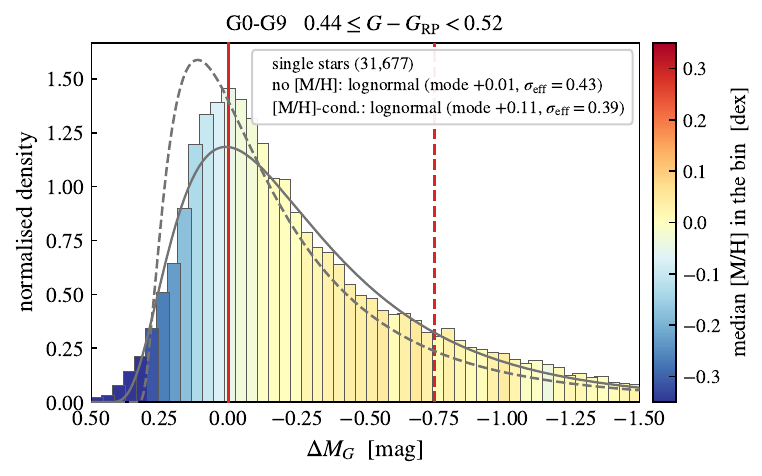}
    \end{subfigure}\hfill
    \begin{subfigure}{0.49\linewidth}
      \includegraphics[width=\linewidth]{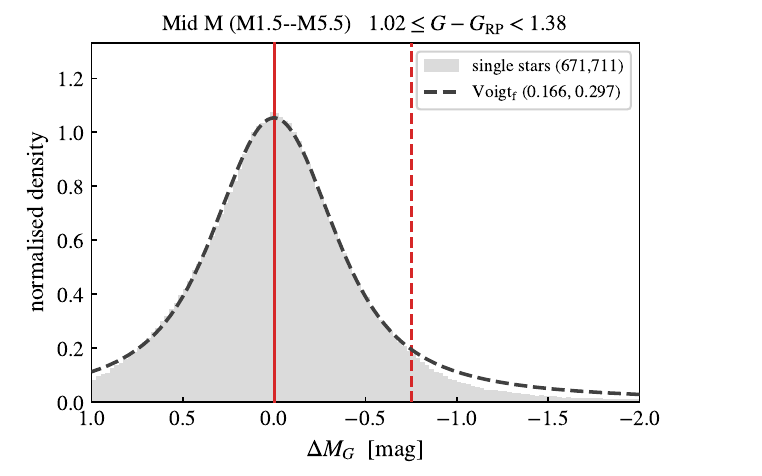}
    \end{subfigure}

    \vspace{1ex}

    \begin{subfigure}{0.49\linewidth}
      \includegraphics[width=\linewidth]{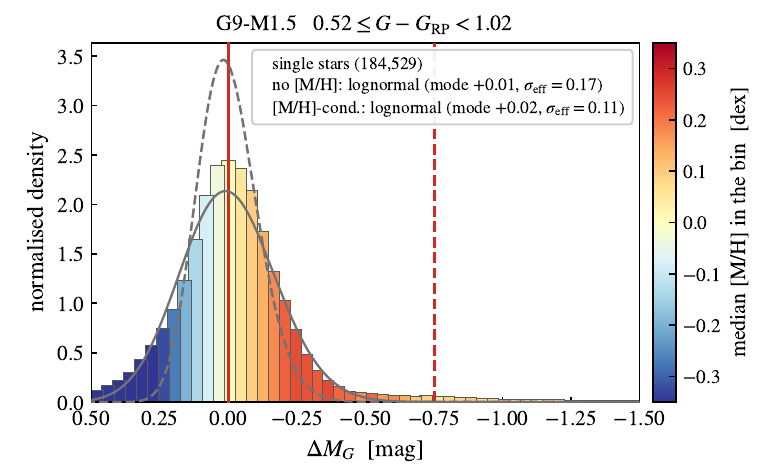}
    \end{subfigure}\hfill
    \begin{subfigure}{0.49\linewidth}
      \includegraphics[width=\linewidth]{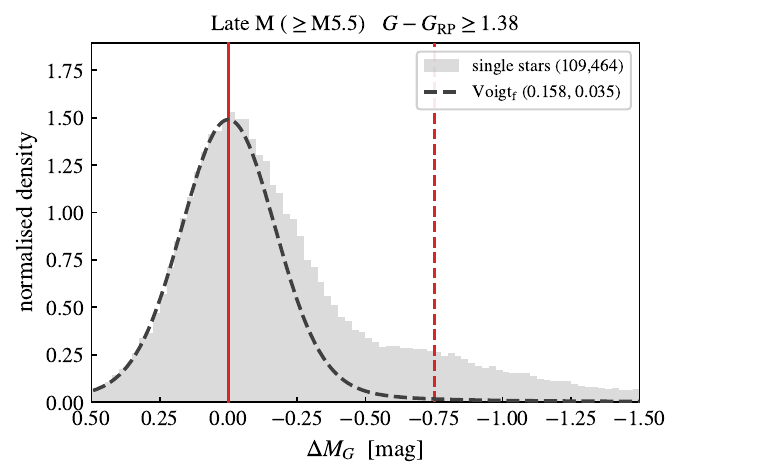}
    \end{subfigure}
  \end{minipage}
\caption{DR4 archive single-star reference.
\textit{Left}: Observed $(M_G,\,G-G_{\rm RP})$ CMD, without extinction correction
(see Appendix~\ref{app:mixerr}), showing the modal ridge
and adopted width (cyan), the equal-flux binary locus
(red dashed), and sources excluded by the CMD gate (gray).
\textit{Middle}: Distributions of the unconditioned reference
residuals $\Delta M_G$ for G0-G9 (top) and G9-M1.5
(bottom) stars. Each bin is colored by the median
$[\mathrm{M/H}]$ of its stars. Solid and dashed curves
are lognormal fits to the unconditioned and
metallicity-conditioned residuals, respectively.
\textit{Right}: Residual distributions for M1.5-M5.5 (top) and
M5.5 and later (bottom), with Voigt profiles fitted to
the faint side ($\Delta M_G>0$) and reflected about the
ridge. No metallicity conditioning is applied in these
ranges. In the middle and right columns, solid red lines
mark the ridge ($\Delta M_G=0$), and dashed red lines
mark the equal-flux binary offset
($\Delta M_G=-0.753$~mag).}
\label{fig:combined-reference}
\end{figure*}

We constructed the reference sample by joining the \gaia\ DR4
\texttt{gaia\_source} and \texttt{spurious\_signal} tables
on \texttt{source\_id}. The former supplies the photometry
and parallax, and the latter the astrometric statistics
used for selection. The initial sample contains
$1\,327\,399$ sources with $G<21$,
$d\leq200$~pc, and $\varpi/\sigma_\varpi>10$, after
excluding sources with an astrometric periodogram
$\mathrm{FAP}\leq0.5$. Sources without a reported FAP
are included.
Table~\ref{tab:reference-inputs} lists the input quantities
used to construct the reference and account for metallicity.
Figure~\ref{fig:combined-reference} shows the resulting single-star reference.

The CMD coordinates are computed from the mean magnitudes
and parallax:
\begin{equation}
\begin{aligned}
c &\equiv G-G_{\rm RP}
   = \mathtt{phot\_g\_mean\_mag}
   - \mathtt{phot\_rp\_mean\_mag},\\
M_G &= G+5\log_{10}\!\left(\frac{\varpi}{\mathrm{mas}}\right)-10.
\end{aligned}
\label{eq:app:mg}
\end{equation}
No extinction correction is applied
(see Appendix~\ref{app:mixerr}).

\begin{table*}
\caption{Input fields used to construct the reference sample and derive
the metallicity conditioning.}
\label{tab:reference-inputs}
\centering
\small
\setlength{\tabcolsep}{4pt}
\begin{tabular}{p{0.43\textwidth}p{0.51\textwidth}}
\hline\hline
Field & Use \\
\hline
\multicolumn{2}{l}{\texttt{gaia\_source}}\\
\texttt{phot\_g\_mean\_mag},
\texttt{phot\_rp\_mean\_mag}
& Mean $G$ and $G_{\rm RP}$ magnitudes defining the
  CMD color and, with parallax, $M_G$.\\
\texttt{phot\_bp\_mean\_mag}
& Mean $G_{\rm BP}$ magnitude used for the
  white-dwarf exclusion.\\
\texttt{parallax}, \texttt{parallax\_error}
& Parallax in mas and its formal uncertainty,
  used for $M_G$, the distance limit, and the
  parallax-significance cut.\\
\texttt{phot\_rp\_mean\_flux},
\texttt{phot\_rp\_mean\_flux\_error}
& $G_{\rm RP}$ flux and uncertainty, used to
  limit color errors.\\
\hline
\multicolumn{2}{l}{\texttt{spurious\_signal}}\\
\texttt{astro\_n\_obs}
& Number of astrometric observations.\\
\texttt{astro\_circ\_freq\_fap}
& Stored $\log_{10}\mathrm{FAP}$ of the circular
  astrometric signal search.\\
\texttt{astro\_scanangle\_red\_chi2}
& Reduced $\chi^2$ of the scan-angle harmonic model.\\
\hline
\multicolumn{2}{l}{\texttt{ap\_rvs}}\\
\texttt{mh\_gspspec\_calib}
& Calibrated spectroscopic $[\mathrm{M/H}]$ used for
  the metallicity conditioning.\\
\texttt{mh\_gspspec\_lower\_calib},
\texttt{mh\_gspspec\_upper\_calib}
& Calibrated metallicity bounds; their half-width
  is adopted as the metallicity uncertainty.\\
\texttt{teff\_gspspec}
& Spectroscopic effective temperature used in
  the metallicity-quality selection.\\
\texttt{flags\_gspspec}
& GSP-Spec quality flags used as specified in
  Table~\ref{tab:gspspec-quality}.\\
\hline
\end{tabular}
\tablefoot{All three tables are joined by \texttt{source\_id}.}
\end{table*}

The astrometric and photometric quality cuts are summarized
in Table~\ref{tab:reference-cuts}.
In addition to the parallax-significance and periodogram
criteria above, we excluded sources with
$\mathtt{astro\_scanangle\_red\_chi2}\geq2.0$.
This limits contamination by scan-angle-dependent astrometric
perturbations, which can arise from partially resolved
companions \citep{holl_2023_gaia_b,2026gdr4.reptE..15A}.
Sources without a reported scan-angle statistic are kept.

A $G_{\rm RP}$ flux signal-to-noise ratio of at least 60
limits photometric broadening of the reference, particularly
for late-M dwarfs, where the steep main sequence amplifies
color errors in the magnitude residuals.

An additional $\mathrm{RUWE}<1.4$ cut removes only
a further 0.5\% of the reference, most sources with higher
RUWE having already been excluded by the scan-angle criterion.
Given this limited impact, we retained the reference
selection without an additional RUWE cut.

\begin{table*}
\caption{Astrometric and photometric quality cuts
for the reference sample.}
\label{tab:reference-cuts}
\centering
\small
\setlength{\tabcolsep}{4pt}
\begin{tabular}{p{0.43\textwidth}p{0.51\textwidth}}
\hline\hline
Selection & Purpose \\
\hline
$\mathtt{phot\_g\_mean\_mag}<21$
& Set the apparent-magnitude limit.\\
$\mathtt{parallax}>5$~mas
& Restrict the sample to $d<200$~pc.\\
$\mathtt{parallax}/\mathtt{parallax\_error}>10$
& Limit uncertainty in distance and absolute magnitude.\\
$\mathtt{astro\_n\_obs}>20$
& Require more than 20 astrometric observations.\\
$\mathtt{astro\_circ\_freq\_fap}>\log_{10}(0.5)$
or null
& Exclude periodic signals with $\mathrm{FAP}\leq0.5$,
  while retaining sources without a reported value.\\
$\mathtt{astro\_scanangle\_red\_chi2}<2.0$ or null
& Limit scan-angle-dependent astrometric perturbations
  from partially resolved companions.\\
$\mathtt{phot\_rp\_mean\_flux}/
 \mathtt{phot\_rp\_mean\_flux\_error}\geq60$
& Limit color errors, especially along the
  steep late-M sequence.\\
\hline
\end{tabular}
\end{table*}

We used spectroscopic metallicities
derived from the RVS spectra by GSP-Spec, independently
of the CMD photometry \citep{DR4-DPACP-265}.
A left join to \texttt{ap\_rvs} on \texttt{source\_id}
provides these measurements where available, without
excluding sources lacking spectroscopy.
Of the initial sample, $198\,036$ sources
(approximately $15\%$) have metallicities satisfying
the quality criteria below.
We adopted the archive-calibrated metallicity
$\mathtt{mh\_gspspec\_calib}$ without further calibration
\citep{DR4-DPACP-265,GSPSpecCalibDR4}.

We restricted the metallicity conditioning to stars with
$\mathtt{teff\_gspspec}\geq3750$~K and applied quality cuts
that limit the effects of spectral defects, flux noise,
model-grid extrapolation, and RV errors on
the inferred atmospheric parameters.
The criteria are listed in Table~\ref{tab:gspspec-quality},
with flag definitions given by
\citet[Sect.~5.1 and Table~F.4]{DR4-DPACP-265};
see also the \gaia\ DR4 documentation
\citep{2026gdr4.reptE..16U}.

\begin{table}
\caption{Selection of GSP-Spec metallicities used for conditioning.}
\label{tab:gspspec-quality}
\centering
\small
\setlength{\tabcolsep}{3pt}
\begin{tabular}{p{0.62\columnwidth}p{0.29\columnwidth}}
\hline\hline
Criterion & Requirement \\
\hline
Effective temperature, $\mathtt{teff\_gspspec}$
& $\geq3750$~K \\

Calibrated metallicity, $\mathtt{mh\_gspspec\_calib}$
& Finite \\

Radial-velocity-induced parameter biases (positions 3-5)
& \texttt{0}, \texttt{1} \\

Flux-noise uncertainties and model-grid extrapolation
(positions 6-7)
& \texttt{0}, \texttt{1} \\

Spectral defects: negative or non-numeric flux,
emission, and null flux uncertainties (positions 8-11)
& \texttt{0}, \texttt{1} \\

Broadening-induced parameter biases (positions 0-2)
& \texttt{0}, \texttt{1}, \texttt{9} \\

Broadening validity (position 12)
& \texttt{0}, \texttt{1}, \texttt{9} \\
\hline
\end{tabular}
\tablefoot{Positions refer to the zero-based indices in
\texttt{flags\_gspspec}. Flag definitions are given in
\citet[Table~F.4]{DR4-DPACP-265}. The value \texttt{9} is accepted only
for the broadening flags (positions 0--2 and 12), where it means that no
line-broadening measurement was possible, as is common for cool
dwarfs. At all other positions, \texttt{2} and \texttt{9} are
rejected.}
\end{table}

Stars without usable spectroscopic metallicities still
contribute to the unconditioned reference.
Surface gravity is not used as a conditioning variable.
Photometrically inferred metallicities are not used either,
since they depend on the photometry whose displacement
we seek to measure.

\subsection{Gating: White dwarfs and evolved stars}
\label{app:ridge:gate}
The color $G_{\rm BP}-G_{\rm RP}$, used to exclude
the white-dwarf sequence, is calculated from
\texttt{phot\_bp\_mean\_mag} and
\texttt{phot\_rp\_mean\_mag}.

\paragraph{White dwarfs.}
The white-dwarf cooling sequence is more clearly separated
from the bottom of the main-sequence (i.e.,\ M and L dwarfs) in the
$(M_G,\,G_{\rm BP}-G_{\rm RP})$ CMD than when using
$G-G_{\rm RP}$. Before fitting the ridge, we therefore
excluded sources satisfying
\begin{equation}
  M_G \geq 4.5\,(G_{\rm BP}-G_{\rm RP}) + 6.5.
  \label{eq:app:wd}
\end{equation}
It is not applied when $G_{\rm BP}-G_{\rm RP}$ is
unavailable, to avoid excluding faint M and L dwarfs
without $G_{\rm BP}$ photometry.

\paragraph{Evolved and over-luminous stars.}
To limit contamination by evolved stars and higher-order
multiples, we excluded sources brighter than the equal-flux
binary sequence, allowing a $3\sigma$ margin, or more than
$2$~mag above the single-star ridge:
\begin{equation}
\begin{aligned}
\Delta_{\rm MS} &< -[0.753+3\,\sigma(G-G_{RP})]\\
&\quad\text{or}\quad \Delta_{\rm MS}<-2.0~\mathrm{mag},
\end{aligned}
\label{eq:app:twin}
\end{equation}
where $\Delta_{\rm MS}=M_G-\mu(G-G_{RP})$ and $\sigma(G-G_{RP})$ is
the reference width. The $0.753$~mag offset corresponds
to an equal-flux binary.
This removes $9\,558$ sources, leaving $1\,033\,734$
in the reference sample.

The ridge is fitted before applying this cut. Its mode-based
center and faint-side dispersion limit the influence of
evolved and over-luminous sources
(Sect.~\ref{app:ridge:build}).
For candidate hosts, the cut defines the applicability of
the main-sequence analysis: excluded systems receive no
dark/bright classification and do not enter the \textit{Gaia}-ASOI
or \textit{Gaia}-BDASOI catalogs.

\subsection{Construction of the ridge}
\label{app:ridge:build}

We divided $0.15\leq G-G_{\rm RP}\leq1.63$ into
53 equal-width bins ($0.028$~mag), discarding bins with
fewer than 25 stars.
In each color bin, the ridge magnitude $\mu(G-G_{\rm RP})$
is the mode of the $M_G$ distribution, determined from a
Gaussian kernel density estimate
with a bandwidth of $0.05$~mag.
The dispersion $\sigma(G-G_{\rm RP})$ is measured from the
scaled median absolute residual on the faint side of the
mode, limiting the influence of unresolved binaries and
evolved stars. We smoothed and interpolated both quantities,
requiring $\mu(G-G_{\rm RP})$ to be nondecreasing with color.

Redward of the K dwarfs, where the $G$-band limit
truncates the faint side of the sequence, we reestimated
the mode using a finer grid of 74 bins ($0.020$~mag)
over the same color interval. In each bin, we retained
only stars close enough that the faint-side level
$M_G=\mu+2\sigma$ would correspond to $G<20$ at their
distance. Redward of $G-G_{\rm RP}=1.55$, we additionally
restricted the sample to stars within 50~pc.

In a second pass, we subtracted the first-pass ridge from
each star's absolute magnitude and repeated the mode and
faint-side dispersion estimates on the residuals
$M_G-\mu^{(1)}(G-G_{\rm RP})$ in the same color bins.
This reduces the broadening caused by the variation of
the main-sequence magnitude within each bin.
The residual modes are smoothed and added as corrections
to the first-pass ridge; the dispersion is replaced by
the smoothed residual-based estimate. No additional outlier rejection is applied.

For $c\gtrsim1.40$, stars at $\mu(G-G_{RP})+2\sigma(G-G_{RP})$ would
be fainter than the adopted completeness limit, $G=20$,
at $200$~pc. Incomplete sampling of the faint side can
therefore bias the ridge toward brighter magnitudes.
We rebuilt the red end on a finer color grid, restricting
each bin to the distance at which $\mu(G-G_{RP})+2\sigma(G-G_{RP})$
remains observable at $G=20$.
The ridge and distance limits are updated iteratively.
For $c>1.55$, we used stars within $50$~pc and held the
dispersion at its smoothed value at the last knot with
$c\leq1.55$.

\subsection{Conditioning on metallicity}
\label{app:ridge:cond}

At fixed $G-G_{\rm RP}$, we approximated the metallicity
dependence of the main-sequence absolute magnitude $M_G$
by a linear relation in $[\mathrm{M/H}]$, with metal-poor
dwarfs being fainter and metal-rich dwarfs brighter. We measured this dependence from reference stars with usable
GSP-Spec metallicities (Appendix~\ref{app:ridge:sample}).
In each color bin, we fitted a linear relation between
$[\mathrm{M/H}]$ and the raw magnitude residual.
The fit uses stars within $100$~pc and excludes large
photometric excesses to limit the influence of unresolved
binaries and evolved stars.

We applied the fitted metallicity correction to the reference
magnitudes and rebuilt the ridge, denoted $\mu_Z$, using
the procedure outlined in Appendix~\ref{app:ridge:build}.
The conditioned residual is then
\begin{equation}
\begin{split}
\Delta M_G^{\rm cond}
={}&M_G-\mu_Z(G-G_{\rm RP})\\
&-s_Z(G-G_{\rm RP})
\bigl[Z-\bar{Z}(G-G_{\rm RP})\bigr],
\end{split}
\label{eq:app:cond}
\end{equation}
where $Z=[\mathrm{M/H}]$, $s_Z$ is the fitted slope,
and $\bar{Z}$ is the median reference-star metallicity.
These functions are determined from the reference stars
alone and then applied to the companion hosts.

Toward the M dwarfs, the spectroscopic sample becomes
sparse and its metallicities increasingly uncertain.
We therefore applied the correction only to hosts with
usable metallicities and $G-G_{\rm RP}\leq1.02$, corresponding to
a spectral type of approximately M1.5.

Of the $121\,795$ scored K1A0 hosts, $38\,208$
are analyzed using metallicity-conditioned residuals.
For the remaining $83\,587$, we used the raw residual
$M_G-\mu(G-G_{\rm RP})$. This group comprises $30\,818$
hosts with $G-G_{\rm RP}\leq1.02$ but no usable metallicity,
and $52\,769$ hosts redward of $G-G_{\rm RP}=1.02$.

\section{Mixture models}
\label{app:mixtures}

\subsection{Adopted models and fitting}
\label{app:mixdef}

We fitted the CMD residuals separately in each spectral-type
range and interval in $M_{2,\rm dark}$ defined in
Sect.~\ref{sec:classification}.
The distribution is described by
\begin{equation}
f(x)=w_d\,f_d(x)+w_b\,f_b(x),
\qquad w_d+w_b=1,
\label{eq:mix}
\end{equation}
where $f_d$ and $f_b$ represent the dark and bright
populations.
Fits are restricted to
$\mathcal{W}=[-1.5,+0.5]$~mag and require at least
150 hosts.

For T1-T3, both components are Voigt profiles, with
free centers $\mu$, Gaussian standard deviations
$\sigma$, and Lorentzian half-widths $\gamma$.
The fitting bounds are
$\mu_d\in[-0.30,+0.30]$~mag,
$\mu_b\in[-1.20,-0.45]$~mag,
$\sigma\in[0.005,0.60]$~mag, and
$\gamma\in[10^{-4},0.60]$~mag.
The parameters are obtained by least squares on an
80-bin, density-normalized histogram within $\mathcal{W}$.
The illustrative T1-T3 panels use the same 80 bins.
Fits with a component center on a bound are flagged.

Where spectroscopic metallicities are usable, a separate
mixture is fitted to $\Delta M_G^{\rm cond}$ and applied
to those hosts.
The unconditioned mixture is fitted to $\Delta M_G$
for all hosts in the same spectral range and mass interval,
and applied to those without a usable metallicity.
Redward of M1.5, all classifications use unconditioned
residuals.
The fitted parameters are listed in
Table~\ref{tab:voigtpars}.

\begin{table*}
\caption{Fitted parameters of the T1-T3 Voigt mixtures.}
\label{tab:voigtpars}
\label{tab:modelpars_cond}
\label{tab:modelpars_raw}
\centering
\small
\setlength{\tabcolsep}{4pt}
\begin{tabular}{llrrrrrrrr}
\hline\hline
 & & & &
\multicolumn{3}{c}{Dark component} &
\multicolumn{3}{c}{Bright component}\\
Spectral range & Tier & $N_{\rm fit}$ & $w_d$ &
$\mu_d$ & $\sigma_d$ & $\gamma_d$ &
$\mu_b$ & $\sigma_b$ & $\gamma_b$\\
\hline
\multicolumn{10}{l}{\emph{Metallicity-conditioned residuals}}\\
\hline
F0-G0 & T1 & 282 & 0.399 &
$-0.053$ & 0.159 & $10^{-4}$ &
$-0.781$ & 0.005 & 0.236\\
F0-G0 & T2 & 471 & 0.431 &
$-0.043$ & 0.163 & $10^{-4}$ &
$-0.715$ & 0.447 & 0.000\\
F0-G0 & T3 & $3\,301$ & 0.224 &
$-0.118$ & 0.168 & $10^{-4}$ &
$-0.572$ & 0.005 & 0.410\\
\hline
G0-G9 & T1 & 753 & 0.404 &
$-0.093$ & 0.164 & $10^{-4}$ &
$-0.809$ & 0.057 & 0.258\\
G0-G9 & T2 & $1\,285$ & 0.413 &
$-0.089$ & 0.152 & $10^{-4}$ &
$-0.679$ & 0.405 & 0.000\\
G0-G9 & T3 & $3\,508$ & 0.269 &
$-0.141$ & 0.146 & $10^{-4}$ &
$-0.581$ & 0.317 & 0.112\\
\hline
G9-M1.5 & T1 & $4\,493$ & 0.648 &
$-0.044$ & 0.076 & 0.031 &
$-0.794$ & 0.060 & 0.060\\
G9-M1.5 & T2 & $6\,488$ & 0.712 &
$-0.081$ & 0.085 & 0.035 &
$-0.746$ & 0.005 & 0.138\\
G9-M1.5 & T3 & $11\,477$ & 0.453 &
$-0.192$ & 0.122 & $10^{-4}$ &
$-0.498$ & 0.209 & 0.064\\
\hline
\multicolumn{10}{l}{\emph{Unconditioned residuals}}\\
\hline
F0-G0 & T1 & 473 & 0.257 &
$-0.028$ & 0.153 & $10^{-4}$ &
$-0.751$ & 0.093 & 0.254\\
F0-G0 & T2 & 748 & 0.268 &
$-0.016$ & 0.146 & $10^{-4}$ &
$-0.708$ & 0.485 & 0.000\\
F0-G0 & T3 & $6\,647$ & 0.402 &
$-0.193$ & 0.256 & $10^{-4}$ &
$-0.727$ & 0.455 & 0.000\\
\hline
G0-G9 & T1 & 918 & 0.237 &
$-0.070$ & 0.182 & $10^{-4}$ &
$-0.734$ & 0.005 & 0.341\\
G0-G9 & T2 & $1\,608$ & 0.292 &
$-0.067$ & 0.179 & $10^{-4}$ &
$-0.693$ & 0.078 & 0.340\\
G0-G9 & T3 & $5\,386$ & 0.342 &
$-0.167$ & 0.219 & $10^{-4}$ &
$-0.703$ & 0.448 & 0.000\\
\hline
G9-M1.5 & T1 & $7\,197$ & 0.612 &
$-0.094$ & 0.122 & 0.081 &
$-0.716$ & 0.113 & 0.047\\
G9-M1.5 & T2 & $12\,017$ & 0.660 &
$-0.106$ & 0.157 & 0.024 &
$-0.638$ & 0.139 & 0.098\\
G9-M1.5 & T3 & $17\,860$ & 0.471 &
$-0.216$ & 0.164 & $10^{-4}$ &
$-0.538$ & 0.005 & 0.257\\
\hline
M1.5-M5.5 & T1 & $34\,172$ & 0.315 &
$-0.095$ & 0.234 & 0.167 &
$-0.623$ & 0.279 & 0.166\\
M1.5-M5.5 & T2 & $4\,751$ & 0.052 &
$-0.283$ & 0.126 & 0.079 &
$-0.450^{\dagger}$ & 0.231 & 0.116\\
M1.5-M5.5 & T3 & 286 & 0.164 &
$-0.300^{\dagger}$ & 0.005 & 0.199 &
$-0.679$ & 0.081 & 0.208\\
\hline
M5.5+ & T1 & $3\,020$ & 0.282 &
$-0.057$ & 0.181 & $10^{-4}$ &
$-0.591$ & 0.005 & 0.225\\
\multicolumn{10}{l}{M5.5+ is capped at $80\,\MJup$ (T1${<}80$ only; no WD branch redward), so it has no T2/T3 tier.}\\
\hline
\end{tabular}
\tablefoot{
The conditioned fits use hosts with usable spectroscopic
metallicities. The unconditioned fits use all hosts in
each spectral range and mass interval.
$N_{\rm fit}$ is the number of fitted hosts and
$w_b=1-w_d$. Centers and widths are in mag.
$\sigma$ is the Gaussian standard deviation and $\gamma$
the Lorentzian half-width at half-maximum.
Confirmed $\gamma_d$ values at the lower fitting bound,
$10^{-4}$~mag, are reported explicitly.
These components are approximately Gaussian near their
centers, although their Lorentzian tails can still affect
the membership probabilities.
Other values are rounded to three decimals; a displayed
$\gamma_b=0.000$ denotes a small positive width.
$^{\dagger}$Component center on a fitting bound.
}
\end{table*}

\begin{figure*}[t]
\centering
\includegraphics[width=0.33\linewidth]{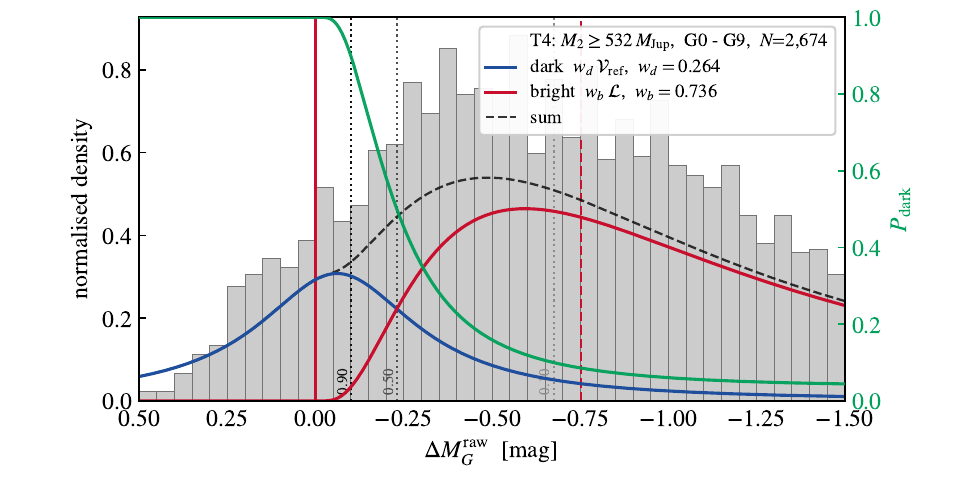}\hfill
\includegraphics[width=0.33\linewidth]{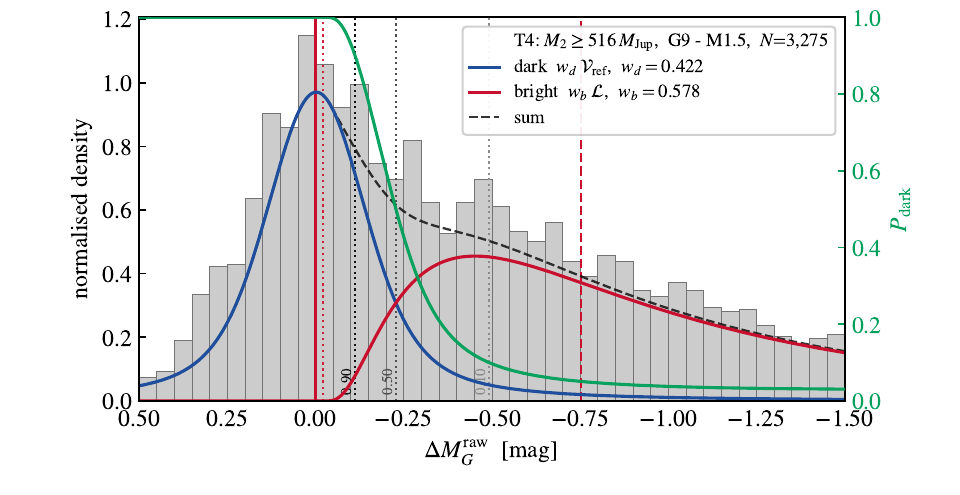}\hfill
\includegraphics[width=0.33\linewidth]{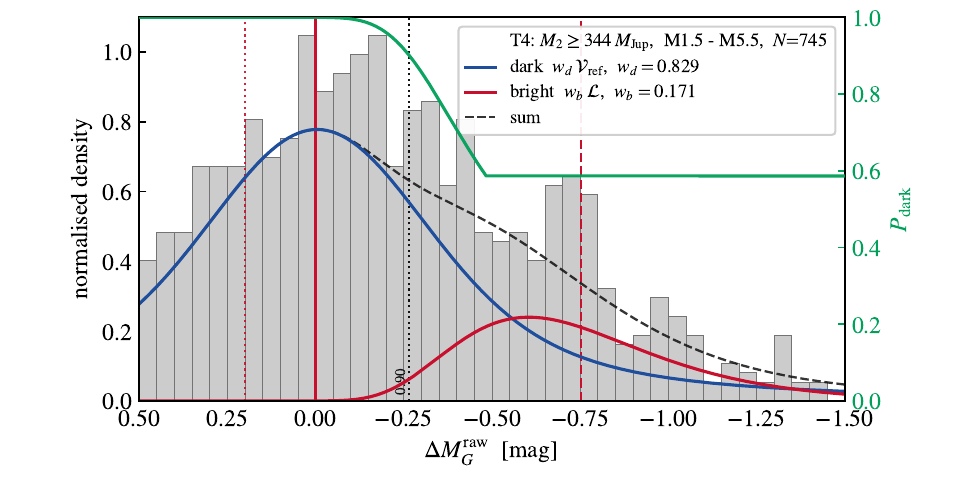}
\caption{T4 mixtures fitted to the unconditioned CMD
residuals of G0-G9, G9-M1.5, and M1.5-M5.5 hosts
(\textit{left} to \textit{right}).
The gray histograms show the host distributions.
Blue and red curves show the weighted fixed
single-star reference and bright lognormal component,
respectively.
The dotted red line marks the fitted faint boundary
$c_b$ of the bright component.
The solid and dashed red lines mark the single-star
ridge and equal-flux binary locus at $-0.753$~mag.
The green curve gives $P_{\rm dark}$ on the right axis.
The M1.5-M5.5 bright boundary reaches its upper
fitting bound.}
\label{fig:t4mix}
\end{figure*}

\begin{figure*}
\centering
\includegraphics[width=0.49\textwidth]{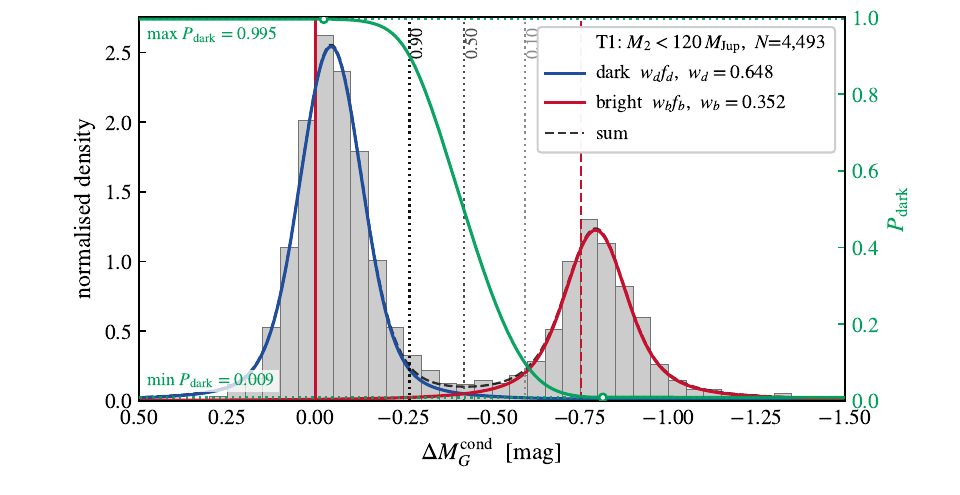}\hfill
\includegraphics[width=0.49\textwidth]{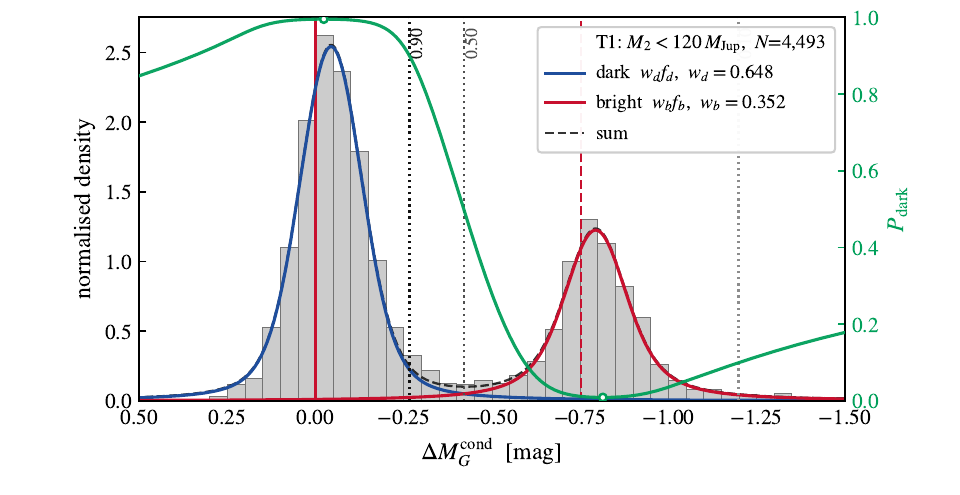}
\caption{Tail treatment of $P_{\rm dark}$ for the
metallicity-conditioned G9-M1.5 T1 sample.
The gray histogram shows the CMD residuals.
Blue and red curves show the weighted dark and bright
Voigt components, and the dashed black curve their sum.
The green curves (right axes) show the clamped
$P_{\rm dark}$ used for selection (\emph{left}) and
the unmodified mixture estimate (\emph{right}).
Open circles mark the probability extrema; beyond these,
the selection probability is held constant at the values
indicated in the left panel.}
\label{fig:pcap}
\end{figure*}

\paragraph{T4.}
The bright population in T4 is no longer concentrated
near the equal-flux binary locus.
We therefore used
\begin{equation}
f(x)=w_d\,\mathcal{V}_{\rm ref}(x)
     +w_b\,\mathcal{L}(c_b-x;m_b,s_b),
\label{eq:t4mix}
\end{equation}
where $\mathcal{V}_{\rm ref}$ is a Voigt profile fitted
to the single-star reference in the same spectral range
and then held fixed.
The bright component is a lognormal profile extending
brightward from its faint boundary $c_b$; it is zero
for $x\geq c_b$.
The four free parameters are $w_d$, $c_b$, $m_b$, and
$s_b$, with bounds
$c_b\in[-0.45,+0.20]$~mag,
$m_b\in[-4,2]$, and $s_b\in[0.05,3]$.
They are fitted by least squares on a 70-bin histogram.

\label{app:t4}
T4 is fitted and classified using unconditioned residuals
for every host, since these give a better fit than the
metallicity-conditioned residuals.
The lower mass boundary is set separately for each
spectral range, where the concentration near the
single-star ridge becomes distinct from the bright
population.
Table~\ref{tab:t4vis} gives the boundaries and parameters;
Fig.~\ref{fig:t4mix} shows the fitted distributions.

For G0-G9 and G9-M1.5, the fitted faint boundary of the
bright component lies close to the single-star ridge.
For M1.5-M5.5, it reaches its upper fitting bound,
$c_b=+0.20$~mag, and the classification is flagged as
model-dependent.
No T4 classification is provided for F0-G0 or M5.5
and later hosts.

\begin{table*}
\caption{T4 boundaries and mixture parameters.}

\label{tab:t4vis}
\centering
\small
\setlength{\tabcolsep}{4pt}
\begin{tabular}{lrrrrrrrrr}
\hline\hline
 & & & &
\multicolumn{3}{c}{Fixed dark component} &
\multicolumn{3}{c}{Bright component}\\
Spectral range & $M_{2,\rm up}$ & $N_{\rm fit}$ & $w_d$ &
$\mu_{\rm ref}$ & $\sigma_{\rm ref}$ & $\gamma_{\rm ref}$ &
$c_b$ & $m_b$ & $s_b$\\
\hline
G0-G9 & 532 & $2\,674$ & 0.264 &
$-0.061$ & $0.001^{\ddagger}$ & 0.273 &
$-0.002$ & $+0.091$ & 0.785\\
G9-M1.5 & 516 & $3\,275$ & 0.422 &
$-0.002$ & 0.103 & 0.079 &
$-0.021$ & $-0.151$ & 0.832\\
M1.5-M5.5 & 344 & 745 & 0.829 &
$-0.004$ & 0.222 & 0.223 &
$+0.200^{\dagger}$ & $-0.107$ & 0.334\\
\hline
\end{tabular}
\tablefoot{
All fits use unconditioned CMD residuals.
The dark-component parameters are fitted to the
single-star reference and held fixed in the host fit.
The four fitted parameters are $w_d$, $c_b$, $m_b$,
and $s_b$.
$M_{2,\rm up}$ is in $\MJup$.
$N_{\rm fit}$ counts hosts within $\mathcal{W}$.
The parameters $\mu_{\rm ref}$, $\sigma_{\rm ref}$,
$\gamma_{\rm ref}$, and $c_b$ are in mag.
The dimensionless parameters $m_b$ and $s_b$ are the
mean and standard deviation of
$\ln[(c_b-x)/\mathrm{mag}]$ for the bright component.
The reference profiles use $30\,619$, $174\,001$,
and $595\,568$ single stars, respectively.
$^{\dagger}$Faint boundary on its upper fitting bound.
$^{\ddagger}$Gaussian width at the reference fit's
$10^{-3}$~mag lower bound; the profile is approximately
Lorentzian.
}
\end{table*}

\subsection{Catalog quantities and tail treatment}
\label{app:mixquantities}

The fitted mixtures give the individual membership
probability $P_{\rm dark}$ and the expected bright
fraction $C_{\rm bright}$ above a residual threshold,
as defined in Eqs.~\eqref{eq:pdark}
and~\eqref{eq:cbright}.
Both quantities are conditional on the adopted mixture
model.

For T1-T3, the fitted Voigt tails can cause the unmodified
$P_{\rm dark}$ to decrease faintward of the single-star
ridge or rise again beyond the bright population
(Fig.~\ref{fig:pcap}, right).
To prevent these reversals from affecting candidate
selection, we held $P_{\rm dark}$ constant beyond its
bright-side minimum and faint-side maximum
(Fig.~\ref{fig:pcap}, left).
For T4, we instead took the running maximum with
increasing $x$, making $P_{\rm dark}$ nondecreasing.
Since the T4 bright component vanishes for $x\geq c_b$,
$P_{\rm dark}=1$ there by construction.

The catalog provides the unmodified mixture
estimates as \texttt{p\_dark\_raw} and
\texttt{c\_bright\_raw}.
The selection columns, \texttt{p\_dark} and
\texttt{c\_bright}, include the tail treatment described
above, with \texttt{c\_bright} held at its boundary value
over the same tail intervals as \texttt{p\_dark}.
Within these intervals, the unmodified
\texttt{c\_bright\_raw} gives the mixture-predicted
bright fraction for a cut at the source's actual residual.
The suffix \texttt{raw} refers to an unmodified mixture
estimate, irrespective of whether the CMD residual was
conditioned on metallicity.
Hosts outside $\mathcal{W}$ receive no $C_{\rm bright}$
and enter none of the candidate selections.
For such a host -- one whose residual lies bright-ward or
faint-ward of the fitted window -- the catalog still carries the
held-boundary \texttt{p\_dark}, but \texttt{c\_bright},
\texttt{p\_dark\_raw} and \texttt{c\_bright\_raw} are left empty;
the empty \texttt{c\_bright} is what removes it from every Gaia-ASOI,
Gaia-BDASOI and \textsc{gold} selection ($4\,433$ such scored
sources, none otherwise designated).

Candidate identifiers are assigned to the sources with
$P_{\rm dark}>0.5$ and $C_{\rm bright}<0.1$ that fall in the
Gaia-ASOI ($M_{2,\rm dark}<30\,\MJup$) or Gaia-BDASOI
($30$--$100\,\MJup$) mass bins, taking the \textsc{strict} sample
together with the \textsc{loose}-only orbits that additionally
satisfy $500\leq P<2500$~d. Gaia-ASOI identifiers are persistent
across data releases: a target that was a Gaia-ASOI in the Gaia~DR3
exoplanet list\footnote{\url{https://www.cosmos.esa.int/web/gaia/exoplanets};
73 objects, \texttt{Gaia-ASOI-001}--\texttt{073}.} keeps its DR3
number, so the numbers \texttt{00001}--\texttt{00073} are reserved for
those objects and the DR4-new Gaia-ASOI are numbered from
\texttt{Gaia-ASOI-00074} upward (by $M_{2,\rm dark}$, \textsc{strict}
block first). A DR3 Gaia-ASOI that DR4 reclassifies into the
$30$--$100\,\MJup$ range is published as a Gaia-BDASOI. Gaia-BDASOI
form their own series from \texttt{Gaia-BDASOI-00001}.
White-dwarf-companion candidates are flagged (T4) without a numbered
identifier.

Table~\ref{tab:k1a0cols} lists the derived columns of
\texttt{nss\_orbital\_alternative\_\allowbreak validation\_criteria\_k1\_a0}; the orbit-quality statistics it shares with the other two tables are described in Appendix~\ref{app:vet-diagnostics}.\\

The weights $w_d$ and $w_b$ in Eq.~(\ref{eq:pdark}) represent
the relative class fractions estimated within each fitted spectral range
and mass tier, rather than occurrence rates among binaries in general.
The candidate lists are moderately sensitive to the membership threshold:
raising $\pdark>0.5$ to $\pdark>0.9$ reduces the Gaia-ASOI and
Gaia-BDASOI counts from 1\,016 and 2\,092 to 953 and 1\,948,
respectively (6--7\%); adopting $\pdark>0.95$ reduces both by
approximately 10\%. Tightening $\cbright<0.1$ to $\cbright<0.05$
leaves both lists unchanged, whereas relaxing it to $\cbright<0.2$
adds 233 and 216 candidates, respectively. These tests assess
threshold sensitivity; the probabilities and contamination estimates
remain conditional on the adopted mixture model.

\begin{table*}[t]

\caption{Derived columns of \pvptableI.}

\label{tab:k1a0cols}
\centering
\small
\setlength{\tabcolsep}{4pt}
\begin{tabular}{
p{0.24\textwidth}
p{0.60\textwidth}
p{0.10\textwidth}}
\hline\hline
Column & Definition & Section \\
\hline
\texttt{m1\_g\_rp\_eem}
& Primary mass ($\Msun$) interpolated from the empirical dwarf sequence
  \citep{Mamajek2022} at the observed $G-G_{\rm RP}$ (not de-reddened).
& \ref{sec:catalogues} \\

\texttt{m1\_origin}
& Origin of the $M_1$ used for \texttt{m2\_dark}: \texttt{nss\_masses:m1} or
  \texttt{nss\_masses\_supp:m1} (archive table and column), or \texttt{eem\_grp}
  (\texttt{m1\_g\_rp\_eem}).
& \ref{sec:catalogues} \\

\texttt{m2\_dark}
& Companion mass $M_{2,\rm dark}$ ($\MJup$) from the photocentric mass function,
  assuming a dark companion, with the $M_1$ given by \texttt{m1\_origin}.
& \ref{sec:strategy} \\

\texttt{spectral\_type\_eem}
& Spectral subtype on the empirical dwarf sequence at the observed $G-G_{\rm RP}$.
& \ref{sec:catalogues} \\

\texttt{spectral\_range}
& $G-G_{\rm RP}$ interval in which the mixture is fitted: \texttt{F0-G0},
  \texttt{G0-G9}, \texttt{G9-M1.5}, \texttt{M1.5-M5.5} or \texttt{M5.5 and later}.
& \ref{sec:classification} \\

\texttt{tier}
& Mass interval of the mixture, \texttt{T1}--\texttt{T3}, or \texttt{T4} for the
  white-dwarf branch.
& \ref{sec:classification} \\

\texttt{metallicity\_conditionned}
& \texttt{true} if the CMD residual is conditioned on GSP-Spec [M/H],
  \texttt{false} if the raw residual is used (always for T4).
& \ref{sec:split} \\

\texttt{p\_dark}, \texttt{c\_bright}
& Membership probability $P_{\rm dark}$ and expected bright fraction
  $C_{\rm bright}$, with the tail treatment.
& \ref{app:mixquantities} \\

\texttt{p\_dark\_raw}, \texttt{c\_bright\_raw}
& Same, from the unmodified mixture.
& \ref{app:mixquantities} \\

\texttt{gaia\_candidate\_id}
& \texttt{Gaia-ASOI-NNNNN} or \texttt{Gaia-BDASOI-NNNNN} for the numbered
  candidates; empty otherwise.
& \ref{sec:catalogues} \\

\texttt{white\_dwarf\_candidate}
& \textsc{strict} T4 host with $P_{\rm dark}>0.5$ and $C_{\rm bright}<0.1$.
& \ref{sec:catalogues} \\

\texttt{gold\_sample}
& Member of the \textsc{gold} sample.
& \ref{sec:goldsample} \\
\hline
\end{tabular}
\tablefoot{Columns tied to the CMD mixtures are empty for the
$13\,694$ sources outside the domain of the fitted mixtures; Boolean
columns are \texttt{true}/\texttt{false}.}
\end{table*}

\subsection{Model dependence and measurement errors}
\label{app:laws}
\label{app:mixerr}

We compared the free Voigt pair with alternative
profiles, including dark components fixed from the
single-star reference and lognormal components.
For this comparison, the mixtures were fitted by
unbinned maximum likelihood within $\mathcal{W}$ and
compared using the BIC.
The free Voigt pair is favored for G9-M1.5 T1 and T2.
Other spectral ranges show a greater dependence on
the adopted profiles, particularly where the two
populations overlap.
In T3, the fitted components cannot be securely
associated with distinct dark and bright populations.

The fits describe the observed residual distributions
without deconvolving measurement errors.
Indicative median residual uncertainties are
$0.004$-$0.005$~mag for the single-star reference
from F0 to M1.5, and $0.013$~mag for the
metallicity-conditioned G9-M1.5 hosts.
They are small compared with the fitted component
widths in these ranges.
The steep main sequence amplifies color errors
toward later types: the median residual uncertainty
rises to $0.034$~mag at M1.5-M5.5 and $0.13$~mag
at M5.5 and later, contributing appreciably to the
observed widths. No Gaia-ASOI or Gaia-BDASOI candidates are selected among
M1.5-M5.5 or later-type hosts under the adopted criteria.

The reported probabilities and contamination estimates
therefore describe membership in the fitted populations.
They do not provide individual limits on companion
flux or include uncertainties arising from the choice
of mixture model

During development, we also explored two-component mixtures in
the ($[\mathrm{M/H}]$, $\Delta M_G$) plane, using an earlier implementation
of the reference sequence and sample selection. The decomposition was
sensitive to the adopted profiles where the populations overlapped.
In the K-dwarf ranges with well-separated components, the results were
broadly consistent with the one-dimensional classification after
metallicity conditioning. Fits to the conditioned residuals also showed
substantially reduced metallicity dependence, providing a consistency
check of the correction. We therefore adopted the simpler
one-dimensional treatment. A continuous mixture in
($M_{2,\rm dark}$, $\Delta M_G$) would couple the classification to a
model of the companion-mass distribution subsequently examined in
Sect.~\ref{sec:bddesert}; we instead fitted separate residual distributions
within the broad mass intervals T1--T4.

\paragraph{Extinction.}
The photometry is not corrected for extinction.
For a fixed ridge of local slope $\mu'$, the CMD residual
shifts by $A_G(1-\mu'K)$, where $K=E(G-G_{\rm RP})/A_G$.
The color-dependent coefficients of
\citet{GaiaBabusiaux2018} imply a displacement toward
the overluminous component over G9--M1.5.
For the median candidate extinction,
$A_G\simeq0.03$~mag estimated from \citet{Leike2020},
the displacement is approximately $-0.01$ to $-0.045$~mag.
Because the reference sequence is also uncorrected,
the relevant effect is approximately differential
relative to the reference population.
A sensitivity test applying these differential residual
shifts at fixed classifier calibration and adopted masses
produces additions of 1.8--2.4\% and removals of at most
0.45\% in the candidate and \textsc{gold} samples.
This supports a predominantly exclusionary effect of
neglected extinction on dark-companion candidates.
The test uses only the mapped portion of sightlines
extending beyond the dust-map boundary; a full treatment
would require recalibration using dereddened photometry.
\section{\gaia\ DR4 metallicities and high-resolution spectroscopy}
\label{app:mh_calib}

\begin{figure}
\centering
\includegraphics[width=\columnwidth]{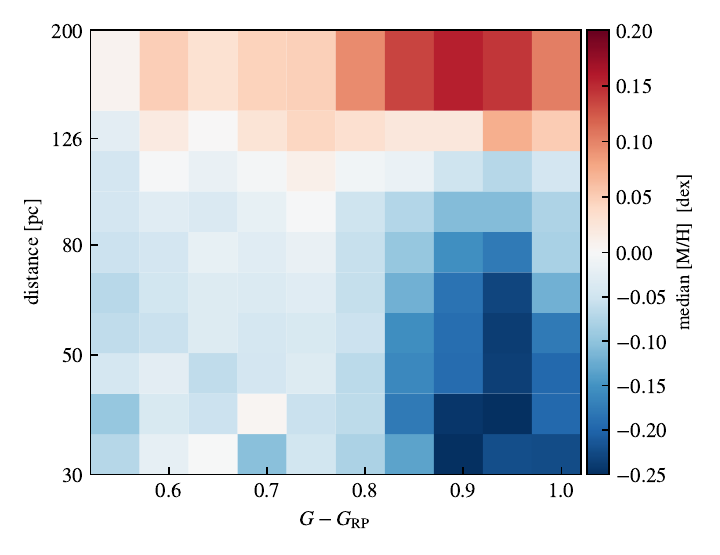}
\caption{Median calibrated GSP-Spec $[\mathrm{M/H}]$ of the gold-like
single dwarfs as a function of color and distance.}
\label{fig:mh_singles_map}
\end{figure}

The metallicity conditioning (Appendix~\ref{app:ridge:cond}) and the
analysis of Sect.~\ref{sec:metallicityeccentricity} use the calibrated
GSP-Spec metallicity, \texttt{mh\_gspspec\_calib}. In the 177\,406
gold-like single dwarfs ($0.52\leq G-G_{\rm RP}<1.02$, $d\leq200$~pc,
quality gate of Table~\ref{tab:gspspec-quality}), the median
$[\mathrm{M/H}]$ rises with distance, by a few hundredths of a dex for
the bluer stars and from about $-0.25$ to $+0.15$~dex for late-K dwarfs
(Fig.~\ref{fig:mh_singles_map}). The rise is present in both the
calibrated and uncalibrated $[\mathrm{M/H}]$, and is steeper in
$[\mathrm{Fe/H}]$ (Fig.~\ref{fig:mh_parallax}); it therefore does not
originate in the calibration.

\begin{figure*}
\centering
\includegraphics[width=\textwidth]{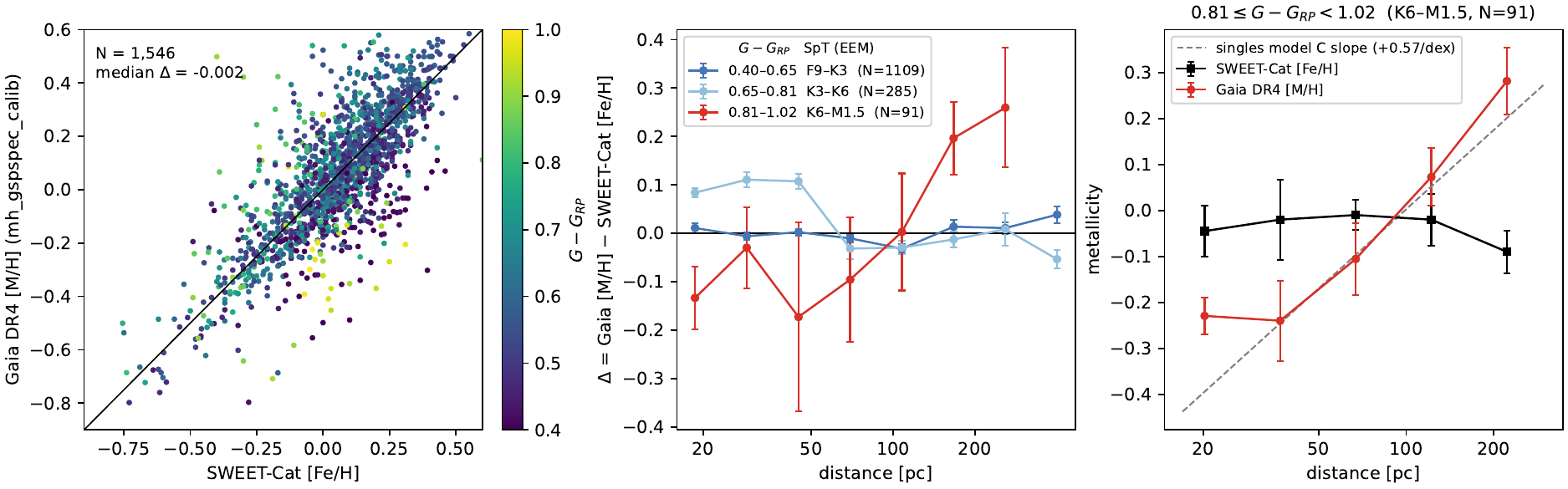}
\caption{\gaia\ DR4 \texttt{mh\_gspspec\_calib} compared with
SWEET-Cat $[\mathrm{Fe/H}]$. \textit{Left}: Star-by-star comparison, colored by
$G-G_{\rm RP}$. Middle: median difference as a function of distance in
three color ranges. \textit{Right}: Median SWEET-Cat and \gaia\ metallicities
of the 91 K6-M1.5 dwarfs as a function of distance. The dashed line is
the distance slope measured in the single stars. Error bars are
standard errors of the median.}
\label{fig:mh_sweetcat}
\end{figure*}

\begin{figure}
\centering
\includegraphics[width=\linewidth]{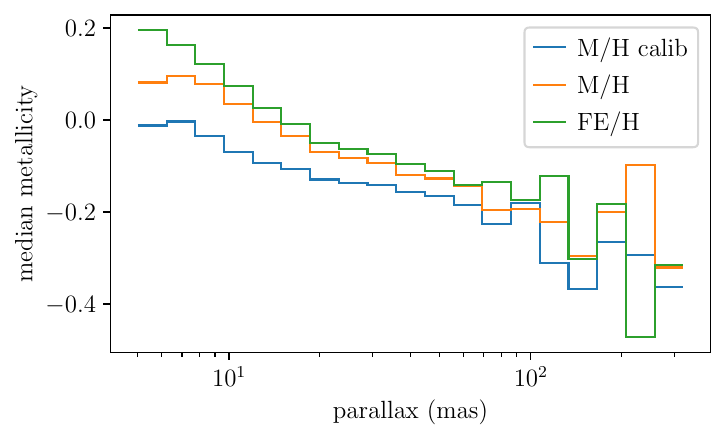}
\caption{Median calibrated $[\mathrm{M/H}]$, uncalibrated
$[\mathrm{M/H}]$, and $[\mathrm{Fe/H}]$ from GSP-Spec as a function of
parallax, for dwarfs with $\varpi>5$~mas.
}
\label{fig:mh_parallax}
\end{figure}

We compared these values with the homogeneous high-resolution
$[\mathrm{Fe/H}]$ of SWEET-Cat \citep{Santos2013,Sousa2021} for the
1\,546 stars in common that pass the same quality gate
(Fig.~\ref{fig:mh_sweetcat}). The median difference is $-0.002$~dex,
with a robust dispersion of 0.12~dex. For F9-K3 dwarfs, the two scales
agree to within about 0.04~dex at all distances. For the 91 K6-M1.5
dwarfs, the SWEET-Cat metallicities are flat with distance, whereas the
\gaia\ values of the same stars rise from about $-0.23$~dex at 20~pc to
$+0.28$~dex at 200~pc. At least for these colors, the trend in the
single stars is therefore a measurement effect, not a property of the
stellar population.

The calibration of GSP-Spec metallicities for late-K and early-M dwarfs
would benefit from a large, homogeneously observed and analyzed
high-resolution spectroscopic reference sample, which would also fix
the amplitude of the metallicity contrast discussed in
Sect.~\ref{sec:metallicityeccentricity} on an absolute scale.

\section{First-order completeness estimation}
\def\Ngoldlike{179,197}

\label{app:completeness}

\begin{figure}
    \centering
    \includegraphics[width=\linewidth]{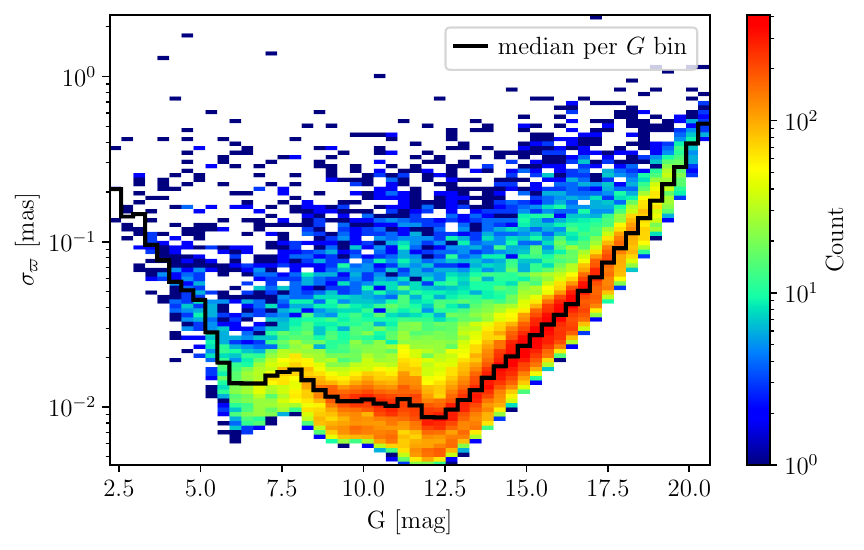}
    \caption{Parallax uncertainty as a function of $G$ magnitude for the sources in the \textsc{strict} restricted to 200~pc and with a S/N on the parallax ($\varpi/\sigma_\varpi$) larger than 10.
    The black line shows the median per $G$ bin,
    which is used as a proxy for the astrometric precision in Appendix~\ref{app:completeness}.}
    \label{fig:prec_Gmag}
\end{figure}

\begin{figure}
    \centering
    \includegraphics[width=\linewidth]{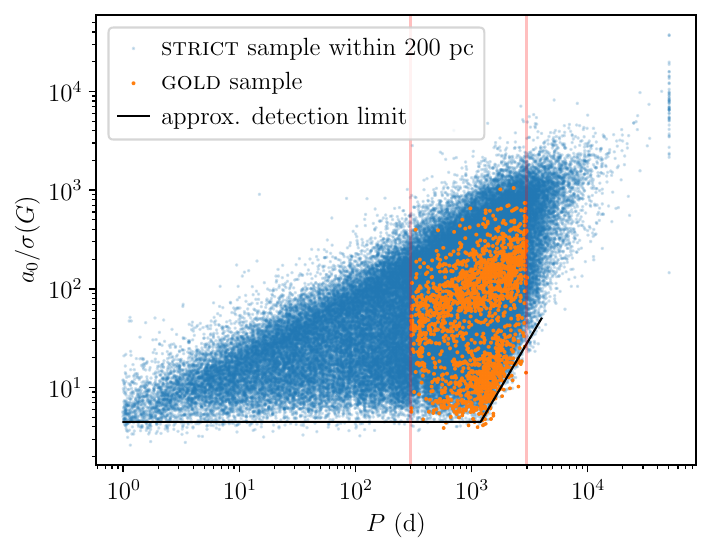}
    \caption{S/N of the signal as a function of orbital period,
    for all detection from the \textsc{strict} sample of K1A0 solutions restricted to 200~pc,
    and with a S/N on the parallax ($\varpi/\sigma_\varpi$) higher than 10.
    The S/N is computed as the semimajor axis of the signal normalized by $\sigma{G}$,
    which is a proxy for the astrometric precision (see Fig.~\ref{fig:prec_Gmag}).
    Sources belonging to the \textsc{gold} sample are shown in orange.
    The red vertical lines highlight the 300-3000~d interval over which the
    \textsc{gold} sample is restricted.
    The black lines highlight approximated detection limits.}
    \label{fig:detection_limit}
\end{figure}

\begin{figure}
    \centering
    \includegraphics[width=\linewidth]{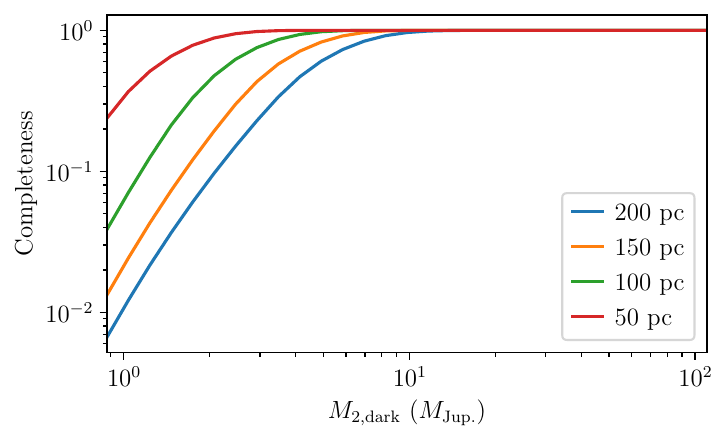}
    \caption{Estimated detection probability as a function of companion mass for the
    \textsc{gold}-like sample.
    We assume a log-uniform distribution of periods over the 300-3000~d interval.}
    \label{fig:completeness}
\end{figure}

\begin{figure}
    \centering
    \includegraphics[width=\linewidth]{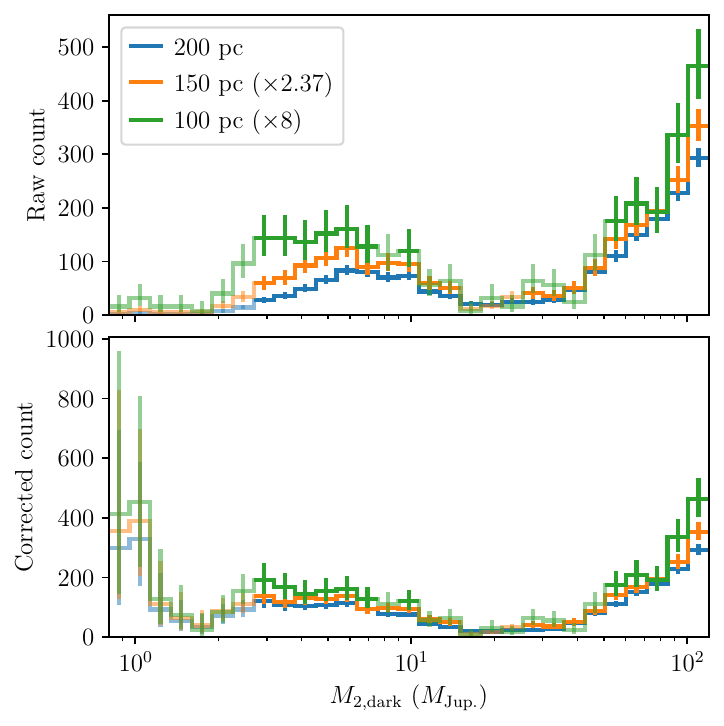}
    \caption{\textit{Top}: Raw histograms of the companion masses in the full \textsc{gold} sample (200~pc) and in subsamples within 150 and 100~pc.
    \textit{Bottom}: Corrected histograms accounting for the completeness in each volume-limited sample.
    In both raw and corrected histograms, the 150 and 100~pc histograms are rescaled by the volume ratio to be directly comparable with the full 200~pc sample.
    Error bars are estimated from the Poisson 1$\sigma$ confidence interval of the raw counts.
    Bins with fewer than 15 raw counts are shown in light color and are particularly subject to small number statistics.}
    \label{fig:hist_m2_corr_dist}
\end{figure}

In order to roughly assess the completeness of our \textsc{gold} sample, we
first looked at the typical precision of our astrometric time series,
and compared it with the typical semimajor axis of the signals we detected.

We first worked on the \textsc{strict} sample of K1A0 solutions restricted to 200~pc,
and with a S/N on the parallax ($\varpi/\sigma_\varpi$) larger than 10.
Figure~\ref{fig:prec_Gmag} shows the uncertainty on the parallax
as a function of the $G$ magnitude for the sources in this sample.
We used the uncertainty on the parallax and not on the semimajor axis,
because it is less correlated with other orbital elements (period, eccentricity),
and thus gives a better estimate of the typical precision we can achieve with a given time series.
We extracted the median uncertainty per $G$ magnitude bin and call it $\sigma(G)$.
This provides us with a proxy for the astrometric precision for any source,
independently of the chosen astrometric model.
We show in Fig.~\ref{fig:detection_limit} the S/N (semimajor axis over $\sigma(G)$)
as a function of the period of the companion for all the sources in our sample.
We estimated rough detection limits from this plot:
\begin{itemize}
    \item $a_0/\sigma(G) > 4.5$,\quad for $P<1200$~d,
    \item $a_0/\sigma(G) > 4.5 (P/1200)^2$,\quad for $P\geq 1200$~d.
\end{itemize}
Sources from the \textsc{gold} sample (which is a subset of the sample we considered here)
are also shown in Fig.~\ref{fig:detection_limit} and follow the
same detection limits.
We stress here that these detection limits are only first-order estimates
and disregard many effects, such as the eccentricity and inclination of the orbits.

We then constructed a reference \textsc{gold}-like sample of stars, with similar criteria as for the \textsc{gold} sample:
\begin{itemize}
    \item within 200~pc,
    \item S/N on the parallax: $\varpi/\sigma_\varpi>10$,
    \item Number of visibility periods: \texttt{visibility\_periods\_used} $\geq 15$,
    \item Color: $G - G_{RP} \in [0.52, 1.02[$,
    \item GSP-Spec quality criteria from Table~\ref{tab:gspspec-quality},
    \item $\pdark>0.9$ and $C_{\rm bright}<0.1$,
\end{itemize}
but adding to the \textsc{gold} sample all sources with single star solutions from
the \texttt{all\_source\_astrometry} table matching these criteria.
We obtained \Ngoldlike{} \textsc{gold}-like sources.

For each star in the sample, we estimated its mass by interpolation
from the empirical dwarf sequence as a function of $G - G_{RP}$
\citep{Mamajek2022}, following the same approach as for the \textsc{gold} sample.
We then computed for a grid of companion mass, the minimum ($P_\mathrm{min}(M_2)$)
and maximum ($P_\mathrm{max}(M_2)$) periods for which
a companion could be detected using the approximate detection limit of Fig.~\ref{fig:detection_limit}. To compute this period range, we took into account the parallax, the estimated mass of the star,
and the approximate precision $\sigma(G)$ calculated from the $G$ magnitude.
Since we only considered companion in the range $[300, 3000]$~d for the \textsc{gold} sample,
we also restricted the minimum and maximum periods to this range.
Assuming a log-uniform prior over $[300, 3000]$~d,
the probability of detecting a companion of a given mass $M_2$ is $p_\mathrm{detect} = \log_{10}(P_\mathrm{max}(M_2)/P_\mathrm{min}(M_2))$.
We show in Fig.~\ref{fig:completeness} the overall probability of detecting companions in the
full \textsc{gold}-like sample as a function of the companion mass.
We also show the same probability for the subsamples of sources within 150, 100, and 50~pc.
As expected, the most massive companions should always be detected even at 200~pc,
but the lowest-mass companions are mostly detected close-by.
We used this completeness estimate to correct the companion mass histogram,
by simply dividing the counts in each bin by the completeness.
We applied the same reasoning to estimate the completeness of the \textsc{gold}-like sample
as a function of the mass-ratio ($q$, instead of companion mass)
and corrected the corresponding histogram.
The results are shown in Fig.~\ref{fig:g9m15-m2dist} for the full \textsc{gold} sample (within 200~pc).

We additionally performed the same correction for the \textsc{gold} subsamples within 150~pc and 100~pc,
using the corresponding completeness factors as a function of the companion mass.
The raw and corrected histograms are compared in Fig.~\ref{fig:hist_m2_corr_dist}.
When looking at the raw histograms (Fig.~\ref{fig:hist_m2_corr_dist}, top),
we observe a deficit of low-mass companions in the range 3-10~$M_\mathrm{Jup.}$ in the full sample (200~pc),
compared to the subsamples.
This is because low-mass companions are very difficult to detect close to 200~pc.
The corrected histogram (Fig.~\ref{fig:hist_m2_corr_dist}, bottom) are much closer to each other,
and overall compatible.
The subsample at 50~pc is not shown in Fig.~\ref{fig:hist_m2_corr_dist}
since it provides noisy (but compatible) results, due to small number statistics.

The results obtained below 3~$M_\mathrm{Jup.}$ are subject to small number statistics since the counts per bin are below 15 even for the full sample, and the completeness is rapidly decreasing (see Fig.~\ref{fig:completeness}).
Therefore, the features observed in this regime should be interpreted with care.

We stress that this completeness correction is only a first order approximation and
a more in-depth analysis would be necessary to account for all parameters affecting the detection
probability (spurious signals preventing detection, orbital eccentricity, inclination, etc.).
In particular, the corrected counts of Figs.~\ref{fig:g9m15-m2dist} and~\ref{fig:hist_m2_corr_dist} should not be compared directly with the total number of sources in the \textsc{gold}-like sample (\Ngoldlike) since we did not assess
the fraction of these sources affected by systematics and/or spurious scan-angle related signals,
which would have been completely rejected by the detection pipeline.

However, the fact that the corrected histograms for the full sample (200~pc) and for the subsamples at 150 and 100~pc do match, is encouraging and shows that our correction indeed account for the main effect affecting the companion mass distribution (relative occurrence).
Indeed, the effective volume in which we detect companions strongly depends on the companion mass.
While the highest mass companions can be found up to 200~pc, the lowest-mass companions are only found close-by.
The rough completeness correction we applied does account for this relative effect.

\section{RVS-astrometry joint fit verifications}
\label{app:jointRVfit}

\begin{figure}
    \centering
    \includegraphics[width=\linewidth]{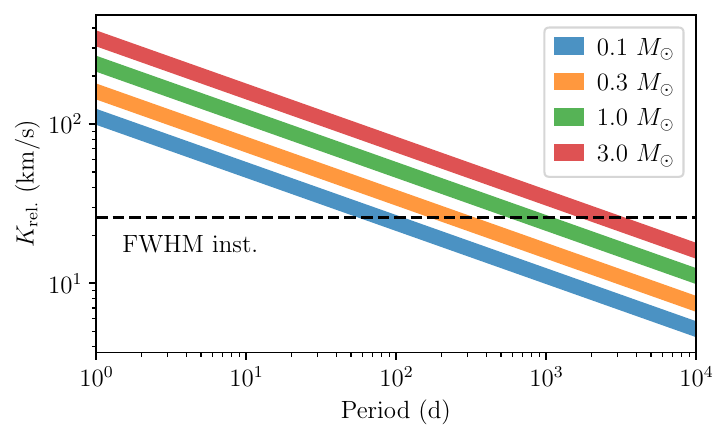}
    \caption{Relative RV semi-amplitude as a function of orbital period for different primary star masses.
    The filled area correspond to the range of possible companion mass, from a particle (lower bound) to an equal mass binary (upper bound).
    The orbits are assumed circular and edge-on.}
    \label{fig:RVrel_Period}
\end{figure}

\begin{figure}
    \centering
    \includegraphics[width=\linewidth]{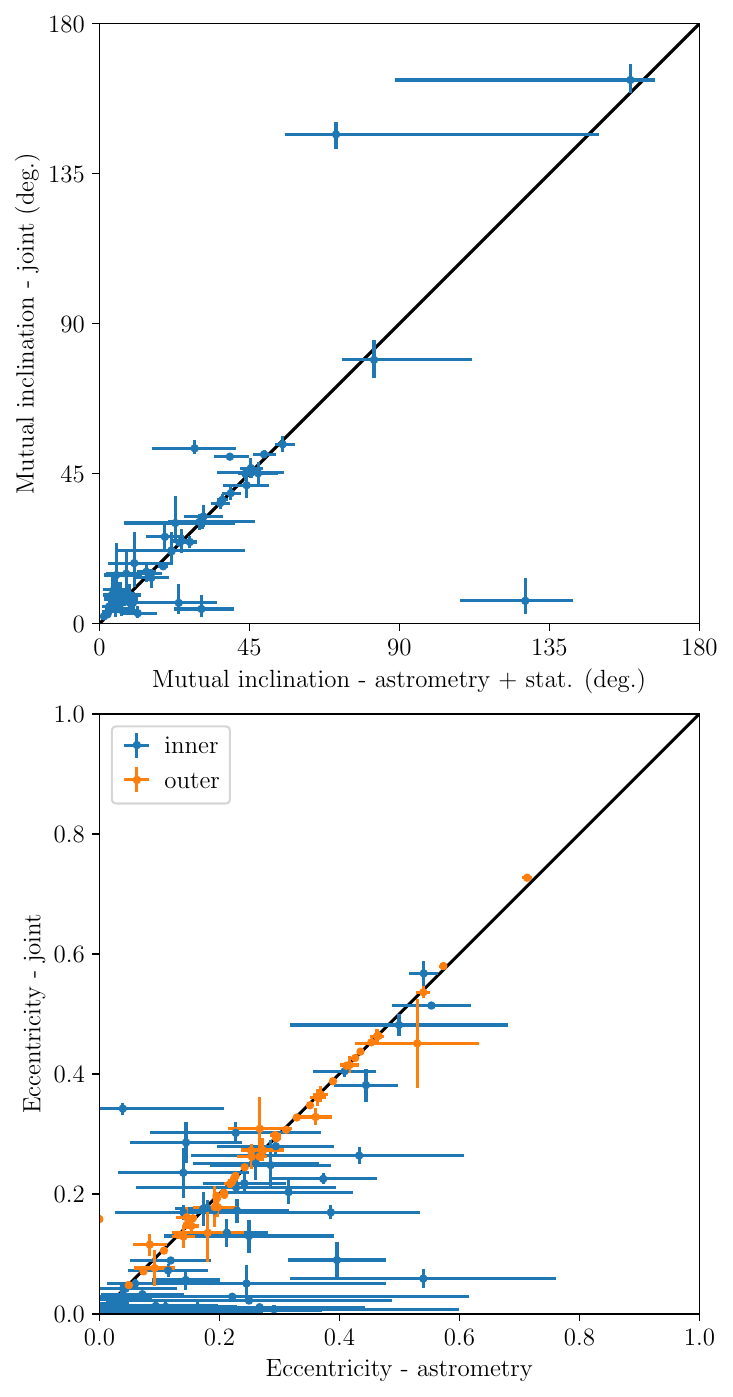}
    \caption{Comparison of the mutual inclination (\textit{top}) and eccentricities (\textit{bottom}) derived with astrometry alone (x-axis) and with a combined astrometry+RVS fit (y-axis), for the 51 three-body systems for which we did a combined astrometry+RVS fit and that pass our strict filters.
    For the mutual inclinations, the astrometry-alone values are the median and 1$\sigma$ quantiles of the posteriors of our statistical method.
    The astrometry-alone eccentricities are the maximum-likelihood estimates and uncertainties provided in the archive.
    For the combined fit, the median and quantiles at 1$\sigma$ from the MCMC are shown.}
    \label{fig:jointfit_J_e_comp}
\end{figure}

\begin{figure}
    \centering
    \includegraphics[width=\linewidth]{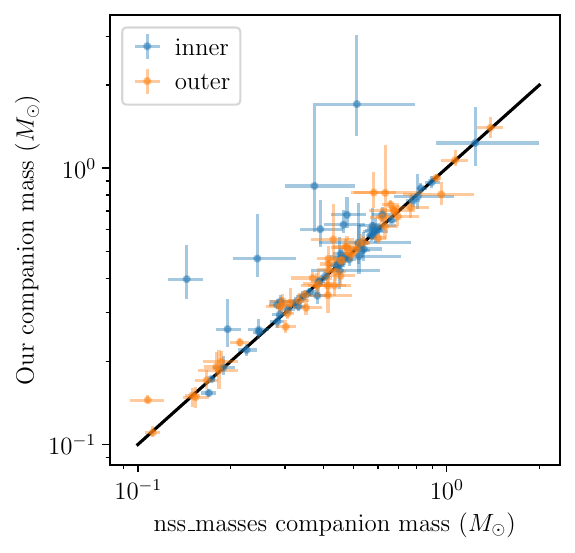}
    \caption{Comparison of our companion mass estimates for the 60 three-body systems for which we performed a combined astrometry+RVS fit.
    The \nssMasses estimates are lacking for 6 inner and 7 outer companions, which are thus not shown here.
    The median and quantiles at 1$\sigma$ from the MCMC are shown.}
    \label{fig:jointfit_nss_mass_comp}
\end{figure}

\begin{figure}
    \centering
    \includegraphics[width=\linewidth]{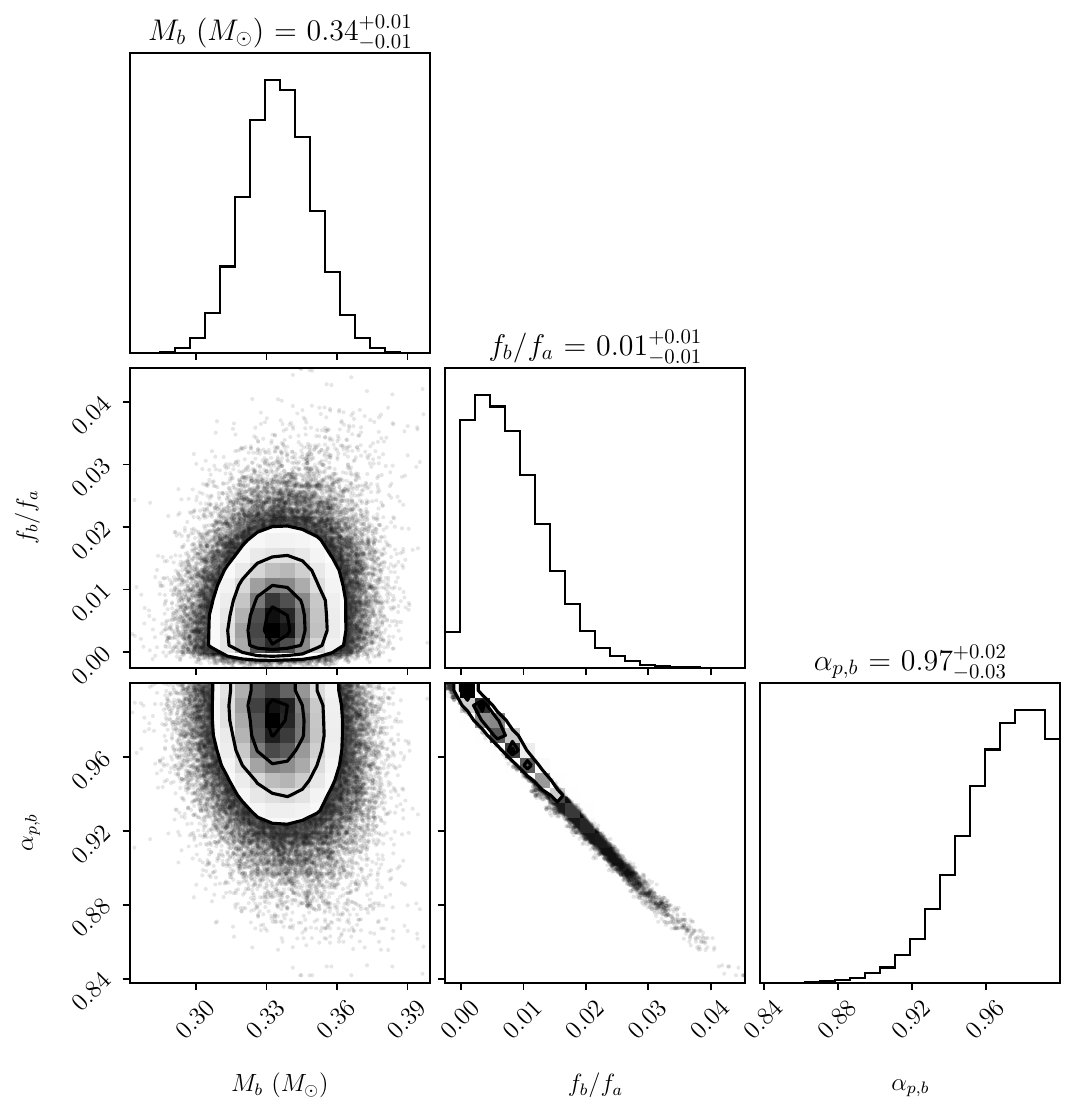}
    \includegraphics[width=\linewidth]{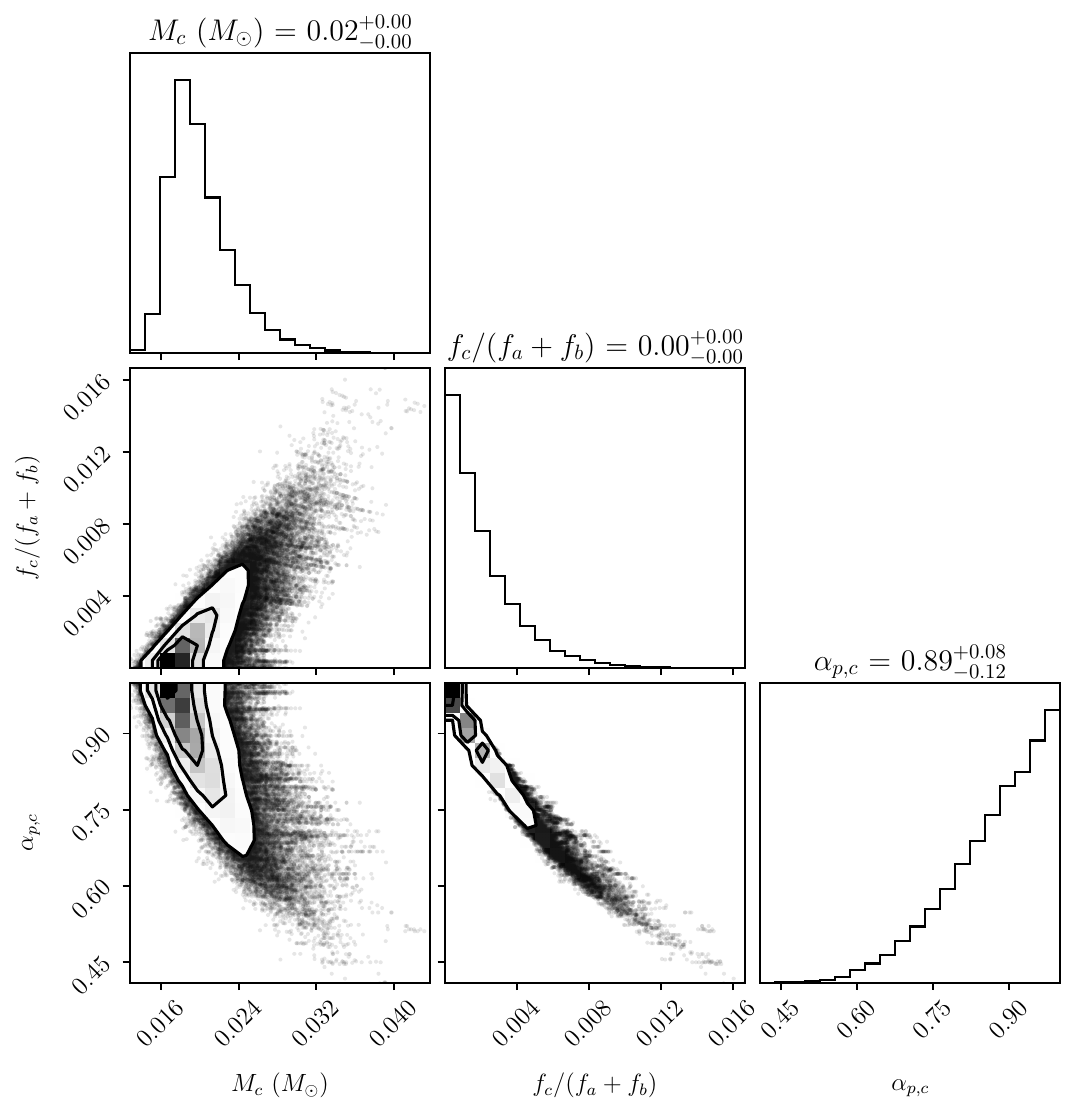}
    \caption{Corner plots of the MCMC posteriors for the masses, flux ratios, and photo-center's orbit scaling factor
    for the inner (\textit{top}) and outer (\textit{bottom}) companions of \circumpla{} (\circumplaid).}
    \label{fig:HD224810_corner_masses}
\end{figure}

\begin{figure}
    \centering
    \includegraphics[width=\linewidth]{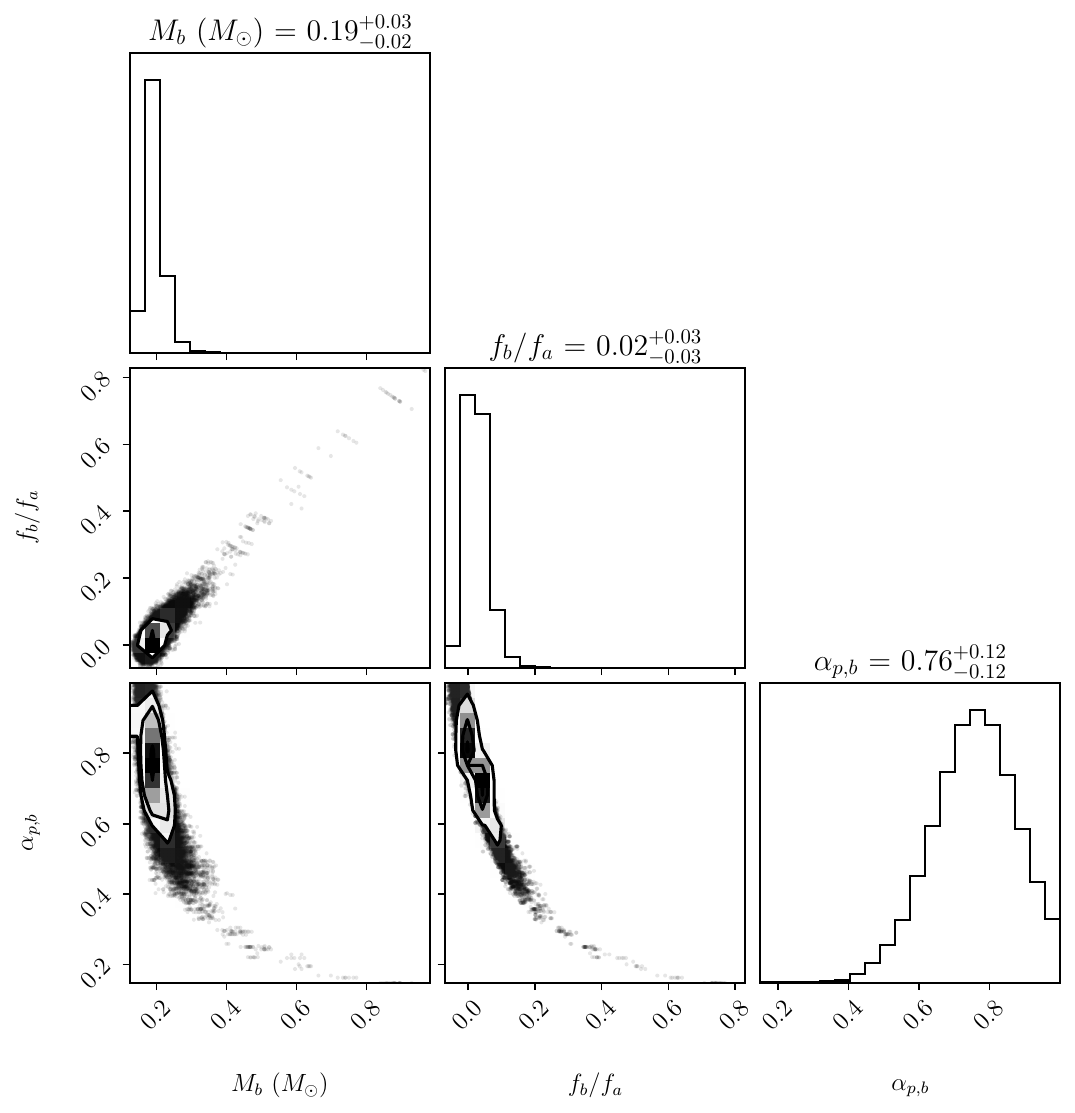}
    \includegraphics[width=\linewidth]{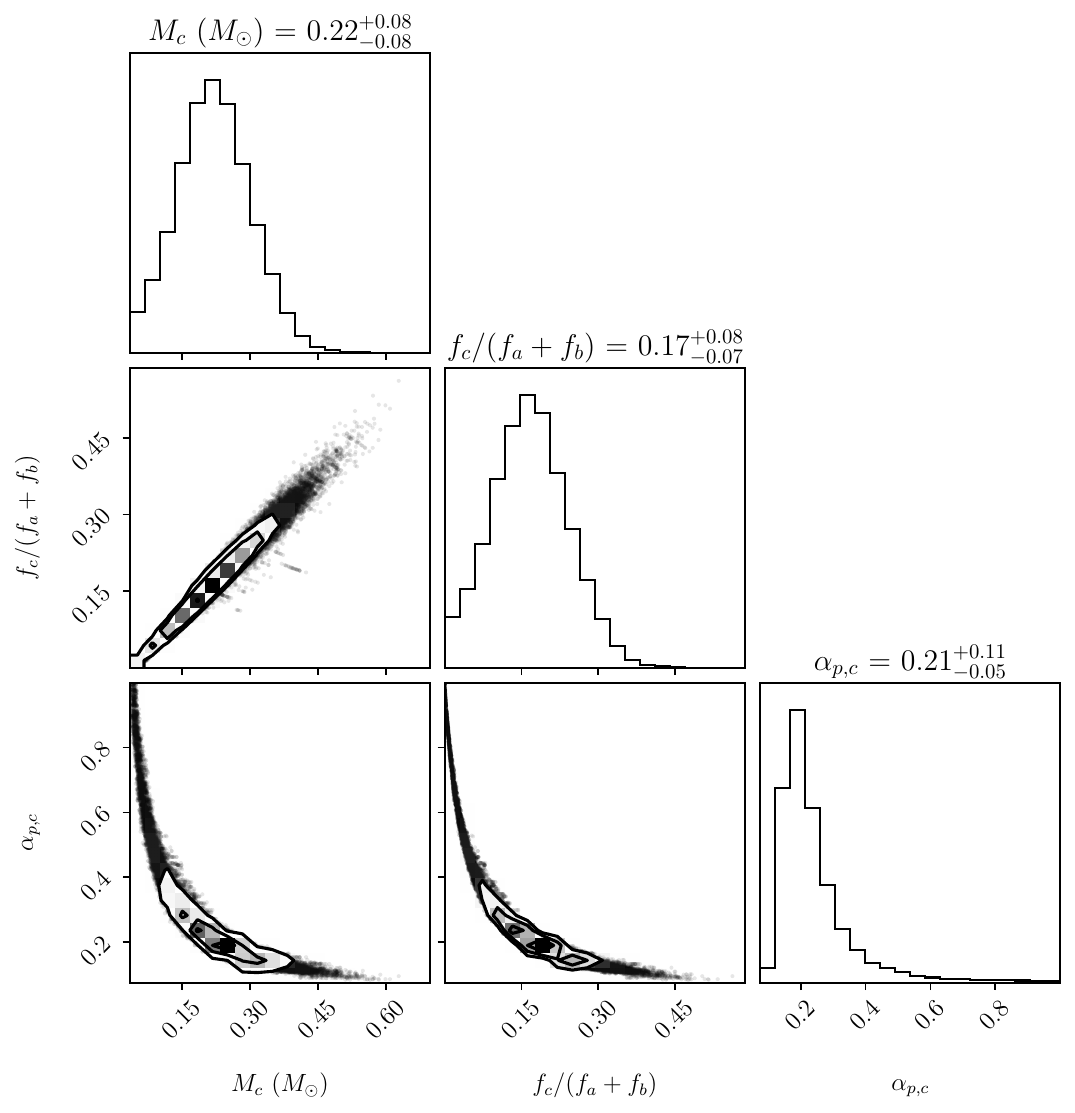}
    \caption{Same as Fig.~\ref{fig:HD224810_corner_masses} but for \invalidbd.}
    \label{fig:5067447679929532032_corner_masses}
\end{figure}

We performed some verifications on the RVS-astrometry joint fits described in Sect.~\ref{sec:jointRVfit}.

\subsection{Relative RV between primary and companions and RVS extraction}
\label{app:relativeRV}

In many cases, while the astrometry is sensitive to the photocentric motion,
the RVS remains sensitive to the primary star motion.
Figure~\ref{fig:RVrel_Period} shows the expected relative RV semi-amplitude ($K_\mathrm{rel.}$) between the primary and the secondary component for different primary masses, and as a function of the orbital period.
This relative RV is to be compared with the typical spectral line width.
The RVS median resolving power is $R=11,500$ \citep[see][]{cropper_2018_gaia},
which corresponds to a FWHM of about 26~km/s.
In addition to this instrumental FWHM, the spectral line broadening (vbroad),
in particular due to the rotational broadening ($v\sin i$) might significantly increase the line width
for rapid rotators.
For relative RV semi-amplitudes on the order of the total FWHM (instrumental + vbroad) or larger,
a companion with a flux ratio close to one (close to equal-mass) should be detected as an SB2.
Moreover, if the flux ratio is lower but non-negligible, the extracted RV should remain mostly unaffected by the secondary, and should correspond to the primary motion.

In Fig.~\ref{fig:RVrel_Period} we assume circular and edge-on orbits,
but based on the astrometric orbit, we can take into account the eccentricity and inclination
to estimate the relative RV semi-amplitude, and compare this value with the instrumental FWHM and the vbroad of the source.
For outer companions in three-body systems, the relative semi-amplitude corresponds to its orbit around the center of mass of the two inner bodies.
Thus, when estimating the typical separation between the primary spectral lines and the outer companion spectral lines,
one must account for the barycentric RV semi-amplitude of the primary due to the inner companion in addition to the relative RV of the outer companion.

\subsection{Comparison of \texttt{SB1SB1} cross-match fits with DR4 catalogs}
\label{app:sb1sb1}

We note that 51 out of the 60 targets studied in Sect.~\ref{sec:jointRVfit} pass our strict filters.
We show in Fig.~\ref{fig:jointfit_J_e_comp} (top) a comparison of the mutual inclinations derived from astrometry alone with our statistical approach, and the ones obtained from the combined fit of astrometry and RVs for these 51 targets.
We also compare (Fig.~\ref{fig:jointfit_J_e_comp}, bottom) the eccentricities obtain from astrometry alone and from the combined fit.
The inner eccentricities are much better constrained with the combined fit while the gain for the outer eccentricities is limited.
Indeed, the astrometric amplitude increases with the period, while the RV amplitude decreases.
Therefore, the S/N of outer companions is typically higher in astrometry while the S/N of inner companions is higher in RVs.

Figure~\ref{fig:jointfit_q_fluxratio} shows the 60 systems in the mass ratio - flux ratio plane,
while Fig.~\ref{fig:jointfit_nss_mass_comp} shows the comparison of the masses we derive here with those of
the \nssMasses table.

\subsection{Mass, flux-ratio, and photocenter scaling factor posteriors for \circumpla{} and \invalidbd{}}
\label{app:K2corner}

We show in Figs.~\ref{fig:HD224810_corner_masses} and~\ref{fig:5067447679929532032_corner_masses}
the posteriors for the masses, flux ratios,
and photocenter orbit scaling factor ($\alpha_{p,k}$)
for \circumpla{} (\circumplaid) and \invalidbd, respectively.
The scaling factors $\alpha_{p,k}$ are the parameters directly explored in the MCMC, while
the two others are derived parameters.
We see that for \circumpla{} (Fig.~\ref{fig:HD224810_corner_masses}) the scaling factors for both orbits
are compatible with 1, and thus compatible with the companions being dark.
On the contrary, for \invalidbd{} (Fig.~\ref{fig:5067447679929532032_corner_masses}),
these factors, especially for the outer orbit, are constrained to significantly lower values,
hinting toward bright companions.

\clearpage
\onecolumn

\section{Kepler-1541: Orbital and physical posteriors from the Gaia DR4 astrometry}
\label{app:kepler1541corner}

\begin{figure}[H]
    \centering
    \includegraphics[width=\linewidth]{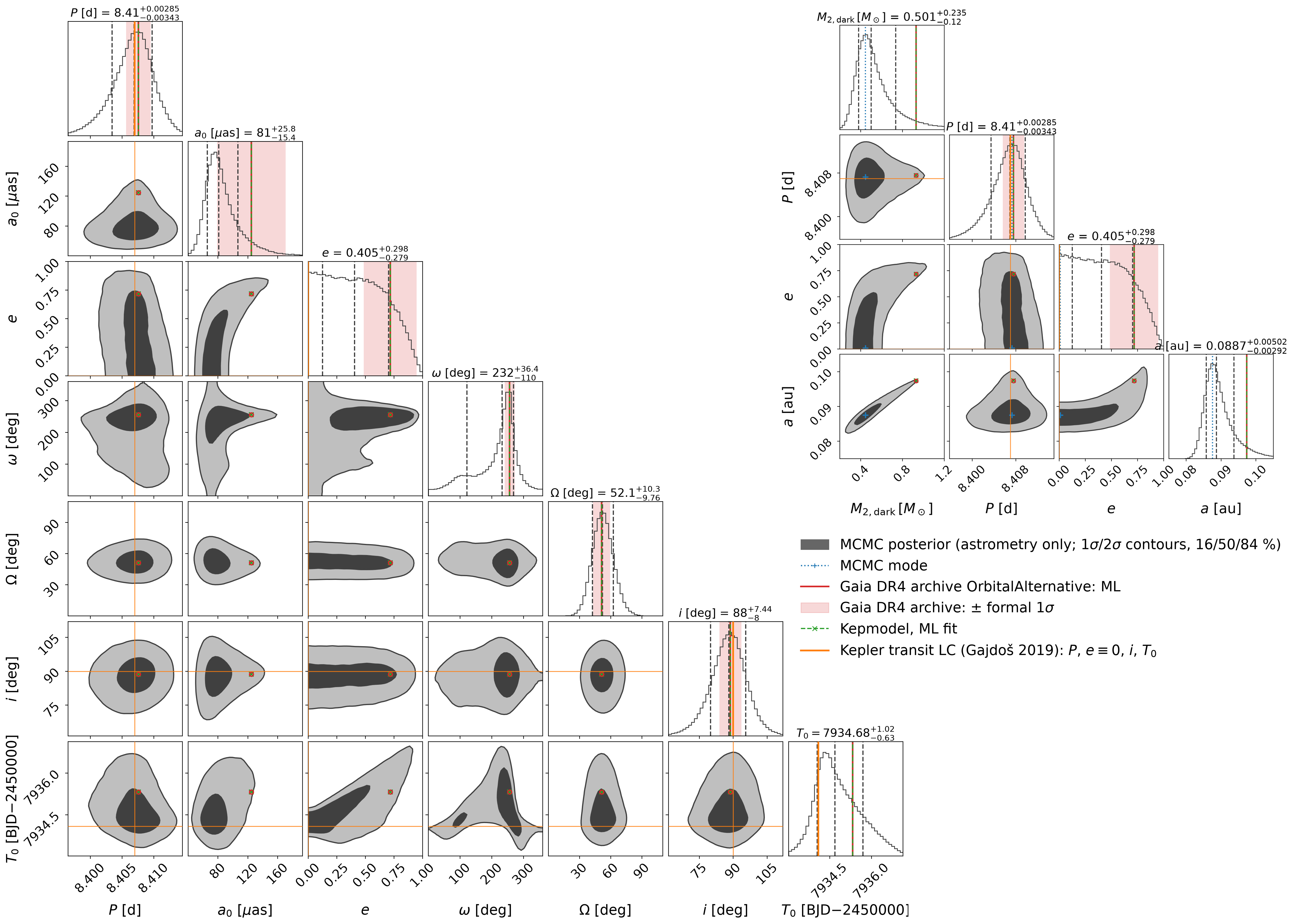}
    \caption{Posterior distributions for Kepler-1541
(Sect.~\ref{sec:kepler1541}) from Gaia DR4 epoch astrometry alone.
\textit{Lower left:} Orbital parameters, with the catalog
\texttt{OrbitalAlternative} solution and the \texttt{kepmodel}
maximum-likelihood refit overlaid. The node is folded onto
$\Omega\in[-40\degr,140\degr)$; $\omega$ refers to the photocenter
orbit, and $T_0$ is the companion inferior-conjunction time nearest
J2017.5. \textit{Upper right:} Companion parameters
($M_{2,\rm dark}$, $P$, $e$, $a$) from the same fit, assuming
negligible companion light and $M_1=0.813\pm0.025\,M_\odot$
\citep{FultonPetigura2018}. The \textit{Kepler} ephemeris \citep{Gajdos2019}
and DR25 transit-model values are shown for comparison and were not
imposed as priors.}
    \label{fig:kepler1541_corner}
\end{figure}

\clearpage
\section{PDS 70: Orbital posterior from the Gaia DR4 astrometry}
\label{app:pds70corner}

\begin{figure}[H]
    \centering
    \includegraphics[width=\linewidth]{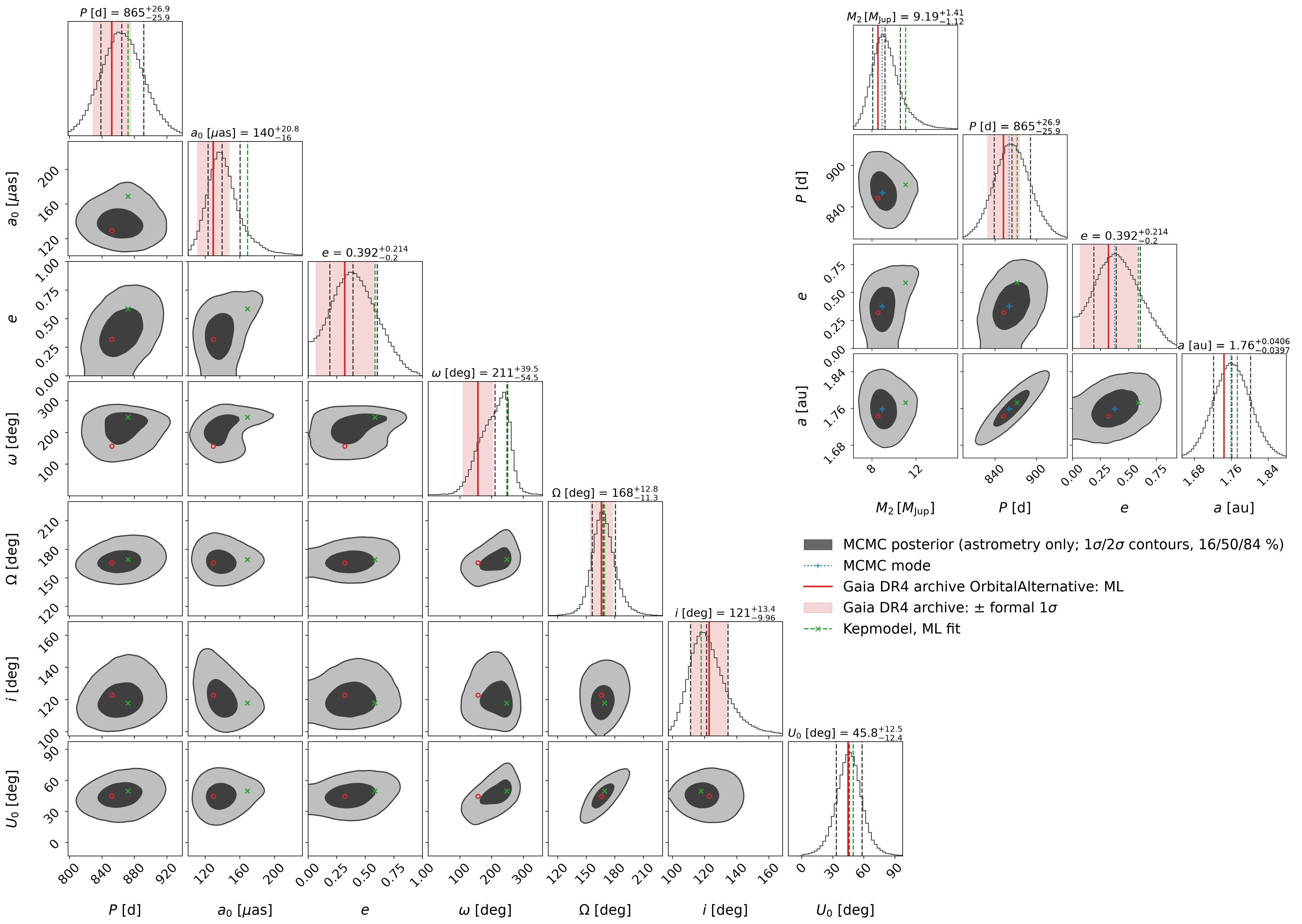}
\caption{Posterior distributions for the inner companion of PDS~70
(Sect.~\ref{sec:pds70}) from Gaia DR4 epoch astrometry alone.
\textit{Lower left:} Orbital parameters, with the catalog
\typeOrbAlt\ solution and the \texttt{kepmodel} maximum-likelihood
refit overlaid. The node is folded onto
$\Omega\in[75\degr,255\degr)$; $\omega$ refers to the photocenter
orbit, and $U_0=M_0+\omega$ is the mean argument of latitude at
J2017.5. \textit{Upper right:} Companion parameters ($M_2$, $P$, $e$,
$a$) from the same fit, assuming negligible companion light and
$M_1=0.966\pm0.030\,M_\odot$ (\citealt{Trevascus2025}, rescaled to the
DR4 parallax).}
    \label{fig:pds70_corner}
\end{figure}


\begin{thebibliography}{106}
\expandafter\ifx\csname natexlab\endcsname\relax\def\natexlab#1{#1}\fi

\bibitem[{An {et~al.}(2025)An, Brandt, Brandt, \& Venner}]{An2025}
An, Q., Brandt, T.~D., Brandt, G.~M., \& Venner, A. 2025, \apjs, 280, 61

\bibitem[{Arenou {et~al.}(2023)Arenou, Babusiaux, Barstow, Faigler, Jorissen,
  Kervella, Mazeh, Mowlavi, Panuzzo, Sahlmann, Shahaf, Sozzetti,
  {et~al.}}]{arenou2023}
Arenou, F., Babusiaux, C., Barstow, M.~A., {et~al.} 2023, A\&A, 674, A34

\bibitem[{{Arenou} \& {et al.}(2026{\natexlab{a}})}]{DR4-DPACP-216}
{Arenou}, F. \& {et al.} 2026{\natexlab{a}}, \aap, Gaia DR4 SI

\bibitem[{{Arenou} \& {et al.}(2026{\natexlab{b}})}]{2026gdr4.reptE..11A}
{Arenou}, F. \& {et al.} 2026{\natexlab{b}}, {Gaia DR4 documentation Chapter
  11: Non-single stars}, Gaia DR4 documentation, European Space Agency; Gaia
  Data Processing and Analysis Consortium. Online at
  \url{https://gea.esac.esa.int/archive/documentation/GDR4/index.html}, id. 11

\bibitem[{{Audard} {et~al.}(2026){Audard}, {Eyer}, \& {et
  al.}}]{2026gdr4.reptE..15A}
{Audard}, M., {Eyer}, L., \& {et al.} 2026, {Gaia DR4 documentation Chapter 15:
  Variability}, Gaia DR4 documentation, European Space Agency; Gaia Data
  Processing and Analysis Consortium. Online at
  \url{https://gea.esac.esa.int/archive/documentation/GDR4/index.html}, id. 15

\bibitem[{{Avenhaus} {et~al.}(2018){Avenhaus}, {Quanz}, {Garufi}, {Perez},
  {Casassus}, {Pinte}, {Bertrang}, {Caceres}, {Benisty}, {Dominik},
  {et~al.}}]{Avenhaus2018}
{Avenhaus}, H., {Quanz}, S.~P., {Garufi}, A., {et~al.} 2018, \apj, 863, 44

\bibitem[{Babusiaux {et~al.}(2018)Babusiaux, {van Leeuwen}, Barstow, Jordi,
  Vallenari, Bossini, Bressan, Cantat-Gaudin, {van Leeuwen},
  {et~al.}}]{GaiaBabusiaux2018}
Babusiaux, C., {van Leeuwen}, F., Barstow, M.~A., {et~al.} 2018, \aap, 616, A10

\bibitem[{{Bailer-Jones} \& Kreidberg(2026)}]{BailerJonesKreidberg2026}
{Bailer-Jones}, C. A.~L. \& Kreidberg, L. 2026, A\&A, 708, A249

\bibitem[{Barbato {et~al.}(2023)Barbato, S{\'e}gransan, Udry, Unger, Bouchy,
  Lovis, Mayor, Pepe, Queloz, Santos, {et~al.}}]{Barbato2023}
Barbato, D., S{\'e}gransan, D., Udry, S., {et~al.} 2023, A\&A, 674, A114

\bibitem[{{Bohn} {et~al.}(2022){Bohn}, {Benisty}, {Perraut}, {van der Marel},
  {W{\"o}lfer}, {van Dishoeck}, {Facchini}, {Manara}, {Teague}, {Francis},
  {Berger}, {Garcia-Lopez}, {Ginski}, {Henning}, {Kenworthy}, {Kraus},
  {M{\'e}nard}, {M{\'e}rand}, \& {P{\'e}rez}}]{Bohn2022}
{Bohn}, A.~J., {Benisty}, M., {Perraut}, K., {et~al.} 2022, \aap, 658, A183

\bibitem[{Bonfils {et~al.}(2005)Bonfils, Delfosse, Udry, Santos, Forveille, \&
  S{\'e}gransan}]{Bonfils2005}
Bonfils, X., Delfosse, X., Udry, S., {et~al.} 2005, \aap, 442, 635

\bibitem[{{Borkovits} {et~al.}(2016){Borkovits}, {Hajdu}, {Sztakovics},
  {Rappaport}, {Levine}, {B{\'\i}r{\'o}}, \&
  {Klagyivik}}]{borkovits_2016_comprehensive}
{Borkovits}, T., {Hajdu}, T., {Sztakovics}, J., {et~al.} 2016, \mnras, 455,
  4136

\bibitem[{Campbell {et~al.}(1988)Campbell, Walker, \& Yang}]{Campbell1988}
Campbell, B., Walker, G.~A.~H., \& Yang, S. 1988, ApJ, 331, 902

\bibitem[{Chabrier {et~al.}(2023)Chabrier, Baraffe, Phillips, \&
  Debras}]{Chabrier2023}
Chabrier, G., Baraffe, I., Phillips, M., \& Debras, F. 2023, \aap, 671, A119

\bibitem[{Chevalier {et~al.}(2023)Chevalier, Babusiaux, Merle, \&
  Arenou}]{Chevalier2023}
Chevalier, S., Babusiaux, C., Merle, T., \& Arenou, F. 2023, \aap, 678, A19

\bibitem[{{Christiaens} {et~al.}(2024){Christiaens}, {Samland}, {Henning},
  {Portilla-Revelo}, {Perotti}, {Matthews}, {Absil}, {Decin}, {Kamp},
  {Boccaletti}, {Tabone}, {Marleau}, {van Dishoeck}, {G{\"u}del}, {Lagage},
  {Barrado}, {Caratti o Garatti}, {Glauser}, {Olofsson}, {Ray}, {Scheithauer},
  {Vandenbussche}, {Waters}, {Arabhavi}, {Grant}, {Jang}, {Kanwar},
  {Schreiber}, {Schwarz}, {Temmink}, \& {{\"O}stlin}}]{Christiaens2024}
{Christiaens}, V., {Samland}, M., {Henning}, T., {et~al.} 2024, \aap, 685, L1

\bibitem[{{Cropper} {et~al.}(2018){Cropper}, {Katz}, {Sartoretti}, {Prusti},
  {de Bruijne}, {Chassat}, {Charvet}, {Boyadjian}, {Perryman}, {Sarri}, {Gare},
  {Erdmann}, {Munari}, {Zwitter}, {Wilkinson}, {Arenou}, {Vallenari},
  {G{\'o}mez}, {Panuzzo}, {Seabroke}, {Allende Prieto}, {Benson}, {Marchal},
  {Huckle}, {Smith}, {Dolding}, {Jan{\ss}en}, {Viala}, {Blomme}, {Baker},
  {Boudreault}, {Crifo}, {Soubiran}, {Fr{\'e}mat}, {Jasniewicz}, {Guerrier},
  {Guy}, {Turon}, {Jean-Antoine-Piccolo}, {Th{\'e}venin}, {David}, {Gosset}, \&
  {Damerdji}}]{cropper_2018_gaia}
{Cropper}, M., {Katz}, D., {Sartoretti}, P., {et~al.} 2018, \aap, 616, A5

\bibitem[{Cui {et~al.}(2026)Cui, Xiao, Feng, Liu, Nayakshin, Hall, Guo, Lai,
  Ogihara, Rui, Boss, Butler, \& Xuan}]{Cui2026}
Cui, K., Xiao, G.-Y., Feng, F., {et~al.} 2026, Proceedings of the National
  Academy of Sciences, 123, e2524764123

\bibitem[{{Delisle}(2026)}]{delisle_2026_uncovering}
{Delisle}, J.-B. 2026, \aap, 715, L26

\bibitem[{{Delisle} \& {Ségransan}(2022)}]{delisle_2022_analytical}
{Delisle}, J.-B. \& {Ségransan}, D. 2022, \aap, 667, A172

\bibitem[{Ehrenreich {et~al.}(2011)Ehrenreich, Lagrange, Bouchy, Perrier,
  H{\'e}brard, Boisse, Bonfils, Arnold, Delfosse, Desort, D{\'i}az,
  Eggenberger, Forveille, Lovis, Moutou, Pepe, Pont, Santos, Santerne,
  S{\'e}gransan, Udry, \& Vidal-Madjar}]{Ehrenreich2010}
Ehrenreich, D., Lagrange, A.-M., Bouchy, F., {et~al.} 2011, \aap, 525, A85

\bibitem[{Emsenhuber {et~al.}(2021)Emsenhuber, Mordasini, Burn, Alibert, Benz,
  \& Asphaug}]{Emsenhuber2021b}
Emsenhuber, A., Mordasini, C., Burn, R., {et~al.} 2021, \aap, 656, A70

\bibitem[{{Fabrycky} \& {Tremaine}(2007)}]{fabrycky_2007_shrinking}
{Fabrycky}, D. \& {Tremaine}, S. 2007, \apj, 669, 1298–1315

\bibitem[{Fischer \& Valenti(2005)}]{FischerValenti2005}
Fischer, D.~A. \& Valenti, J. 2005, ApJ, 622, 1102

\bibitem[{Fulton \& Petigura(2018)}]{FultonPetigura2018}
Fulton, B.~J. \& Petigura, E.~A. 2018, \aj, 156, 264

\bibitem[{Fulton {et~al.}(2021)Fulton, Rosenthal, Hirsch, Isaacson, Howard,
  Dedrick, Sherstyuk, Blunt, Petigura, Knutson, {et~al.}}]{Fulton2021}
Fulton, B.~J., Rosenthal, L.~J., Hirsch, L.~A., {et~al.} 2021, ApJS, 255, 14

\bibitem[{{Gaia Collaboration} {et~al.}(2026{\natexlab{a}}){Gaia
  Collaboration}, {Babusiaux}, {Jorissen}, {Dsilva}, {Arenou}, \&
  {Creevey}}]{DR4-DPACP-234}
{Gaia Collaboration}, {Babusiaux}, C., {Jorissen}, A., {et~al.}
  2026{\natexlab{a}}, \aap, Gaia DR4 SI

\bibitem[{{Gaia Collaboration} {et~al.}(2026{\natexlab{b}}){Gaia
  Collaboration}, {Brown}, \& {Vallenari}}]{DR4-DPACP-297}
{Gaia Collaboration}, {Brown}, A., \& {Vallenari}, A. 2026{\natexlab{b}}, \aap,
  Gaia DR4 SI

\bibitem[{{Gaia Collaboration} {et~al.}(2026{\natexlab{c}}){Gaia
  Collaboration}, {Mazeh}, {Panuzzo}, {Holl}, \& {El-Badry}}]{DR4-DPACP-225}
{Gaia Collaboration}, {Mazeh}, T., {Panuzzo}, P., {Holl}, B., \& {El-Badry}, K.
  2026{\natexlab{c}}, \aap, Gaia DR4 SI

\bibitem[{{Gaia Collaboration} {et~al.}(2024){Gaia Collaboration}, Panuzzo,
  Mazeh, Arenou, {et~al.}}]{Panuzzo2024}
{Gaia Collaboration}, Panuzzo, P., Mazeh, T., Arenou, F., {et~al.} 2024,
  Astronomy \& Astrophysics, 686, L2

\bibitem[{{Gaia Collaboration} {et~al.}(2026{\natexlab{d}}){Gaia
  Collaboration}, {Sozzetti}, {Arenou}, \& {Babusiaux}}]{DR4-DPACP-292}
{Gaia Collaboration}, {Sozzetti}, A., {Arenou}, F., \& {Babusiaux}, C.
  2026{\natexlab{d}}, \aap, Gaia DR4 SI

\bibitem[{Gajdo{\v s} {et~al.}(2019)Gajdo{\v s}, Va{\v n}ko, \&
  Parimucha}]{Gajdos2019}
Gajdo{\v s}, P., Va{\v n}ko, M., \& Parimucha, {\v S}. 2019, Research in
  Astronomy and Astrophysics, 19, 41

\bibitem[{Giacalone {et~al.}(2026)Giacalone, Howard, Gilbert, Van~Zandt,
  Petigura, \& Handley}]{Giacalone2025}
Giacalone, S., Howard, A.~W., Gilbert, G.~J., {et~al.} 2026, AJ, 171, 75

\bibitem[{Gilbert {et~al.}(2026)Gilbert, Van~Zandt, Petigura, Giacalone,
  Howard, \& Handley}]{Gilbert2025}
Gilbert, G.~J., Van~Zandt, J., Petigura, E.~A., {et~al.} 2026, AJ, 171, 67

\bibitem[{{GRAVITY Collaboration} {et~al.}(2017){GRAVITY Collaboration},
  Abuter, Accardo, {et~al.}}]{GRAVITY2017}
{GRAVITY Collaboration}, Abuter, R., Accardo, M., {et~al.} 2017, Astronomy \&
  Astrophysics, 602, A94

\bibitem[{{GRAVITY Collaboration} {et~al.}(2020{\natexlab{a}}){GRAVITY
  Collaboration}, Abuter, Amorim, {et~al.}}]{GRAVITY2020S2}
{GRAVITY Collaboration}, Abuter, R., Amorim, A., {et~al.} 2020{\natexlab{a}},
  Astronomy \& Astrophysics, 636, L5

\bibitem[{{GRAVITY Collaboration} {et~al.}(2020{\natexlab{b}}){GRAVITY
  Collaboration}, Nowak, Lacour, {et~al.}}]{GRAVITY2020BetaPicb}
{GRAVITY Collaboration}, Nowak, M., Lacour, S., {et~al.} 2020{\natexlab{b}},
  Astronomy \& Astrophysics, 633, A110

\bibitem[{Grether \& Lineweaver(2006)}]{GretherLineweaver2006}
Grether, D. \& Lineweaver, C.~H. 2006, ApJ, 640, 1051

\bibitem[{{Haffert} {et~al.}(2019){Haffert}, {Bohn}, {de Boer}, {Snellen},
  {Brinchmann}, {Girard}, {Keller}, \& {Bacon}}]{Haffert2019}
{Haffert}, S.~Y., {Bohn}, A.~J., {de Boer}, J., {et~al.} 2019, Nature
  Astronomy, 3, 749

\bibitem[{Halbwachs {et~al.}(2000)Halbwachs, Arenou, Mayor, Udry, \&
  Queloz}]{Halbwachs2000}
Halbwachs, J.-L., Arenou, F., Mayor, M., Udry, S., \& Queloz, D. 2000, A\&A,
  355, 581

\bibitem[{Halbwachs {et~al.}(2023)Halbwachs, Pourbaix, Arenou, Galluccio,
  Guillout, Bauchet, Marchal, Sadowski, \& Teyssier}]{Halbwachs2023}
Halbwachs, J.-L., Pourbaix, D., Arenou, F., {et~al.} 2023, \aap, 674, A9

\bibitem[{{Hambly} \& {et al.}(2026)}]{2026gdr4.reptE..25H}
{Hambly}, N. \& {et al.} 2026, {Gaia DR4 documentation Chapter 25: Datamodel
  description}, Gaia DR4 documentation, European Space Agency; Gaia Data
  Processing and Analysis Consortium. Online at
  \url{https://gea.esac.esa.int/archive/documentation/GDR4/index.html}, id. 25

\bibitem[{{Hammond} {et~al.}(2025){Hammond}, {Christiaens}, {Price}, {Blakely},
  {Trevascus}, {Bonse}, {Cantalloube}, {Marleau}, {Pinte}, {Juillard},
  {Samland}, {Thompson}, \& {Wallace}}]{Hammond2025}
{Hammond}, I., {Christiaens}, V., {Price}, D.~J., {et~al.} 2025, \mnras, 539,
  1613

\bibitem[{{Harrison} {et~al.}(submitted){Harrison}, {C{\'a}novas}, {Hodgkin},
  {et~al.}}]{Harrison_inprep}
{Harrison}, D.~L., {C{\'a}novas}, H., {Hodgkin}, S.~T., {et~al.} submitted,
  \aap, placeholder: complete author list and year on acceptance

\bibitem[{{Hashimoto} {et~al.}(2012){Hashimoto}, {Dong}, {Kudo}, {Honda},
  {McClure}, {Zhu}, {Muto}, {Wisniewski}, {Abe}, {Brandner}, {Brandt},
  {Carson}, {Egner}, {Feldt}, {Fukagawa}, {Goto}, {Grady}, {Guyon}, {Hayano},
  {Hayashi}, {Hayashi}, {Henning}, {Hodapp}, {Ishii}, {Iye}, {Janson},
  {Kandori}, {Knapp}, {Kusakabe}, {Kuzuhara}, {Kwon}, {Matsuo}, {Mayama},
  {McElwain}, {Miyama}, {Morino}, {Moro-Martin}, {Nishimura}, {Pyo}, {Serabyn},
  {Suenaga}, {Suto}, {Suzuki}, {Takahashi}, {Takami}, {Takato}, {Terada},
  {Thalmann}, {Tomono}, {Turner}, {Watanabe}, {Yamada}, {Takami}, {Usuda}, \&
  {Tamura}}]{Hashimoto2012}
{Hashimoto}, J., {Dong}, R., {Kudo}, T., {et~al.} 2012, \apjl, 758, L19

\bibitem[{{Heidari} {et~al.}(2025){Heidari}, {H{\'e}brard}, {Martioli},
  {Eastman}, {Jackson}, {et~al.}}]{Heidari2025}
{Heidari}, N., {H{\'e}brard}, G., {Martioli}, E., {et~al.} 2025, A\&A, 694, A36

\bibitem[{{Holl} {et~al.}(2023{\natexlab{a}}){Holl}, {Fabricius}, {Portell},
  {Lindegren}, {Panuzzo}, {Bernet}, {Casta{\~n}eda}, { Jevardat de Fombelle},
  {Audard}, {Ducourant}, { Harrison}, {Evans}, {Busso}, {Sozzetti}, {Gosset},
  {Arenou}, {De Angeli}, {Riello}, {Eyer}, {Rimoldini}, {Gavras}, {Mowlavi },
  {Nienartowicz}, {Lecoeur-Ta{\"\i}bi}, {Garc{ \'\i}a-Lario}, \&
  {Pourbaix}}]{holl_2023_gaia_b}
{Holl}, B., {Fabricius}, C., {Portell}, J., {et~al.} 2023{\natexlab{a}}, \aap,
  674, A25

\bibitem[{{Holl} {et~al.}(2023{\natexlab{b}}){Holl}, {Sozzetti}, {Sahlmann},
  {Giacobbe}, {S{\'e}gransan}, {Unger}, {Delisle}, { Barbato}, {Lattanzi},
  {Morbidelli}, \& { Sosnowska}}]{holl_2023_gaia}
{Holl}, B., {Sozzetti}, A., {Sahlmann}, J., {et~al.} 2023{\natexlab{b}}, \aap,
  674, A10

\bibitem[{Ida \& Lin(2004)}]{IdaLin2004}
Ida, S. \& Lin, D.~N.~C. 2004, ApJ, 616, 567

\bibitem[{Janssens {et~al.}(2022)Janssens, Shenar, Sana, Faigler, Langer,
  Marchant, Mazeh, Sch{\"u}rmann, \& Shahaf}]{Janssens2022}
Janssens, S., Shenar, T., Sana, H., {et~al.} 2022, Astronomy \& Astrophysics,
  658, A129

\bibitem[{{Jenkins} {et~al.}(2011){Jenkins}, {Murgas}, {Rojo}, {Jones},
  {Day-Jones}, {Jones}, {Clarke}, {Ruiz}, \&
  {Pinfield}}]{jenkins_2011_chromospheric}
{Jenkins}, J.~S., {Murgas}, F., {Rojo}, P., {et~al.} 2011, \aap, 531, A8

\bibitem[{Jorissen {et~al.}(2001)Jorissen, Mayor, \& Udry}]{Jorissen2001}
Jorissen, A., Mayor, M., \& Udry, S. 2001, A\&A, 379, 992

\bibitem[{{Kaufer} {et~al.}(1999){Kaufer}, {Stahl}, {Tubbesing},
  {N{\o}rregaard}, {Avila}, {Francois}, {Pasquini}, \& {Pizzella}}]{Kaufer1999}
{Kaufer}, A., {Stahl}, O., {Tubbesing}, S., {et~al.} 1999, The Messenger, 95, 8

\bibitem[{{Keppler} {et~al.}(2018){Keppler}, {Benisty}, {M{\"u}ller},
  {Henning}, {van Boekel}, {Cantalloube}, {Ginski}, {van Holstein}, {Maire},
  {Pohl}, {Samland}, {Avenhaus}, {Baudino}, {Boccaletti}, {de Boer},
  {Bonnefoy}, {Chauvin}, {Desidera}, {Langlois}, {Lazzoni}, {Marleau},
  {Mordasini}, {Pawellek}, {Stolker}, {Vigan}, {Zurlo}, {Birnstiel},
  {Brandner}, {Feldt}, {Flock}, {Girard}, {Gratton}, {Hagelberg}, {Isella},
  {Janson}, {Juhasz}, {Kemmer}, {Kral}, {Lagrange}, {Launhardt}, {Matter},
  {M{\'e}nard}, {Milli}, {Molli{\`e}re}, {Olofsson}, {P{\'e}rez}, {Pinilla},
  {Pinte}, {Quanz}, {Schmidt}, {Udry}, {Wahhaj}, {Williams}, {Buenzli},
  {Cudel}, {Dominik}, {Galicher}, {Kasper}, {Lannier}, {Mesa}, {Mouillet},
  {Peretti}, {Perrot}, {Salter}, {Sissa}, {Wildi}, {Abe}, {Antichi},
  {Augereau}, {Baruffolo}, {Baudoz}, {Bazzon}, {Beuzit}, {Blanchard}, {Brems},
  {Buey}, {De Caprio}, {Carbillet}, {Carle}, {Cascone}, {Cheetham}, {Claudi},
  {Costille}, {Delboulb{\'e}}, {Dohlen}, {Fantinel}, {Feautrier}, {Fusco},
  {Giro}, {Gluck}, {Gry}, {Hubin}, {Hugot}, {Jaquet}, {Le Mignant}, {Llored},
  {Madec}, {Magnard}, {Martinez}, {Maurel}, {Meyer}, {M{\"o}ller-Nilsson},
  {Moulin}, {Mugnier}, {Orign{\'e}}, {Pavlov}, {Perret}, {Petit}, {Pragt},
  {Puget}, {Rabou}, {Ramos}, {Rigal}, {Rochat}, {Roelfsema}, {Rousset}, {Roux},
  {Salasnich}, {Sauvage}, {Sevin}, {Soenke}, {Stadler}, {Suarez}, {Turatto}, \&
  {Weber}}]{Keppler2018}
{Keppler}, M., {Benisty}, M., {M{\"u}ller}, A., {et~al.} 2018, \aap, 617, A44

\bibitem[{{Keppler} {et~al.}(2019){Keppler}, {Teague}, {Bae}, {Benisty},
  {Henning}, {van Boekel}, {Chapillon}, {Pinilla}, {Williams}, {Bertrang},
  {Facchini}, {Flock}, {Ginski}, {Juhasz}, {Klahr}, {Liu}, {M{\"u}ller},
  {P{\'e}rez}, {Pohl}, {Rosotti}, {Samland}, \&
  {Semenov}}]{keppler_2019_highly}
{Keppler}, M., {Teague}, R., {Bae}, J., {et~al.} 2019, \aap, 625, A118

\bibitem[{{Kozai}(1962)}]{kozai_1962_secular}
{Kozai}, Y. 1962, \aj, 67, 591

\bibitem[{{Leike} {et~al.}(2020){Leike}, {Glatzle}, \&
  {En{\ss}lin}}]{Leike2020}
{Leike}, R.~H., {Glatzle}, M., \& {En{\ss}lin}, T.~A. 2020, \aap, 639, A138

\bibitem[{{Lidov}(1962)}]{lidov_1962_evolution}
{Lidov}, M.~L. 1962, \planss, 9, 719–759

\bibitem[{Maldonado \& Villaver(2017)}]{MaldonadoVillaver2017}
Maldonado, J. \& Villaver, E. 2017, A\&A, 602, A38

\bibitem[{Mamajek(2022)}]{Mamajek2022}
Mamajek, E.~E. 2022, A modern mean dwarf stellar color and effective
  temperature sequence, Online table, version 2022.04.16, updating Pecaut \&
  Mamajek (2013),
  \url{http://www.pas.rochester.edu/~emamajek/EEM_dwarf_UBVIJHK_colors_Teff.txt}

\bibitem[{Mann {et~al.}(2019)Mann, Dupuy, Kraus, Gaidos, Ansdell, Ireland,
  Rizzuto, Hung, Dittmann, Factor, {et~al.}}]{Mann2019}
Mann, A.~W., Dupuy, T., Kraus, A.~L., {et~al.} 2019, \apj, 871, 63

\bibitem[{Mann {et~al.}(2015)Mann, Feiden, Gaidos, Boyajian, \& von
  Braun}]{Mann2015}
Mann, A.~W., Feiden, G.~A., Gaidos, E., Boyajian, T., \& von Braun, K. 2015,
  \apj, 804, 64

\bibitem[{{Marchal} \& {Bozis}(1982)}]{marchal_1982_hill}
{Marchal}, C. \& {Bozis}, G. 1982, Celestial Mechanics, 26, 311

\bibitem[{{Marcussen} \& {Albrecht}(2023)}]{MarcussenAlbrecht2023}
{Marcussen}, M.~L. \& {Albrecht}, S.~H. 2023, \aj, 165, 266

\bibitem[{Marcy \& Benitz(1989)}]{MarcyBenitz1989}
Marcy, G.~W. \& Benitz, K.~J. 1989, ApJ, 344, 441

\bibitem[{{Marcy} {et~al.}(2014){Marcy}, {Isaacson}, {Howard},
  {et~al.}}]{Marcy2014}
{Marcy}, G.~W., {Isaacson}, H., {Howard}, A.~W., {et~al.} 2014, ApJS, 210, 20

\bibitem[{Mayor {et~al.}(1998)Mayor, Queloz, \& Udry}]{MayorQuelozUdry1998}
Mayor, M., Queloz, D., \& Udry, S. 1998, in Astronomical Society of the Pacific
  Conference Series, Vol. 134, Brown Dwarfs and Extrasolar Planets, ed.
  R.~Rebolo, E.~L. Mart{\'i}n, \& M.~R. Zapatero~Osorio, 140--151

\bibitem[{Mazeh {et~al.}(1998)Mazeh, Goldberg, \&
  Latham}]{MazehGoldbergLatham1998}
Mazeh, T., Goldberg, D., \& Latham, D.~W. 1998, ApJL, 501, L199

\bibitem[{{Mesa} {et~al.}(2019){Mesa}, {Keppler}, {Cantalloube}, {Rodet},
  {Charnay}, {Gratton}, {Langlois}, {Boccaletti}, {Bonnefoy}, {Vigan},
  {Flasseur}, {Bae}, {Benisty}, {Chauvin}, {de Boer}, {Desidera}, {Henning},
  {Lagrange}, {Meyer}, {Milli}, {M{\"u}ller}, {Pairet}, {Zurlo}, {Antoniucci},
  {Baudino}, {Brown Sevilla}, {Cascone}, {Cheetham}, {Claudi}, {Delorme},
  {D'Orazi}, {Feldt}, {Hagelberg}, {Janson}, {Kral}, {Lagadec}, {Lazzoni},
  {Ligi}, {Maire}, {Martinez}, {Menard}, {Meunier}, {Perrot}, {Petrus},
  {Pinte}, {Rickman}, {Rochat}, {Rouan}, {Samland}, {Sauvage}, {Schmidt},
  {Udry}, {Weber}, \& {Wildi}}]{Mesa2019}
{Mesa}, D., {Keppler}, M., {Cantalloube}, F., {et~al.} 2019, \aap, 632, A25

\bibitem[{Mordasini {et~al.}(2012)Mordasini, Alibert, Benz, Klahr, \&
  Henning}]{Mordasini2012}
Mordasini, C., Alibert, Y., Benz, W., Klahr, H., \& Henning, T. 2012, \aap,
  541, A97

\bibitem[{Morton {et~al.}(2016)Morton, Bryson, Coughlin, {et~al.}}]{Morton2016}
Morton, T.~D., Bryson, S.~T., Coughlin, J.~L., {et~al.} 2016, ApJ, 822, 86

\bibitem[{Muirhead {et~al.}(2013)Muirhead, Vanderburg, Shporer, Becker, Swift,
  Lloyd, Fuller, Zhao, Hinkley, Pineda, Bottom, Howard, {von Braun}, Boyajian,
  Law, Baranec, Riddle, Ramaprakash, Tendulkar, Bui, Burse, Chordia, Das,
  Dekany, Punnadi, \& Johnson}]{Muirhead2013}
Muirhead, P.~S., Vanderburg, A., Shporer, A., {et~al.} 2013, \apj, 767, 111

\bibitem[{{M{\"u}ller} {et~al.}(2018){M{\"u}ller}, {Keppler}, {Henning},
  {Samland}, {Chauvin}, {Beust}, {Maire}, {Molaverdikhani}, {van Boekel},
  {Benisty}, {Boccaletti}, {Bonnefoy}, {Cantalloube}, {Charnay}, {Baudino},
  {Gennaro}, {Long}, {Cheetham}, {Desidera}, {Feldt}, {Fusco}, {Girard},
  {Gratton}, {Hagelberg}, {Janson}, {Lagrange}, {Langlois}, {Lazzoni}, {Ligi},
  {M{\'e}nard}, {Mesa}, {Meyer}, {Molli{\`e}re}, {Mordasini}, {Moulin},
  {Pavlov}, {Pawellek}, {Quanz}, {Ramos}, {Rouan}, {Sissa}, {Stadler}, {Vigan},
  {Wahhaj}, {Weber}, \& {Zurlo}}]{Muller2018}
{M{\"u}ller}, A., {Keppler}, M., {Henning}, T., {et~al.} 2018, \aap, 617, L2

\bibitem[{{Palicio} {et~al.}(2026{\natexlab{a}}){Palicio}, {Recio-Blanco}, \&
  {de Laverny}}]{DR4-DPACP-265}
{Palicio}, P., {Recio-Blanco}, A., \& {de Laverny}, P. 2026{\natexlab{a}},
  \aap, Gaia DR4 SI

\bibitem[{{Palicio} {et~al.}(2026{\natexlab{b}}){Palicio}, {Recio-Blanco}, \&
  {de Laverny}}]{GSPSpecCalibDR4}
{Palicio}, P.~A., {Recio-Blanco}, A., \& {de Laverny}, P. 2026{\natexlab{b}},
  Bias and calibration of GSP-Spec products for {Gaia} DR4, Technical Note
  GAIA-C8-TN-OCA-PAP-002, Gaia Data Processing and Analysis Consortium (DPAC)

\bibitem[{Penoyre {et~al.}(2020)Penoyre, Belokurov, Evans,
  {et~al.}}]{Penoyre2020}
Penoyre, Z., Belokurov, V., Evans, N.~W., {et~al.} 2020, \mnras, 495, 321

\bibitem[{{Pepe} {et~al.}(2000){Pepe}, {Mayor}, {Delabre}, {Kohler}, {Lacroix},
  {Queloz}, {Udry}, {Benz}, {Bertaux}, \& {Sivan}}]{Pepe2000}
{Pepe}, F., {Mayor}, M., {Delabre}, B., {et~al.} 2000, in Proc. SPIE, Vol.
  4008, Optical and IR Telescope Instrumentation and Detectors, ed.
  A.~{Moorwood}, 582--592

\bibitem[{Riello {et~al.}(2021)Riello, {De Angeli}, Evans, Montegriffo,
  Carrasco, Busso, Palaversa, Burgess, Diener, Davidson, {et~al.}}]{Riello2021}
Riello, M., {De Angeli}, F., Evans, D.~W., {et~al.} 2021, \aap, 649, A3

\bibitem[{Rosenthal {et~al.}(2021)Rosenthal, Fulton, Hirsch, Isaacson, Howard,
  Dedrick, Sherstyuk, Blunt, Petigura, Knutson, {et~al.}}]{Rosenthal2021}
Rosenthal, L.~J., Fulton, B.~J., Hirsch, L.~A., {et~al.} 2021, ApJS, 255, 8

\bibitem[{{Sahlmann} {et~al.}(2026){Sahlmann}, {Delisle}, \&
  {Holl}}]{DR4-DPACP-223}
{Sahlmann}, J., {Delisle}, J.-B., \& {Holl}, B. 2026, \aap, Gaia DR4 SI

\bibitem[{Sahlmann {et~al.}(2011)Sahlmann, S{\'e}gransan, Queloz, Udry, Santos,
  Marmier, Mayor, Naef, Pepe, \& Zucker}]{Sahlmann2011}
Sahlmann, J., S{\'e}gransan, D., Queloz, D., {et~al.} 2011, A\&A, 525, A95

\bibitem[{Santos {et~al.}(2017)Santos, Adibekyan, Figueira, Andreasen, Barros,
  Delgado-Mena, Demangeon, Faria, Oshagh, Sousa, Viana, \&
  Ferreira}]{Santos2017}
Santos, N.~C., Adibekyan, V., Figueira, P., {et~al.} 2017, A\&A, 603, A30

\bibitem[{Santos {et~al.}(2004)Santos, Israelian, \& Mayor}]{Santos2004}
Santos, N.~C., Israelian, G., \& Mayor, M. 2004, A\&A, 415, 1153

\bibitem[{Santos {et~al.}(2013)Santos, Sousa, Mortier, {et~al.}}]{Santos2013}
Santos, N.~C., Sousa, S.~G., Mortier, A., {et~al.} 2013, \aap, 556, A150

\bibitem[{Schlaufman(2018)}]{Schlaufman2018}
Schlaufman, K.~C. 2018, ApJ, 853, 37

\bibitem[{Shahaf {et~al.}(2023)Shahaf, Bashi, Mazeh, Faigler, Arenou, El-Badry,
  \& Rix}]{Shahaf2023}
Shahaf, S., Bashi, D., Mazeh, T., {et~al.} 2023, MNRAS, 518, 2991

\bibitem[{Shahaf {et~al.}(2019)Shahaf, Mazeh, Faigler, \& Holl}]{Shahaf2019}
Shahaf, S., Mazeh, T., Faigler, S., \& Holl, B. 2019, \mnras, 487, 5610

\bibitem[{Sousa {et~al.}(2021)Sousa, Adibekyan, Delgado-Mena,
  {et~al.}}]{Sousa2021}
Sousa, S.~G., Adibekyan, V., Delgado-Mena, E., {et~al.} 2021, \aap, 656, A53

\bibitem[{Stef{\'a}nsson {et~al.}(2025)Stef{\'a}nsson, Mahadevan, Winn,
  {et~al.}}]{Stefansson2025}
Stef{\'a}nsson, G., Mahadevan, S., Winn, J.~N., {et~al.} 2025, \aj, 169, 107

\bibitem[{{Sterzik} \& {Tokovinin}(2002)}]{sterzik_2002_relative}
{Sterzik}, M.~F. \& {Tokovinin}, A.~A. 2002, \aap, 384, 1030

\bibitem[{{Tokovinin}(2017)}]{tokovinin_2017_orbit}
{Tokovinin}, A. 2017, \apj, 844, 103

\bibitem[{{Trevascus} {et~al.}(2025){Trevascus}, {Blunt}, {Christiaens},
  {Matthews}, {Hammond}, {Brandner}, {Wang}, {Lacour}, {Vigan}, {Balmer},
  {Bonnefoy}, {Burn}, {Chauvin}, {Gratton}, {Houll{\'e}}, {Hinkley},
  {Kammerer}, {Kreidberg}, {Marleau}, {Mesa}, {Otten}, {Nowak}, {Rickman},
  {Sanchez-Bermudez}, \& {Sauter}}]{Trevascus2025}
{Trevascus}, D., {Blunt}, S., {Christiaens}, V., {et~al.} 2025, \aap, 698, A19

\bibitem[{Udry {et~al.}(2002)Udry, Mayor, Naef, Pepe, Queloz, Santos, \&
  Burnet}]{Udry2002}
Udry, S., Mayor, M., Naef, D., {et~al.} 2002, A\&A, 390, 267

\bibitem[{{Udry} {et~al.}(2000){Udry}, {Mayor}, {Naef}, {Pepe}, {Queloz},
  {Santos}, {Burnet}, {Confino}, \& {Melo}}]{Udry2000}
{Udry}, S., {Mayor}, M., {Naef}, D., {et~al.} 2000, \aap, 356, 590

\bibitem[{{Ulla} \& {et al.}(2026)}]{2026gdr4.reptE..16U}
{Ulla}, A. \& {et al.} 2026, {Gaia DR4 documentation Chapter 16: Astrophysical
  parameters}, Gaia DR4 documentation, European Space Agency; Gaia Data
  Processing and Analysis Consortium. Online at
  \url{https://gea.esac.esa.int/archive/documentation/GDR4/index.html}, id. 16

\bibitem[{Unger {et~al.}(2023)Unger, S{\'e}gransan, Barbato, Delisle, Sahlmann,
  Holl, \& Udry}]{Unger2023}
Unger, N., S{\'e}gransan, D., Barbato, D., {et~al.} 2023, A\&A, 680, A16

\bibitem[{Van~Zandt {et~al.}(2026)Van~Zandt, Gilbert, Petigura, Giacalone,
  Howard, \& Handley}]{VanZandt2025}
Van~Zandt, J., Gilbert, G.~J., Petigura, E.~A., {et~al.} 2026, AJ, 171, 267

\bibitem[{{von Zeipel}(1910)}]{vonzeipel_1910_lapplication}
{von Zeipel}, H. 1910, Astronomische Nachrichten, 183, 345

\bibitem[{{Wang} {et~al.}(2021){Wang}, {Vigan}, {Lacour}, {Nowak}, {Stolker},
  {De Rosa}, {Ginzburg}, {Gao}, {Abuter}, {Amorim}, {Asensio-Torres},
  {Baub{\"o}ck}, {Benisty}, {Berger}, {Beust}, {Beuzit}, {Blunt}, {Boccaletti},
  {Bohn}, {Bonnefoy}, {Bonnet}, {Brandner}, {Cantalloube}, {Caselli},
  {Charnay}, {Chauvin}, {Choquet}, {Christiaens}, {Cl{\'e}net}, {Coud{\'e} Du
  Foresto}, {Cridland}, {de Zeeuw}, {Dembet}, {Dexter}, {Drescher}, {Duvert},
  {Eckart}, {Eisenhauer}, {Facchini}, {Gao}, {Garcia}, {Garcia Lopez},
  {Gardner}, {Gendron}, {Genzel}, {Gillessen}, {Girard}, {Haubois},
  {Hei{\ss}el}, {Henning}, {Hinkley}, {Hippler}, {Horrobin}, {Houll{\'e}},
  {Hubert}, {Jim{\'e}nez-Rosales}, {Jocou}, {Kammerer}, {Keppler}, {Kervella},
  {Meyer}, {Kreidberg}, {Lagrange}, {Lapeyr{\`e}re}, {Le Bouquin}, {L{\'e}na},
  {Lutz}, {Maire}, {M{\'e}nard}, {M{\'e}rand}, {Molli{\`e}re}, {Monnier},
  {Mouillet}, {M{\"u}ller}, {Nasedkin}, {Ott}, {Otten}, {Paladini}, {Paumard},
  {Perraut}, {Perrin}, {Pfuhl}, {Pueyo}, {Rameau}, {Rodet},
  {Rodr{\'\i}guez-Coira}, {Rousset}, {Scheithauer}, {Shangguan}, {Shimizu},
  {Stadler}, {Straub}, {Straubmeier}, {Sturm}, {Tacconi}, {van Dishoeck},
  {Vincent}, {von Fellenberg}, {Ward-Duong}, {Widmann}, {Wieprecht},
  {Wiezorrek}, {Woillez}, \& {Gravity Collaboration}}]{Wang2021}
{Wang}, J.~J., {Vigan}, A., {Lacour}, S., {et~al.} 2021, \aj, 161, 148

\bibitem[{Whitworth(2018)}]{Whitworth2018}
Whitworth, A.~P. 2018, in Handbook of Exoplanets (Springer)

\bibitem[{{Worley}(1967)}]{worley_1967_multiple}
{Worley}, C.~E. 1967, in On the Evolution of Double Stars, ed. J.~{Dommanget},
  Vol.~17, 221

\bibitem[{Yamaguchi {et~al.}(2025)Yamaguchi, El-Badry, \&
  Shahaf}]{Yamaguchi2025}
Yamaguchi, N., El-Badry, K., \& Shahaf, S. 2025, \pasp, 137, 104205

\bibitem[{Yee \& Winn(2023)}]{YeeWinn2023}
Yee, S.~W. \& Winn, J.~N. 2023, ApJL, 949, L21

\bibitem[{Zhang(2025)}]{Zhang2025}
Zhang, K. 2025, ApJL, 995, L55

\bibitem[{Zucker \& Mazeh(2001{\natexlab{a}})}]{ZuckerMazeh2001}
Zucker, S. \& Mazeh, T. 2001{\natexlab{a}}, ApJ, 562, 549

\bibitem[{Zucker \& Mazeh(2001{\natexlab{b}})}]{ZuckerMazeh2001maxlima}
Zucker, S. \& Mazeh, T. 2001{\natexlab{b}}, ApJ, 562, 1038

\end{thebibliography}
\end{document}